\documentclass[11pt]{article}

\usepackage[a4paper,margin=30mm]{geometry}
\usepackage[round,authoryear]{natbib}
\usepackage{microtype}
\usepackage{pp-manuscript}
\usepackage[hidelinks]{hyperref}
\usepackage[capitalise,nameinlink,noabbrev]{cleveref}

\newcommand{\papertitle}{Firms Are Portfolios: Measuring Corporate
Diversification with Language-Model Representations}

\newcommand{\paperauthors}{Marcus Gawronsky, Chun-Sung Huang}

\newcommand{\paperaffiliations}{Department of Finance and Tax,
University of Cape Town}

\newcommand{\paperdate}{December 2026}

\newcommand{\paperkeywords}{Corporate diversification; Return volatility;
  Optimal transport; Geodesic MAD; Herfindahl--Hirschman index; Spectral peer
factors}
\newcommand{\paperjel}{G11; G12; G32; C58; C63}

\ppDeclareValue{p4-tav-n-firms}{100}
\ppDeclareValue{p4-tav-n-quarters}{38}
\ppDeclareValue{p4-tav-n-days}{2435}
\ppDeclareValue{p4-tav-date-start}{2016-08-03}
\ppDeclareValue{p4-tav-date-end}{2026-04-10}

\ppDeclareValue{p4-tav-cs-q-mmd2-beta}{0.420554}
\ppDeclareValue{p4-tav-cs-q-mmd2-t}{4.097994}
\ppDeclareValue{p4-tav-cs-q-mmd2-p}{0.000086}
\ppDeclareValue{p4-tav-cs-q-mmd2-r2-pct}{17.686576}
\ppDeclareValue{p4-tav-cs-q-mmd2-rho}{0.468287}
\ppDeclareValue{p4-tav-cs-q-mmd2-rho-p}{0.000001}
\ppDeclareValue{p4-tav-cs-q-energy-beta}{0.414497}
\ppDeclareValue{p4-tav-cs-q-energy-t}{3.995978}
\ppDeclareValue{p4-tav-cs-q-energy-p}{0.000125}
\ppDeclareValue{p4-tav-cs-q-energy-r2-pct}{17.180813}
\ppDeclareValue{p4-tav-cs-q-energy-rho}{0.467627}
\ppDeclareValue{p4-tav-cs-q-energy-rho-p}{0.000001}
\ppDeclareValue{p4-tav-cs-q-deb-beta}{0.240880}
\ppDeclareValue{p4-tav-cs-q-deb-t}{2.287403}
\ppDeclareValue{p4-tav-cs-q-deb-p}{0.024322}
\ppDeclareValue{p4-tav-cs-q-deb-r2-pct}{5.802302}
\ppDeclareValue{p4-tav-cs-q-deb-rho}{0.263882}
\ppDeclareValue{p4-tav-cs-q-deb-rho-p}{0.007982}
\ppDeclareValue{p4-tav-cs-q-raw-beta}{-0.326776}
\ppDeclareValue{p4-tav-cs-q-raw-t}{-3.649279}
\ppDeclareValue{p4-tav-cs-q-raw-p}{0.000424}
\ppDeclareValue{p4-tav-cs-q-raw-r2-pct}{10.678243}
\ppDeclareValue{p4-tav-cs-q-raw-rho}{-0.393255}
\ppDeclareValue{p4-tav-cs-q-raw-rho-p}{0.000052}
\ppDeclareValue{p4-tav-cs-q-hr-deb-beta}{-0.376734}
\ppDeclareValue{p4-tav-cs-q-hr-deb-t}{-1.879173}
\ppDeclareValue{p4-tav-cs-q-hr-deb-p}{0.063223}
\ppDeclareValue{p4-tav-cs-q-hr-energy-beta}{0.732251}
\ppDeclareValue{p4-tav-cs-q-hr-energy-t}{3.291059}
\ppDeclareValue{p4-tav-cs-q-hr-energy-p}{0.001393}
\ppDeclareValue{p4-tav-cs-q-hr-r2-pct}{21.276884}

\ppDeclareValue{p4-tav-cs-a-mmd2-beta}{0.274064}
\ppDeclareValue{p4-tav-cs-a-mmd2-t}{1.847271}
\ppDeclareValue{p4-tav-cs-a-mmd2-p}{0.067725}
\ppDeclareValue{p4-tav-cs-a-mmd2-r2-pct}{7.511130}
\ppDeclareValue{p4-tav-cs-a-mmd2-rho}{0.408653}
\ppDeclareValue{p4-tav-cs-a-mmd2-rho-p}{0.000024}
\ppDeclareValue{p4-tav-cs-a-energy-beta}{0.266601}
\ppDeclareValue{p4-tav-cs-a-energy-t}{1.856101}
\ppDeclareValue{p4-tav-cs-a-energy-p}{0.066444}
\ppDeclareValue{p4-tav-cs-a-energy-r2-pct}{7.107625}
\ppDeclareValue{p4-tav-cs-a-energy-rho}{0.410273}
\ppDeclareValue{p4-tav-cs-a-energy-rho-p}{0.000022}
\ppDeclareValue{p4-tav-cs-a-deb-beta}{0.292788}
\ppDeclareValue{p4-tav-cs-a-deb-t}{2.544088}
\ppDeclareValue{p4-tav-cs-a-deb-p}{0.012519}
\ppDeclareValue{p4-tav-cs-a-deb-r2-pct}{8.572506}
\ppDeclareValue{p4-tav-cs-a-deb-rho}{0.315992}
\ppDeclareValue{p4-tav-cs-a-deb-rho-p}{0.001362}
\ppDeclareValue{p4-tav-cs-a-raw-beta}{-0.302347}
\ppDeclareValue{p4-tav-cs-a-raw-t}{-3.389646}
\ppDeclareValue{p4-tav-cs-a-raw-p}{0.001010}
\ppDeclareValue{p4-tav-cs-a-raw-r2-pct}{9.141350}
\ppDeclareValue{p4-tav-cs-a-raw-rho}{-0.360732}
\ppDeclareValue{p4-tav-cs-a-raw-rho-p}{0.000227}
\ppDeclareValue{p4-tav-cs-a-hr-deb-beta}{0.222720}
\ppDeclareValue{p4-tav-cs-a-hr-deb-t}{1.276428}
\ppDeclareValue{p4-tav-cs-a-hr-deb-p}{0.204852}
\ppDeclareValue{p4-tav-cs-a-hr-energy-beta}{0.086788}
\ppDeclareValue{p4-tav-cs-a-hr-energy-t}{0.431855}
\ppDeclareValue{p4-tav-cs-a-hr-energy-p}{0.666805}
\ppDeclareValue{p4-tav-cs-a-hr-r2-pct}{8.834764}

\ppDeclareValue{p4-tav-cs-5y-mmd2-beta}{0.211757}
\ppDeclareValue{p4-tav-cs-5y-mmd2-t}{2.206612}
\ppDeclareValue{p4-tav-cs-5y-mmd2-p}{0.029676}
\ppDeclareValue{p4-tav-cs-5y-mmd2-r2-pct}{4.484090}
\ppDeclareValue{p4-tav-cs-5y-mmd2-rho}{0.192883}
\ppDeclareValue{p4-tav-cs-5y-mmd2-rho-p}{0.054520}
\ppDeclareValue{p4-tav-cs-5y-energy-beta}{0.202683}
\ppDeclareValue{p4-tav-cs-5y-energy-t}{2.106276}
\ppDeclareValue{p4-tav-cs-5y-energy-p}{0.037735}
\ppDeclareValue{p4-tav-cs-5y-energy-r2-pct}{4.108027}
\ppDeclareValue{p4-tav-cs-5y-energy-rho}{0.206169}
\ppDeclareValue{p4-tav-cs-5y-energy-rho-p}{0.039597}
\ppDeclareValue{p4-tav-cs-5y-deb-beta}{0.203413}
\ppDeclareValue{p4-tav-cs-5y-deb-t}{2.215037}
\ppDeclareValue{p4-tav-cs-5y-deb-p}{0.029073}
\ppDeclareValue{p4-tav-cs-5y-deb-r2-pct}{4.137689}
\ppDeclareValue{p4-tav-cs-5y-deb-rho}{0.220966}
\ppDeclareValue{p4-tav-cs-5y-deb-rho-p}{0.027156}
\ppDeclareValue{p4-tav-cs-5y-raw-beta}{-0.267056}
\ppDeclareValue{p4-tav-cs-5y-raw-t}{-2.964476}
\ppDeclareValue{p4-tav-cs-5y-raw-p}{0.003807}
\ppDeclareValue{p4-tav-cs-5y-raw-r2-pct}{7.131884}
\ppDeclareValue{p4-tav-cs-5y-raw-rho}{-0.317372}
\ppDeclareValue{p4-tav-cs-5y-raw-rho-p}{0.001293}
\ppDeclareValue{p4-tav-cs-5y-hr-deb-beta}{0.123574}
\ppDeclareValue{p4-tav-cs-5y-hr-deb-t}{0.867761}
\ppDeclareValue{p4-tav-cs-5y-hr-deb-p}{0.387667}
\ppDeclareValue{p4-tav-cs-5y-hr-energy-beta}{0.121442}
\ppDeclareValue{p4-tav-cs-5y-hr-energy-t}{0.827634}
\ppDeclareValue{p4-tav-cs-5y-hr-energy-p}{0.409909}
\ppDeclareValue{p4-tav-cs-5y-hr-r2-pct}{4.975081}

\ppDeclareValue{p4-tav-cs-q-sys-beta}{0.114720}
\ppDeclareValue{p4-tav-cs-q-sys-t}{1.106676}
\ppDeclareValue{p4-tav-cs-q-sys-p}{0.271143}
\ppDeclareValue{p4-tav-cs-q-sys-r2-pct}{1.316075}
\ppDeclareValue{p4-tav-cs-q-sys-rho}{0.093177}
\ppDeclareValue{p4-tav-cs-q-tot-beta}{0.314792}
\ppDeclareValue{p4-tav-cs-q-tot-t}{3.066881}
\ppDeclareValue{p4-tav-cs-q-tot-p}{0.002796}
\ppDeclareValue{p4-tav-cs-q-tot-r2-pct}{9.909420}
\ppDeclareValue{p4-tav-cs-q-tot-rho}{0.330417}

\ppDeclareValue{p4-tav-fe-logrv-mmd2-n-obs}{3700}
\ppDeclareValue{p4-tav-fe-logrv-mmd2-n-periods}{37}
\ppDeclareValue{p4-tav-fe-logrv-mmd2-slope}{2.148841}
\ppDeclareValue{p4-tav-fe-logrv-mmd2-r}{0.057918}
\ppDeclareValue{p4-tav-fe-logrv-mmd2-t-homo}{3.463464}
\ppDeclareValue{p4-tav-fe-logrv-mmd2-t-twoway}{2.298382}
\ppDeclareValue{p4-tav-fe-logrv-mmd2-p-twoway}{0.027455}
\ppDeclareValue{p4-tav-fe-logrv-energy-n-obs}{3700}
\ppDeclareValue{p4-tav-fe-logrv-energy-n-periods}{37}
\ppDeclareValue{p4-tav-fe-logrv-energy-slope}{1.876765}
\ppDeclareValue{p4-tav-fe-logrv-energy-r}{0.057661}
\ppDeclareValue{p4-tav-fe-logrv-energy-t-homo}{3.448034}
\ppDeclareValue{p4-tav-fe-logrv-energy-t-twoway}{2.236011}
\ppDeclareValue{p4-tav-fe-logrv-energy-p-twoway}{0.031641}
\ppDeclareValue{p4-tav-fe-logrv-deb-n-obs}{3082}
\ppDeclareValue{p4-tav-fe-logrv-deb-n-periods}{36}
\ppDeclareValue{p4-tav-fe-logrv-deb-slope}{-0.040951}
\ppDeclareValue{p4-tav-fe-logrv-deb-r}{-0.005297}
\ppDeclareValue{p4-tav-fe-logrv-deb-t-homo}{-0.287539}
\ppDeclareValue{p4-tav-fe-logrv-deb-t-twoway}{-0.248386}
\ppDeclareValue{p4-tav-fe-logrv-deb-p-twoway}{0.805287}
\ppDeclareValue{p4-tav-fe-logrv-raw-n-obs}{3082}
\ppDeclareValue{p4-tav-fe-logrv-raw-n-periods}{36}
\ppDeclareValue{p4-tav-fe-logrv-raw-slope}{-0.943067}
\ppDeclareValue{p4-tav-fe-logrv-raw-r}{-0.134083}
\ppDeclareValue{p4-tav-fe-logrv-raw-t-homo}{-7.345214}
\ppDeclareValue{p4-tav-fe-logrv-raw-t-twoway}{-4.786755}
\ppDeclareValue{p4-tav-fe-logrv-raw-p-twoway}{0.000031}

\ppDeclareValue{p4-tav-fe-dlogrv-mmd2-n-obs}{3700}
\ppDeclareValue{p4-tav-fe-dlogrv-mmd2-n-periods}{37}
\ppDeclareValue{p4-tav-fe-dlogrv-mmd2-slope}{1.779191}
\ppDeclareValue{p4-tav-fe-dlogrv-mmd2-r}{0.061337}
\ppDeclareValue{p4-tav-fe-dlogrv-mmd2-t-homo}{3.668657}
\ppDeclareValue{p4-tav-fe-dlogrv-mmd2-t-twoway}{2.297959}
\ppDeclareValue{p4-tav-fe-dlogrv-mmd2-p-twoway}{0.027482}
\ppDeclareValue{p4-tav-fe-dlogrv-energy-n-obs}{3700}
\ppDeclareValue{p4-tav-fe-dlogrv-energy-n-periods}{37}
\ppDeclareValue{p4-tav-fe-dlogrv-energy-slope}{1.523345}
\ppDeclareValue{p4-tav-fe-dlogrv-energy-r}{0.059863}
\ppDeclareValue{p4-tav-fe-dlogrv-energy-t-homo}{3.580185}
\ppDeclareValue{p4-tav-fe-dlogrv-energy-t-twoway}{2.255510}
\ppDeclareValue{p4-tav-fe-dlogrv-energy-p-twoway}{0.030275}
\ppDeclareValue{p4-tav-fe-dlogrv-deb-n-obs}{3082}
\ppDeclareValue{p4-tav-fe-dlogrv-deb-n-periods}{36}
\ppDeclareValue{p4-tav-fe-dlogrv-deb-slope}{0.075705}
\ppDeclareValue{p4-tav-fe-dlogrv-deb-r}{0.012428}
\ppDeclareValue{p4-tav-fe-dlogrv-deb-t-homo}{0.674733}
\ppDeclareValue{p4-tav-fe-dlogrv-deb-t-twoway}{0.608724}
\ppDeclareValue{p4-tav-fe-dlogrv-deb-p-twoway}{0.546638}
\ppDeclareValue{p4-tav-fe-dlogrv-raw-n-obs}{3082}
\ppDeclareValue{p4-tav-fe-dlogrv-raw-n-periods}{36}
\ppDeclareValue{p4-tav-fe-dlogrv-raw-slope}{0.006618}
\ppDeclareValue{p4-tav-fe-dlogrv-raw-r}{0.001194}
\ppDeclareValue{p4-tav-fe-dlogrv-raw-t-homo}{0.064834}
\ppDeclareValue{p4-tav-fe-dlogrv-raw-t-twoway}{0.068812}
\ppDeclareValue{p4-tav-fe-dlogrv-raw-p-twoway}{0.945531}

\ppDeclareValue{p4-tav-k40-mean-raw}{1.251281}
\ppDeclareValue{p4-tav-k40-mean-self}{1.171289}
\ppDeclareValue{p4-tav-k40-mean-deb}{0.079992}
\ppDeclareValue{p4-tav-k40-raw-t}{-3.060729}
\ppDeclareValue{p4-tav-k40-deb-beta}{0.147404}
\ppDeclareValue{p4-tav-k40-deb-t}{1.448160}
\ppDeclareValue{p4-tav-k40-deb-p}{0.150764}
\ppDeclareValue{p4-tav-k100-mean-raw}{1.168180}
\ppDeclareValue{p4-tav-k100-mean-self}{1.055906}
\ppDeclareValue{p4-tav-k100-mean-deb}{0.112274}
\ppDeclareValue{p4-tav-k100-raw-t}{-2.935631}
\ppDeclareValue{p4-tav-k100-deb-beta}{0.295047}
\ppDeclareValue{p4-tav-k100-deb-t}{3.216085}
\ppDeclareValue{p4-tav-k100-deb-p}{0.001761}
\ppDeclareValue{p4-tav-k250-mean-raw}{1.094416}
\ppDeclareValue{p4-tav-k250-mean-self}{0.948390}
\ppDeclareValue{p4-tav-k250-mean-deb}{0.146026}
\ppDeclareValue{p4-tav-k250-raw-t}{-3.010708}
\ppDeclareValue{p4-tav-k250-deb-beta}{0.234896}
\ppDeclareValue{p4-tav-k250-deb-t}{2.538061}
\ppDeclareValue{p4-tav-k250-deb-p}{0.012722}
\ppDeclareValue{p4-tav-k500-mean-raw}{1.042899}
\ppDeclareValue{p4-tav-k500-mean-self}{0.865742}
\ppDeclareValue{p4-tav-k500-mean-deb}{0.177157}
\ppDeclareValue{p4-tav-k500-raw-t}{-3.021890}
\ppDeclareValue{p4-tav-k500-deb-beta}{0.220621}
\ppDeclareValue{p4-tav-k500-deb-t}{2.388165}
\ppDeclareValue{p4-tav-k500-deb-p}{0.018849}
\ppDeclareValue{p4-tav-k1000-mean-raw}{0.998958}
\ppDeclareValue{p4-tav-k1000-mean-self}{0.784825}
\ppDeclareValue{p4-tav-k1000-mean-deb}{0.214133}
\ppDeclareValue{p4-tav-k1000-raw-t}{-2.735598}
\ppDeclareValue{p4-tav-k1000-deb-beta}{0.251709}
\ppDeclareValue{p4-tav-k1000-deb-t}{2.787566}
\ppDeclareValue{p4-tav-k1000-deb-p}{0.006379}

\ppDeclareValue{p4-tav-eps0p05-beta}{-0.306769}
\ppDeclareValue{p4-tav-eps0p05-t}{-3.386514}
\ppDeclareValue{p4-tav-eps0p05-p}{0.001020}
\ppDeclareValue{p4-tav-eps0p05-rho}{-0.373381}
\ppDeclareValue{p4-tav-eps0p05-fe-t-twoway}{-5.294341}
\ppDeclareValue{p4-tav-eps0p1-beta}{-0.284104}
\ppDeclareValue{p4-tav-eps0p1-t}{-3.159098}
\ppDeclareValue{p4-tav-eps0p1-p}{0.002105}
\ppDeclareValue{p4-tav-eps0p1-rho}{-0.342634}
\ppDeclareValue{p4-tav-eps0p1-fe-t-twoway}{-5.547772}
\ppDeclareValue{p4-tav-eps0p25-beta}{0.010153}
\ppDeclareValue{p4-tav-eps0p25-t}{0.094524}
\ppDeclareValue{p4-tav-eps0p25-p}{0.924886}
\ppDeclareValue{p4-tav-eps0p25-rho}{-0.037324}
\ppDeclareValue{p4-tav-eps0p25-fe-t-twoway}{-2.048694}
\ppDeclareValue{p4-tav-eps0p5-beta}{0.292808}
\ppDeclareValue{p4-tav-eps0p5-t}{2.620290}
\ppDeclareValue{p4-tav-eps0p5-p}{0.010184}
\ppDeclareValue{p4-tav-eps0p5-rho}{0.258650}
\ppDeclareValue{p4-tav-eps0p5-fe-t-twoway}{0.486078}
\ppDeclareValue{p4-tav-eps1-beta}{0.364940}
\ppDeclareValue{p4-tav-eps1-t}{3.462891}
\ppDeclareValue{p4-tav-eps1-p}{0.000794}
\ppDeclareValue{p4-tav-eps1-rho}{0.356412}
\ppDeclareValue{p4-tav-eps1-fe-t-twoway}{1.244237}
\ppDeclareValue{p4-tav-eps2-beta}{0.384169}
\ppDeclareValue{p4-tav-eps2-t}{3.686666}
\ppDeclareValue{p4-tav-eps2-p}{0.000373}
\ppDeclareValue{p4-tav-eps2-rho}{0.389223}
\ppDeclareValue{p4-tav-eps2-fe-t-twoway}{1.519369}
\ppDeclareValue{p4-tav-eps5-beta}{0.392126}
\ppDeclareValue{p4-tav-eps5-t}{3.771337}
\ppDeclareValue{p4-tav-eps5-p}{0.000278}
\ppDeclareValue{p4-tav-eps5-rho}{0.407021}
\ppDeclareValue{p4-tav-eps5-fe-t-twoway}{1.655774}

\ppDeclareValue{p4-tav-uni-n-matched}{3082}
\ppDeclareValue{p4-tav-uni-mean-w1g-raw}{1.067887}
\ppDeclareValue{p4-tav-uni-mean-half-eg-raw}{0.039387}
\ppDeclareValue{p4-tav-uni-mean-rg-raw}{1.028500}
\ppDeclareValue{p4-tav-uni-mean-w2c-raw}{1.052964}
\ppDeclareValue{p4-tav-uni-mean-mmd-lin-v}{0.047839}
\ppDeclareValue{p4-tav-uni-mean-rc-raw}{1.005126}
\ppDeclareValue{p4-tav-uni-rvresid-hem-bA}{2.980539}
\ppDeclareValue{p4-tav-uni-rvresid-hem-tA}{2.459428}
\ppDeclareValue{p4-tav-uni-rvresid-hem-bR}{-2.402573}
\ppDeclareValue{p4-tav-uni-rvresid-hem-tR}{-5.421415}
\ppDeclareValue{p4-tav-uni-rvresid-hem-p-agg}{0.0000}
\ppDeclareValue{p4-tav-uni-rvresid-hem-p-trans}{0.0001}
\ppDeclareValue{p4-tav-uni-rvresid-hem-p-joint}{0.0000}
\ppDeclareValue{p4-tav-uni-rvlead1-hem-bA}{2.227233}
\ppDeclareValue{p4-tav-uni-rvlead1-hem-tA}{1.558094}
\ppDeclareValue{p4-tav-uni-rvlead1-hem-bR}{-2.003660}
\ppDeclareValue{p4-tav-uni-rvlead1-hem-tR}{-4.684454}
\ppDeclareValue{p4-tav-uni-rvlead1-hem-p-agg}{0.0000}
\ppDeclareValue{p4-tav-uni-rvlead1-hem-p-trans}{0.0070}
\ppDeclareValue{p4-tav-uni-rvlead1-hem-p-joint}{0.0000}
\ppDeclareValue{p4-tav-uni-dbeta-hem-bA}{3.689894}
\ppDeclareValue{p4-tav-uni-dbeta-hem-tA}{1.811316}
\ppDeclareValue{p4-tav-uni-dbeta-hem-bR}{-2.749242}
\ppDeclareValue{p4-tav-uni-dbeta-hem-tR}{-3.660586}
\ppDeclareValue{p4-tav-uni-dbeta-hem-p-agg}{0.0003}
\ppDeclareValue{p4-tav-uni-dbeta-hem-p-trans}{0.0065}
\ppDeclareValue{p4-tav-uni-dbeta-hem-p-joint}{0.0009}
\ppDeclareValue{p4-tav-uni-rvsys-hem-bA}{0.662858}
\ppDeclareValue{p4-tav-uni-rvsys-hem-tA}{0.560485}
\ppDeclareValue{p4-tav-uni-rvsys-hem-bR}{-1.135203}
\ppDeclareValue{p4-tav-uni-rvsys-hem-tR}{-2.205487}
\ppDeclareValue{p4-tav-uni-rvsys-hem-p-agg}{0.0274}
\ppDeclareValue{p4-tav-uni-rvsys-hem-p-trans}{0.2190}
\ppDeclareValue{p4-tav-uni-rvsys-hem-p-joint}{0.0832}
\ppDeclareValue{p4-tav-uni-rvresid-lq-tL}{-0.786273}
\ppDeclareValue{p4-tav-uni-rvresid-lq-tQ}{1.074503}
\ppDeclareValue{p4-tav-uni-dbeta-lq-tL}{-0.281485}
\ppDeclareValue{p4-tav-uni-dbeta-lq-tQ}{0.699872}

\ppDeclareValue{p4-tav-cs-ctrl-q-mmd2-beta}{0.424854}
\ppDeclareValue{p4-tav-cs-ctrl-q-mmd2-t}{4.375869}
\ppDeclareValue{p4-tav-cs-ctrl-q-mmd2-p}{0.000033}
\ppDeclareValue{p4-tav-cs-ctrl-q-mmd2-r2-pct}{39.535618}
\ppDeclareValue{p4-tav-cs-ctrl-q-energy-beta}{0.407132}
\ppDeclareValue{p4-tav-cs-ctrl-q-energy-t}{4.077662}
\ppDeclareValue{p4-tav-cs-ctrl-q-energy-p}{0.000099}
\ppDeclareValue{p4-tav-cs-ctrl-q-energy-r2-pct}{38.811179}
\ppDeclareValue{p4-tav-cs-ctrl-q-deb-beta}{0.174370}
\ppDeclareValue{p4-tav-cs-ctrl-q-deb-t}{1.563731}
\ppDeclareValue{p4-tav-cs-ctrl-q-deb-p}{0.121430}
\ppDeclareValue{p4-tav-cs-ctrl-q-deb-r2-pct}{29.695560}
\ppDeclareValue{p4-tav-cs-ctrl-q-raw-beta}{-0.412079}
\ppDeclareValue{p4-tav-cs-ctrl-q-raw-t}{-4.640408}
\ppDeclareValue{p4-tav-cs-ctrl-q-raw-p}{0.000012}
\ppDeclareValue{p4-tav-cs-ctrl-q-raw-r2-pct}{40.865750}
\ppDeclareValue{p4-tav-cs-ctrl-a-mmd2-beta}{0.276987}
\ppDeclareValue{p4-tav-cs-ctrl-a-mmd2-t}{1.660275}
\ppDeclareValue{p4-tav-cs-ctrl-a-mmd2-p}{0.100379}
\ppDeclareValue{p4-tav-cs-ctrl-a-mmd2-r2-pct}{31.924311}
\ppDeclareValue{p4-tav-cs-ctrl-a-energy-beta}{0.278904}
\ppDeclareValue{p4-tav-cs-ctrl-a-energy-t}{1.791682}
\ppDeclareValue{p4-tav-cs-ctrl-a-energy-p}{0.076583}
\ppDeclareValue{p4-tav-cs-ctrl-a-energy-r2-pct}{32.240554}
\ppDeclareValue{p4-tav-cs-ctrl-a-deb-beta}{0.218627}
\ppDeclareValue{p4-tav-cs-ctrl-a-deb-t}{1.664961}
\ppDeclareValue{p4-tav-cs-ctrl-a-deb-p}{0.099437}
\ppDeclareValue{p4-tav-cs-ctrl-a-deb-r2-pct}{30.477812}
\ppDeclareValue{p4-tav-cs-ctrl-a-raw-beta}{-0.393093}
\ppDeclareValue{p4-tav-cs-ctrl-a-raw-t}{-4.436330}
\ppDeclareValue{p4-tav-cs-ctrl-a-raw-p}{0.000026}
\ppDeclareValue{p4-tav-cs-ctrl-a-raw-r2-pct}{39.775962}
\ppDeclareValue{p4-tav-cs-ctrl-5y-mmd2-beta}{0.165588}
\ppDeclareValue{p4-tav-cs-ctrl-5y-mmd2-t}{1.562205}
\ppDeclareValue{p4-tav-cs-ctrl-5y-mmd2-p}{0.121789}
\ppDeclareValue{p4-tav-cs-ctrl-5y-mmd2-r2-pct}{29.115695}
\ppDeclareValue{p4-tav-cs-ctrl-5y-energy-beta}{0.187409}
\ppDeclareValue{p4-tav-cs-ctrl-5y-energy-t}{1.798967}
\ppDeclareValue{p4-tav-cs-ctrl-5y-energy-p}{0.075413}
\ppDeclareValue{p4-tav-cs-ctrl-5y-energy-r2-pct}{29.751604}
\ppDeclareValue{p4-tav-cs-ctrl-5y-deb-beta}{0.089539}
\ppDeclareValue{p4-tav-cs-ctrl-5y-deb-t}{0.801763}
\ppDeclareValue{p4-tav-cs-ctrl-5y-deb-p}{0.424826}
\ppDeclareValue{p4-tav-cs-ctrl-5y-deb-r2-pct}{27.858087}
\ppDeclareValue{p4-tav-cs-ctrl-5y-raw-beta}{-0.369640}
\ppDeclareValue{p4-tav-cs-ctrl-5y-raw-t}{-4.006151}
\ppDeclareValue{p4-tav-cs-ctrl-5y-raw-p}{0.000128}
\ppDeclareValue{p4-tav-cs-ctrl-5y-raw-r2-pct}{38.271451}

\ppDeclareValue{p4-tav-fe-ctrl-logrv-mmd2-n-obs}{3700}
\ppDeclareValue{p4-tav-fe-ctrl-logrv-mmd2-r}{0.038288}
\ppDeclareValue{p4-tav-fe-ctrl-logrv-mmd2-t-twoway}{1.753547}
\ppDeclareValue{p4-tav-fe-ctrl-logrv-mmd2-p-twoway}{0.079508}
\ppDeclareValue{p4-tav-fe-ctrl-logrv-energy-n-obs}{3700}
\ppDeclareValue{p4-tav-fe-ctrl-logrv-energy-r}{0.037950}
\ppDeclareValue{p4-tav-fe-ctrl-logrv-energy-t-twoway}{1.707842}
\ppDeclareValue{p4-tav-fe-ctrl-logrv-energy-p-twoway}{0.087666}
\ppDeclareValue{p4-tav-fe-ctrl-logrv-deb-n-obs}{3082}
\ppDeclareValue{p4-tav-fe-ctrl-logrv-deb-r}{-0.002974}
\ppDeclareValue{p4-tav-fe-ctrl-logrv-deb-t-twoway}{-0.144491}
\ppDeclareValue{p4-tav-fe-ctrl-logrv-deb-p-twoway}{0.885113}
\ppDeclareValue{p4-tav-fe-ctrl-logrv-raw-n-obs}{3082}
\ppDeclareValue{p4-tav-fe-ctrl-logrv-raw-r}{-0.087224}
\ppDeclareValue{p4-tav-fe-ctrl-logrv-raw-t-twoway}{-4.232803}
\ppDeclareValue{p4-tav-fe-ctrl-logrv-raw-p-twoway}{0.000023}
\ppDeclareValue{p4-tav-fe-ctrl-dlogrv-mmd2-n-obs}{3700}
\ppDeclareValue{p4-tav-fe-ctrl-dlogrv-mmd2-r}{0.050457}
\ppDeclareValue{p4-tav-fe-ctrl-dlogrv-mmd2-t-twoway}{1.883253}
\ppDeclareValue{p4-tav-fe-ctrl-dlogrv-mmd2-p-twoway}{0.059666}
\ppDeclareValue{p4-tav-fe-ctrl-dlogrv-energy-n-obs}{3700}
\ppDeclareValue{p4-tav-fe-ctrl-dlogrv-energy-r}{0.049005}
\ppDeclareValue{p4-tav-fe-ctrl-dlogrv-energy-t-twoway}{1.838559}
\ppDeclareValue{p4-tav-fe-ctrl-dlogrv-energy-p-twoway}{0.065980}
\ppDeclareValue{p4-tav-fe-ctrl-dlogrv-deb-n-obs}{3082}
\ppDeclareValue{p4-tav-fe-ctrl-dlogrv-deb-r}{0.011300}
\ppDeclareValue{p4-tav-fe-ctrl-dlogrv-deb-t-twoway}{0.551123}
\ppDeclareValue{p4-tav-fe-ctrl-dlogrv-deb-p-twoway}{0.581549}
\ppDeclareValue{p4-tav-fe-ctrl-dlogrv-raw-n-obs}{3082}
\ppDeclareValue{p4-tav-fe-ctrl-dlogrv-raw-r}{0.017115}
\ppDeclareValue{p4-tav-fe-ctrl-dlogrv-raw-t-twoway}{0.947767}
\ppDeclareValue{p4-tav-fe-ctrl-dlogrv-raw-p-twoway}{0.343248}

\ppDeclareValue{p4-tav-uni-ctrl-rvresid-hem-bA}{1.466450}
\ppDeclareValue{p4-tav-uni-ctrl-rvresid-hem-tA}{1.362575}
\ppDeclareValue{p4-tav-uni-ctrl-rvresid-hem-bR}{-1.440915}
\ppDeclareValue{p4-tav-uni-ctrl-rvresid-hem-tR}{-4.535781}
\ppDeclareValue{p4-tav-uni-ctrl-rvresid-hem-p-joint}{0.000034}
\ppDeclareValue{p4-tav-uni-ctrl-rvlead1-hem-bA}{2.284111}
\ppDeclareValue{p4-tav-uni-ctrl-rvlead1-hem-tA}{1.685494}
\ppDeclareValue{p4-tav-uni-ctrl-rvlead1-hem-bR}{-1.501628}
\ppDeclareValue{p4-tav-uni-ctrl-rvlead1-hem-tR}{-3.934889}
\ppDeclareValue{p4-tav-uni-ctrl-rvlead1-hem-p-joint}{0.000290}
\ppDeclareValue{p4-tav-uni-ctrl-dbeta-hem-bA}{1.477605}
\ppDeclareValue{p4-tav-uni-ctrl-dbeta-hem-tA}{0.913439}
\ppDeclareValue{p4-tav-uni-ctrl-dbeta-hem-bR}{-0.642215}
\ppDeclareValue{p4-tav-uni-ctrl-dbeta-hem-tR}{-1.068571}
\ppDeclareValue{p4-tav-uni-ctrl-dbeta-hem-p-joint}{0.472838}

\ppDeclareValue{p4-tav-cb-cs-q-mmd2-beta}{0.393017}
\ppDeclareValue{p4-tav-cb-cs-q-mmd2-t}{3.177861}
\ppDeclareValue{p4-tav-cb-cs-q-mmd2-p}{0.001985}
\ppDeclareValue{p4-tav-cb-cs-q-energy-beta}{0.394140}
\ppDeclareValue{p4-tav-cb-cs-q-energy-t}{3.548235}
\ppDeclareValue{p4-tav-cb-cs-q-energy-p}{0.000597}
\ppDeclareValue{p4-tav-cb-cs-q-deb-beta}{0.336944}
\ppDeclareValue{p4-tav-cb-cs-q-deb-t}{3.342410}
\ppDeclareValue{p4-tav-cb-cs-q-deb-p}{0.001177}
\ppDeclareValue{p4-tav-cb-cs-q-raw-beta}{0.045002}
\ppDeclareValue{p4-tav-cb-cs-q-raw-t}{0.501824}
\ppDeclareValue{p4-tav-cb-cs-q-raw-p}{0.616917}
\ppDeclareValue{p4-tav-cb-cs-ctrl-q-mmd2-beta}{0.416615}
\ppDeclareValue{p4-tav-cb-cs-ctrl-q-mmd2-t}{2.733799}
\ppDeclareValue{p4-tav-cb-cs-ctrl-q-mmd2-p}{0.007553}
\ppDeclareValue{p4-tav-cb-cs-ctrl-q-energy-beta}{0.448450}
\ppDeclareValue{p4-tav-cb-cs-ctrl-q-energy-t}{3.228056}
\ppDeclareValue{p4-tav-cb-cs-ctrl-q-energy-p}{0.001746}
\ppDeclareValue{p4-tav-cb-cs-ctrl-q-deb-beta}{0.317216}
\ppDeclareValue{p4-tav-cb-cs-ctrl-q-deb-t}{3.078693}
\ppDeclareValue{p4-tav-cb-cs-ctrl-q-deb-p}{0.002764}
\ppDeclareValue{p4-tav-cb-cs-ctrl-q-raw-beta}{-0.176481}
\ppDeclareValue{p4-tav-cb-cs-ctrl-q-raw-t}{-1.738498}
\ppDeclareValue{p4-tav-cb-cs-ctrl-q-raw-p}{0.085581}
\ppDeclareValue{p4-tav-cb-fe-logrv-mmd2-n-obs}{3300}
\ppDeclareValue{p4-tav-cb-fe-logrv-mmd2-r}{0.013910}
\ppDeclareValue{p4-tav-cb-fe-logrv-mmd2-t-twoway}{0.814974}
\ppDeclareValue{p4-tav-cb-fe-logrv-mmd2-p-twoway}{0.421112}
\ppDeclareValue{p4-tav-cb-fe-logrv-energy-n-obs}{3300}
\ppDeclareValue{p4-tav-cb-fe-logrv-energy-r}{0.011900}
\ppDeclareValue{p4-tav-cb-fe-logrv-energy-t-twoway}{0.634356}
\ppDeclareValue{p4-tav-cb-fe-logrv-energy-p-twoway}{0.530358}
\ppDeclareValue{p4-tav-cb-fe-logrv-deb-n-obs}{2794}
\ppDeclareValue{p4-tav-cb-fe-logrv-deb-r}{-0.009190}
\ppDeclareValue{p4-tav-cb-fe-logrv-deb-t-twoway}{-0.440799}
\ppDeclareValue{p4-tav-cb-fe-logrv-deb-p-twoway}{0.662322}
\ppDeclareValue{p4-tav-cb-fe-logrv-raw-n-obs}{2794}
\ppDeclareValue{p4-tav-cb-fe-logrv-raw-r}{-0.047579}
\ppDeclareValue{p4-tav-cb-fe-logrv-raw-t-twoway}{-2.106848}
\ppDeclareValue{p4-tav-cb-fe-logrv-raw-p-twoway}{0.043061}
\ppDeclareValue{p4-tav-cb-fe-dlogrv-mmd2-n-obs}{3300}
\ppDeclareValue{p4-tav-cb-fe-dlogrv-mmd2-r}{0.051666}
\ppDeclareValue{p4-tav-cb-fe-dlogrv-mmd2-t-twoway}{2.866606}
\ppDeclareValue{p4-tav-cb-fe-dlogrv-mmd2-p-twoway}{0.007279}
\ppDeclareValue{p4-tav-cb-fe-dlogrv-energy-n-obs}{3300}
\ppDeclareValue{p4-tav-cb-fe-dlogrv-energy-r}{0.051782}
\ppDeclareValue{p4-tav-cb-fe-dlogrv-energy-t-twoway}{2.928060}
\ppDeclareValue{p4-tav-cb-fe-dlogrv-energy-p-twoway}{0.006236}
\ppDeclareValue{p4-tav-cb-fe-dlogrv-deb-n-obs}{2794}
\ppDeclareValue{p4-tav-cb-fe-dlogrv-deb-r}{0.028903}
\ppDeclareValue{p4-tav-cb-fe-dlogrv-deb-t-twoway}{1.637295}
\ppDeclareValue{p4-tav-cb-fe-dlogrv-deb-p-twoway}{0.111367}
\ppDeclareValue{p4-tav-cb-fe-dlogrv-raw-n-obs}{2794}
\ppDeclareValue{p4-tav-cb-fe-dlogrv-raw-r}{0.024442}
\ppDeclareValue{p4-tav-cb-fe-dlogrv-raw-t-twoway}{1.315636}
\ppDeclareValue{p4-tav-cb-fe-dlogrv-raw-p-twoway}{0.197645}
\ppDeclareValue{p4-tav-cb-fe-ctrl-logrv-mmd2-n-obs}{3300}
\ppDeclareValue{p4-tav-cb-fe-ctrl-logrv-mmd2-r}{-0.009452}
\ppDeclareValue{p4-tav-cb-fe-ctrl-logrv-mmd2-t-twoway}{-0.537915}
\ppDeclareValue{p4-tav-cb-fe-ctrl-logrv-mmd2-p-twoway}{0.590636}
\ppDeclareValue{p4-tav-cb-fe-ctrl-logrv-energy-n-obs}{3300}
\ppDeclareValue{p4-tav-cb-fe-ctrl-logrv-energy-r}{-0.010708}
\ppDeclareValue{p4-tav-cb-fe-ctrl-logrv-energy-t-twoway}{-0.598279}
\ppDeclareValue{p4-tav-cb-fe-ctrl-logrv-energy-p-twoway}{0.549654}
\ppDeclareValue{p4-tav-cb-fe-ctrl-logrv-deb-n-obs}{2794}
\ppDeclareValue{p4-tav-cb-fe-ctrl-logrv-deb-r}{-0.024054}
\ppDeclareValue{p4-tav-cb-fe-ctrl-logrv-deb-t-twoway}{-1.233192}
\ppDeclareValue{p4-tav-cb-fe-ctrl-logrv-deb-p-twoway}{0.217504}
\ppDeclareValue{p4-tav-cb-fe-ctrl-logrv-raw-n-obs}{2794}
\ppDeclareValue{p4-tav-cb-fe-ctrl-logrv-raw-r}{-0.045539}
\ppDeclareValue{p4-tav-cb-fe-ctrl-logrv-raw-t-twoway}{-2.528799}
\ppDeclareValue{p4-tav-cb-fe-ctrl-logrv-raw-p-twoway}{0.011445}
\ppDeclareValue{p4-tav-cb-fe-ctrl-dlogrv-mmd2-n-obs}{3300}
\ppDeclareValue{p4-tav-cb-fe-ctrl-dlogrv-mmd2-r}{0.043236}
\ppDeclareValue{p4-tav-cb-fe-ctrl-dlogrv-mmd2-t-twoway}{2.567906}
\ppDeclareValue{p4-tav-cb-fe-ctrl-dlogrv-mmd2-p-twoway}{0.010231}
\ppDeclareValue{p4-tav-cb-fe-ctrl-dlogrv-energy-n-obs}{3300}
\ppDeclareValue{p4-tav-cb-fe-ctrl-dlogrv-energy-r}{0.043632}
\ppDeclareValue{p4-tav-cb-fe-ctrl-dlogrv-energy-t-twoway}{2.624502}
\ppDeclareValue{p4-tav-cb-fe-ctrl-dlogrv-energy-p-twoway}{0.008678}
\ppDeclareValue{p4-tav-cb-fe-ctrl-dlogrv-deb-n-obs}{2794}
\ppDeclareValue{p4-tav-cb-fe-ctrl-dlogrv-deb-r}{0.023484}
\ppDeclareValue{p4-tav-cb-fe-ctrl-dlogrv-deb-t-twoway}{1.331268}
\ppDeclareValue{p4-tav-cb-fe-ctrl-dlogrv-deb-p-twoway}{0.183101}
\ppDeclareValue{p4-tav-cb-fe-ctrl-dlogrv-raw-n-obs}{2794}
\ppDeclareValue{p4-tav-cb-fe-ctrl-dlogrv-raw-r}{0.025392}
\ppDeclareValue{p4-tav-cb-fe-ctrl-dlogrv-raw-t-twoway}{1.401656}
\ppDeclareValue{p4-tav-cb-fe-ctrl-dlogrv-raw-p-twoway}{0.161018}

\ppDeclareValue{p4-anchor-n-obs}{3500}
\ppDeclareValue{p4-anchor-st-mmd2-t}{1.763438}
\ppDeclareValue{p4-anchor-st-mmd2-p}{0.0778}
\ppDeclareValue{p4-anchor-st-energy-t}{1.703802}
\ppDeclareValue{p4-anchor-st-energy-p}{0.0884}
\ppDeclareValue{p4-anchor-st-bfkr-shift-t}{0.142050}
\ppDeclareValue{p4-anchor-st-bfkr-shift-p}{0.8870}
\ppDeclareValue{p4-anchor-st-bfkr-entropy-t}{-0.021178}
\ppDeclareValue{p4-anchor-st-bfkr-entropy-p}{0.9831}
\ppDeclareValue{p4-anchor-st-tetlock-t}{-0.991420}
\ppDeclareValue{p4-anchor-st-tetlock-p}{0.3215}
\ppDeclareValue{p4-anchor-st-bbst-t}{2.019371}
\ppDeclareValue{p4-anchor-st-bbst-p}{0.0434}
\ppDeclareValue{p4-anchor-hr-mmd2-mmd2-t}{2.664355}
\ppDeclareValue{p4-anchor-hr-mmd2-mmd2-p}{0.0077}
\ppDeclareValue{p4-anchor-hr-mmd2-bfkr-shift-t}{-1.477194}
\ppDeclareValue{p4-anchor-hr-mmd2-bfkr-shift-p}{0.1396}
\ppDeclareValue{p4-anchor-hr-mmd2-bfkr-entropy-t}{0.200152}
\ppDeclareValue{p4-anchor-hr-mmd2-bfkr-entropy-p}{0.8414}
\ppDeclareValue{p4-anchor-hr-mmd2-tetlock-t}{-2.212889}
\ppDeclareValue{p4-anchor-hr-mmd2-tetlock-p}{0.0269}
\ppDeclareValue{p4-anchor-hr-mmd2-bbst-t}{2.470695}
\ppDeclareValue{p4-anchor-hr-mmd2-bbst-p}{0.0135}
\ppDeclareValue{p4-anchor-hr-energy-energy-t}{2.599844}
\ppDeclareValue{p4-anchor-hr-energy-energy-p}{0.0093}
\ppDeclareValue{p4-anchor-hr-energy-bfkr-shift-t}{-1.420561}
\ppDeclareValue{p4-anchor-hr-energy-bfkr-shift-p}{0.1554}
\ppDeclareValue{p4-anchor-hr-energy-bfkr-entropy-t}{0.196169}
\ppDeclareValue{p4-anchor-hr-energy-bfkr-entropy-p}{0.8445}
\ppDeclareValue{p4-anchor-hr-energy-tetlock-t}{-2.213061}
\ppDeclareValue{p4-anchor-hr-energy-tetlock-p}{0.0269}
\ppDeclareValue{p4-anchor-hr-energy-bbst-t}{2.467403}
\ppDeclareValue{p4-anchor-hr-energy-bbst-p}{0.0136}

\ppDeclareValue{p4-sys-n-firms}{100}
\ppDeclareValue{p4-sys-n-train-days}{1615}
\ppDeclareValue{p4-sys-n-test-days}{820}
\ppDeclareValue{p4-sys-train-end}{2022-12-31}
\ppDeclareValue{p4-sys-test-start}{2023-01-01}
\ppDeclareValue{p4-sys-full-mad-idio-beta}{-0.213092}
\ppDeclareValue{p4-sys-full-mad-idio-t}{-2.329869}
\ppDeclareValue{p4-sys-full-mad-idio-r2-pct}{4.540805}
\ppDeclareValue{p4-sys-full-mad-tot-beta}{-0.166956}
\ppDeclareValue{p4-sys-full-mad-tot-t}{-1.945423}
\ppDeclareValue{p4-sys-full-mad-tot-r2-pct}{2.787434}
\ppDeclareValue{p4-sys-full-det-share-beta}{-0.441959}
\ppDeclareValue{p4-sys-full-det-share-t}{-5.017500}
\ppDeclareValue{p4-sys-full-det-share-r2-pct}{19.532778}
\ppDeclareValue{p4-sys-oos-q-mad-sys-beta}{0.053707}
\ppDeclareValue{p4-sys-oos-q-mad-sys-t}{0.587646}
\ppDeclareValue{p4-sys-oos-q-mad-sys-r2-pct}{0.288444}
\ppDeclareValue{p4-sys-oos-q-det-sys-beta}{-0.300810}
\ppDeclareValue{p4-sys-oos-q-det-sys-t}{-3.276379}
\ppDeclareValue{p4-sys-oos-q-det-sys-r2-pct}{9.048673}
\ppDeclareValue{p4-sys-oos-q-det-share-beta}{-0.484568}
\ppDeclareValue{p4-sys-oos-q-det-share-t}{-4.576093}
\ppDeclareValue{p4-sys-oos-q-det-share-r2-pct}{23.480639}
\ppDeclareValue{p4-sys-oos-cb-det-share-beta}{-0.308128}
\ppDeclareValue{p4-sys-oos-cb-det-share-t}{-4.520659}
\ppDeclareValue{p4-sys-oos-cb-det-share-r2-pct}{9.494288}
\ppDeclareValue{p4-sys-oos-pw-sys-beta}{-0.239192}
\ppDeclareValue{p4-sys-oos-pw-sys-t}{-3.253534}
\ppDeclareValue{p4-sys-oos-pw-sys-r2-pct}{5.721295}
\ppDeclareValue{p4-sys-oos-w1-k5-white-beta}{-0.184186}
\ppDeclareValue{p4-sys-oos-w1-k5-white-t}{-2.103058}
\ppDeclareValue{p4-sys-oos-w1-k5-white-r2-pct}{3.392450}
\ppDeclareValue{p4-sys-oos-w1-k5-psf-beta}{-0.133772}
\ppDeclareValue{p4-sys-oos-w1-k5-psf-t}{-1.400061}
\ppDeclareValue{p4-sys-oos-w1-k5-psf-r2-pct}{1.789487}
\ppDeclareValue{p4-sys-oos-w1-k5-cross-beta}{0.210246}
\ppDeclareValue{p4-sys-oos-w1-k5-cross-t}{2.222650}
\ppDeclareValue{p4-sys-oos-w1-k5-cross-r2-pct}{4.420335}
\ppDeclareValue{p4-sys-oos-w1-k5-aff-beta}{0.115214}
\ppDeclareValue{p4-sys-oos-w1-k5-aff-t}{1.189865}
\ppDeclareValue{p4-sys-oos-w1-k5-aff-r2-pct}{1.327427}
\ppDeclareValue{p4-sys-oos-w1-k5-aff-null-p95-pct}{11.532738}
\ppDeclareValue{p4-sys-oos-w1-k5-aff-null-p}{0.9560}
\ppDeclareValue{p4-sys-oos-w1-k5-top1-pct}{40.359061}
\ppDeclareValue{p4-sys-oos-w1-k10-white-beta}{-0.161480}
\ppDeclareValue{p4-sys-oos-w1-k10-white-t}{-1.772544}
\ppDeclareValue{p4-sys-oos-w1-k10-white-r2-pct}{2.607573}
\ppDeclareValue{p4-sys-oos-w1-k10-psf-beta}{0.062109}
\ppDeclareValue{p4-sys-oos-w1-k10-psf-t}{0.656066}
\ppDeclareValue{p4-sys-oos-w1-k10-psf-r2-pct}{0.385752}
\ppDeclareValue{p4-sys-oos-w1-k10-cross-beta}{0.531702}
\ppDeclareValue{p4-sys-oos-w1-k10-cross-t}{5.697633}
\ppDeclareValue{p4-sys-oos-w1-k10-cross-r2-pct}{28.270682}
\ppDeclareValue{p4-sys-oos-w1-k10-aff-beta}{0.485406}
\ppDeclareValue{p4-sys-oos-w1-k10-aff-t}{5.474953}
\ppDeclareValue{p4-sys-oos-w1-k10-aff-r2-pct}{23.561851}
\ppDeclareValue{p4-sys-oos-w1-k10-aff-null-p95-pct}{17.554547}
\ppDeclareValue{p4-sys-oos-w1-k10-aff-null-p}{0.0040}
\ppDeclareValue{p4-sys-oos-w1-k10-top1-pct}{32.867617}
\ppDeclareValue{p4-sys-oos-w2-k5-white-beta}{-0.186048}
\ppDeclareValue{p4-sys-oos-w2-k5-white-t}{-2.056542}
\ppDeclareValue{p4-sys-oos-w2-k5-white-r2-pct}{3.461375}
\ppDeclareValue{p4-sys-oos-w2-k5-psf-beta}{-0.148171}
\ppDeclareValue{p4-sys-oos-w2-k5-psf-t}{-1.529416}
\ppDeclareValue{p4-sys-oos-w2-k5-psf-r2-pct}{2.195478}
\ppDeclareValue{p4-sys-oos-w2-k5-cross-beta}{0.226672}
\ppDeclareValue{p4-sys-oos-w2-k5-cross-t}{2.449209}
\ppDeclareValue{p4-sys-oos-w2-k5-cross-r2-pct}{5.138021}
\ppDeclareValue{p4-sys-oos-w2-k5-aff-beta}{0.124194}
\ppDeclareValue{p4-sys-oos-w2-k5-aff-t}{1.257445}
\ppDeclareValue{p4-sys-oos-w2-k5-aff-r2-pct}{1.542421}
\ppDeclareValue{p4-sys-oos-w2-k5-aff-null-p95-pct}{12.000504}
\ppDeclareValue{p4-sys-oos-w2-k5-aff-null-p}{0.9610}
\ppDeclareValue{p4-sys-oos-w2-k5-top1-pct}{40.246224}
\ppDeclareValue{p4-sys-oos-w2-k10-white-beta}{-0.173434}
\ppDeclareValue{p4-sys-oos-w2-k10-white-t}{-1.923003}
\ppDeclareValue{p4-sys-oos-w2-k10-white-r2-pct}{3.007943}
\ppDeclareValue{p4-sys-oos-w2-k10-psf-beta}{0.029492}
\ppDeclareValue{p4-sys-oos-w2-k10-psf-t}{0.306557}
\ppDeclareValue{p4-sys-oos-w2-k10-psf-r2-pct}{0.086977}
\ppDeclareValue{p4-sys-oos-w2-k10-cross-beta}{0.525597}
\ppDeclareValue{p4-sys-oos-w2-k10-cross-t}{5.565970}
\ppDeclareValue{p4-sys-oos-w2-k10-cross-r2-pct}{27.625223}
\ppDeclareValue{p4-sys-oos-w2-k10-aff-beta}{0.471911}
\ppDeclareValue{p4-sys-oos-w2-k10-aff-t}{5.215169}
\ppDeclareValue{p4-sys-oos-w2-k10-aff-r2-pct}{22.270011}
\ppDeclareValue{p4-sys-oos-w2-k10-aff-null-p95-pct}{18.017569}
\ppDeclareValue{p4-sys-oos-w2-k10-aff-null-p}{0.0080}
\ppDeclareValue{p4-sys-oos-w2-k10-top1-pct}{32.519935}
\ppDeclareValue{p4-sys-oos-cb-k5-white-beta}{-0.000517}
\ppDeclareValue{p4-sys-oos-cb-k5-white-t}{-0.004532}
\ppDeclareValue{p4-sys-oos-cb-k5-white-r2-pct}{0.000027}
\ppDeclareValue{p4-sys-oos-cb-k5-psf-beta}{0.104027}
\ppDeclareValue{p4-sys-oos-cb-k5-psf-t}{0.918157}
\ppDeclareValue{p4-sys-oos-cb-k5-psf-r2-pct}{1.082171}
\ppDeclareValue{p4-sys-oos-cb-k5-cross-beta}{0.229927}
\ppDeclareValue{p4-sys-oos-cb-k5-cross-t}{1.664633}
\ppDeclareValue{p4-sys-oos-cb-k5-cross-r2-pct}{5.286633}
\ppDeclareValue{p4-sys-oos-cb-k5-aff-beta}{0.251819}
\ppDeclareValue{p4-sys-oos-cb-k5-aff-t}{1.767575}
\ppDeclareValue{p4-sys-oos-cb-k5-aff-r2-pct}{6.341295}
\ppDeclareValue{p4-sys-oos-cb-k5-aff-null-p95-pct}{13.235190}
\ppDeclareValue{p4-sys-oos-cb-k5-aff-null-p}{0.5040}
\ppDeclareValue{p4-sys-oos-cb-k5-top1-pct}{40.774566}
\ppDeclareValue{p4-sys-oos-cb-k10-white-beta}{-0.018497}
\ppDeclareValue{p4-sys-oos-cb-k10-white-t}{-0.176045}
\ppDeclareValue{p4-sys-oos-cb-k10-white-r2-pct}{0.034213}
\ppDeclareValue{p4-sys-oos-cb-k10-psf-beta}{0.184749}
\ppDeclareValue{p4-sys-oos-cb-k10-psf-t}{1.885182}
\ppDeclareValue{p4-sys-oos-cb-k10-psf-r2-pct}{3.413214}
\ppDeclareValue{p4-sys-oos-cb-k10-cross-beta}{0.476708}
\ppDeclareValue{p4-sys-oos-cb-k10-cross-t}{5.417632}
\ppDeclareValue{p4-sys-oos-cb-k10-cross-r2-pct}{22.725092}
\ppDeclareValue{p4-sys-oos-cb-k10-aff-beta}{0.484538}
\ppDeclareValue{p4-sys-oos-cb-k10-aff-t}{5.842208}
\ppDeclareValue{p4-sys-oos-cb-k10-aff-r2-pct}{23.477700}
\ppDeclareValue{p4-sys-oos-cb-k10-aff-null-p95-pct}{18.938230}
\ppDeclareValue{p4-sys-oos-cb-k10-aff-null-p}{0.0050}
\ppDeclareValue{p4-sys-oos-cb-k10-top1-pct}{31.630076}
\ppDeclareValue{p4-sys-oos-cbw1-k5-white-beta}{0.037563}
\ppDeclareValue{p4-sys-oos-cbw1-k5-white-t}{0.323752}
\ppDeclareValue{p4-sys-oos-cbw1-k5-white-r2-pct}{0.141096}
\ppDeclareValue{p4-sys-oos-cbw1-k5-psf-beta}{0.115278}
\ppDeclareValue{p4-sys-oos-cbw1-k5-psf-t}{1.055929}
\ppDeclareValue{p4-sys-oos-cbw1-k5-psf-r2-pct}{1.328895}
\ppDeclareValue{p4-sys-oos-cbw1-k5-cross-beta}{0.077657}
\ppDeclareValue{p4-sys-oos-cbw1-k5-cross-t}{0.660174}
\ppDeclareValue{p4-sys-oos-cbw1-k5-cross-r2-pct}{0.603064}
\ppDeclareValue{p4-sys-oos-cbw1-k5-aff-beta}{0.109311}
\ppDeclareValue{p4-sys-oos-cbw1-k5-aff-t}{0.935839}
\ppDeclareValue{p4-sys-oos-cbw1-k5-aff-r2-pct}{1.194900}
\ppDeclareValue{p4-sys-oos-cbw1-k5-aff-null-p95-pct}{10.249771}
\ppDeclareValue{p4-sys-oos-cbw1-k5-aff-null-p}{0.8970}
\ppDeclareValue{p4-sys-oos-cbw1-k5-top1-pct}{40.818069}
\ppDeclareValue{p4-sys-oos-cbw1-k10-white-beta}{-0.017955}
\ppDeclareValue{p4-sys-oos-cbw1-k10-white-t}{-0.165891}
\ppDeclareValue{p4-sys-oos-cbw1-k10-white-r2-pct}{0.032240}
\ppDeclareValue{p4-sys-oos-cbw1-k10-psf-beta}{0.171689}
\ppDeclareValue{p4-sys-oos-cbw1-k10-psf-t}{1.647755}
\ppDeclareValue{p4-sys-oos-cbw1-k10-psf-r2-pct}{2.947725}
\ppDeclareValue{p4-sys-oos-cbw1-k10-cross-beta}{0.531635}
\ppDeclareValue{p4-sys-oos-cbw1-k10-cross-t}{6.470538}
\ppDeclareValue{p4-sys-oos-cbw1-k10-cross-r2-pct}{28.263531}
\ppDeclareValue{p4-sys-oos-cbw1-k10-aff-beta}{0.552433}
\ppDeclareValue{p4-sys-oos-cbw1-k10-aff-t}{7.194686}
\ppDeclareValue{p4-sys-oos-cbw1-k10-aff-r2-pct}{30.518187}
\ppDeclareValue{p4-sys-oos-cbw1-k10-aff-null-p95-pct}{21.921971}
\ppDeclareValue{p4-sys-oos-cbw1-k10-aff-null-p}{0.0020}
\ppDeclareValue{p4-sys-oos-cbw1-k10-top1-pct}{32.113787}

\ppDeclareValue{p4-div-full-madmed-tot-beta}{-0.166519}
\ppDeclareValue{p4-div-full-madmed-tot-t}{-1.940419}
\ppDeclareValue{p4-div-full-madmed-tot-p}{0.0552}
\ppDeclareValue{p4-div-full-madmed-tot-r2-pct}{2.772855}
\ppDeclareValue{p4-div-full-madmed-sys-beta}{-0.032141}
\ppDeclareValue{p4-div-full-madmed-sys-t}{-0.345371}
\ppDeclareValue{p4-div-full-madmed-sys-p}{0.7306}
\ppDeclareValue{p4-div-full-madmed-sys-r2-pct}{0.103303}
\ppDeclareValue{p4-div-full-madmed-idio-beta}{-0.212807}
\ppDeclareValue{p4-div-full-madmed-idio-t}{-2.326382}
\ppDeclareValue{p4-div-full-madmed-idio-p}{0.0221}
\ppDeclareValue{p4-div-full-madmed-idio-r2-pct}{4.528664}
\ppDeclareValue{p4-div-full-madmed-share-beta}{0.135689}
\ppDeclareValue{p4-div-full-madmed-share-t}{1.296903}
\ppDeclareValue{p4-div-full-madmed-share-p}{0.1977}
\ppDeclareValue{p4-div-full-madmed-share-r2-pct}{1.841145}
\ppDeclareValue{p4-div-full-mad-tot-beta}{-0.166956}
\ppDeclareValue{p4-div-full-mad-tot-t}{-1.945423}
\ppDeclareValue{p4-div-full-mad-tot-p}{0.0546}
\ppDeclareValue{p4-div-full-mad-tot-r2-pct}{2.787434}
\ppDeclareValue{p4-div-full-mad-sys-beta}{-0.032470}
\ppDeclareValue{p4-div-full-mad-sys-t}{-0.348877}
\ppDeclareValue{p4-div-full-mad-sys-p}{0.7279}
\ppDeclareValue{p4-div-full-mad-sys-r2-pct}{0.105433}
\ppDeclareValue{p4-div-full-mad-idio-beta}{-0.213092}
\ppDeclareValue{p4-div-full-mad-idio-t}{-2.329869}
\ppDeclareValue{p4-div-full-mad-idio-p}{0.0219}
\ppDeclareValue{p4-div-full-mad-idio-r2-pct}{4.540805}
\ppDeclareValue{p4-div-full-mad-share-beta}{0.135570}
\ppDeclareValue{p4-div-full-mad-share-t}{1.295970}
\ppDeclareValue{p4-div-full-mad-share-p}{0.1980}
\ppDeclareValue{p4-div-full-mad-share-r2-pct}{1.837913}
\ppDeclareValue{p4-div-full-giniu-tot-beta}{-0.168320}
\ppDeclareValue{p4-div-full-giniu-tot-t}{-1.942254}
\ppDeclareValue{p4-div-full-giniu-tot-p}{0.0550}
\ppDeclareValue{p4-div-full-giniu-tot-r2-pct}{2.833167}
\ppDeclareValue{p4-div-full-giniu-sys-beta}{-0.028123}
\ppDeclareValue{p4-div-full-giniu-sys-t}{-0.301866}
\ppDeclareValue{p4-div-full-giniu-sys-p}{0.7634}
\ppDeclareValue{p4-div-full-giniu-sys-r2-pct}{0.079089}
\ppDeclareValue{p4-div-full-giniu-idio-beta}{-0.217996}
\ppDeclareValue{p4-div-full-giniu-idio-t}{-2.349428}
\ppDeclareValue{p4-div-full-giniu-idio-p}{0.0208}
\ppDeclareValue{p4-div-full-giniu-idio-r2-pct}{4.752218}
\ppDeclareValue{p4-div-full-giniu-share-beta}{0.143607}
\ppDeclareValue{p4-div-full-giniu-share-t}{1.364038}
\ppDeclareValue{p4-div-full-giniu-share-p}{0.1757}
\ppDeclareValue{p4-div-full-giniu-share-r2-pct}{2.062288}
\ppDeclareValue{p4-div-full-gini-tot-beta}{-0.168320}
\ppDeclareValue{p4-div-full-gini-tot-t}{-1.942254}
\ppDeclareValue{p4-div-full-gini-tot-p}{0.0550}
\ppDeclareValue{p4-div-full-gini-tot-r2-pct}{2.833167}
\ppDeclareValue{p4-div-full-gini-sys-beta}{-0.028123}
\ppDeclareValue{p4-div-full-gini-sys-t}{-0.301866}
\ppDeclareValue{p4-div-full-gini-sys-p}{0.7634}
\ppDeclareValue{p4-div-full-gini-sys-r2-pct}{0.079089}
\ppDeclareValue{p4-div-full-gini-idio-beta}{-0.217996}
\ppDeclareValue{p4-div-full-gini-idio-t}{-2.349428}
\ppDeclareValue{p4-div-full-gini-idio-p}{0.0208}
\ppDeclareValue{p4-div-full-gini-idio-r2-pct}{4.752218}
\ppDeclareValue{p4-div-full-gini-share-beta}{0.143607}
\ppDeclareValue{p4-div-full-gini-share-t}{1.364038}
\ppDeclareValue{p4-div-full-gini-share-p}{0.1757}
\ppDeclareValue{p4-div-full-gini-share-r2-pct}{2.062288}
\ppDeclareValue{p4-div-full-sd-tot-beta}{-0.172509}
\ppDeclareValue{p4-div-full-sd-tot-t}{-2.016167}
\ppDeclareValue{p4-div-full-sd-tot-p}{0.0465}
\ppDeclareValue{p4-div-full-sd-tot-r2-pct}{2.975931}
\ppDeclareValue{p4-div-full-sd-sys-beta}{-0.036219}
\ppDeclareValue{p4-div-full-sd-sys-t}{-0.388575}
\ppDeclareValue{p4-div-full-sd-sys-p}{0.6984}
\ppDeclareValue{p4-div-full-sd-sys-r2-pct}{0.131179}
\ppDeclareValue{p4-div-full-sd-idio-beta}{-0.215709}
\ppDeclareValue{p4-div-full-sd-idio-t}{-2.381569}
\ppDeclareValue{p4-div-full-sd-idio-p}{0.0192}
\ppDeclareValue{p4-div-full-sd-idio-r2-pct}{4.653017}
\ppDeclareValue{p4-div-full-sd-share-beta}{0.133322}
\ppDeclareValue{p4-div-full-sd-share-t}{1.282364}
\ppDeclareValue{p4-div-full-sd-share-p}{0.2027}
\ppDeclareValue{p4-div-full-sd-share-r2-pct}{1.777484}
\ppDeclareValue{p4-div-full-hemvar-tot-beta}{0.168320}
\ppDeclareValue{p4-div-full-hemvar-tot-t}{1.942254}
\ppDeclareValue{p4-div-full-hemvar-tot-p}{0.0550}
\ppDeclareValue{p4-div-full-hemvar-tot-r2-pct}{2.833167}
\ppDeclareValue{p4-div-full-hemvar-sys-beta}{0.028123}
\ppDeclareValue{p4-div-full-hemvar-sys-t}{0.301866}
\ppDeclareValue{p4-div-full-hemvar-sys-p}{0.7634}
\ppDeclareValue{p4-div-full-hemvar-sys-r2-pct}{0.079089}
\ppDeclareValue{p4-div-full-hemvar-idio-beta}{0.217996}
\ppDeclareValue{p4-div-full-hemvar-idio-t}{2.349428}
\ppDeclareValue{p4-div-full-hemvar-idio-p}{0.0208}
\ppDeclareValue{p4-div-full-hemvar-idio-r2-pct}{4.752218}
\ppDeclareValue{p4-div-full-hemvar-share-beta}{-0.143607}
\ppDeclareValue{p4-div-full-hemvar-share-t}{-1.364038}
\ppDeclareValue{p4-div-full-hemvar-share-p}{0.1757}
\ppDeclareValue{p4-div-full-hemvar-share-r2-pct}{2.062288}
\ppDeclareValue{p4-div-full-det-tot-beta}{0.030416}
\ppDeclareValue{p4-div-full-det-tot-t}{0.338706}
\ppDeclareValue{p4-div-full-det-tot-p}{0.7356}
\ppDeclareValue{p4-div-full-det-tot-r2-pct}{0.092515}
\ppDeclareValue{p4-div-full-det-sys-beta}{-0.235128}
\ppDeclareValue{p4-div-full-det-sys-t}{-3.182165}
\ppDeclareValue{p4-div-full-det-sys-p}{0.0020}
\ppDeclareValue{p4-div-full-det-sys-r2-pct}{5.528508}
\ppDeclareValue{p4-div-full-det-idio-beta}{0.262789}
\ppDeclareValue{p4-div-full-det-idio-t}{3.220151}
\ppDeclareValue{p4-div-full-det-idio-p}{0.0017}
\ppDeclareValue{p4-div-full-det-idio-r2-pct}{6.905808}
\ppDeclareValue{p4-div-full-det-share-beta}{-0.441959}
\ppDeclareValue{p4-div-full-det-share-t}{-5.017500}
\ppDeclareValue{p4-div-full-det-share-p}{0.0000}
\ppDeclareValue{p4-div-full-det-share-r2-pct}{19.532778}
\ppDeclareValue{p4-div-oos-q-madmed-tot-beta}{-0.137002}
\ppDeclareValue{p4-div-oos-q-madmed-tot-t}{-1.627186}
\ppDeclareValue{p4-div-oos-q-madmed-tot-p}{0.1069}
\ppDeclareValue{p4-div-oos-q-madmed-tot-r2-pct}{1.876964}
\ppDeclareValue{p4-div-oos-q-madmed-sys-beta}{0.053837}
\ppDeclareValue{p4-div-oos-q-madmed-sys-t}{0.589201}
\ppDeclareValue{p4-div-oos-q-madmed-sys-p}{0.5571}
\ppDeclareValue{p4-div-oos-q-madmed-sys-r2-pct}{0.289837}
\ppDeclareValue{p4-div-oos-q-madmed-idio-beta}{-0.201045}
\ppDeclareValue{p4-div-oos-q-madmed-idio-t}{-2.425416}
\ppDeclareValue{p4-div-oos-q-madmed-idio-p}{0.0171}
\ppDeclareValue{p4-div-oos-q-madmed-idio-r2-pct}{4.041894}
\ppDeclareValue{p4-div-oos-q-madmed-sem-beta}{-0.073857}
\ppDeclareValue{p4-div-oos-q-madmed-sem-t}{-0.818915}
\ppDeclareValue{p4-div-oos-q-madmed-sem-p}{0.4148}
\ppDeclareValue{p4-div-oos-q-madmed-sem-r2-pct}{0.545491}
\ppDeclareValue{p4-div-oos-q-madmed-share-beta}{0.160996}
\ppDeclareValue{p4-div-oos-q-madmed-share-t}{1.724365}
\ppDeclareValue{p4-div-oos-q-madmed-share-p}{0.0878}
\ppDeclareValue{p4-div-oos-q-madmed-share-r2-pct}{2.591970}
\ppDeclareValue{p4-div-oos-q-mad-tot-beta}{-0.137097}
\ppDeclareValue{p4-div-oos-q-mad-tot-t}{-1.627974}
\ppDeclareValue{p4-div-oos-q-mad-tot-p}{0.1067}
\ppDeclareValue{p4-div-oos-q-mad-tot-r2-pct}{1.879555}
\ppDeclareValue{p4-div-oos-q-mad-sys-beta}{0.053707}
\ppDeclareValue{p4-div-oos-q-mad-sys-t}{0.587646}
\ppDeclareValue{p4-div-oos-q-mad-sys-p}{0.5581}
\ppDeclareValue{p4-div-oos-q-mad-sys-r2-pct}{0.288444}
\ppDeclareValue{p4-div-oos-q-mad-idio-beta}{-0.201007}
\ppDeclareValue{p4-div-oos-q-mad-idio-t}{-2.424682}
\ppDeclareValue{p4-div-oos-q-mad-idio-p}{0.0172}
\ppDeclareValue{p4-div-oos-q-mad-idio-r2-pct}{4.040398}
\ppDeclareValue{p4-div-oos-q-mad-sem-beta}{-0.073797}
\ppDeclareValue{p4-div-oos-q-mad-sem-t}{-0.818050}
\ppDeclareValue{p4-div-oos-q-mad-sem-p}{0.4153}
\ppDeclareValue{p4-div-oos-q-mad-sem-r2-pct}{0.544601}
\ppDeclareValue{p4-div-oos-q-mad-share-beta}{0.160747}
\ppDeclareValue{p4-div-oos-q-mad-share-t}{1.721487}
\ppDeclareValue{p4-div-oos-q-mad-share-p}{0.0883}
\ppDeclareValue{p4-div-oos-q-mad-share-r2-pct}{2.583972}
\ppDeclareValue{p4-div-oos-q-giniu-tot-beta}{-0.134047}
\ppDeclareValue{p4-div-oos-q-giniu-tot-t}{-1.569760}
\ppDeclareValue{p4-div-oos-q-giniu-tot-p}{0.1197}
\ppDeclareValue{p4-div-oos-q-giniu-tot-r2-pct}{1.796871}
\ppDeclareValue{p4-div-oos-q-giniu-sys-beta}{0.061706}
\ppDeclareValue{p4-div-oos-q-giniu-sys-t}{0.683267}
\ppDeclareValue{p4-div-oos-q-giniu-sys-p}{0.4961}
\ppDeclareValue{p4-div-oos-q-giniu-sys-r2-pct}{0.380761}
\ppDeclareValue{p4-div-oos-q-giniu-idio-beta}{-0.201414}
\ppDeclareValue{p4-div-oos-q-giniu-idio-t}{-2.383650}
\ppDeclareValue{p4-div-oos-q-giniu-idio-p}{0.0191}
\ppDeclareValue{p4-div-oos-q-giniu-idio-r2-pct}{4.056748}
\ppDeclareValue{p4-div-oos-q-giniu-sem-beta}{-0.077142}
\ppDeclareValue{p4-div-oos-q-giniu-sem-t}{-0.851931}
\ppDeclareValue{p4-div-oos-q-giniu-sem-p}{0.3963}
\ppDeclareValue{p4-div-oos-q-giniu-sem-r2-pct}{0.595092}
\ppDeclareValue{p4-div-oos-q-giniu-share-beta}{0.169548}
\ppDeclareValue{p4-div-oos-q-giniu-share-t}{1.857487}
\ppDeclareValue{p4-div-oos-q-giniu-share-p}{0.0662}
\ppDeclareValue{p4-div-oos-q-giniu-share-r2-pct}{2.874639}
\ppDeclareValue{p4-div-oos-q-gini-tot-beta}{-0.134047}
\ppDeclareValue{p4-div-oos-q-gini-tot-t}{-1.569760}
\ppDeclareValue{p4-div-oos-q-gini-tot-p}{0.1197}
\ppDeclareValue{p4-div-oos-q-gini-tot-r2-pct}{1.796871}
\ppDeclareValue{p4-div-oos-q-gini-sys-beta}{0.061706}
\ppDeclareValue{p4-div-oos-q-gini-sys-t}{0.683267}
\ppDeclareValue{p4-div-oos-q-gini-sys-p}{0.4961}
\ppDeclareValue{p4-div-oos-q-gini-sys-r2-pct}{0.380761}
\ppDeclareValue{p4-div-oos-q-gini-idio-beta}{-0.201414}
\ppDeclareValue{p4-div-oos-q-gini-idio-t}{-2.383650}
\ppDeclareValue{p4-div-oos-q-gini-idio-p}{0.0191}
\ppDeclareValue{p4-div-oos-q-gini-idio-r2-pct}{4.056748}
\ppDeclareValue{p4-div-oos-q-gini-sem-beta}{-0.077142}
\ppDeclareValue{p4-div-oos-q-gini-sem-t}{-0.851931}
\ppDeclareValue{p4-div-oos-q-gini-sem-p}{0.3963}
\ppDeclareValue{p4-div-oos-q-gini-sem-r2-pct}{0.595092}
\ppDeclareValue{p4-div-oos-q-gini-share-beta}{0.169548}
\ppDeclareValue{p4-div-oos-q-gini-share-t}{1.857487}
\ppDeclareValue{p4-div-oos-q-gini-share-p}{0.0662}
\ppDeclareValue{p4-div-oos-q-gini-share-r2-pct}{2.874639}
\ppDeclareValue{p4-div-oos-q-sd-tot-beta}{-0.138820}
\ppDeclareValue{p4-div-oos-q-sd-tot-t}{-1.641431}
\ppDeclareValue{p4-div-oos-q-sd-tot-p}{0.1039}
\ppDeclareValue{p4-div-oos-q-sd-tot-r2-pct}{1.927102}
\ppDeclareValue{p4-div-oos-q-sd-sys-beta}{0.052571}
\ppDeclareValue{p4-div-oos-q-sd-sys-t}{0.571668}
\ppDeclareValue{p4-div-oos-q-sd-sys-p}{0.5689}
\ppDeclareValue{p4-div-oos-q-sd-sys-r2-pct}{0.276375}
\ppDeclareValue{p4-div-oos-q-sd-idio-beta}{-0.199840}
\ppDeclareValue{p4-div-oos-q-sd-idio-t}{-2.412756}
\ppDeclareValue{p4-div-oos-q-sd-idio-p}{0.0177}
\ppDeclareValue{p4-div-oos-q-sd-idio-r2-pct}{3.993614}
\ppDeclareValue{p4-div-oos-q-sd-sem-beta}{-0.072292}
\ppDeclareValue{p4-div-oos-q-sd-sem-t}{-0.795173}
\ppDeclareValue{p4-div-oos-q-sd-sem-p}{0.4284}
\ppDeclareValue{p4-div-oos-q-sd-sem-r2-pct}{0.522611}
\ppDeclareValue{p4-div-oos-q-sd-share-beta}{0.156086}
\ppDeclareValue{p4-div-oos-q-sd-share-t}{1.671674}
\ppDeclareValue{p4-div-oos-q-sd-share-p}{0.0978}
\ppDeclareValue{p4-div-oos-q-sd-share-r2-pct}{2.436273}
\ppDeclareValue{p4-div-oos-q-hemvar-tot-beta}{0.134047}
\ppDeclareValue{p4-div-oos-q-hemvar-tot-t}{1.569760}
\ppDeclareValue{p4-div-oos-q-hemvar-tot-p}{0.1197}
\ppDeclareValue{p4-div-oos-q-hemvar-tot-r2-pct}{1.796871}
\ppDeclareValue{p4-div-oos-q-hemvar-sys-beta}{-0.061706}
\ppDeclareValue{p4-div-oos-q-hemvar-sys-t}{-0.683267}
\ppDeclareValue{p4-div-oos-q-hemvar-sys-p}{0.4961}
\ppDeclareValue{p4-div-oos-q-hemvar-sys-r2-pct}{0.380761}
\ppDeclareValue{p4-div-oos-q-hemvar-idio-beta}{0.201414}
\ppDeclareValue{p4-div-oos-q-hemvar-idio-t}{2.383650}
\ppDeclareValue{p4-div-oos-q-hemvar-idio-p}{0.0191}
\ppDeclareValue{p4-div-oos-q-hemvar-idio-r2-pct}{4.056748}
\ppDeclareValue{p4-div-oos-q-hemvar-sem-beta}{0.077142}
\ppDeclareValue{p4-div-oos-q-hemvar-sem-t}{0.851931}
\ppDeclareValue{p4-div-oos-q-hemvar-sem-p}{0.3963}
\ppDeclareValue{p4-div-oos-q-hemvar-sem-r2-pct}{0.595092}
\ppDeclareValue{p4-div-oos-q-hemvar-share-beta}{-0.169548}
\ppDeclareValue{p4-div-oos-q-hemvar-share-t}{-1.857487}
\ppDeclareValue{p4-div-oos-q-hemvar-share-p}{0.0662}
\ppDeclareValue{p4-div-oos-q-hemvar-share-r2-pct}{2.874639}
\ppDeclareValue{p4-div-oos-q-det-tot-beta}{0.015307}
\ppDeclareValue{p4-div-oos-q-det-tot-t}{0.128522}
\ppDeclareValue{p4-div-oos-q-det-tot-p}{0.8980}
\ppDeclareValue{p4-div-oos-q-det-tot-r2-pct}{0.023431}
\ppDeclareValue{p4-div-oos-q-det-sys-beta}{-0.300810}
\ppDeclareValue{p4-div-oos-q-det-sys-t}{-3.276379}
\ppDeclareValue{p4-div-oos-q-det-sys-p}{0.0015}
\ppDeclareValue{p4-div-oos-q-det-sys-r2-pct}{9.048673}
\ppDeclareValue{p4-div-oos-q-det-idio-beta}{0.229488}
\ppDeclareValue{p4-div-oos-q-det-idio-t}{2.233553}
\ppDeclareValue{p4-div-oos-q-det-idio-p}{0.0278}
\ppDeclareValue{p4-div-oos-q-det-idio-r2-pct}{5.266452}
\ppDeclareValue{p4-div-oos-q-det-sem-beta}{0.204954}
\ppDeclareValue{p4-div-oos-q-det-sem-t}{1.872227}
\ppDeclareValue{p4-div-oos-q-det-sem-p}{0.0642}
\ppDeclareValue{p4-div-oos-q-det-sem-r2-pct}{4.200603}
\ppDeclareValue{p4-div-oos-q-det-share-beta}{-0.484568}
\ppDeclareValue{p4-div-oos-q-det-share-t}{-4.576093}
\ppDeclareValue{p4-div-oos-q-det-share-p}{0.0000}
\ppDeclareValue{p4-div-oos-q-det-share-r2-pct}{23.480639}
\ppDeclareValue{p4-div-oos-cb-madmed-tot-beta}{-0.090411}
\ppDeclareValue{p4-div-oos-cb-madmed-tot-t}{-1.002245}
\ppDeclareValue{p4-div-oos-cb-madmed-tot-p}{0.3187}
\ppDeclareValue{p4-div-oos-cb-madmed-tot-r2-pct}{0.817417}
\ppDeclareValue{p4-div-oos-cb-madmed-sys-beta}{-0.071740}
\ppDeclareValue{p4-div-oos-cb-madmed-sys-t}{-0.791071}
\ppDeclareValue{p4-div-oos-cb-madmed-sys-p}{0.4308}
\ppDeclareValue{p4-div-oos-cb-madmed-sys-r2-pct}{0.514657}
\ppDeclareValue{p4-div-oos-cb-madmed-idio-beta}{-0.039032}
\ppDeclareValue{p4-div-oos-cb-madmed-idio-t}{-0.437947}
\ppDeclareValue{p4-div-oos-cb-madmed-idio-p}{0.6624}
\ppDeclareValue{p4-div-oos-cb-madmed-idio-r2-pct}{0.152352}
\ppDeclareValue{p4-div-oos-cb-madmed-sem-beta}{-0.003578}
\ppDeclareValue{p4-div-oos-cb-madmed-sem-t}{-0.038079}
\ppDeclareValue{p4-div-oos-cb-madmed-sem-p}{0.9697}
\ppDeclareValue{p4-div-oos-cb-madmed-sem-r2-pct}{0.001280}
\ppDeclareValue{p4-div-oos-cb-madmed-share-beta}{-0.095941}
\ppDeclareValue{p4-div-oos-cb-madmed-share-t}{-0.839547}
\ppDeclareValue{p4-div-oos-cb-madmed-share-p}{0.4032}
\ppDeclareValue{p4-div-oos-cb-madmed-share-r2-pct}{0.920462}
\ppDeclareValue{p4-div-oos-cb-mad-tot-beta}{-0.089645}
\ppDeclareValue{p4-div-oos-cb-mad-tot-t}{-0.992252}
\ppDeclareValue{p4-div-oos-cb-mad-tot-p}{0.3235}
\ppDeclareValue{p4-div-oos-cb-mad-tot-r2-pct}{0.803631}
\ppDeclareValue{p4-div-oos-cb-mad-sys-beta}{-0.070729}
\ppDeclareValue{p4-div-oos-cb-mad-sys-t}{-0.781671}
\ppDeclareValue{p4-div-oos-cb-mad-sys-p}{0.4363}
\ppDeclareValue{p4-div-oos-cb-mad-sys-r2-pct}{0.500262}
\ppDeclareValue{p4-div-oos-cb-mad-idio-beta}{-0.038521}
\ppDeclareValue{p4-div-oos-cb-mad-idio-t}{-0.429193}
\ppDeclareValue{p4-div-oos-cb-mad-idio-p}{0.6687}
\ppDeclareValue{p4-div-oos-cb-mad-idio-r2-pct}{0.148387}
\ppDeclareValue{p4-div-oos-cb-mad-sem-beta}{-0.002732}
\ppDeclareValue{p4-div-oos-cb-mad-sem-t}{-0.028895}
\ppDeclareValue{p4-div-oos-cb-mad-sem-p}{0.9770}
\ppDeclareValue{p4-div-oos-cb-mad-sem-r2-pct}{0.000747}
\ppDeclareValue{p4-div-oos-cb-mad-share-beta}{-0.095337}
\ppDeclareValue{p4-div-oos-cb-mad-share-t}{-0.837860}
\ppDeclareValue{p4-div-oos-cb-mad-share-p}{0.4041}
\ppDeclareValue{p4-div-oos-cb-mad-share-r2-pct}{0.908907}
\ppDeclareValue{p4-div-oos-cb-giniu-tot-beta}{-0.090183}
\ppDeclareValue{p4-div-oos-cb-giniu-tot-t}{-1.010288}
\ppDeclareValue{p4-div-oos-cb-giniu-tot-p}{0.3148}
\ppDeclareValue{p4-div-oos-cb-giniu-tot-r2-pct}{0.813290}
\ppDeclareValue{p4-div-oos-cb-giniu-sys-beta}{-0.074454}
\ppDeclareValue{p4-div-oos-cb-giniu-sys-t}{-0.821471}
\ppDeclareValue{p4-div-oos-cb-giniu-sys-p}{0.4134}
\ppDeclareValue{p4-div-oos-cb-giniu-sys-r2-pct}{0.554343}
\ppDeclareValue{p4-div-oos-cb-giniu-idio-beta}{-0.034881}
\ppDeclareValue{p4-div-oos-cb-giniu-idio-t}{-0.386078}
\ppDeclareValue{p4-div-oos-cb-giniu-idio-p}{0.7003}
\ppDeclareValue{p4-div-oos-cb-giniu-idio-r2-pct}{0.121667}
\ppDeclareValue{p4-div-oos-cb-giniu-sem-beta}{0.004813}
\ppDeclareValue{p4-div-oos-cb-giniu-sem-t}{0.050047}
\ppDeclareValue{p4-div-oos-cb-giniu-sem-p}{0.9602}
\ppDeclareValue{p4-div-oos-cb-giniu-sem-r2-pct}{0.002316}
\ppDeclareValue{p4-div-oos-cb-giniu-share-beta}{-0.103710}
\ppDeclareValue{p4-div-oos-cb-giniu-share-t}{-0.900270}
\ppDeclareValue{p4-div-oos-cb-giniu-share-p}{0.3702}
\ppDeclareValue{p4-div-oos-cb-giniu-share-r2-pct}{1.075583}
\ppDeclareValue{p4-div-oos-cb-gini-tot-beta}{-0.090183}
\ppDeclareValue{p4-div-oos-cb-gini-tot-t}{-1.010288}
\ppDeclareValue{p4-div-oos-cb-gini-tot-p}{0.3148}
\ppDeclareValue{p4-div-oos-cb-gini-tot-r2-pct}{0.813290}
\ppDeclareValue{p4-div-oos-cb-gini-sys-beta}{-0.074454}
\ppDeclareValue{p4-div-oos-cb-gini-sys-t}{-0.821471}
\ppDeclareValue{p4-div-oos-cb-gini-sys-p}{0.4134}
\ppDeclareValue{p4-div-oos-cb-gini-sys-r2-pct}{0.554343}
\ppDeclareValue{p4-div-oos-cb-gini-idio-beta}{-0.034881}
\ppDeclareValue{p4-div-oos-cb-gini-idio-t}{-0.386078}
\ppDeclareValue{p4-div-oos-cb-gini-idio-p}{0.7003}
\ppDeclareValue{p4-div-oos-cb-gini-idio-r2-pct}{0.121667}
\ppDeclareValue{p4-div-oos-cb-gini-sem-beta}{0.004813}
\ppDeclareValue{p4-div-oos-cb-gini-sem-t}{0.050047}
\ppDeclareValue{p4-div-oos-cb-gini-sem-p}{0.9602}
\ppDeclareValue{p4-div-oos-cb-gini-sem-r2-pct}{0.002316}
\ppDeclareValue{p4-div-oos-cb-gini-share-beta}{-0.103710}
\ppDeclareValue{p4-div-oos-cb-gini-share-t}{-0.900270}
\ppDeclareValue{p4-div-oos-cb-gini-share-p}{0.3702}
\ppDeclareValue{p4-div-oos-cb-gini-share-r2-pct}{1.075583}
\ppDeclareValue{p4-div-oos-cb-sd-tot-beta}{-0.084646}
\ppDeclareValue{p4-div-oos-cb-sd-tot-t}{-0.929615}
\ppDeclareValue{p4-div-oos-cb-sd-tot-p}{0.3549}
\ppDeclareValue{p4-div-oos-cb-sd-tot-r2-pct}{0.716490}
\ppDeclareValue{p4-div-oos-cb-sd-sys-beta}{-0.065893}
\ppDeclareValue{p4-div-oos-cb-sd-sys-t}{-0.728943}
\ppDeclareValue{p4-div-oos-cb-sd-sys-p}{0.4678}
\ppDeclareValue{p4-div-oos-cb-sd-sys-r2-pct}{0.434192}
\ppDeclareValue{p4-div-oos-cb-sd-idio-beta}{-0.034688}
\ppDeclareValue{p4-div-oos-cb-sd-idio-t}{-0.365866}
\ppDeclareValue{p4-div-oos-cb-sd-idio-p}{0.7153}
\ppDeclareValue{p4-div-oos-cb-sd-idio-r2-pct}{0.120325}
\ppDeclareValue{p4-div-oos-cb-sd-sem-beta}{0.001239}
\ppDeclareValue{p4-div-oos-cb-sd-sem-t}{0.012531}
\ppDeclareValue{p4-div-oos-cb-sd-sem-p}{0.9900}
\ppDeclareValue{p4-div-oos-cb-sd-sem-r2-pct}{0.000153}
\ppDeclareValue{p4-div-oos-cb-sd-share-beta}{-0.093588}
\ppDeclareValue{p4-div-oos-cb-sd-share-t}{-0.825759}
\ppDeclareValue{p4-div-oos-cb-sd-share-p}{0.4109}
\ppDeclareValue{p4-div-oos-cb-sd-share-r2-pct}{0.875865}
\ppDeclareValue{p4-div-oos-cb-hemvar-tot-beta}{0.090183}
\ppDeclareValue{p4-div-oos-cb-hemvar-tot-t}{1.010288}
\ppDeclareValue{p4-div-oos-cb-hemvar-tot-p}{0.3148}
\ppDeclareValue{p4-div-oos-cb-hemvar-tot-r2-pct}{0.813290}
\ppDeclareValue{p4-div-oos-cb-hemvar-sys-beta}{0.074454}
\ppDeclareValue{p4-div-oos-cb-hemvar-sys-t}{0.821471}
\ppDeclareValue{p4-div-oos-cb-hemvar-sys-p}{0.4134}
\ppDeclareValue{p4-div-oos-cb-hemvar-sys-r2-pct}{0.554343}
\ppDeclareValue{p4-div-oos-cb-hemvar-idio-beta}{0.034881}
\ppDeclareValue{p4-div-oos-cb-hemvar-idio-t}{0.386078}
\ppDeclareValue{p4-div-oos-cb-hemvar-idio-p}{0.7003}
\ppDeclareValue{p4-div-oos-cb-hemvar-idio-r2-pct}{0.121667}
\ppDeclareValue{p4-div-oos-cb-hemvar-sem-beta}{-0.004813}
\ppDeclareValue{p4-div-oos-cb-hemvar-sem-t}{-0.050047}
\ppDeclareValue{p4-div-oos-cb-hemvar-sem-p}{0.9602}
\ppDeclareValue{p4-div-oos-cb-hemvar-sem-r2-pct}{0.002316}
\ppDeclareValue{p4-div-oos-cb-hemvar-share-beta}{0.103710}
\ppDeclareValue{p4-div-oos-cb-hemvar-share-t}{0.900270}
\ppDeclareValue{p4-div-oos-cb-hemvar-share-p}{0.3702}
\ppDeclareValue{p4-div-oos-cb-hemvar-share-r2-pct}{1.075583}
\ppDeclareValue{p4-div-oos-cb-det-tot-beta}{0.119055}
\ppDeclareValue{p4-div-oos-cb-det-tot-t}{1.267741}
\ppDeclareValue{p4-div-oos-cb-det-tot-p}{0.2079}
\ppDeclareValue{p4-div-oos-cb-det-tot-r2-pct}{1.417399}
\ppDeclareValue{p4-div-oos-cb-det-sys-beta}{-0.135638}
\ppDeclareValue{p4-div-oos-cb-det-sys-t}{-2.194327}
\ppDeclareValue{p4-div-oos-cb-det-sys-p}{0.0306}
\ppDeclareValue{p4-div-oos-cb-det-sys-r2-pct}{1.839760}
\ppDeclareValue{p4-div-oos-cb-det-idio-beta}{0.251125}
\ppDeclareValue{p4-div-oos-cb-det-idio-t}{2.843260}
\ppDeclareValue{p4-div-oos-cb-det-idio-p}{0.0054}
\ppDeclareValue{p4-div-oos-cb-det-idio-r2-pct}{6.306375}
\ppDeclareValue{p4-div-oos-cb-det-sem-beta}{0.284374}
\ppDeclareValue{p4-div-oos-cb-det-sem-t}{3.337914}
\ppDeclareValue{p4-div-oos-cb-det-sem-p}{0.0012}
\ppDeclareValue{p4-div-oos-cb-det-sem-r2-pct}{8.086857}
\ppDeclareValue{p4-div-oos-cb-det-share-beta}{-0.308128}
\ppDeclareValue{p4-div-oos-cb-det-share-t}{-4.520659}
\ppDeclareValue{p4-div-oos-cb-det-share-p}{0.0000}
\ppDeclareValue{p4-div-oos-cb-det-share-r2-pct}{9.494288}
\ppDeclareValue{p4-scale-full-mad-sd}{0.048}
\ppDeclareValue{p4-scale-full-gini-sd}{0.047}
\ppDeclareValue{p4-scale-full-lv-idio-sd}{0.575}
\ppDeclareValue{p4-scale-full-mad-1sd-idio-log}{-0.12}
\ppDeclareValue{p4-scale-full-mad-1sd-idio-pct}{11.5}
\ppDeclareValue{p4-scale-full-mad-per01-idio-log}{-0.25}
\ppDeclareValue{p4-scale-full-mad-per01-idio-pct}{22.4}
\ppDeclareValue{p4-scale-full-mad-per01-tot-pct}{16.0}
\ppDeclareValue{p4-scale-full-mad-1sd-idio-vol-pct}{5.9}
\ppDeclareValue{p4-scale-full-mad-per01-idio-vol-pct}{11.9}
\ppDeclareValue{p4-scale-full-mad-per01-tot-vol-pct}{8.4}
\ppDeclareValue{p4-scale-oos-mad-sd}{0.044}
\ppDeclareValue{p4-scale-oos-gini-sd}{0.043}
\ppDeclareValue{p4-scale-oos-lv-idio-sd}{0.581}
\ppDeclareValue{p4-scale-oos-mad-1sd-idio-log}{-0.12}
\ppDeclareValue{p4-scale-oos-mad-1sd-idio-pct}{11.0}
\ppDeclareValue{p4-scale-oos-mad-per01-idio-log}{-0.27}
\ppDeclareValue{p4-scale-oos-mad-per01-idio-pct}{23.3}
\ppDeclareValue{p4-scale-oos-mad-per01-tot-pct}{16.5}
\ppDeclareValue{p4-scale-oos-mad-1sd-idio-vol-pct}{5.7}
\ppDeclareValue{p4-scale-oos-mad-per01-idio-vol-pct}{12.4}
\ppDeclareValue{p4-scale-oos-mad-per01-tot-vol-pct}{8.6}
\ppDeclareValue{p4-h1-q-q-tot-madmed-beta}{-0.006816}
\ppDeclareValue{p4-h1-q-q-tot-madmed-t}{-0.482893}
\ppDeclareValue{p4-h1-q-q-tot-madmed-p}{0.6292}
\ppDeclareValue{p4-h1-q-q-tot-madmed-n-obs}{3700}
\ppDeclareValue{p4-h1-q-q-tot-madmed-betaystd}{-0.007885}
\ppDeclareValue{p4-h1-q-q-tot-madmed-tfirm}{-0.466333}
\ppDeclareValue{p4-h1-q-q-tot-madmed-pfirm}{0.6420}
\ppDeclareValue{p4-h1-q-q-tot-madmed-psmall}{0.6438}
\ppDeclareValue{p4-h1-q-q-tot-giniu-beta}{-0.008145}
\ppDeclareValue{p4-h1-q-q-tot-giniu-t}{-0.562552}
\ppDeclareValue{p4-h1-q-q-tot-giniu-p}{0.5737}
\ppDeclareValue{p4-h1-q-q-tot-giniu-n-obs}{3700}
\ppDeclareValue{p4-h1-q-q-tot-giniu-betaystd}{-0.009423}
\ppDeclareValue{p4-h1-q-q-tot-giniu-tfirm}{-0.547023}
\ppDeclareValue{p4-h1-q-q-tot-giniu-pfirm}{0.5856}
\ppDeclareValue{p4-h1-q-q-tot-giniu-psmall}{0.5877}
\ppDeclareValue{p4-h1-q-q-tot-det-beta}{-0.021762}
\ppDeclareValue{p4-h1-q-q-tot-det-t}{-1.133915}
\ppDeclareValue{p4-h1-q-q-tot-det-p}{0.2568}
\ppDeclareValue{p4-h1-q-q-tot-det-n-obs}{3700}
\ppDeclareValue{p4-h1-q-q-tot-det-betaystd}{-0.025176}
\ppDeclareValue{p4-h1-q-q-tot-det-tfirm}{-1.463492}
\ppDeclareValue{p4-h1-q-q-tot-det-pfirm}{0.1465}
\ppDeclareValue{p4-h1-q-q-tot-det-psmall}{0.2643}
\ppDeclareValue{p4-h1-q-q-ff-madmed-beta}{-0.019951}
\ppDeclareValue{p4-h1-q-q-ff-madmed-t}{-1.227057}
\ppDeclareValue{p4-h1-q-q-ff-madmed-p}{0.2198}
\ppDeclareValue{p4-h1-q-q-ff-madmed-n-obs}{3700}
\ppDeclareValue{p4-h1-q-q-ff-madmed-betaystd}{-0.023744}
\ppDeclareValue{p4-h1-q-q-ff-madmed-tfirm}{-1.177313}
\ppDeclareValue{p4-h1-q-q-ff-madmed-pfirm}{0.2419}
\ppDeclareValue{p4-h1-q-q-ff-madmed-psmall}{0.2468}
\ppDeclareValue{p4-h1-q-q-ff-giniu-beta}{-0.019260}
\ppDeclareValue{p4-h1-q-q-ff-giniu-t}{-1.183852}
\ppDeclareValue{p4-h1-q-q-ff-giniu-p}{0.2365}
\ppDeclareValue{p4-h1-q-q-ff-giniu-n-obs}{3700}
\ppDeclareValue{p4-h1-q-q-ff-giniu-betaystd}{-0.022922}
\ppDeclareValue{p4-h1-q-q-ff-giniu-tfirm}{-1.122434}
\ppDeclareValue{p4-h1-q-q-ff-giniu-pfirm}{0.2644}
\ppDeclareValue{p4-h1-q-q-ff-giniu-psmall}{0.2691}
\ppDeclareValue{p4-h1-q-q-ff-det-beta}{-0.024442}
\ppDeclareValue{p4-h1-q-q-ff-det-t}{-1.152618}
\ppDeclareValue{p4-h1-q-q-ff-det-p}{0.2491}
\ppDeclareValue{p4-h1-q-q-ff-det-n-obs}{3700}
\ppDeclareValue{p4-h1-q-q-ff-det-betaystd}{-0.029089}
\ppDeclareValue{p4-h1-q-q-ff-det-tfirm}{-1.308166}
\ppDeclareValue{p4-h1-q-q-ff-det-pfirm}{0.1938}
\ppDeclareValue{p4-h1-q-q-ff-det-psmall}{0.2567}
\ppDeclareValue{p4-h1-q-q-sem-madmed-beta}{-0.020245}
\ppDeclareValue{p4-h1-q-q-sem-madmed-t}{-0.481710}
\ppDeclareValue{p4-h1-q-q-sem-madmed-p}{0.6300}
\ppDeclareValue{p4-h1-q-q-sem-madmed-n-obs}{1200}
\ppDeclareValue{p4-h1-q-q-sem-madmed-betaystd}{-0.028231}
\ppDeclareValue{p4-h1-q-q-sem-madmed-tfirm}{-0.567707}
\ppDeclareValue{p4-h1-q-q-sem-madmed-pfirm}{0.5715}
\ppDeclareValue{p4-h1-q-q-sem-madmed-psmall}{0.6395}
\ppDeclareValue{p4-h1-q-q-sem-giniu-beta}{-0.023848}
\ppDeclareValue{p4-h1-q-q-sem-giniu-t}{-0.551465}
\ppDeclareValue{p4-h1-q-q-sem-giniu-p}{0.5813}
\ppDeclareValue{p4-h1-q-q-sem-giniu-n-obs}{1200}
\ppDeclareValue{p4-h1-q-q-sem-giniu-betaystd}{-0.033254}
\ppDeclareValue{p4-h1-q-q-sem-giniu-tfirm}{-0.637139}
\ppDeclareValue{p4-h1-q-q-sem-giniu-pfirm}{0.5255}
\ppDeclareValue{p4-h1-q-q-sem-giniu-psmall}{0.5923}
\ppDeclareValue{p4-h1-q-q-sem-det-beta}{-0.040292}
\ppDeclareValue{p4-h1-q-q-sem-det-t}{-1.805538}
\ppDeclareValue{p4-h1-q-q-sem-det-p}{0.0710}
\ppDeclareValue{p4-h1-q-q-sem-det-n-obs}{1200}
\ppDeclareValue{p4-h1-q-q-sem-det-betaystd}{-0.056185}
\ppDeclareValue{p4-h1-q-q-sem-det-tfirm}{-2.013851}
\ppDeclareValue{p4-h1-q-q-sem-det-pfirm}{0.0467}
\ppDeclareValue{p4-h1-q-q-sem-det-psmall}{0.0984}
\ppDeclareValue{p4-h1-q-cb-tot-madmed-beta}{-0.003109}
\ppDeclareValue{p4-h1-q-cb-tot-madmed-t}{-0.213282}
\ppDeclareValue{p4-h1-q-cb-tot-madmed-p}{0.8311}
\ppDeclareValue{p4-h1-q-cb-tot-madmed-n-obs}{3200}
\ppDeclareValue{p4-h1-q-cb-tot-madmed-betaystd}{-0.003714}
\ppDeclareValue{p4-h1-q-cb-tot-madmed-tfirm}{-0.239283}
\ppDeclareValue{p4-h1-q-cb-tot-madmed-pfirm}{0.8114}
\ppDeclareValue{p4-h1-q-cb-tot-madmed-psmall}{0.8325}
\ppDeclareValue{p4-h1-q-cb-tot-giniu-beta}{-0.007590}
\ppDeclareValue{p4-h1-q-cb-tot-giniu-t}{-0.516977}
\ppDeclareValue{p4-h1-q-cb-tot-giniu-p}{0.6052}
\ppDeclareValue{p4-h1-q-cb-tot-giniu-n-obs}{3200}
\ppDeclareValue{p4-h1-q-cb-tot-giniu-betaystd}{-0.009068}
\ppDeclareValue{p4-h1-q-cb-tot-giniu-tfirm}{-0.580093}
\ppDeclareValue{p4-h1-q-cb-tot-giniu-pfirm}{0.5632}
\ppDeclareValue{p4-h1-q-cb-tot-giniu-psmall}{0.6088}
\ppDeclareValue{p4-h1-q-cb-tot-det-beta}{0.012214}
\ppDeclareValue{p4-h1-q-cb-tot-det-t}{0.719787}
\ppDeclareValue{p4-h1-q-cb-tot-det-p}{0.4717}
\ppDeclareValue{p4-h1-q-cb-tot-det-n-obs}{3200}
\ppDeclareValue{p4-h1-q-cb-tot-det-betaystd}{0.014592}
\ppDeclareValue{p4-h1-q-cb-tot-det-tfirm}{0.863308}
\ppDeclareValue{p4-h1-q-cb-tot-det-pfirm}{0.3901}
\ppDeclareValue{p4-h1-q-cb-tot-det-psmall}{0.5130}
\ppDeclareValue{p4-h1-q-cb-ff-madmed-beta}{-0.007846}
\ppDeclareValue{p4-h1-q-cb-ff-madmed-t}{-0.441145}
\ppDeclareValue{p4-h1-q-cb-ff-madmed-p}{0.6591}
\ppDeclareValue{p4-h1-q-cb-ff-madmed-n-obs}{3200}
\ppDeclareValue{p4-h1-q-cb-ff-madmed-betaystd}{-0.009622}
\ppDeclareValue{p4-h1-q-cb-ff-madmed-tfirm}{-0.518756}
\ppDeclareValue{p4-h1-q-cb-ff-madmed-pfirm}{0.6051}
\ppDeclareValue{p4-h1-q-cb-ff-madmed-psmall}{0.6622}
\ppDeclareValue{p4-h1-q-cb-ff-giniu-beta}{-0.010672}
\ppDeclareValue{p4-h1-q-cb-ff-giniu-t}{-0.592234}
\ppDeclareValue{p4-h1-q-cb-ff-giniu-p}{0.5537}
\ppDeclareValue{p4-h1-q-cb-ff-giniu-n-obs}{3200}
\ppDeclareValue{p4-h1-q-cb-ff-giniu-betaystd}{-0.013087}
\ppDeclareValue{p4-h1-q-cb-ff-giniu-tfirm}{-0.698226}
\ppDeclareValue{p4-h1-q-cb-ff-giniu-pfirm}{0.4867}
\ppDeclareValue{p4-h1-q-cb-ff-giniu-psmall}{0.5580}
\ppDeclareValue{p4-h1-q-cb-ff-det-beta}{-0.010469}
\ppDeclareValue{p4-h1-q-cb-ff-det-t}{-0.505109}
\ppDeclareValue{p4-h1-q-cb-ff-det-p}{0.6135}
\ppDeclareValue{p4-h1-q-cb-ff-det-n-obs}{3200}
\ppDeclareValue{p4-h1-q-cb-ff-det-betaystd}{-0.012839}
\ppDeclareValue{p4-h1-q-cb-ff-det-tfirm}{-0.597321}
\ppDeclareValue{p4-h1-q-cb-ff-det-pfirm}{0.5517}
\ppDeclareValue{p4-h1-q-cb-ff-det-psmall}{0.6724}
\ppDeclareValue{p4-h1-q-cb-sem-madmed-beta}{-0.014598}
\ppDeclareValue{p4-h1-q-cb-sem-madmed-t}{-0.483725}
\ppDeclareValue{p4-h1-q-cb-sem-madmed-p}{0.6286}
\ppDeclareValue{p4-h1-q-cb-sem-madmed-n-obs}{1200}
\ppDeclareValue{p4-h1-q-cb-sem-madmed-betaystd}{-0.020357}
\ppDeclareValue{p4-h1-q-cb-sem-madmed-tfirm}{-0.694967}
\ppDeclareValue{p4-h1-q-cb-sem-madmed-pfirm}{0.4887}
\ppDeclareValue{p4-h1-q-cb-sem-madmed-psmall}{0.6951}
\ppDeclareValue{p4-h1-q-cb-sem-giniu-beta}{-0.017752}
\ppDeclareValue{p4-h1-q-cb-sem-giniu-t}{-0.586876}
\ppDeclareValue{p4-h1-q-cb-sem-giniu-p}{0.5573}
\ppDeclareValue{p4-h1-q-cb-sem-giniu-n-obs}{1200}
\ppDeclareValue{p4-h1-q-cb-sem-giniu-betaystd}{-0.024754}
\ppDeclareValue{p4-h1-q-cb-sem-giniu-tfirm}{-0.834830}
\ppDeclareValue{p4-h1-q-cb-sem-giniu-pfirm}{0.4058}
\ppDeclareValue{p4-h1-q-cb-sem-giniu-psmall}{0.6318}
\ppDeclareValue{p4-h1-q-cb-sem-det-beta}{-0.039634}
\ppDeclareValue{p4-h1-q-cb-sem-det-t}{-1.562052}
\ppDeclareValue{p4-h1-q-cb-sem-det-p}{0.1183}
\ppDeclareValue{p4-h1-q-cb-sem-det-n-obs}{1200}
\ppDeclareValue{p4-h1-q-cb-sem-det-betaystd}{-0.055268}
\ppDeclareValue{p4-h1-q-cb-sem-det-tfirm}{-2.019987}
\ppDeclareValue{p4-h1-q-cb-sem-det-pfirm}{0.0461}
\ppDeclareValue{p4-h1-q-cb-sem-det-psmall}{0.2780}
\ppDeclareValue{p4-h1-qmatched-q-tot-madmed-beta}{-0.001375}
\ppDeclareValue{p4-h1-qmatched-q-tot-madmed-t}{-0.033249}
\ppDeclareValue{p4-h1-qmatched-q-tot-madmed-p}{0.9735}
\ppDeclareValue{p4-h1-qmatched-q-tot-madmed-n-obs}{1200}
\ppDeclareValue{p4-h1-qmatched-q-tot-madmed-betaystd}{-0.001870}
\ppDeclareValue{p4-h1-qmatched-q-tot-madmed-tfirm}{-0.039553}
\ppDeclareValue{p4-h1-qmatched-q-tot-madmed-pfirm}{0.9685}
\ppDeclareValue{p4-h1-qmatched-q-tot-madmed-psmall}{0.9741}
\ppDeclareValue{p4-h1-qmatched-q-ff-madmed-beta}{-0.016714}
\ppDeclareValue{p4-h1-qmatched-q-ff-madmed-t}{-0.391728}
\ppDeclareValue{p4-h1-qmatched-q-ff-madmed-p}{0.6953}
\ppDeclareValue{p4-h1-qmatched-q-ff-madmed-n-obs}{1200}
\ppDeclareValue{p4-h1-qmatched-q-ff-madmed-betaystd}{-0.022837}
\ppDeclareValue{p4-h1-qmatched-q-ff-madmed-tfirm}{-0.434765}
\ppDeclareValue{p4-h1-qmatched-q-ff-madmed-pfirm}{0.6647}
\ppDeclareValue{p4-h1-qmatched-q-ff-madmed-psmall}{0.7027}
\ppDeclareValue{p4-h1-qmatched-q-sem-madmed-beta}{-0.020245}
\ppDeclareValue{p4-h1-qmatched-q-sem-madmed-t}{-0.481710}
\ppDeclareValue{p4-h1-qmatched-q-sem-madmed-p}{0.6300}
\ppDeclareValue{p4-h1-qmatched-q-sem-madmed-n-obs}{1200}
\ppDeclareValue{p4-h1-qmatched-q-sem-madmed-betaystd}{-0.028231}
\ppDeclareValue{p4-h1-qmatched-q-sem-madmed-tfirm}{-0.567707}
\ppDeclareValue{p4-h1-qmatched-q-sem-madmed-pfirm}{0.5715}
\ppDeclareValue{p4-h1-qmatched-q-sem-madmed-psmall}{0.6395}
\ppDeclareValue{p4-h1-qmatched-cb-tot-madmed-beta}{-0.007300}
\ppDeclareValue{p4-h1-qmatched-cb-tot-madmed-t}{-0.287512}
\ppDeclareValue{p4-h1-qmatched-cb-tot-madmed-p}{0.7737}
\ppDeclareValue{p4-h1-qmatched-cb-tot-madmed-n-obs}{1200}
\ppDeclareValue{p4-h1-qmatched-cb-tot-madmed-betaystd}{-0.009926}
\ppDeclareValue{p4-h1-qmatched-cb-tot-madmed-tfirm}{-0.339885}
\ppDeclareValue{p4-h1-qmatched-cb-tot-madmed-pfirm}{0.7347}
\ppDeclareValue{p4-h1-qmatched-cb-tot-madmed-psmall}{0.7956}
\ppDeclareValue{p4-h1-qmatched-cb-ff-madmed-beta}{-0.021702}
\ppDeclareValue{p4-h1-qmatched-cb-ff-madmed-t}{-0.750206}
\ppDeclareValue{p4-h1-qmatched-cb-ff-madmed-p}{0.4531}
\ppDeclareValue{p4-h1-qmatched-cb-ff-madmed-n-obs}{1200}
\ppDeclareValue{p4-h1-qmatched-cb-ff-madmed-betaystd}{-0.029653}
\ppDeclareValue{p4-h1-qmatched-cb-ff-madmed-tfirm}{-1.072131}
\ppDeclareValue{p4-h1-qmatched-cb-ff-madmed-pfirm}{0.2863}
\ppDeclareValue{p4-h1-qmatched-cb-ff-madmed-psmall}{0.5277}
\ppDeclareValue{p4-h1-qmatched-cb-sem-madmed-beta}{-0.014598}
\ppDeclareValue{p4-h1-qmatched-cb-sem-madmed-t}{-0.483725}
\ppDeclareValue{p4-h1-qmatched-cb-sem-madmed-p}{0.6286}
\ppDeclareValue{p4-h1-qmatched-cb-sem-madmed-n-obs}{1200}
\ppDeclareValue{p4-h1-qmatched-cb-sem-madmed-betaystd}{-0.020357}
\ppDeclareValue{p4-h1-qmatched-cb-sem-madmed-tfirm}{-0.694967}
\ppDeclareValue{p4-h1-qmatched-cb-sem-madmed-pfirm}{0.4887}
\ppDeclareValue{p4-h1-qmatched-cb-sem-madmed-psmall}{0.6951}
\ppDeclareValue{p4-h1-a-q-tot-madmed-beta}{-0.058918}
\ppDeclareValue{p4-h1-a-q-tot-madmed-t}{-1.754771}
\ppDeclareValue{p4-h1-a-q-tot-madmed-p}{0.0793}
\ppDeclareValue{p4-h1-a-q-tot-madmed-n-obs}{800}
\ppDeclareValue{p4-h1-a-q-tot-madmed-betaystd}{-0.079800}
\ppDeclareValue{p4-h1-a-q-tot-madmed-tfirm}{-1.569668}
\ppDeclareValue{p4-h1-a-q-tot-madmed-pfirm}{0.1197}
\ppDeclareValue{p4-h1-a-q-tot-madmed-psmall}{0.1605}
\ppDeclareValue{p4-h1-a-q-tot-giniu-beta}{-0.059746}
\ppDeclareValue{p4-h1-a-q-tot-giniu-t}{-1.786663}
\ppDeclareValue{p4-h1-a-q-tot-giniu-p}{0.0740}
\ppDeclareValue{p4-h1-a-q-tot-giniu-n-obs}{800}
\ppDeclareValue{p4-h1-a-q-tot-giniu-betaystd}{-0.080922}
\ppDeclareValue{p4-h1-a-q-tot-giniu-tfirm}{-1.564782}
\ppDeclareValue{p4-h1-a-q-tot-giniu-pfirm}{0.1208}
\ppDeclareValue{p4-h1-a-q-tot-giniu-psmall}{0.1616}
\ppDeclareValue{p4-h1-a-q-tot-det-beta}{-0.024906}
\ppDeclareValue{p4-h1-a-q-tot-det-t}{-0.630349}
\ppDeclareValue{p4-h1-a-q-tot-det-p}{0.5285}
\ppDeclareValue{p4-h1-a-q-tot-det-n-obs}{800}
\ppDeclareValue{p4-h1-a-q-tot-det-betaystd}{-0.033733}
\ppDeclareValue{p4-h1-a-q-tot-det-tfirm}{-0.621105}
\ppDeclareValue{p4-h1-a-q-tot-det-pfirm}{0.5360}
\ppDeclareValue{p4-h1-a-q-tot-det-psmall}{0.5542}
\ppDeclareValue{p4-h1-a-q-ff-madmed-beta}{-0.077052}
\ppDeclareValue{p4-h1-a-q-ff-madmed-t}{-1.970261}
\ppDeclareValue{p4-h1-a-q-ff-madmed-p}{0.0488}
\ppDeclareValue{p4-h1-a-q-ff-madmed-n-obs}{800}
\ppDeclareValue{p4-h1-a-q-ff-madmed-betaystd}{-0.106211}
\ppDeclareValue{p4-h1-a-q-ff-madmed-tfirm}{-1.993399}
\ppDeclareValue{p4-h1-a-q-ff-madmed-pfirm}{0.0490}
\ppDeclareValue{p4-h1-a-q-ff-madmed-psmall}{0.0895}
\ppDeclareValue{p4-h1-a-q-ff-giniu-beta}{-0.075771}
\ppDeclareValue{p4-h1-a-q-ff-giniu-t}{-1.963259}
\ppDeclareValue{p4-h1-a-q-ff-giniu-p}{0.0496}
\ppDeclareValue{p4-h1-a-q-ff-giniu-n-obs}{800}
\ppDeclareValue{p4-h1-a-q-ff-giniu-betaystd}{-0.104444}
\ppDeclareValue{p4-h1-a-q-ff-giniu-tfirm}{-1.930619}
\ppDeclareValue{p4-h1-a-q-ff-giniu-pfirm}{0.0564}
\ppDeclareValue{p4-h1-a-q-ff-giniu-psmall}{0.0948}
\ppDeclareValue{p4-h1-a-q-ff-det-beta}{-0.000952}
\ppDeclareValue{p4-h1-a-q-ff-det-t}{-0.020381}
\ppDeclareValue{p4-h1-a-q-ff-det-p}{0.9837}
\ppDeclareValue{p4-h1-a-q-ff-det-n-obs}{800}
\ppDeclareValue{p4-h1-a-q-ff-det-betaystd}{-0.001312}
\ppDeclareValue{p4-h1-a-q-ff-det-tfirm}{-0.022219}
\ppDeclareValue{p4-h1-a-q-ff-det-pfirm}{0.9823}
\ppDeclareValue{p4-h1-a-q-ff-det-psmall}{0.9843}
\ppDeclareValue{p4-h1-a-q-sem-madmed-beta}{-0.197038}
\ppDeclareValue{p4-h1-a-q-sem-madmed-t}{-2.916488}
\ppDeclareValue{p4-h1-a-q-sem-madmed-p}{0.0035}
\ppDeclareValue{p4-h1-a-q-sem-madmed-n-obs}{200}
\ppDeclareValue{p4-h1-a-q-sem-madmed-betaystd}{-0.298717}
\ppDeclareValue{p4-h1-a-q-sem-madmed-tfirm}{-2.072554}
\ppDeclareValue{p4-h1-a-q-sem-madmed-pfirm}{0.0408}
\ppDeclareValue{p4-h1-a-q-sem-madmed-psmall}{0.2862}
\ppDeclareValue{p4-h1-a-q-sem-giniu-beta}{-0.204867}
\ppDeclareValue{p4-h1-a-q-sem-giniu-t}{-2.946104}
\ppDeclareValue{p4-h1-a-q-sem-giniu-p}{0.0032}
\ppDeclareValue{p4-h1-a-q-sem-giniu-n-obs}{200}
\ppDeclareValue{p4-h1-a-q-sem-giniu-betaystd}{-0.310587}
\ppDeclareValue{p4-h1-a-q-sem-giniu-tfirm}{-2.093600}
\ppDeclareValue{p4-h1-a-q-sem-giniu-pfirm}{0.0389}
\ppDeclareValue{p4-h1-a-q-sem-giniu-psmall}{0.2837}
\ppDeclareValue{p4-h1-a-q-sem-det-beta}{0.018115}
\ppDeclareValue{p4-h1-a-q-sem-det-t}{0.266847}
\ppDeclareValue{p4-h1-a-q-sem-det-p}{0.7896}
\ppDeclareValue{p4-h1-a-q-sem-det-n-obs}{200}
\ppDeclareValue{p4-h1-a-q-sem-det-betaystd}{0.027464}
\ppDeclareValue{p4-h1-a-q-sem-det-tfirm}{0.189630}
\ppDeclareValue{p4-h1-a-q-sem-det-pfirm}{0.8500}
\ppDeclareValue{p4-h1-a-q-sem-det-psmall}{0.8807}
\ppDeclareValue{p4-h1-a-cb-tot-madmed-beta}{-0.012863}
\ppDeclareValue{p4-h1-a-cb-tot-madmed-t}{-0.308489}
\ppDeclareValue{p4-h1-a-cb-tot-madmed-p}{0.7577}
\ppDeclareValue{p4-h1-a-cb-tot-madmed-n-obs}{700}
\ppDeclareValue{p4-h1-a-cb-tot-madmed-betaystd}{-0.016889}
\ppDeclareValue{p4-h1-a-cb-tot-madmed-tfirm}{-0.454664}
\ppDeclareValue{p4-h1-a-cb-tot-madmed-pfirm}{0.6503}
\ppDeclareValue{p4-h1-a-cb-tot-madmed-psmall}{0.7681}
\ppDeclareValue{p4-h1-a-cb-tot-giniu-beta}{-0.011370}
\ppDeclareValue{p4-h1-a-cb-tot-giniu-t}{-0.267670}
\ppDeclareValue{p4-h1-a-cb-tot-giniu-p}{0.7890}
\ppDeclareValue{p4-h1-a-cb-tot-giniu-n-obs}{700}
\ppDeclareValue{p4-h1-a-cb-tot-giniu-betaystd}{-0.014930}
\ppDeclareValue{p4-h1-a-cb-tot-giniu-tfirm}{-0.402123}
\ppDeclareValue{p4-h1-a-cb-tot-giniu-pfirm}{0.6885}
\ppDeclareValue{p4-h1-a-cb-tot-giniu-psmall}{0.7979}
\ppDeclareValue{p4-h1-a-cb-tot-det-beta}{-0.005052}
\ppDeclareValue{p4-h1-a-cb-tot-det-t}{-0.094377}
\ppDeclareValue{p4-h1-a-cb-tot-det-p}{0.9248}
\ppDeclareValue{p4-h1-a-cb-tot-det-n-obs}{700}
\ppDeclareValue{p4-h1-a-cb-tot-det-betaystd}{-0.006633}
\ppDeclareValue{p4-h1-a-cb-tot-det-tfirm}{-0.112722}
\ppDeclareValue{p4-h1-a-cb-tot-det-pfirm}{0.9105}
\ppDeclareValue{p4-h1-a-cb-tot-det-psmall}{0.9279}
\ppDeclareValue{p4-h1-a-cb-ff-madmed-beta}{-0.045911}
\ppDeclareValue{p4-h1-a-cb-ff-madmed-t}{-1.425938}
\ppDeclareValue{p4-h1-a-cb-ff-madmed-p}{0.1539}
\ppDeclareValue{p4-h1-a-cb-ff-madmed-n-obs}{700}
\ppDeclareValue{p4-h1-a-cb-ff-madmed-betaystd}{-0.063436}
\ppDeclareValue{p4-h1-a-cb-ff-madmed-tfirm}{-1.543148}
\ppDeclareValue{p4-h1-a-cb-ff-madmed-pfirm}{0.1260}
\ppDeclareValue{p4-h1-a-cb-ff-madmed-psmall}{0.2038}
\ppDeclareValue{p4-h1-a-cb-ff-giniu-beta}{-0.044877}
\ppDeclareValue{p4-h1-a-cb-ff-giniu-t}{-1.343721}
\ppDeclareValue{p4-h1-a-cb-ff-giniu-p}{0.1790}
\ppDeclareValue{p4-h1-a-cb-ff-giniu-n-obs}{700}
\ppDeclareValue{p4-h1-a-cb-ff-giniu-betaystd}{-0.062008}
\ppDeclareValue{p4-h1-a-cb-ff-giniu-tfirm}{-1.494514}
\ppDeclareValue{p4-h1-a-cb-ff-giniu-pfirm}{0.1382}
\ppDeclareValue{p4-h1-a-cb-ff-giniu-psmall}{0.2276}
\ppDeclareValue{p4-h1-a-cb-ff-det-beta}{-0.033841}
\ppDeclareValue{p4-h1-a-cb-ff-det-t}{-0.681354}
\ppDeclareValue{p4-h1-a-cb-ff-det-p}{0.4956}
\ppDeclareValue{p4-h1-a-cb-ff-det-n-obs}{700}
\ppDeclareValue{p4-h1-a-cb-ff-det-betaystd}{-0.046759}
\ppDeclareValue{p4-h1-a-cb-ff-det-tfirm}{-0.725495}
\ppDeclareValue{p4-h1-a-cb-ff-det-pfirm}{0.4699}
\ppDeclareValue{p4-h1-a-cb-ff-det-psmall}{0.5211}
\ppDeclareValue{p4-h1-a-cb-sem-madmed-beta}{-0.124206}
\ppDeclareValue{p4-h1-a-cb-sem-madmed-t}{-2.266072}
\ppDeclareValue{p4-h1-a-cb-sem-madmed-p}{0.0234}
\ppDeclareValue{p4-h1-a-cb-sem-madmed-n-obs}{200}
\ppDeclareValue{p4-h1-a-cb-sem-madmed-betaystd}{-0.188302}
\ppDeclareValue{p4-h1-a-cb-sem-madmed-tfirm}{-1.610347}
\ppDeclareValue{p4-h1-a-cb-sem-madmed-pfirm}{0.1105}
\ppDeclareValue{p4-h1-a-cb-sem-madmed-psmall}{0.3538}
\ppDeclareValue{p4-h1-a-cb-sem-giniu-beta}{-0.122601}
\ppDeclareValue{p4-h1-a-cb-sem-giniu-t}{-2.144716}
\ppDeclareValue{p4-h1-a-cb-sem-giniu-p}{0.0320}
\ppDeclareValue{p4-h1-a-cb-sem-giniu-n-obs}{200}
\ppDeclareValue{p4-h1-a-cb-sem-giniu-betaystd}{-0.185868}
\ppDeclareValue{p4-h1-a-cb-sem-giniu-tfirm}{-1.524107}
\ppDeclareValue{p4-h1-a-cb-sem-giniu-pfirm}{0.1307}
\ppDeclareValue{p4-h1-a-cb-sem-giniu-psmall}{0.3697}
\ppDeclareValue{p4-h1-a-cb-sem-det-beta}{-0.164408}
\ppDeclareValue{p4-h1-a-cb-sem-det-t}{-2.569876}
\ppDeclareValue{p4-h1-a-cb-sem-det-p}{0.0102}
\ppDeclareValue{p4-h1-a-cb-sem-det-n-obs}{200}
\ppDeclareValue{p4-h1-a-cb-sem-det-betaystd}{-0.249249}
\ppDeclareValue{p4-h1-a-cb-sem-det-tfirm}{-1.826240}
\ppDeclareValue{p4-h1-a-cb-sem-det-pfirm}{0.0708}
\ppDeclareValue{p4-h1-a-cb-sem-det-psmall}{0.3189}
\ppDeclareValue{p4-sys-oos-p2op-k5-aff-beta}{0.321466}
\ppDeclareValue{p4-sys-oos-p2op-k5-aff-t}{3.247121}
\ppDeclareValue{p4-sys-oos-p2op-k5-aff-r2-pct}{10.334070}
\ppDeclareValue{p4-sys-oos-p2op-k5-aff-null-p}{0.1360}
\ppDeclareValue{p4-sys-oos-p2op-k10-aff-beta}{0.487634}
\ppDeclareValue{p4-sys-oos-p2op-k10-aff-t}{6.197482}
\ppDeclareValue{p4-sys-oos-p2op-k10-aff-r2-pct}{23.778717}
\ppDeclareValue{p4-sys-oos-p2op-k10-aff-null-p}{0.0020}
\ppDeclareValue{p4-sys-oos-p2top-k5-aff-beta}{-0.041543}
\ppDeclareValue{p4-sys-oos-p2top-k5-aff-t}{-0.432389}
\ppDeclareValue{p4-sys-oos-p2top-k5-aff-r2-pct}{0.172582}
\ppDeclareValue{p4-sys-oos-p2top-k5-aff-null-p}{0.8990}
\ppDeclareValue{p4-sys-oos-p2top-k10-aff-beta}{0.401551}
\ppDeclareValue{p4-sys-oos-p2top-k10-aff-t}{5.112439}
\ppDeclareValue{p4-sys-oos-p2top-k10-aff-r2-pct}{16.124344}
\ppDeclareValue{p4-sys-oos-p2top-k10-aff-null-p}{0.0120}
\ppDeclareValue{p4-h2-hp-n-firms}{16}
\ppDeclareValue{p4-h2-hp-tot-madmed-beta}{-0.104724}
\ppDeclareValue{p4-h2-hp-tot-madmed-t}{-0.764212}
\ppDeclareValue{p4-h2-hp-tot-madmed-p}{0.4447}
\ppDeclareValue{p4-h2-hp-tot-madmed-n-obs}{77}
\ppDeclareValue{p4-h2-hp-tot-madmed-betaystd}{-0.121144}
\ppDeclareValue{p4-h2-hp-tot-madmed-tfirm}{-0.831593}
\ppDeclareValue{p4-h2-hp-tot-madmed-pfirm}{0.4187}
\ppDeclareValue{p4-h2-hp-tot-madmed-psmall}{0.4873}
\ppDeclareValue{p4-h2-hp-ff-madmed-beta}{-0.166798}
\ppDeclareValue{p4-h2-hp-ff-madmed-t}{-1.308524}
\ppDeclareValue{p4-h2-hp-ff-madmed-p}{0.1907}
\ppDeclareValue{p4-h2-hp-ff-madmed-n-obs}{77}
\ppDeclareValue{p4-h2-hp-ff-madmed-betaystd}{-0.212096}
\ppDeclareValue{p4-h2-hp-ff-madmed-tfirm}{-1.311244}
\ppDeclareValue{p4-h2-hp-ff-madmed-pfirm}{0.2095}
\ppDeclareValue{p4-h2-hp-ff-madmed-psmall}{0.2608}
\ppDeclareValue{p4-h4-tot-madmed-beta}{0.006558}
\ppDeclareValue{p4-h4-tot-madmed-t}{0.406641}
\ppDeclareValue{p4-h4-tot-madmed-p}{0.6843}
\ppDeclareValue{p4-h4-tot-madmed-n-obs}{3500}
\ppDeclareValue{p4-h4-tot-madmed-betaystd}{0.007734}
\ppDeclareValue{p4-h4-tot-madmed-tfirm}{0.397812}
\ppDeclareValue{p4-h4-tot-madmed-pfirm}{0.6916}
\ppDeclareValue{p4-h4-tot-madmed-psmall}{0.6933}
\ppDeclareValue{p4-h4-tot-det-beta}{-0.024551}
\ppDeclareValue{p4-h4-tot-det-t}{-1.415850}
\ppDeclareValue{p4-h4-tot-det-p}{0.1568}
\ppDeclareValue{p4-h4-tot-det-n-obs}{3500}
\ppDeclareValue{p4-h4-tot-det-betaystd}{-0.028953}
\ppDeclareValue{p4-h4-tot-det-tfirm}{-1.607857}
\ppDeclareValue{p4-h4-tot-det-pfirm}{0.1111}
\ppDeclareValue{p4-h4-tot-det-psmall}{0.1659}
\ppDeclareValue{p4-h4-tot-ldahhi-beta}{0.027263}
\ppDeclareValue{p4-h4-tot-ldahhi-t}{1.214347}
\ppDeclareValue{p4-h4-tot-ldahhi-p}{0.2246}
\ppDeclareValue{p4-h4-tot-ldahhi-n-obs}{3500}
\ppDeclareValue{p4-h4-tot-ldahhi-betaystd}{0.032151}
\ppDeclareValue{p4-h4-tot-ldahhi-tfirm}{1.288823}
\ppDeclareValue{p4-h4-tot-ldahhi-pfirm}{0.2005}
\ppDeclareValue{p4-h4-tot-ldahhi-psmall}{0.2330}
\ppDeclareValue{p4-h4-tot-mmd2-beta}{0.009794}
\ppDeclareValue{p4-h4-tot-mmd2-t}{0.745936}
\ppDeclareValue{p4-h4-tot-mmd2-p}{0.4557}
\ppDeclareValue{p4-h4-tot-mmd2-n-obs}{3500}
\ppDeclareValue{p4-h4-tot-mmd2-betaystd}{0.011550}
\ppDeclareValue{p4-h4-tot-mmd2-tfirm}{0.781204}
\ppDeclareValue{p4-h4-tot-mmd2-pfirm}{0.4365}
\ppDeclareValue{p4-h4-tot-mmd2-psmall}{0.4608}
\ppDeclareValue{p4-h4-tot-ldashift-beta}{0.005409}
\ppDeclareValue{p4-h4-tot-ldashift-t}{0.617172}
\ppDeclareValue{p4-h4-tot-ldashift-p}{0.5371}
\ppDeclareValue{p4-h4-tot-ldashift-n-obs}{3500}
\ppDeclareValue{p4-h4-tot-ldashift-betaystd}{0.006379}
\ppDeclareValue{p4-h4-tot-ldashift-tfirm}{0.638634}
\ppDeclareValue{p4-h4-tot-ldashift-pfirm}{0.5245}
\ppDeclareValue{p4-h4-tot-ldashift-psmall}{0.5412}
\ppDeclareValue{p4-h4-tot-tetlock-beta}{-0.003426}
\ppDeclareValue{p4-h4-tot-tetlock-t}{-0.295979}
\ppDeclareValue{p4-h4-tot-tetlock-p}{0.7672}
\ppDeclareValue{p4-h4-tot-tetlock-n-obs}{3500}
\ppDeclareValue{p4-h4-tot-tetlock-betaystd}{-0.004040}
\ppDeclareValue{p4-h4-tot-tetlock-tfirm}{-0.385964}
\ppDeclareValue{p4-h4-tot-tetlock-pfirm}{0.7004}
\ppDeclareValue{p4-h4-tot-tetlock-psmall}{0.7838}
\ppDeclareValue{p4-h4-tot-bbst-beta}{0.025578}
\ppDeclareValue{p4-h4-tot-bbst-t}{3.171436}
\ppDeclareValue{p4-h4-tot-bbst-p}{0.0015}
\ppDeclareValue{p4-h4-tot-bbst-n-obs}{3500}
\ppDeclareValue{p4-h4-tot-bbst-betaystd}{0.030164}
\ppDeclareValue{p4-h4-tot-bbst-tfirm}{1.432252}
\ppDeclareValue{p4-h4-tot-bbst-pfirm}{0.1552}
\ppDeclareValue{p4-h4-tot-bbst-psmall}{0.1612}
\ppDeclareValue{p4-h4-ff-madmed-beta}{-0.000419}
\ppDeclareValue{p4-h4-ff-madmed-t}{-0.021850}
\ppDeclareValue{p4-h4-ff-madmed-p}{0.9826}
\ppDeclareValue{p4-h4-ff-madmed-n-obs}{3500}
\ppDeclareValue{p4-h4-ff-madmed-betaystd}{-0.000506}
\ppDeclareValue{p4-h4-ff-madmed-tfirm}{-0.021042}
\ppDeclareValue{p4-h4-ff-madmed-pfirm}{0.9833}
\ppDeclareValue{p4-h4-ff-madmed-psmall}{0.9833}
\ppDeclareValue{p4-h4-ff-det-beta}{-0.034589}
\ppDeclareValue{p4-h4-ff-det-t}{-1.655263}
\ppDeclareValue{p4-h4-ff-det-p}{0.0979}
\ppDeclareValue{p4-h4-ff-det-n-obs}{3500}
\ppDeclareValue{p4-h4-ff-det-betaystd}{-0.041738}
\ppDeclareValue{p4-h4-ff-det-tfirm}{-1.968549}
\ppDeclareValue{p4-h4-ff-det-pfirm}{0.0518}
\ppDeclareValue{p4-h4-ff-det-psmall}{0.1071}
\ppDeclareValue{p4-h4-ff-ldahhi-beta}{0.039049}
\ppDeclareValue{p4-h4-ff-ldahhi-t}{1.360820}
\ppDeclareValue{p4-h4-ff-ldahhi-p}{0.1736}
\ppDeclareValue{p4-h4-ff-ldahhi-n-obs}{3500}
\ppDeclareValue{p4-h4-ff-ldahhi-betaystd}{0.047120}
\ppDeclareValue{p4-h4-ff-ldahhi-tfirm}{1.469356}
\ppDeclareValue{p4-h4-ff-ldahhi-pfirm}{0.1449}
\ppDeclareValue{p4-h4-ff-ldahhi-psmall}{0.1825}
\ppDeclareValue{p4-h4-ff-mmd2-beta}{0.028165}
\ppDeclareValue{p4-h4-ff-mmd2-t}{1.752559}
\ppDeclareValue{p4-h4-ff-mmd2-p}{0.0797}
\ppDeclareValue{p4-h4-ff-mmd2-n-obs}{3500}
\ppDeclareValue{p4-h4-ff-mmd2-betaystd}{0.033986}
\ppDeclareValue{p4-h4-ff-mmd2-tfirm}{1.854005}
\ppDeclareValue{p4-h4-ff-mmd2-pfirm}{0.0667}
\ppDeclareValue{p4-h4-ff-mmd2-psmall}{0.0887}
\ppDeclareValue{p4-h4-ff-ldashift-beta}{-0.011974}
\ppDeclareValue{p4-h4-ff-ldashift-t}{-1.058397}
\ppDeclareValue{p4-h4-ff-ldashift-p}{0.2899}
\ppDeclareValue{p4-h4-ff-ldashift-n-obs}{3500}
\ppDeclareValue{p4-h4-ff-ldashift-betaystd}{-0.014449}
\ppDeclareValue{p4-h4-ff-ldashift-tfirm}{-1.225285}
\ppDeclareValue{p4-h4-ff-ldashift-pfirm}{0.2234}
\ppDeclareValue{p4-h4-ff-ldashift-psmall}{0.2973}
\ppDeclareValue{p4-h4-ff-tetlock-beta}{-0.011618}
\ppDeclareValue{p4-h4-ff-tetlock-t}{-0.869774}
\ppDeclareValue{p4-h4-ff-tetlock-p}{0.3844}
\ppDeclareValue{p4-h4-ff-tetlock-n-obs}{3500}
\ppDeclareValue{p4-h4-ff-tetlock-betaystd}{-0.014020}
\ppDeclareValue{p4-h4-ff-tetlock-tfirm}{-1.151653}
\ppDeclareValue{p4-h4-ff-tetlock-pfirm}{0.2522}
\ppDeclareValue{p4-h4-ff-tetlock-psmall}{0.4046}
\ppDeclareValue{p4-h4-ff-bbst-beta}{0.034303}
\ppDeclareValue{p4-h4-ff-bbst-t}{2.691847}
\ppDeclareValue{p4-h4-ff-bbst-p}{0.0071}
\ppDeclareValue{p4-h4-ff-bbst-n-obs}{3500}
\ppDeclareValue{p4-h4-ff-bbst-betaystd}{0.041393}
\ppDeclareValue{p4-h4-ff-bbst-tfirm}{1.873873}
\ppDeclareValue{p4-h4-ff-bbst-pfirm}{0.0639}
\ppDeclareValue{p4-h4-ff-bbst-psmall}{0.0722}
\ppDeclareValue{p4-h4-sem-madmed-beta}{0.002122}
\ppDeclareValue{p4-h4-sem-madmed-t}{0.047449}
\ppDeclareValue{p4-h4-sem-madmed-p}{0.9622}
\ppDeclareValue{p4-h4-sem-madmed-n-obs}{1200}
\ppDeclareValue{p4-h4-sem-madmed-betaystd}{0.002960}
\ppDeclareValue{p4-h4-sem-madmed-tfirm}{0.053227}
\ppDeclareValue{p4-h4-sem-madmed-pfirm}{0.9577}
\ppDeclareValue{p4-h4-sem-madmed-psmall}{0.9630}
\ppDeclareValue{p4-h4-sem-det-beta}{-0.050862}
\ppDeclareValue{p4-h4-sem-det-t}{-1.850714}
\ppDeclareValue{p4-h4-sem-det-p}{0.0642}
\ppDeclareValue{p4-h4-sem-det-n-obs}{1200}
\ppDeclareValue{p4-h4-sem-det-betaystd}{-0.070925}
\ppDeclareValue{p4-h4-sem-det-tfirm}{-2.168984}
\ppDeclareValue{p4-h4-sem-det-pfirm}{0.0325}
\ppDeclareValue{p4-h4-sem-det-psmall}{0.0912}
\ppDeclareValue{p4-h4-sem-ldahhi-beta}{0.038209}
\ppDeclareValue{p4-h4-sem-ldahhi-t}{0.971983}
\ppDeclareValue{p4-h4-sem-ldahhi-p}{0.3311}
\ppDeclareValue{p4-h4-sem-ldahhi-n-obs}{1200}
\ppDeclareValue{p4-h4-sem-ldahhi-betaystd}{0.053281}
\ppDeclareValue{p4-h4-sem-ldahhi-tfirm}{0.890965}
\ppDeclareValue{p4-h4-sem-ldahhi-pfirm}{0.3751}
\ppDeclareValue{p4-h4-sem-ldahhi-psmall}{0.3920}
\ppDeclareValue{p4-h4-sem-mmd2-beta}{0.009576}
\ppDeclareValue{p4-h4-sem-mmd2-t}{0.542694}
\ppDeclareValue{p4-h4-sem-mmd2-p}{0.5873}
\ppDeclareValue{p4-h4-sem-mmd2-n-obs}{1200}
\ppDeclareValue{p4-h4-sem-mmd2-betaystd}{0.013354}
\ppDeclareValue{p4-h4-sem-mmd2-tfirm}{0.417531}
\ppDeclareValue{p4-h4-sem-mmd2-pfirm}{0.6772}
\ppDeclareValue{p4-h4-sem-mmd2-psmall}{0.6843}
\ppDeclareValue{p4-h4-sem-ldashift-beta}{0.017536}
\ppDeclareValue{p4-h4-sem-ldashift-t}{1.360004}
\ppDeclareValue{p4-h4-sem-ldashift-p}{0.1738}
\ppDeclareValue{p4-h4-sem-ldashift-n-obs}{1200}
\ppDeclareValue{p4-h4-sem-ldashift-betaystd}{0.024453}
\ppDeclareValue{p4-h4-sem-ldashift-tfirm}{1.062016}
\ppDeclareValue{p4-h4-sem-ldashift-pfirm}{0.2908}
\ppDeclareValue{p4-h4-sem-ldashift-psmall}{0.3110}
\ppDeclareValue{p4-h4-sem-tetlock-beta}{-0.028350}
\ppDeclareValue{p4-h4-sem-tetlock-t}{-1.155462}
\ppDeclareValue{p4-h4-sem-tetlock-p}{0.2479}
\ppDeclareValue{p4-h4-sem-tetlock-n-obs}{1200}
\ppDeclareValue{p4-h4-sem-tetlock-betaystd}{-0.039532}
\ppDeclareValue{p4-h4-sem-tetlock-tfirm}{-1.359242}
\ppDeclareValue{p4-h4-sem-tetlock-pfirm}{0.1772}
\ppDeclareValue{p4-h4-sem-tetlock-psmall}{0.2724}
\ppDeclareValue{p4-h4-sem-bbst-beta}{0.098920}
\ppDeclareValue{p4-h4-sem-bbst-t}{1.642166}
\ppDeclareValue{p4-h4-sem-bbst-p}{0.1006}
\ppDeclareValue{p4-h4-sem-bbst-n-obs}{1200}
\ppDeclareValue{p4-h4-sem-bbst-betaystd}{0.137939}
\ppDeclareValue{p4-h4-sem-bbst-tfirm}{1.864616}
\ppDeclareValue{p4-h4-sem-bbst-pfirm}{0.0652}
\ppDeclareValue{p4-h4-sem-bbst-psmall}{0.1288}

\ppDeclareValue{p4-bench-trsys-sys-beta}{0.829}
\ppDeclareValue{p4-bench-trsys-sys-t}{14.41}
\ppDeclareValue{p4-bench-trsys-sys-r2-pct}{68.7}
\ppDeclareValue{p4-bench-trsys-idio-beta}{0.290}
\ppDeclareValue{p4-bench-trsys-idio-t}{3.21}
\ppDeclareValue{p4-bench-trsys-idio-r2-pct}{8.4}
\ppDeclareValue{p4-bench-trsys-share-beta}{0.724}
\ppDeclareValue{p4-bench-trsys-share-t}{11.13}
\ppDeclareValue{p4-bench-trsys-share-r2-pct}{52.5}
\ppDeclareValue{p4-bench-tridio-sys-beta}{0.397}
\ppDeclareValue{p4-bench-tridio-sys-t}{4.45}
\ppDeclareValue{p4-bench-tridio-sys-r2-pct}{15.8}
\ppDeclareValue{p4-bench-tridio-idio-beta}{0.831}
\ppDeclareValue{p4-bench-tridio-idio-t}{19.35}
\ppDeclareValue{p4-bench-tridio-idio-r2-pct}{69.1}
\ppDeclareValue{p4-bench-tridio-share-beta}{-0.143}
\ppDeclareValue{p4-bench-tridio-share-t}{-1.33}
\ppDeclareValue{p4-bench-tridio-share-r2-pct}{2.0}
\ppDeclareValue{p4-bench-trshare-sys-beta}{0.395}
\ppDeclareValue{p4-bench-trshare-sys-t}{5.34}
\ppDeclareValue{p4-bench-trshare-sys-r2-pct}{15.6}
\ppDeclareValue{p4-bench-trshare-idio-beta}{-0.503}
\ppDeclareValue{p4-bench-trshare-idio-t}{-6.15}
\ppDeclareValue{p4-bench-trshare-idio-r2-pct}{25.3}
\ppDeclareValue{p4-bench-trshare-share-beta}{0.798}
\ppDeclareValue{p4-bench-trshare-share-t}{15.80}
\ppDeclareValue{p4-bench-trshare-share-r2-pct}{63.7}
\ppDeclareValue{p4-bench-betapre-sys-beta}{0.852}
\ppDeclareValue{p4-bench-betapre-sys-t}{15.32}
\ppDeclareValue{p4-bench-betapre-sys-r2-pct}{72.6}
\ppDeclareValue{p4-bench-betapre-idio-beta}{0.341}
\ppDeclareValue{p4-bench-betapre-idio-t}{3.88}
\ppDeclareValue{p4-bench-betapre-idio-r2-pct}{11.6}
\ppDeclareValue{p4-bench-betapre-share-beta}{0.724}
\ppDeclareValue{p4-bench-betapre-share-t}{10.79}
\ppDeclareValue{p4-bench-betapre-share-r2-pct}{52.5}
\ppDeclareValue{p4-bench-logbeta2-sys-beta}{0.843}
\ppDeclareValue{p4-bench-logbeta2-sys-t}{13.30}
\ppDeclareValue{p4-bench-logbeta2-sys-r2-pct}{71.1}
\ppDeclareValue{p4-bench-logbeta2-idio-beta}{0.327}
\ppDeclareValue{p4-bench-logbeta2-idio-t}{3.73}
\ppDeclareValue{p4-bench-logbeta2-idio-r2-pct}{10.7}
\ppDeclareValue{p4-bench-logbeta2-share-beta}{0.716}
\ppDeclareValue{p4-bench-logbeta2-share-t}{10.89}
\ppDeclareValue{p4-bench-logbeta2-share-r2-pct}{51.3}
\ppDeclareValue{p4-bench-j-w1aff-trsys-beta}{-0.109}
\ppDeclareValue{p4-bench-j-w1aff-trsys-t}{-1.09}
\ppDeclareValue{p4-bench-j-w1aff-trsys-p}{0.2802}
\ppDeclareValue{p4-bench-j-w1aff-trsys-r2-pct}{69.3}
\ppDeclareValue{p4-bench-j-w1aff-trsys-adjr2-pct}{68.7}
\ppDeclareValue{p4-bench-j-w1aff-beta-beta}{-0.017}
\ppDeclareValue{p4-bench-j-w1aff-beta-t}{-0.21}
\ppDeclareValue{p4-bench-j-w1aff-beta-p}{0.8350}
\ppDeclareValue{p4-bench-j-w1aff-beta-r2-pct}{72.6}
\ppDeclareValue{p4-bench-j-w1aff-beta-adjr2-pct}{72.1}
\ppDeclareValue{p4-bench-j-w1cross-trsys-beta}{-0.072}
\ppDeclareValue{p4-bench-j-w1cross-trsys-t}{-0.59}
\ppDeclareValue{p4-bench-j-w1cross-trsys-p}{0.5556}
\ppDeclareValue{p4-bench-j-w1cross-trsys-r2-pct}{69.0}
\ppDeclareValue{p4-bench-j-w1cross-trsys-adjr2-pct}{68.3}
\ppDeclareValue{p4-bench-j-w1cross-beta-beta}{-0.060}
\ppDeclareValue{p4-bench-j-w1cross-beta-t}{-0.55}
\ppDeclareValue{p4-bench-j-w1cross-beta-p}{0.5810}
\ppDeclareValue{p4-bench-j-w1cross-beta-r2-pct}{72.8}
\ppDeclareValue{p4-bench-j-w1cross-beta-adjr2-pct}{72.3}
\ppDeclareValue{p4-bench-j-p2aff-trsys-beta}{-0.082}
\ppDeclareValue{p4-bench-j-p2aff-trsys-t}{-0.97}
\ppDeclareValue{p4-bench-j-p2aff-trsys-p}{0.3368}
\ppDeclareValue{p4-bench-j-p2aff-trsys-r2-pct}{69.1}
\ppDeclareValue{p4-bench-j-p2aff-trsys-adjr2-pct}{68.4}
\ppDeclareValue{p4-bench-j-p2aff-beta-beta}{-0.001}
\ppDeclareValue{p4-bench-j-p2aff-beta-t}{-0.02}
\ppDeclareValue{p4-bench-j-p2aff-beta-p}{0.9825}
\ppDeclareValue{p4-bench-j-p2aff-beta-r2-pct}{72.6}
\ppDeclareValue{p4-bench-j-p2aff-beta-adjr2-pct}{72.0}
\ppDeclareValue{p4-bench-j-det-trsys-beta}{-0.048}
\ppDeclareValue{p4-bench-j-det-trsys-t}{-0.99}
\ppDeclareValue{p4-bench-j-det-trsys-p}{0.3258}
\ppDeclareValue{p4-bench-j-det-trsys-r2-pct}{68.9}
\ppDeclareValue{p4-bench-j-det-trsys-adjr2-pct}{68.2}
\ppDeclareValue{p4-bench-j-det-beta-beta}{-0.057}
\ppDeclareValue{p4-bench-j-det-beta-t}{-1.25}
\ppDeclareValue{p4-bench-j-det-beta-p}{0.2131}
\ppDeclareValue{p4-bench-j-det-beta-r2-pct}{72.9}
\ppDeclareValue{p4-bench-j-det-beta-adjr2-pct}{72.3}
\ppDeclareValue{p4-bench-j-det-trshare-beta}{-0.158}
\ppDeclareValue{p4-bench-j-det-trshare-t}{-2.29}
\ppDeclareValue{p4-bench-j-det-trshare-p}{0.0240}
\ppDeclareValue{p4-bench-j-det-trshare-r2-pct}{65.7}
\ppDeclareValue{p4-bench-j-det-trshare-adjr2-pct}{65.0}
\ppDeclareValue{p4-bench-j-det-trshare-sec-beta}{-0.156}
\ppDeclareValue{p4-bench-j-det-trshare-sec-t}{-2.21}
\ppDeclareValue{p4-bench-j-det-trshare-sec-p}{0.0300}
\ppDeclareValue{p4-bench-j-det-trshare-sec-r2-pct}{71.1}
\ppDeclareValue{p4-bench-j-det-trshare-sec-adjr2-pct}{67.8}
\ppDeclareValue{p4-bench-j-w1aff-trshare-beta}{0.176}
\ppDeclareValue{p4-bench-j-w1aff-trshare-t}{2.67}
\ppDeclareValue{p4-bench-j-w1aff-trshare-p}{0.0089}
\ppDeclareValue{p4-bench-j-w1aff-trshare-r2-pct}{66.7}
\ppDeclareValue{p4-bench-j-w1aff-trshare-adjr2-pct}{66.0}
\ppDeclareValue{p4-bench-j-mad-tridio-beta}{0.036}
\ppDeclareValue{p4-bench-j-mad-tridio-t}{0.53}
\ppDeclareValue{p4-bench-j-mad-tridio-p}{0.6002}
\ppDeclareValue{p4-bench-j-mad-tridio-r2-pct}{69.3}
\ppDeclareValue{p4-bench-j-mad-tridio-adjr2-pct}{68.6}
\ppDeclareValue{p4-bench-j-gini-tridio-beta}{0.034}
\ppDeclareValue{p4-bench-j-gini-tridio-t}{0.48}
\ppDeclareValue{p4-bench-j-gini-tridio-p}{0.6318}
\ppDeclareValue{p4-bench-j-gini-tridio-r2-pct}{69.2}
\ppDeclareValue{p4-bench-j-gini-tridio-adjr2-pct}{68.6}
\ppDeclareValue{p4-bench-j-mad-dvol-sec-beta}{-0.202}
\ppDeclareValue{p4-bench-j-mad-dvol-sec-t}{-2.97}
\ppDeclareValue{p4-bench-j-mad-dvol-sec-p}{0.0039}
\ppDeclareValue{p4-bench-j-mad-dvol-sec-r2-pct}{57.7}
\ppDeclareValue{p4-bench-j-mad-dvol-sec-adjr2-pct}{52.4}
\ppDeclareValue{p4-bench-j-mad-tridio-dvol-sec-beta}{-0.019}
\ppDeclareValue{p4-bench-j-mad-tridio-dvol-sec-t}{-0.26}
\ppDeclareValue{p4-bench-j-mad-tridio-dvol-sec-p}{0.7938}
\ppDeclareValue{p4-bench-j-mad-tridio-dvol-sec-r2-pct}{77.5}
\ppDeclareValue{p4-bench-j-mad-tridio-dvol-sec-adjr2-pct}{74.4}
\ppDeclareValue{p4-bench-j-mad-dvol-lda-sec-beta}{-0.297}
\ppDeclareValue{p4-bench-j-mad-dvol-lda-sec-t}{-2.54}
\ppDeclareValue{p4-bench-j-mad-dvol-lda-sec-p}{0.0130}
\ppDeclareValue{p4-bench-j-mad-dvol-lda-sec-r2-pct}{37.4}
\ppDeclareValue{p4-bench-j-mad-dvol-lda-sec-adjr2-pct}{29.6}
\ppDeclareValue{p4-bench-j-mad-dvol-ldahhi-sec-beta}{-0.295}
\ppDeclareValue{p4-bench-j-mad-dvol-ldahhi-sec-t}{-2.41}
\ppDeclareValue{p4-bench-j-mad-dvol-ldahhi-sec-p}{0.0183}
\ppDeclareValue{p4-bench-j-mad-dvol-ldahhi-sec-r2-pct}{37.5}
\ppDeclareValue{p4-bench-j-mad-dvol-ldahhi-sec-adjr2-pct}{28.8}
\ppDeclareValue{p4-bench-j-mad-beta-dvol-lda-sec-beta}{-0.230}
\ppDeclareValue{p4-bench-j-mad-beta-dvol-lda-sec-t}{-2.35}
\ppDeclareValue{p4-bench-j-mad-beta-dvol-lda-sec-p}{0.0212}
\ppDeclareValue{p4-bench-j-mad-beta-dvol-lda-sec-r2-pct}{57.9}
\ppDeclareValue{p4-bench-j-mad-beta-dvol-lda-sec-adjr2-pct}{52.0}
\ppDeclareValue{p4-bench-j-gini-dvol-lda-sec-beta}{-0.297}
\ppDeclareValue{p4-bench-j-gini-dvol-lda-sec-t}{-2.48}
\ppDeclareValue{p4-bench-j-gini-dvol-lda-sec-p}{0.0149}
\ppDeclareValue{p4-bench-j-gini-dvol-lda-sec-r2-pct}{37.3}
\ppDeclareValue{p4-bench-j-gini-dvol-lda-sec-adjr2-pct}{29.4}
\ppDeclareValue{p4-bench-j-mad-adr-dvol-lda-sec-beta}{-0.260}
\ppDeclareValue{p4-bench-j-mad-adr-dvol-lda-sec-t}{-2.25}
\ppDeclareValue{p4-bench-j-mad-adr-dvol-lda-sec-p}{0.0269}
\ppDeclareValue{p4-bench-j-mad-adr-dvol-lda-sec-r2-pct}{39.0}
\ppDeclareValue{p4-bench-j-mad-adr-dvol-lda-sec-adjr2-pct}{30.6}
\ppDeclareValue{p4-adr-idio-mad-adr-beta}{-0.148}
\ppDeclareValue{p4-adr-idio-mad-adr-t}{-1.83}
\ppDeclareValue{p4-adr-idio-mad-adr-p}{0.0708}
\ppDeclareValue{p4-adr-idio-mad-adr-r2-pct}{6.8}
\ppDeclareValue{p4-adr-idio-mad-adr-adjr2-pct}{4.9}
\ppDeclareValue{p4-adr-idio-mad-dom72-beta}{-0.167}
\ppDeclareValue{p4-adr-idio-mad-dom72-t}{-1.68}
\ppDeclareValue{p4-adr-idio-mad-dom72-p}{0.0967}
\ppDeclareValue{p4-adr-idio-mad-dom72-r2-pct}{2.8}
\ppDeclareValue{p4-adr-idio-mad-dom72-adjr2-pct}{1.4}
\ppDeclareValue{p4-adr-share-det-adr-beta}{-0.417}
\ppDeclareValue{p4-adr-share-det-adr-t}{-3.89}
\ppDeclareValue{p4-adr-share-det-adr-p}{0.0002}
\ppDeclareValue{p4-adr-share-det-adr-r2-pct}{28.3}
\ppDeclareValue{p4-adr-share-det-adr-adjr2-pct}{26.8}
\ppDeclareValue{p4-adr-share-det-dom72-beta}{-0.497}
\ppDeclareValue{p4-adr-share-det-dom72-t}{-4.23}
\ppDeclareValue{p4-adr-share-det-dom72-p}{0.0001}
\ppDeclareValue{p4-adr-share-det-dom72-r2-pct}{24.7}
\ppDeclareValue{p4-adr-share-det-dom72-adjr2-pct}{23.7}
\ppDeclareValue{p4-adr-share-det-trsh-adr-beta}{-0.158}
\ppDeclareValue{p4-adr-share-det-trsh-adr-t}{-2.30}
\ppDeclareValue{p4-adr-share-det-trsh-adr-p}{0.0236}
\ppDeclareValue{p4-adr-share-det-trsh-adr-r2-pct}{65.7}
\ppDeclareValue{p4-adr-share-det-trsh-adr-adjr2-pct}{64.7}
\ppDeclareValue{p4-adr-share-det-trsh-dom72-beta}{-0.185}
\ppDeclareValue{p4-adr-share-det-trsh-dom72-t}{-1.86}
\ppDeclareValue{p4-adr-share-det-trsh-dom72-p}{0.0667}
\ppDeclareValue{p4-adr-share-det-trsh-dom72-r2-pct}{60.6}
\ppDeclareValue{p4-adr-share-det-trsh-dom72-adjr2-pct}{59.4}
\ppDeclareValue{p4-adr-sys-det-adr-beta}{-0.282}
\ppDeclareValue{p4-adr-sys-det-adr-t}{-2.91}
\ppDeclareValue{p4-adr-sys-det-adr-p}{0.0045}
\ppDeclareValue{p4-adr-sys-det-adr-r2-pct}{9.4}
\ppDeclareValue{p4-adr-sys-det-adr-adjr2-pct}{7.6}
\ppDeclareValue{p4-adr-sys-det-dom72-beta}{-0.318}
\ppDeclareValue{p4-adr-sys-det-dom72-t}{-3.08}
\ppDeclareValue{p4-adr-sys-det-dom72-p}{0.0030}
\ppDeclareValue{p4-adr-sys-det-dom72-r2-pct}{10.1}
\ppDeclareValue{p4-adr-sys-det-dom72-adjr2-pct}{8.8}
\ppDeclareValue{p4-froos-det-sys-dm-pct}{7.8}
\ppDeclareValue{p4-froos-det-sys-ct-pct}{4.6}
\ppDeclareValue{p4-froos-det-share-dm-pct}{23.1}
\ppDeclareValue{p4-froos-det-share-ct-pct}{10.2}
\ppDeclareValue{p4-froos-w1aff-sys-dm-pct}{22.8}
\ppDeclareValue{p4-froos-w1aff-sys-ct-pct}{13.5}
\ppDeclareValue{p4-froos-w1aff-share-dm-pct}{9.7}
\ppDeclareValue{p4-froos-w1aff-share-ct-pct}{4.3}
\ppDeclareValue{p4-froos-p2aff-sys-dm-pct}{22.8}
\ppDeclareValue{p4-froos-p2aff-sys-ct-pct}{13.5}
\ppDeclareValue{p4-froos-p2aff-share-dm-pct}{11.5}
\ppDeclareValue{p4-froos-p2aff-share-ct-pct}{5.1}
\ppDeclareValue{p4-froos-p2top-sys-dm-pct}{15.7}
\ppDeclareValue{p4-froos-p2top-sys-ct-pct}{9.3}
\ppDeclareValue{p4-froos-p2top-share-dm-pct}{7.4}
\ppDeclareValue{p4-froos-p2top-share-ct-pct}{3.3}
\ppDeclareValue{p4-froos-beta-sys-dm-pct}{65.1}
\ppDeclareValue{p4-froos-beta-sys-ct-pct}{38.7}
\ppDeclareValue{p4-froos-beta-share-dm-pct}{44.8}
\ppDeclareValue{p4-froos-beta-share-ct-pct}{19.9}
\ppDeclareValue{p4-froos-mad-idio-dm-pct}{3.1}
\ppDeclareValue{p4-froos-mad-idio-ct-pct}{3.0}
\ppDeclareValue{p4-froos-w1aff-beta-sys-dm-pct}{64.4}
\ppDeclareValue{p4-froos-w1aff-beta-sys-ct-pct}{38.2}
\ppDeclareValue{p4-froos-det-beta-sys-dm-pct}{65.3}
\ppDeclareValue{p4-froos-det-beta-sys-ct-pct}{38.8}
\ppDeclareValue{p4-froos-det-beta-share-dm-pct}{52.9}
\ppDeclareValue{p4-froos-det-beta-share-ct-pct}{23.5}
\ppDeclareValue{p4-bench-dvol-beta}{-0.377}
\ppDeclareValue{p4-bench-dvol-t}{-4.39}
\ppDeclareValue{p4-bench-corr-cross-beta}{0.663}
\ppDeclareValue{p4-bench-corr-cross-trsys}{0.688}
\ppDeclareValue{p4-sys-rawdecomp-aff-logsys-r2-pct}{19.0}
\ppDeclareValue{p4-sys-rawdecomp-aff-rawsys-r2-pct}{19.5}
\ppDeclareValue{p4-sys-rawdecomp-cross-logsys-r2-pct}{28.3}
\ppDeclareValue{p4-sys-rawdecomp-cross-rawsys-r2-pct}{24.8}
\ppDeclareValue{p4-sys-rawdecomp-quad-logsys-r2-pct}{2.0}
\ppDeclareValue{p4-sys-rawdecomp-quad-rawsys-r2-pct}{3.3}
\ppDeclareValue{p4-sys-rawdecomp-n-nonpos}{3}

\ppDeclareValue{p4-gm19-idio-g-beta}{-0.167}
\ppDeclareValue{p4-gm19-idio-g-t}{-1.27}
\ppDeclareValue{p4-gm19-idio-ent-t}{-1.16}
\ppDeclareValue{p4-gm19-idio-full-g-t}{-1.98}
\ppDeclareValue{p4-gm19-tot-g-beta}{-0.192}
\ppDeclareValue{p4-gm19-tot-g-t}{-1.57}
\ppDeclareValue{p4-gm19-tot-ent-t}{-0.19}
\ppDeclareValue{p4-gm19-tot-full-g-t}{-1.86}

\ppDeclareValue{p4-gm19-h4-nobs}{3300}
\ppDeclareValue{p4-gm19-h4-mmd2-jt-t}{2.65}
\ppDeclareValue{p4-gm19-h4-unusual-st-t}{0.20}
\ppDeclareValue{p4-gm19-h4-unusual-jt-t}{0.37}
\ppDeclareValue{p4-gm19-h4-ent-jt-t}{-0.30}

\ppDeclareValue{p4-ab-qwen8b-mean-g}{1.260}
\ppDeclareValue{p4-ab-qwen8b-h1-idio-beta}{-0.240}
\ppDeclareValue{p4-ab-qwen8b-h1-idio-p}{0.0120}
\ppDeclareValue{p4-ab-qwen8b-h1-idio-t}{-2.56}
\ppDeclareValue{p4-ab-qwen8b-h1-tot-beta}{-0.203}
\ppDeclareValue{p4-ab-qwen8b-h1-tot-t}{-2.29}
\ppDeclareValue{p4-ab-qwen8b-h4-mmd2-t}{1.50}
\ppDeclareValue{p4-ab-mrl32-h1-idio-t}{-2.42}
\ppDeclareValue{p4-ab-mrl32-h4-mmd2-t}{0.93}
\ppDeclareValue{p4-ab-qwen06b-h1-idio-t}{-2.23}
\ppDeclareValue{p4-ab-qwen06b-h4-mmd2-t}{1.34}
\ppDeclareValue{p4-ab-bgem3-h1-idio-t}{-0.97}
\ppDeclareValue{p4-ab-bgem3-h4-mmd2-t}{0.88}
\ppDeclareValue{p4-ab-gemma-h1-idio-t}{-1.07}
\ppDeclareValue{p4-ab-gemma-h4-mmd2-t}{0.96}
\ppDeclareValue{p4-ab-cb-mean-g}{0.169}
\ppDeclareValue{p4-ab-cb-h1-idio-beta}{0.031}
\ppDeclareValue{p4-ab-cb-h1-idio-p}{0.7343}
\ppDeclareValue{p4-ab-cb-h1-idio-t}{0.34}
\ppDeclareValue{p4-ab-cb-h1-tot-beta}{-0.038}
\ppDeclareValue{p4-ab-cb-h1-tot-t}{-0.45}
\ppDeclareValue{p4-ab-cb-h4-mmd2-t}{-0.47}
\ppDeclareValue{p4-ab-tfidf-mean-g}{1.457}
\ppDeclareValue{p4-ab-tfidf-h1-idio-beta}{-0.314}
\ppDeclareValue{p4-ab-tfidf-h1-idio-p}{0.0001}
\ppDeclareValue{p4-ab-tfidf-h1-idio-t}{-3.96}
\ppDeclareValue{p4-ab-tfidf-h1-tot-beta}{-0.235}
\ppDeclareValue{p4-ab-tfidf-h1-tot-t}{-2.87}

\ppDeclareValue{p4-contrast-idio-qwen4b-diff}{0.025}
\ppDeclareValue{p4-contrast-idio-qwen4b-tw}{1.37}
\ppDeclareValue{p4-contrast-idio-qwen4b-pw}{0.1732}
\ppDeclareValue{p4-contrast-idio-qwen4b-pboot}{0.2588}
\ppDeclareValue{p4-contrast-idio-qwen06b-diff}{0.005}
\ppDeclareValue{p4-contrast-idio-qwen06b-tw}{0.18}
\ppDeclareValue{p4-contrast-idio-qwen06b-pw}{0.8558}
\ppDeclareValue{p4-contrast-idio-qwen06b-pboot}{0.8644}
\ppDeclareValue{p4-contrast-idio-gemma-diff}{-0.142}
\ppDeclareValue{p4-contrast-idio-gemma-tw}{-3.88}
\ppDeclareValue{p4-contrast-idio-gemma-pw}{0.0002}
\ppDeclareValue{p4-contrast-idio-gemma-pboot}{0.0004}
\ppDeclareValue{p4-contrast-idio-bgem3-diff}{-0.148}
\ppDeclareValue{p4-contrast-idio-bgem3-tw}{-2.56}
\ppDeclareValue{p4-contrast-idio-bgem3-pw}{0.0120}
\ppDeclareValue{p4-contrast-idio-bgem3-pboot}{0.0008}
\ppDeclareValue{p4-contrast-idio-bgelarge-diff}{-0.144}
\ppDeclareValue{p4-contrast-idio-bgelarge-tw}{-3.69}
\ppDeclareValue{p4-contrast-idio-bgelarge-pw}{0.0004}
\ppDeclareValue{p4-contrast-idio-bgelarge-pboot}{0.0004}
\ppDeclareValue{p4-contrast-idio-cb-diff}{-0.271}
\ppDeclareValue{p4-contrast-idio-cb-tw}{-3.54}
\ppDeclareValue{p4-contrast-idio-cb-pw}{0.0006}
\ppDeclareValue{p4-contrast-idio-cb-pboot}{0.0004}
\ppDeclareValue{p4-contrast-tot-qwen4b-diff}{0.014}
\ppDeclareValue{p4-contrast-tot-qwen4b-tw}{0.76}
\ppDeclareValue{p4-contrast-tot-qwen4b-pw}{0.4489}
\ppDeclareValue{p4-contrast-tot-qwen4b-pboot}{0.5576}
\ppDeclareValue{p4-contrast-tot-qwen06b-diff}{0.004}
\ppDeclareValue{p4-contrast-tot-qwen06b-tw}{0.14}
\ppDeclareValue{p4-contrast-tot-qwen06b-pw}{0.8852}
\ppDeclareValue{p4-contrast-tot-qwen06b-pboot}{0.9132}
\ppDeclareValue{p4-contrast-tot-gemma-diff}{-0.084}
\ppDeclareValue{p4-contrast-tot-gemma-tw}{-2.17}
\ppDeclareValue{p4-contrast-tot-gemma-pw}{0.0325}
\ppDeclareValue{p4-contrast-tot-gemma-pboot}{0.0240}
\ppDeclareValue{p4-contrast-tot-bgem3-diff}{-0.070}
\ppDeclareValue{p4-contrast-tot-bgem3-tw}{-1.18}
\ppDeclareValue{p4-contrast-tot-bgem3-pw}{0.2399}
\ppDeclareValue{p4-contrast-tot-bgem3-pboot}{0.1372}
\ppDeclareValue{p4-contrast-tot-bgelarge-diff}{-0.080}
\ppDeclareValue{p4-contrast-tot-bgelarge-tw}{-1.95}
\ppDeclareValue{p4-contrast-tot-bgelarge-pw}{0.0540}
\ppDeclareValue{p4-contrast-tot-bgelarge-pboot}{0.0336}
\ppDeclareValue{p4-contrast-tot-cb-diff}{-0.165}
\ppDeclareValue{p4-contrast-tot-cb-tw}{-2.08}
\ppDeclareValue{p4-contrast-tot-cb-pw}{0.0401}
\ppDeclareValue{p4-contrast-tot-cb-pboot}{0.0044}

\ppDeclareValue{p4-cone-cb-full-mc-mean-g}{1.483}
\ppDeclareValue{p4-cone-cb-full-mc-sp}{-0.292}
\ppDeclareValue{p4-cone-cb-full-mc-idio-beta}{-0.200}
\ppDeclareValue{p4-cone-cb-full-mc-idio-t}{-1.61}
\ppDeclareValue{p4-cone-cb-full-mc-idio-p}{0.1105}
\ppDeclareValue{p4-cone-cb-full-mc-tot-beta}{-0.103}
\ppDeclareValue{p4-cone-cb-full-mc-tot-t}{-1.43}
\ppDeclareValue{p4-cone-cb-full-mc-tot-p}{0.1562}
\ppDeclareValue{p4-cone-cb-oos-mc-mean-g}{1.480}
\ppDeclareValue{p4-cone-cb-oos-mc-sp}{-0.324}
\ppDeclareValue{p4-cone-cb-oos-mc-idio-beta}{-0.221}
\ppDeclareValue{p4-cone-cb-oos-mc-idio-t}{-1.45}
\ppDeclareValue{p4-cone-cb-oos-mc-idio-p}{0.1492}
\ppDeclareValue{p4-cone-cb-oos-mc-tot-beta}{-0.128}
\ppDeclareValue{p4-cone-cb-oos-mc-tot-t}{-1.11}
\ppDeclareValue{p4-cone-cb-oos-mc-tot-p}{0.2704}
\ppDeclareValue{p4-cone-cb-full-abtt3-mean-g}{1.497}
\ppDeclareValue{p4-cone-cb-full-abtt3-sp}{-0.388}
\ppDeclareValue{p4-cone-cb-full-abtt3-idio-beta}{-0.338}
\ppDeclareValue{p4-cone-cb-full-abtt3-idio-t}{-3.86}
\ppDeclareValue{p4-cone-cb-full-abtt3-idio-p}{0.0002}
\ppDeclareValue{p4-cone-cb-full-abtt3-tot-beta}{-0.176}
\ppDeclareValue{p4-cone-cb-full-abtt3-tot-t}{-2.26}
\ppDeclareValue{p4-cone-cb-full-abtt3-tot-p}{0.0257}
\ppDeclareValue{p4-cone-cb-oos-abtt3-mean-g}{1.493}
\ppDeclareValue{p4-cone-cb-oos-abtt3-sp}{-0.393}
\ppDeclareValue{p4-cone-cb-oos-abtt3-idio-beta}{-0.333}
\ppDeclareValue{p4-cone-cb-oos-abtt3-idio-t}{-4.54}
\ppDeclareValue{p4-cone-cb-oos-abtt3-idio-p}{0.0000}
\ppDeclareValue{p4-cone-cb-oos-abtt3-tot-beta}{-0.224}
\ppDeclareValue{p4-cone-cb-oos-abtt3-tot-t}{-2.80}
\ppDeclareValue{p4-cone-cb-oos-abtt3-tot-p}{0.0062}
\ppDeclareValue{p4-cone-cb-full-zca-mean-g}{1.511}
\ppDeclareValue{p4-cone-cb-full-zca-sp}{-0.414}
\ppDeclareValue{p4-cone-cb-full-zca-idio-beta}{-0.329}
\ppDeclareValue{p4-cone-cb-full-zca-idio-t}{-3.86}
\ppDeclareValue{p4-cone-cb-full-zca-idio-p}{0.0002}
\ppDeclareValue{p4-cone-cb-full-zca-tot-beta}{-0.153}
\ppDeclareValue{p4-cone-cb-full-zca-tot-t}{-2.27}
\ppDeclareValue{p4-cone-cb-full-zca-tot-p}{0.0254}
\ppDeclareValue{p4-cone-cb-oos-zca-mean-g}{1.510}
\ppDeclareValue{p4-cone-cb-oos-zca-sp}{-0.392}
\ppDeclareValue{p4-cone-cb-oos-zca-idio-beta}{-0.333}
\ppDeclareValue{p4-cone-cb-oos-zca-idio-t}{-4.15}
\ppDeclareValue{p4-cone-cb-oos-zca-idio-p}{0.0001}
\ppDeclareValue{p4-cone-cb-oos-zca-tot-beta}{-0.172}
\ppDeclareValue{p4-cone-cb-oos-zca-tot-t}{-2.07}
\ppDeclareValue{p4-cone-cb-oos-zca-tot-p}{0.0410}
\ppDeclareValue{p4-cone-cb-oos-raw-mean-g}{0.169}
\ppDeclareValue{p4-cone-cb-oos-raw-sp}{0.018}
\ppDeclareValue{p4-cone-cb-oos-raw-idio-beta}{-0.014}
\ppDeclareValue{p4-cone-cb-oos-raw-idio-t}{-0.17}
\ppDeclareValue{p4-cone-cb-oos-raw-idio-p}{0.8631}
\ppDeclareValue{p4-cone-cb-oos-raw-tot-beta}{-0.051}
\ppDeclareValue{p4-cone-cb-oos-raw-tot-t}{-0.63}
\ppDeclareValue{p4-cone-cb-oos-raw-tot-p}{0.5273}
\ppDeclareValue{p4-cone-tfidf-pre2023-mean-g}{1.470}
\ppDeclareValue{p4-cone-tfidf-pre2023-sp}{-0.308}
\ppDeclareValue{p4-cone-tfidf-pre2023-idio-beta}{-0.304}
\ppDeclareValue{p4-cone-tfidf-pre2023-idio-t}{-3.92}
\ppDeclareValue{p4-cone-tfidf-pre2023-idio-p}{0.0002}
\ppDeclareValue{p4-cone-tfidf-pre2023-tot-beta}{-0.203}
\ppDeclareValue{p4-cone-tfidf-pre2023-tot-t}{-2.61}
\ppDeclareValue{p4-cone-tfidf-pre2023-tot-p}{0.0103}

\ppDeclareValue{p4-ur-tot-fisher-p}{0.0000}
\ppDeclareValue{p4-ur-tot-ips-w}{-27.05}
\ppDeclareValue{p4-ur-tot-ips-p}{0.0000}
\ppDeclareValue{p4-ur-ff-fisher-p}{0.0000}
\ppDeclareValue{p4-ur-ff-ips-w}{-23.46}
\ppDeclareValue{p4-ur-ff-ips-p}{0.0000}
\ppDeclareValue{p4-ur-mad-fisher-p}{0.0000}
\ppDeclareValue{p4-ur-mad-ips-w}{-23.33}
\ppDeclareValue{p4-ur-mad-ips-p}{0.0000}
\ppDeclareValue{p4-ur-gini-fisher-p}{0.0000}
\ppDeclareValue{p4-ur-gini-ips-w}{-22.81}
\ppDeclareValue{p4-ur-gini-ips-p}{0.0000}
\ppDeclareValue{p4-diag-qtot-dyn-beta}{-0.027}
\ppDeclareValue{p4-diag-qtot-dyn-tcgm}{-1.61}
\ppDeclareValue{p4-diag-qtot-dyn-tdk}{-2.87}
\ppDeclareValue{p4-diag-qtot-dyn-tfirm}{-1.64}
\ppDeclareValue{p4-diag-qtot-stat-beta}{-0.086}
\ppDeclareValue{p4-diag-qtot-stat-tcgm}{-3.49}
\ppDeclareValue{p4-diag-qtot-hpj-beta}{-0.032}
\ppDeclareValue{p4-diag-qtot-nickell}{0.005}
\ppDeclareValue{p4-diag-qtot-wool-p}{0.0000}
\ppDeclareValue{p4-diag-qtot-cd-stat}{-3.56}
\ppDeclareValue{p4-diag-qtot-cd-p}{0.0004}
\ppDeclareValue{p4-diag-qff-dyn-beta}{-0.042}
\ppDeclareValue{p4-diag-qff-dyn-tcgm}{-2.40}
\ppDeclareValue{p4-diag-qff-dyn-tdk}{-3.89}
\ppDeclareValue{p4-diag-qff-dyn-tfirm}{-2.30}
\ppDeclareValue{p4-diag-qff-stat-beta}{-0.103}
\ppDeclareValue{p4-diag-qff-stat-tcgm}{-4.03}
\ppDeclareValue{p4-diag-qff-hpj-beta}{-0.055}
\ppDeclareValue{p4-diag-qff-nickell}{0.014}
\ppDeclareValue{p4-diag-qff-wool-p}{0.0000}
\ppDeclareValue{p4-diag-qff-cd-stat}{-4.07}
\ppDeclareValue{p4-diag-qff-cd-p}{0.0000}
\ppDeclareValue{p4-diag-qostot-dyn-beta}{-0.004}
\ppDeclareValue{p4-diag-qostot-dyn-tcgm}{-0.11}
\ppDeclareValue{p4-diag-qostot-dyn-tdk}{-0.19}
\ppDeclareValue{p4-diag-qostot-dyn-tfirm}{-0.15}
\ppDeclareValue{p4-diag-qostot-stat-beta}{-0.043}
\ppDeclareValue{p4-diag-qostot-stat-tcgm}{-1.01}
\ppDeclareValue{p4-diag-qostot-hpj-beta}{-0.015}
\ppDeclareValue{p4-diag-qostot-nickell}{0.010}
\ppDeclareValue{p4-diag-qostot-wool-p}{0.0124}
\ppDeclareValue{p4-diag-qostot-cd-stat}{-1.94}
\ppDeclareValue{p4-diag-qostot-cd-p}{0.0529}
\ppDeclareValue{p4-diag-qosff-dyn-beta}{-0.020}
\ppDeclareValue{p4-diag-qosff-dyn-tcgm}{-0.50}
\ppDeclareValue{p4-diag-qosff-dyn-tdk}{-0.72}
\ppDeclareValue{p4-diag-qosff-dyn-tfirm}{-0.62}
\ppDeclareValue{p4-diag-qosff-stat-beta}{-0.062}
\ppDeclareValue{p4-diag-qosff-stat-tcgm}{-1.39}
\ppDeclareValue{p4-diag-qosff-hpj-beta}{-0.032}
\ppDeclareValue{p4-diag-qosff-nickell}{0.012}
\ppDeclareValue{p4-diag-qosff-wool-p}{0.1506}
\ppDeclareValue{p4-diag-qosff-cd-stat}{-2.30}
\ppDeclareValue{p4-diag-qosff-cd-p}{0.0212}
\ppDeclareValue{p4-diag-atot-dyn-beta}{-0.079}
\ppDeclareValue{p4-diag-atot-dyn-tcgm}{-2.15}
\ppDeclareValue{p4-diag-atot-dyn-tdk}{-3.89}
\ppDeclareValue{p4-diag-atot-dyn-tfirm}{-1.96}
\ppDeclareValue{p4-diag-atot-stat-beta}{-0.094}
\ppDeclareValue{p4-diag-atot-stat-tcgm}{-2.42}
\ppDeclareValue{p4-diag-atot-hpj-beta}{-0.037}
\ppDeclareValue{p4-diag-atot-nickell}{-0.042}
\ppDeclareValue{p4-diag-atot-wool-p}{0.3941}
\ppDeclareValue{p4-diag-atot-cd-stat}{-1.60}
\ppDeclareValue{p4-diag-atot-cd-p}{0.1088}
\ppDeclareValue{p4-diag-aff-dyn-beta}{-0.099}
\ppDeclareValue{p4-diag-aff-dyn-tcgm}{-2.41}
\ppDeclareValue{p4-diag-aff-dyn-tdk}{-3.08}
\ppDeclareValue{p4-diag-aff-dyn-tfirm}{-2.34}
\ppDeclareValue{p4-diag-aff-stat-beta}{-0.122}
\ppDeclareValue{p4-diag-aff-stat-tcgm}{-2.72}
\ppDeclareValue{p4-diag-aff-hpj-beta}{-0.071}
\ppDeclareValue{p4-diag-aff-nickell}{-0.028}
\ppDeclareValue{p4-diag-aff-wool-p}{0.4108}
\ppDeclareValue{p4-diag-aff-cd-stat}{-1.70}
\ppDeclareValue{p4-diag-aff-cd-p}{0.0885}
\ppDeclareValue{p4-cs-full-log-idio-beta}{-0.213}
\ppDeclareValue{p4-cs-full-log-idio-t}{-2.33}
\ppDeclareValue{p4-cs-full-log-idio-huber-beta}{-0.224}
\ppDeclareValue{p4-cs-full-log-idio-huber-p}{0.0248}
\ppDeclareValue{p4-cs-full-log-idio-bp-p}{0.9547}
\ppDeclareValue{p4-cs-full-log-idio-jb-p}{0.4083}
\ppDeclareValue{p4-cs-full-log-idio-reset-p}{0.2647}
\ppDeclareValue{p4-cs-full-log-idio-cooks-max}{0.093}
\ppDeclareValue{p4-cs-oos-log-idio-beta}{-0.201}
\ppDeclareValue{p4-cs-oos-log-idio-t}{-2.43}
\ppDeclareValue{p4-cs-oos-log-idio-huber-beta}{-0.200}
\ppDeclareValue{p4-cs-oos-log-idio-huber-p}{0.0541}
\ppDeclareValue{p4-cs-oos-log-idio-bp-p}{0.6376}
\ppDeclareValue{p4-cs-oos-log-idio-jb-p}{0.3164}
\ppDeclareValue{p4-cs-oos-log-idio-reset-p}{0.4919}
\ppDeclareValue{p4-cs-oos-log-idio-cooks-max}{0.094}
\ppDeclareValue{p4-cs-full-lin-idio-beta}{-0.193}
\ppDeclareValue{p4-cs-full-lin-idio-t}{-1.94}
\ppDeclareValue{p4-cs-full-lin-idio-huber-beta}{-0.155}
\ppDeclareValue{p4-cs-full-lin-idio-huber-p}{0.0316}
\ppDeclareValue{p4-cs-full-lin-idio-bp-p}{0.4708}
\ppDeclareValue{p4-cs-full-lin-idio-jb-p}{0.0000}
\ppDeclareValue{p4-cs-full-lin-idio-reset-p}{0.4900}
\ppDeclareValue{p4-cs-full-lin-idio-cooks-max}{0.208}
\ppDeclareValue{p4-cs-oos-lin-idio-beta}{-0.190}
\ppDeclareValue{p4-cs-oos-lin-idio-t}{-1.99}
\ppDeclareValue{p4-cs-oos-lin-idio-huber-beta}{-0.129}
\ppDeclareValue{p4-cs-oos-lin-idio-huber-p}{0.0724}
\ppDeclareValue{p4-cs-oos-lin-idio-bp-p}{0.2192}
\ppDeclareValue{p4-cs-oos-lin-idio-jb-p}{0.0000}
\ppDeclareValue{p4-cs-oos-lin-idio-reset-p}{0.5839}
\ppDeclareValue{p4-cs-oos-lin-idio-cooks-max}{0.185}
\ppDeclareValue{p4-rival-full-idio-vb-beta}{-0.240}
\ppDeclareValue{p4-rival-full-idio-vb-t}{-2.50}
\ppDeclareValue{p4-rival-full-idio-vb-p}{0.0143}
\ppDeclareValue{p4-rival-full-idio-vbs-beta}{-0.347}
\ppDeclareValue{p4-rival-full-idio-vbs-t}{-3.56}
\ppDeclareValue{p4-rival-full-idio-vbs-p}{0.0006}
\ppDeclareValue{p4-rival-oos-idio-vb-beta}{-0.212}
\ppDeclareValue{p4-rival-oos-idio-vb-t}{-2.17}
\ppDeclareValue{p4-rival-oos-idio-vb-p}{0.0325}
\ppDeclareValue{p4-rival-oos-idio-vbs-beta}{-0.300}
\ppDeclareValue{p4-rival-oos-idio-vbs-t}{-3.53}
\ppDeclareValue{p4-rival-oos-idio-vbs-p}{0.0007}
\ppDeclareValue{p4-rival-oos-tot-vb-beta}{-0.110}
\ppDeclareValue{p4-rival-oos-tot-vb-t}{-1.24}
\ppDeclareValue{p4-rival-oos-tot-vb-p}{0.2177}
\ppDeclareValue{p4-rival-oos-tot-vbs-beta}{-0.171}
\ppDeclareValue{p4-rival-oos-tot-vbs-t}{-2.03}
\ppDeclareValue{p4-rival-oos-tot-vbs-p}{0.0451}
\ppDeclareValue{p4-alpha-oos-q1-ann}{-3.51}
\ppDeclareValue{p4-alpha-oos-q1-t}{-0.91}
\ppDeclareValue{p4-alpha-oos-q1-p}{0.3637}
\ppDeclareValue{p4-alpha-oos-q5-ann}{2.98}
\ppDeclareValue{p4-alpha-oos-q5-t}{0.83}
\ppDeclareValue{p4-alpha-oos-q5-p}{0.4061}
\ppDeclareValue{p4-alpha-oos-ls-ann}{6.49}
\ppDeclareValue{p4-alpha-oos-ls-t}{1.30}
\ppDeclareValue{p4-alpha-oos-ls-p}{0.1933}
\ppDeclareValue{p4-alpha-oos-ls-ivorth-ann}{9.45}
\ppDeclareValue{p4-alpha-oos-ls-ivorth-t}{1.88}
\ppDeclareValue{p4-alpha-oos-ls-ivorth-p}{0.0608}
\ppDeclareValue{p4-grs-oos-f}{1.07}
\ppDeclareValue{p4-grs-oos-p}{0.3741}
\ppDeclareValue{p4-grs-oos-gmm-p}{\ppmissing}
\ppDeclareValue{p4-alpha-ann-ls-ann}{-4.84}
\ppDeclareValue{p4-alpha-ann-ls-t}{-1.39}
\ppDeclareValue{p4-alpha-ann-ls-p}{0.1635}
\ppDeclareValue{p4-grs-ann-f}{2.52}
\ppDeclareValue{p4-grs-ann-p}{0.0278}
\ppDeclareValue{p4-fm-mad-lam}{3.73}
\ppDeclareValue{p4-fm-mad-tnw}{2.18}
\ppDeclareValue{p4-fm-mad-pnw}{0.0293}
\ppDeclareValue{p4-fm-mad-tboot}{2.17}
\ppDeclareValue{p4-fm-mad-pboot}{0.0350}
\ppDeclareValue{p4-fm-mad-ci-lo}{0.08}
\ppDeclareValue{p4-fm-mad-ci-hi}{6.71}
\ppDeclareValue{p4-fm-mad-uni-lam}{2.43}
\ppDeclareValue{p4-fm-mad-uni-tnw}{1.59}
\ppDeclareValue{p4-fm-mad-uni-pnw}{0.1115}
\ppDeclareValue{p4-fm-mad-uni-tboot}{1.67}
\ppDeclareValue{p4-fm-mad-uni-pboot}{0.0970}
\ppDeclareValue{p4-fm-mad-uni-ci-lo}{-0.43}
\ppDeclareValue{p4-fm-mad-uni-ci-hi}{5.42}

\ppDeclareValue{p4-xpr-anova-max-err}{2.22e-16}
\ppDeclareValue{p4-xpr-anova-diag-err}{6.66e-16}
\ppDeclareValue{p4-xpr-anova-total-g}{1.331}
\ppDeclareValue{p4-xpr-anova-within-g}{1.236}
\ppDeclareValue{p4-xpr-anova-between-eg}{0.095}
\ppDeclareValue{p4-xpr-anova-within-pct}{92.9}
\ppDeclareValue{p4-xpr-anova-between-pct}{7.1}

\ppDeclareValue{p4-xpr-lvl-tot-nofe-beta}{-0.244}
\ppDeclareValue{p4-xpr-lvl-tot-nofe-t}{-1.88}
\ppDeclareValue{p4-xpr-lvl-tot-nofe-p}{0.0629}
\ppDeclareValue{p4-xpr-lvl-tot-secfe-beta}{-0.343}
\ppDeclareValue{p4-xpr-lvl-tot-secfe-t}{-2.14}
\ppDeclareValue{p4-xpr-lvl-tot-secfe-p}{0.0348}
\ppDeclareValue{p4-xpr-lvl-res-nofe-beta}{-0.221}
\ppDeclareValue{p4-xpr-lvl-res-nofe-t}{-2.26}
\ppDeclareValue{p4-xpr-lvl-res-nofe-p}{0.0262}
\ppDeclareValue{p4-xpr-lvl-res-secfe-beta}{-0.355}
\ppDeclareValue{p4-xpr-lvl-res-secfe-t}{-3.00}
\ppDeclareValue{p4-xpr-lvl-res-secfe-p}{0.0034}
\ppDeclareValue{p4-xpr-lvl-sys-nofe-beta}{-0.023}
\ppDeclareValue{p4-xpr-lvl-sys-nofe-t}{-0.40}
\ppDeclareValue{p4-xpr-lvl-sys-nofe-p}{0.6909}
\ppDeclareValue{p4-xpr-lvl-sys-secfe-beta}{0.012}
\ppDeclareValue{p4-xpr-lvl-sys-secfe-t}{0.19}
\ppDeclareValue{p4-xpr-lvl-sys-secfe-p}{0.8534}
\ppDeclareValue{p4-xpr-lvl-res-share-nofe-pct}{90.6}
\ppDeclareValue{p4-xpr-lvl-sys-share-nofe-pct}{9.4}
\ppDeclareValue{p4-xpr-lvl-res-share-secfe-pct}{103.6}
\ppDeclareValue{p4-xpr-lvl-m128-res-share-nofe-pct}{86.8}
\ppDeclareValue{p4-xpr-lvl-m128-tot-nofe-t}{-1.71}
\ppDeclareValue{p4-xpr-lvl-oos-fm-resid-r}{-0.241}
\ppDeclareValue{p4-xpr-lvl-oos-fm-resid-t}{-8.14}
\ppDeclareValue{p4-xpr-lvl-oos-fm-total-r}{-0.186}
\ppDeclareValue{p4-xpr-lvl-oos-fm-total-t}{-5.07}

\ppDeclareValue{p4-xpr-c4q-resid-beta}{-2.061}
\ppDeclareValue{p4-xpr-c4q-resid-se}{0.511}
\ppDeclareValue{p4-xpr-c4q-resid-t}{-4.03}
\ppDeclareValue{p4-xpr-c4q-resid-p}{0.0003}
\ppDeclareValue{p4-xpr-c4q-resid-dk-t}{-4.04}
\ppDeclareValue{p4-xpr-c4q-resid-nobs}{3300}
\ppDeclareValue{p4-xpr-c4q-resid-var-drop05-pct}{9.8}
\ppDeclareValue{p4-xpr-c4q-resid-vol-drop05-pct}{5.0}
\ppDeclareValue{p4-xpr-c4q-total-beta}{-2.237}
\ppDeclareValue{p4-xpr-c4q-total-t}{-4.87}
\ppDeclareValue{p4-xpr-c4q-ex20-beta}{-1.590}
\ppDeclareValue{p4-xpr-c4q-ex20-t}{-2.79}
\ppDeclareValue{p4-xpr-c4q-stress-beta}{-1.926}
\ppDeclareValue{p4-xpr-c4q-stress-t}{-3.83}
\ppDeclareValue{p4-xpr-c4q-stress-atten-pct}{6.5}
\ppDeclareValue{p4-xpr-c4q-neg-beta}{-1.742}
\ppDeclareValue{p4-xpr-c4q-neg-t}{-2.06}
\ppDeclareValue{p4-xpr-c4q-pos-beta}{-2.147}
\ppDeclareValue{p4-xpr-c4q-pos-t}{-3.20}
\ppDeclareValue{p4-xpr-c4q-diff-t}{0.43}
\ppDeclareValue{p4-xpr-g1q-fwd-beta}{0.156}
\ppDeclareValue{p4-xpr-g1q-fwd-t}{0.52}
\ppDeclareValue{p4-xpr-g1q-fwd-p}{0.608}
\ppDeclareValue{p4-xpr-g1q-fwd-lag2-t}{0.07}
\ppDeclareValue{p4-xpr-g1q-rev-beta}{-0.0014}
\ppDeclareValue{p4-xpr-g1q-rev-t}{-1.47}
\ppDeclareValue{p4-xpr-g1q-rev-p}{0.150}
\ppDeclareValue{p4-xpr-g1q-rev-tot-t}{-1.00}
\ppDeclareValue{p4-xpr-g4q-fwd-beta}{-0.520}
\ppDeclareValue{p4-xpr-g4q-fwd-t}{-1.27}
\ppDeclareValue{p4-xpr-g4q-fwd-p}{0.215}
\ppDeclareValue{p4-xpr-g4q-rev-t}{0.13}
\ppDeclareValue{p4-xpr-g4q-rev-p}{0.895}

\ppDeclareValue{p4-xpr-bv-n-firms}{100}
\ppDeclareValue{p4-xpr-bv-n-days}{2435}
\ppDeclareValue{p4-xpr-bv-pff-w1-vtot-beta}{-0.17}
\ppDeclareValue{p4-xpr-bv-pff-w1-vtot-t}{-1.95}
\ppDeclareValue{p4-xpr-bv-pff-w1-vtot-r2-pct}{2.8}
\ppDeclareValue{p4-xpr-bv-pff-w1-vidio-beta}{-0.21}
\ppDeclareValue{p4-xpr-bv-pff-w1-vidio-t}{-2.33}
\ppDeclareValue{p4-xpr-bv-pff-w1-vidio-r2-pct}{4.5}
\ppDeclareValue{p4-xpr-bv-pff-w1-ishare-beta}{-0.14}
\ppDeclareValue{p4-xpr-bv-pff-w1-ishare-t}{-1.30}
\ppDeclareValue{p4-xpr-bv-pff-w1-ishare-r2-pct}{1.8}
\ppDeclareValue{p4-xpr-bv-pff-w1-te-beta}{-0.09}
\ppDeclareValue{p4-xpr-bv-pff-w1-te-t}{-0.84}
\ppDeclareValue{p4-xpr-bv-pff-w1-te-r2-pct}{0.7}
\ppDeclareValue{p4-xpr-bv-aff-w1-vtot-beta}{-0.08}
\ppDeclareValue{p4-xpr-bv-aff-w1-vtot-t}{-0.80}
\ppDeclareValue{p4-xpr-bv-aff-w1-vtot-r2-pct}{0.7}
\ppDeclareValue{p4-xpr-bv-aff-w1-vidio-beta}{0.08}
\ppDeclareValue{p4-xpr-bv-aff-w1-vidio-t}{0.73}
\ppDeclareValue{p4-xpr-bv-aff-w1-vidio-r2-pct}{0.6}
\ppDeclareValue{p4-xpr-bv-aff-w1-ishare-beta}{0.27}
\ppDeclareValue{p4-xpr-bv-aff-w1-ishare-t}{3.16}
\ppDeclareValue{p4-xpr-bv-aff-w1-ishare-r2-pct}{7.4}
\ppDeclareValue{p4-xpr-bv-aff-w1-te-beta}{0.22}
\ppDeclareValue{p4-xpr-bv-aff-w1-te-t}{2.34}
\ppDeclareValue{p4-xpr-bv-aff-w1-te-r2-pct}{4.7}
\ppDeclareValue{p4-xpr-bv-afb-w1-vtot-beta}{0.00}
\ppDeclareValue{p4-xpr-bv-afb-w1-vtot-t}{0.04}
\ppDeclareValue{p4-xpr-bv-afb-w1-vtot-r2-pct}{0.0}
\ppDeclareValue{p4-xpr-bv-afb-w1-vidio-beta}{0.19}
\ppDeclareValue{p4-xpr-bv-afb-w1-vidio-t}{2.01}
\ppDeclareValue{p4-xpr-bv-afb-w1-vidio-r2-pct}{3.5}
\ppDeclareValue{p4-xpr-bv-afb-w1-ishare-beta}{0.34}
\ppDeclareValue{p4-xpr-bv-afb-w1-ishare-t}{4.26}
\ppDeclareValue{p4-xpr-bv-afb-w1-ishare-r2-pct}{11.5}
\ppDeclareValue{p4-xpr-bv-afb-w1-te-beta}{0.26}
\ppDeclareValue{p4-xpr-bv-afb-w1-te-t}{2.94}
\ppDeclareValue{p4-xpr-bv-afb-w1-te-r2-pct}{6.7}
\ppDeclareValue{p4-xpr-bv-afp-w1-vtot-beta}{0.03}
\ppDeclareValue{p4-xpr-bv-afp-w1-vtot-t}{0.34}
\ppDeclareValue{p4-xpr-bv-afp-w1-vtot-r2-pct}{0.1}
\ppDeclareValue{p4-xpr-bv-afp-w1-vidio-beta}{0.26}
\ppDeclareValue{p4-xpr-bv-afp-w1-vidio-t}{3.22}
\ppDeclareValue{p4-xpr-bv-afp-w1-vidio-r2-pct}{6.9}
\ppDeclareValue{p4-xpr-bv-afp-w1-ishare-beta}{0.44}
\ppDeclareValue{p4-xpr-bv-afp-w1-ishare-t}{5.02}
\ppDeclareValue{p4-xpr-bv-afp-w1-ishare-r2-pct}{19.5}
\ppDeclareValue{p4-xpr-bv-afp-w1-te-beta}{0.34}
\ppDeclareValue{p4-xpr-bv-afp-w1-te-t}{4.31}
\ppDeclareValue{p4-xpr-bv-afp-w1-te-r2-pct}{11.4}

\ppDeclareValue{p4-md-ew-atoms}{12800}
\ppDeclareValue{p4-md-ew-gm}{1.3434}
\ppDeclareValue{p4-md-ew-qm}{0.1448}
\ppDeclareValue{p4-md-ew-l-mean}{0.0395}
\ppDeclareValue{p4-md-ew-loo-err}{3.89e-16}
\ppDeclareValue{p4-md-dv-neff}{23.16}
\ppDeclareValue{p4-md-dv-top5-pct}{38.98}
\ppDeclareValue{p4-md-dv-top10-pct}{55.15}
\ppDeclareValue{p4-md-dv-gm}{1.3350}
\ppDeclareValue{p4-md-dv-qm}{0.1501}
\ppDeclareValue{p4-md-dv-l-corr-ew}{0.9754}
\ppDeclareValue{p4-md-dv-loo-err}{4.51e-16}
\ppDeclareValue{p4-md-samp-l-min}{0.0166}
\ppDeclareValue{p4-md-samp-r-min}{1.0801}
\ppDeclareValue{p4-md-samp-l-corr-full}{0.9964}
\ppDeclareValue{p4-md-samp-l-rho-full}{0.9925}
\ppDeclareValue{p4-md-min-pre-articles}{2685}
\ppDeclareValue{p4-md-cb-qm}{0.8869}
\ppDeclareValue{p4-md-cb-l-corr-qwen}{0.8059}
\ppDeclareValue{p4-md-seed-gv-r-min}{0.953}
\ppDeclareValue{p4-md-seed-gv-rho-min}{0.924}
\ppDeclareValue{p4-md-nk-gv-r-min}{0.967}
\ppDeclareValue{p4-md-seed-gu-r-min}{0.953}
\ppDeclareValue{p4-md-seed-gu-rho-min}{0.924}
\ppDeclareValue{p4-md-nk-gu-r-min}{0.967}
\ppDeclareValue{p4-md-seed-lfull-r-min}{0.958}
\ppDeclareValue{p4-md-seed-lfull-rho-min}{0.926}
\ppDeclareValue{p4-md-nk-lfull-r-min}{0.980}
\ppDeclareValue{p4-md-seed-wsamp-r-min}{0.896}
\ppDeclareValue{p4-md-seed-wsamp-rho-min}{0.790}
\ppDeclareValue{p4-md-nk-wsamp-r-min}{0.966}

\ppDeclareValue{p4-md-ew-oos-var-m}{0.020339}
\ppDeclareValue{p4-md-ew-oos-ret-err}{5.55e-17}
\ppDeclareValue{p4-md-cal-hem-beta-pred-mean}{1.0000}
\ppDeclareValue{p4-md-cal-hem-beta-obs-mean}{1.0000}
\ppDeclareValue{p4-md-cal-hem-beta-bias}{0.0000}
\ppDeclareValue{p4-md-cal-hem-beta-rmse}{0.4563}
\ppDeclareValue{p4-md-cal-hem-beta-mae}{0.3635}
\ppDeclareValue{p4-md-cal-hem-beta-r}{0.195485}
\ppDeclareValue{p4-md-cal-hem-beta-rho}{0.225539}
\ppDeclareValue{p4-md-cal-hem-beta-mz-a}{-0.329}
\ppDeclareValue{p4-md-cal-hem-beta-mz-b}{1.329}
\ppDeclareValue{p4-md-cal-hem-beta-mz-p}{0.8106}
\ppDeclareValue{p4-md-cal-hem-share-pred-mean}{0.7522}
\ppDeclareValue{p4-md-cal-hem-share-obs-mean}{0.2473}
\ppDeclareValue{p4-md-cal-hem-share-bias}{0.5049}
\ppDeclareValue{p4-md-cal-hem-share-rmse}{0.5233}
\ppDeclareValue{p4-md-cal-hem-share-mae}{0.5049}
\ppDeclareValue{p4-md-cal-hem-share-r}{0.371768}
\ppDeclareValue{p4-md-cal-hem-share-rho}{0.341974}
\ppDeclareValue{p4-md-cal-hem-share-mz-a}{-0.176}
\ppDeclareValue{p4-md-cal-hem-share-mz-b}{0.562}
\ppDeclareValue{p4-md-cal-hem-share-mz-p}{0.0000}
\ppDeclareValue{p4-md-cal-hem-relte-pred-mean}{0.3473}
\ppDeclareValue{p4-md-cal-hem-relte-obs-mean}{3.6616}
\ppDeclareValue{p4-md-cal-hem-relte-bias}{-3.3143}
\ppDeclareValue{p4-md-cal-hem-relte-rmse}{4.0843}
\ppDeclareValue{p4-md-cal-hem-relte-mae}{3.3143}
\ppDeclareValue{p4-md-cal-hem-relte-r}{0.191037}
\ppDeclareValue{p4-md-cal-hem-relte-rho}{0.233207}
\ppDeclareValue{p4-md-cal-hem-relte-mz-a}{2.749}
\ppDeclareValue{p4-md-cal-hem-relte-mz-b}{2.628}
\ppDeclareValue{p4-md-cal-hem-relte-mz-p}{0.0000}
\ppDeclareValue{p4-md-cal-pool-beta-pred-mean}{1.0000}
\ppDeclareValue{p4-md-cal-pool-beta-obs-mean}{1.0000}
\ppDeclareValue{p4-md-cal-pool-beta-bias}{-0.0000}
\ppDeclareValue{p4-md-cal-pool-beta-rmse}{0.4564}
\ppDeclareValue{p4-md-cal-pool-beta-mae}{0.3634}
\ppDeclareValue{p4-md-cal-pool-beta-r}{0.195336}
\ppDeclareValue{p4-md-cal-pool-beta-rho}{0.224038}
\ppDeclareValue{p4-md-cal-pool-beta-mz-a}{-0.353}
\ppDeclareValue{p4-md-cal-pool-beta-mz-b}{1.353}
\ppDeclareValue{p4-md-cal-pool-beta-mz-p}{0.7918}
\ppDeclareValue{p4-md-cal-pool-share-pred-mean}{0.7696}
\ppDeclareValue{p4-md-cal-pool-share-obs-mean}{0.2473}
\ppDeclareValue{p4-md-cal-pool-share-bias}{0.5223}
\ppDeclareValue{p4-md-cal-pool-share-rmse}{0.5402}
\ppDeclareValue{p4-md-cal-pool-share-mae}{0.5223}
\ppDeclareValue{p4-md-cal-pool-share-r}{0.369638}
\ppDeclareValue{p4-md-cal-pool-share-rho}{0.346247}
\ppDeclareValue{p4-md-cal-pool-share-mz-a}{-0.184}
\ppDeclareValue{p4-md-cal-pool-share-mz-b}{0.560}
\ppDeclareValue{p4-md-cal-pool-share-mz-p}{0.0000}
\ppDeclareValue{p4-md-cal-pool-relte-pred-mean}{0.3159}
\ppDeclareValue{p4-md-cal-pool-relte-obs-mean}{3.6616}
\ppDeclareValue{p4-md-cal-pool-relte-bias}{-3.3458}
\ppDeclareValue{p4-md-cal-pool-relte-rmse}{4.1103}
\ppDeclareValue{p4-md-cal-pool-relte-mae}{3.3458}
\ppDeclareValue{p4-md-cal-pool-relte-r}{0.192610}
\ppDeclareValue{p4-md-cal-pool-relte-rho}{0.232523}
\ppDeclareValue{p4-md-cal-pool-relte-mz-a}{2.783}
\ppDeclareValue{p4-md-cal-pool-relte-mz-b}{2.781}
\ppDeclareValue{p4-md-cal-pool-relte-mz-p}{0.0000}
\ppDeclareValue{p4-md-cal-hist-beta-pred-mean}{1.0000}
\ppDeclareValue{p4-md-cal-hist-beta-obs-mean}{1.0000}
\ppDeclareValue{p4-md-cal-hist-beta-bias}{0.0000}
\ppDeclareValue{p4-md-cal-hist-beta-rmse}{0.2674}
\ppDeclareValue{p4-md-cal-hist-beta-mae}{0.2021}
\ppDeclareValue{p4-md-cal-hist-beta-r}{0.851533}
\ppDeclareValue{p4-md-cal-hist-beta-rho}{0.859370}
\ppDeclareValue{p4-md-cal-hist-beta-mz-a}{-0.386}
\ppDeclareValue{p4-md-cal-hist-beta-mz-b}{1.386}
\ppDeclareValue{p4-md-cal-hist-beta-mz-p}{0.0002}
\ppDeclareValue{p4-md-cal-hist-share-pred-mean}{0.4038}
\ppDeclareValue{p4-md-cal-hist-share-obs-mean}{0.2473}
\ppDeclareValue{p4-md-cal-hist-share-bias}{0.1565}
\ppDeclareValue{p4-md-cal-hist-share-rmse}{0.1828}
\ppDeclareValue{p4-md-cal-hist-share-mae}{0.1594}
\ppDeclareValue{p4-md-cal-hist-share-r}{0.762670}
\ppDeclareValue{p4-md-cal-hist-share-rho}{0.747783}
\ppDeclareValue{p4-md-cal-hist-share-mz-a}{-0.086}
\ppDeclareValue{p4-md-cal-hist-share-mz-b}{0.824}
\ppDeclareValue{p4-md-cal-hist-share-mz-p}{0.0000}
\ppDeclareValue{p4-md-cal-hist-relte-pred-mean}{1.7386}
\ppDeclareValue{p4-md-cal-hist-relte-obs-mean}{3.6616}
\ppDeclareValue{p4-md-cal-hist-relte-bias}{-1.9230}
\ppDeclareValue{p4-md-cal-hist-relte-rmse}{2.5383}
\ppDeclareValue{p4-md-cal-hist-relte-mae}{1.9274}
\ppDeclareValue{p4-md-cal-hist-relte-r}{0.787783}
\ppDeclareValue{p4-md-cal-hist-relte-rho}{0.771869}
\ppDeclareValue{p4-md-cal-hist-relte-mz-a}{0.838}
\ppDeclareValue{p4-md-cal-hist-relte-mz-b}{1.624}
\ppDeclareValue{p4-md-cal-hist-relte-mz-p}{0.0000}
\ppDeclareValue{p4-md-addup-sf-total-g-beta}{-6.4708}
\ppDeclareValue{p4-md-addup-sf-total-g-se}{9.0792}
\ppDeclareValue{p4-md-addup-sf-total-g-t}{-0.71}
\ppDeclareValue{p4-md-addup-sf-total-g-p}{0.4777}
\ppDeclareValue{p4-md-addup-sf-total-g-r2-pct}{1.60}
\ppDeclareValue{p4-md-addup-sf-total-g-adjr2-pct}{-0.43}
\ppDeclareValue{p4-md-addup-sf-total-l-beta}{6.7289}
\ppDeclareValue{p4-md-addup-sf-total-l-se}{22.8304}
\ppDeclareValue{p4-md-addup-sf-total-l-t}{0.29}
\ppDeclareValue{p4-md-addup-sf-total-l-p}{0.7688}
\ppDeclareValue{p4-md-addup-sf-total-l-r2-pct}{1.60}
\ppDeclareValue{p4-md-addup-sf-total-l-adjr2-pct}{-0.43}
\ppDeclareValue{p4-md-addup-sf-sys-g-beta}{-5.4877}
\ppDeclareValue{p4-md-addup-sf-sys-g-se}{2.9150}
\ppDeclareValue{p4-md-addup-sf-sys-g-t}{-1.88}
\ppDeclareValue{p4-md-addup-sf-sys-g-p}{0.0628}
\ppDeclareValue{p4-md-addup-sf-sys-g-r2-pct}{4.44}
\ppDeclareValue{p4-md-addup-sf-sys-g-adjr2-pct}{2.47}
\ppDeclareValue{p4-md-addup-sf-sys-l-beta}{-15.6243}
\ppDeclareValue{p4-md-addup-sf-sys-l-se}{6.1508}
\ppDeclareValue{p4-md-addup-sf-sys-l-t}{-2.54}
\ppDeclareValue{p4-md-addup-sf-sys-l-p}{0.0127}
\ppDeclareValue{p4-md-addup-sf-sys-l-r2-pct}{4.44}
\ppDeclareValue{p4-md-addup-sf-sys-l-adjr2-pct}{2.47}
\ppDeclareValue{p4-md-addup-sf-perp-g-beta}{-0.9831}
\ppDeclareValue{p4-md-addup-sf-perp-g-se}{6.9984}
\ppDeclareValue{p4-md-addup-sf-perp-g-t}{-0.14}
\ppDeclareValue{p4-md-addup-sf-perp-g-p}{0.8886}
\ppDeclareValue{p4-md-addup-sf-perp-g-r2-pct}{4.26}
\ppDeclareValue{p4-md-addup-sf-perp-g-adjr2-pct}{2.29}
\ppDeclareValue{p4-md-addup-sf-perp-l-beta}{22.3531}
\ppDeclareValue{p4-md-addup-sf-perp-l-se}{18.8819}
\ppDeclareValue{p4-md-addup-sf-perp-l-t}{1.18}
\ppDeclareValue{p4-md-addup-sf-perp-l-p}{0.2394}
\ppDeclareValue{p4-md-addup-sf-perp-l-r2-pct}{4.26}
\ppDeclareValue{p4-md-addup-sf-perp-l-adjr2-pct}{2.29}

\ppDeclareValue{p4-md-mp-share-w-beta}{-2.9379}
\ppDeclareValue{p4-md-mp-share-w-se}{0.6420}
\ppDeclareValue{p4-md-mp-share-w-t}{-4.58}
\ppDeclareValue{p4-md-mp-share-w-p}{0.0000}
\ppDeclareValue{p4-md-mp-share-w-r2-pct}{23.48}
\ppDeclareValue{p4-md-mp-share-w-adjr2-pct}{22.70}
\ppDeclareValue{p4-md-mp-share-lsamp-beta}{-3.7587}
\ppDeclareValue{p4-md-mp-share-lsamp-se}{1.0189}
\ppDeclareValue{p4-md-mp-share-lsamp-t}{-3.69}
\ppDeclareValue{p4-md-mp-share-lsamp-p}{0.0004}
\ppDeclareValue{p4-md-mp-share-lsamp-r2-pct}{21.00}
\ppDeclareValue{p4-md-mp-share-lsamp-adjr2-pct}{20.19}
\ppDeclareValue{p4-md-mp-share-rsamp-beta}{-1.8916}
\ppDeclareValue{p4-md-mp-share-rsamp-se}{0.8155}
\ppDeclareValue{p4-md-mp-share-rsamp-t}{-2.32}
\ppDeclareValue{p4-md-mp-share-rsamp-p}{0.0224}
\ppDeclareValue{p4-md-mp-share-rsamp-r2-pct}{4.55}
\ppDeclareValue{p4-md-mp-share-rsamp-adjr2-pct}{3.58}
\ppDeclareValue{p4-md-mp-share-lfull-beta}{-3.5728}
\ppDeclareValue{p4-md-mp-share-lfull-se}{0.9155}
\ppDeclareValue{p4-md-mp-share-lfull-t}{-3.90}
\ppDeclareValue{p4-md-mp-share-lfull-p}{0.0002}
\ppDeclareValue{p4-md-mp-share-lfull-r2-pct}{19.62}
\ppDeclareValue{p4-md-mp-share-lfull-adjr2-pct}{18.80}
\ppDeclareValue{p4-md-mp-share-loglfull-beta}{-0.1856}
\ppDeclareValue{p4-md-mp-share-loglfull-se}{0.0317}
\ppDeclareValue{p4-md-mp-share-loglfull-t}{-5.86}
\ppDeclareValue{p4-md-mp-share-loglfull-p}{0.0000}
\ppDeclareValue{p4-md-mp-share-loglfull-r2-pct}{26.15}
\ppDeclareValue{p4-md-mp-share-loglfull-adjr2-pct}{25.40}
\ppDeclareValue{p4-md-mp-share-loglsamp-beta}{-0.2122}
\ppDeclareValue{p4-md-mp-share-loglsamp-se}{0.0337}
\ppDeclareValue{p4-md-mp-share-loglsamp-t}{-6.30}
\ppDeclareValue{p4-md-mp-share-loglsamp-p}{0.0000}
\ppDeclareValue{p4-md-mp-share-loglsamp-r2-pct}{28.47}
\ppDeclareValue{p4-md-mp-share-loglsamp-adjr2-pct}{27.74}
\ppDeclareValue{p4-md-mp-share-wmd-beta}{-1.1972}
\ppDeclareValue{p4-md-mp-share-wmd-se}{0.2685}
\ppDeclareValue{p4-md-mp-share-wmd-t}{-4.46}
\ppDeclareValue{p4-md-mp-share-wmd-p}{0.0000}
\ppDeclareValue{p4-md-mp-share-wmd-r2-pct}{14.81}
\ppDeclareValue{p4-md-mp-share-wmd-adjr2-pct}{13.94}
\ppDeclareValue{p4-md-mp-share-lr-r2-pct}{25.82}
\ppDeclareValue{p4-md-mp-share-lr-bl}{-3.783}
\ppDeclareValue{p4-md-mp-share-lr-br}{-1.948}
\ppDeclareValue{p4-md-mp-share-wald-eq-f}{2.65}
\ppDeclareValue{p4-md-mp-share-wald-eq-p}{0.1065}
\ppDeclareValue{p4-md-mp-share-wald-r0-f}{7.93}
\ppDeclareValue{p4-md-mp-share-wald-r0-p}{0.0059}
\ppDeclareValue{p4-md-mp-idio-w-beta}{4.9983}
\ppDeclareValue{p4-md-mp-idio-w-se}{2.2378}
\ppDeclareValue{p4-md-mp-idio-w-t}{2.23}
\ppDeclareValue{p4-md-mp-idio-w-p}{0.0278}
\ppDeclareValue{p4-md-mp-idio-w-r2-pct}{5.27}
\ppDeclareValue{p4-md-mp-idio-w-adjr2-pct}{4.30}
\ppDeclareValue{p4-md-mp-idio-lsamp-beta}{9.2504}
\ppDeclareValue{p4-md-mp-idio-lsamp-se}{2.1290}
\ppDeclareValue{p4-md-mp-idio-lsamp-t}{4.34}
\ppDeclareValue{p4-md-mp-idio-lsamp-p}{0.0000}
\ppDeclareValue{p4-md-mp-idio-lsamp-r2-pct}{9.85}
\ppDeclareValue{p4-md-mp-idio-lsamp-adjr2-pct}{8.93}
\ppDeclareValue{p4-md-mp-idio-rsamp-beta}{-0.1177}
\ppDeclareValue{p4-md-mp-idio-rsamp-se}{2.8027}
\ppDeclareValue{p4-md-mp-idio-rsamp-t}{-0.04}
\ppDeclareValue{p4-md-mp-idio-rsamp-p}{0.9666}
\ppDeclareValue{p4-md-mp-idio-rsamp-r2-pct}{0.00}
\ppDeclareValue{p4-md-mp-idio-rsamp-adjr2-pct}{-1.02}
\ppDeclareValue{p4-md-mp-idio-lfull-beta}{9.3800}
\ppDeclareValue{p4-md-mp-idio-lfull-se}{2.1094}
\ppDeclareValue{p4-md-mp-idio-lfull-t}{4.45}
\ppDeclareValue{p4-md-mp-idio-lfull-p}{0.0000}
\ppDeclareValue{p4-md-mp-idio-lfull-r2-pct}{10.48}
\ppDeclareValue{p4-md-mp-idio-lfull-adjr2-pct}{9.56}
\ppDeclareValue{p4-md-mp-idio-loglfull-beta}{0.4533}
\ppDeclareValue{p4-md-mp-idio-loglfull-se}{0.1055}
\ppDeclareValue{p4-md-mp-idio-loglfull-t}{4.30}
\ppDeclareValue{p4-md-mp-idio-loglfull-p}{0.0000}
\ppDeclareValue{p4-md-mp-idio-loglfull-r2-pct}{12.09}
\ppDeclareValue{p4-md-mp-idio-loglfull-adjr2-pct}{11.19}
\ppDeclareValue{p4-md-mp-idio-loglsamp-beta}{0.4747}
\ppDeclareValue{p4-md-mp-idio-loglsamp-se}{0.1163}
\ppDeclareValue{p4-md-mp-idio-loglsamp-t}{4.08}
\ppDeclareValue{p4-md-mp-idio-loglsamp-p}{0.0001}
\ppDeclareValue{p4-md-mp-idio-loglsamp-r2-pct}{11.04}
\ppDeclareValue{p4-md-mp-idio-loglsamp-adjr2-pct}{10.13}
\ppDeclareValue{p4-md-mp-idio-wmd-beta}{3.2172}
\ppDeclareValue{p4-md-mp-idio-wmd-se}{0.9373}
\ppDeclareValue{p4-md-mp-idio-wmd-t}{3.43}
\ppDeclareValue{p4-md-mp-idio-wmd-p}{0.0009}
\ppDeclareValue{p4-md-mp-idio-wmd-r2-pct}{8.29}
\ppDeclareValue{p4-md-mp-idio-wmd-adjr2-pct}{7.35}
\ppDeclareValue{p4-md-mp-idio-lr-r2-pct}{9.85}
\ppDeclareValue{p4-md-mp-idio-lr-bl}{9.251}
\ppDeclareValue{p4-md-mp-idio-lr-br}{0.020}
\ppDeclareValue{p4-md-mp-idio-wald-eq-f}{8.38}
\ppDeclareValue{p4-md-mp-idio-wald-eq-p}{0.0047}
\ppDeclareValue{p4-md-mp-idio-wald-r0-f}{0.00}
\ppDeclareValue{p4-md-mp-idio-wald-r0-p}{0.9942}
\ppDeclareValue{p4-md-lad-s0-pp}{-12.87}
\ppDeclareValue{p4-md-lad-s0-t}{-5.86}
\ppDeclareValue{p4-md-lad-s0-r2-pct}{26.15}
\ppDeclareValue{p4-md-lad-s0-cilo}{-17.22}
\ppDeclareValue{p4-md-lad-s0-cihi}{-8.51}
\ppDeclareValue{p4-md-lad-s0c-pp}{-3.85}
\ppDeclareValue{p4-md-lad-s0c-t}{-2.39}
\ppDeclareValue{p4-md-lad-s0c-r2-pct}{65.50}
\ppDeclareValue{p4-md-lad-s0c-cilo}{-7.05}
\ppDeclareValue{p4-md-lad-s0c-cihi}{-0.65}
\ppDeclareValue{p4-md-lad-s1-pp}{-12.18}
\ppDeclareValue{p4-md-lad-s1-t}{-5.62}
\ppDeclareValue{p4-md-lad-s1-r2-pct}{51.86}
\ppDeclareValue{p4-md-lad-s1-cilo}{-16.48}
\ppDeclareValue{p4-md-lad-s1-cihi}{-7.87}
\ppDeclareValue{p4-md-lad-s2-pp}{-9.37}
\ppDeclareValue{p4-md-lad-s2-t}{-3.93}
\ppDeclareValue{p4-md-lad-s2-r2-pct}{57.05}
\ppDeclareValue{p4-md-lad-s2-cilo}{-14.10}
\ppDeclareValue{p4-md-lad-s2-cihi}{-4.63}
\ppDeclareValue{p4-md-lad-s3-pp}{-7.64}
\ppDeclareValue{p4-md-lad-s3-t}{-2.99}
\ppDeclareValue{p4-md-lad-s3-r2-pct}{59.66}
\ppDeclareValue{p4-md-lad-s3-cilo}{-12.71}
\ppDeclareValue{p4-md-lad-s3-cihi}{-2.57}
\ppDeclareValue{p4-md-lad-s4-pp}{-3.46}
\ppDeclareValue{p4-md-lad-s4-t}{-1.72}
\ppDeclareValue{p4-md-lad-s4-r2-pct}{72.33}
\ppDeclareValue{p4-md-lad-s4-cilo}{-7.48}
\ppDeclareValue{p4-md-lad-s4-cihi}{0.55}
\ppDeclareValue{p4-md-lad-s5-pp}{-6.08}
\ppDeclareValue{p4-md-lad-s5-t}{-3.39}
\ppDeclareValue{p4-md-lad-s5-r2-pct}{83.91}
\ppDeclareValue{p4-md-lad-s5-cilo}{-9.64}
\ppDeclareValue{p4-md-lad-s5-cihi}{-2.51}
\ppDeclareValue{p4-md-infl-raw-max-cook}{0.376}
\ppDeclareValue{p4-md-infl-raw-max-lev}{0.310}
\ppDeclareValue{p4-md-infl-log-max-cook}{0.067}
\ppDeclareValue{p4-md-infl-log-top-tkr}{BAC}
\ppDeclareValue{p4-md-rc-cmkt-vs-mubar-pp}{11.62}
\ppDeclareValue{p4-md-rc-cmkt-vs-mubar-cilo}{9.46}
\ppDeclareValue{p4-md-rc-cmkt-vs-mubar-cihi}{12.81}
\ppDeclareValue{p4-md-boot-idio-lfull-vs-w-pp}{5.21}
\ppDeclareValue{p4-md-boot-idio-lfull-vs-w-cilo}{2.82}
\ppDeclareValue{p4-md-boot-idio-lfull-vs-w-cihi}{7.35}
\ppDeclareValue{p4-md-boot-idio-lfull-vs-w-p}{0.0010}
\ppDeclareValue{p4-md-mp-share-dw-r2-pct}{25.72}
\ppDeclareValue{p4-md-mp-idio-dw-r2-pct}{9.10}
\ppDeclareValue{p4-md-mp-share-glogl-r2-pct}{31.56}
\ppDeclareValue{p4-md-mp-share-glogl-g-beta}{-1.19}
\ppDeclareValue{p4-md-mp-share-glogl-g-t}{-3.49}
\ppDeclareValue{p4-md-mp-idio-d-r2-pct}{4.04}
\ppDeclareValue{p4-md-lad-idio-s3-t}{2.25}
\ppDeclareValue{p4-md-lad-idio-s3-var-pct}{15.8}
\ppDeclareValue{p4-md-lad-idio-s3-vol-pct}{7.6}
\ppDeclareValue{p4-md-lad-idio-s4-t}{-0.52}
\ppDeclareValue{p4-md-cos-corr-h}{0.999942}
\ppDeclareValue{p4-md-cb-share-w-beta}{-7.5636}
\ppDeclareValue{p4-md-cb-share-w-se}{1.6731}
\ppDeclareValue{p4-md-cb-share-w-t}{-4.52}
\ppDeclareValue{p4-md-cb-share-w-p}{0.0000}
\ppDeclareValue{p4-md-cb-share-w-r2-pct}{9.49}
\ppDeclareValue{p4-md-cb-share-w-adjr2-pct}{8.57}
\ppDeclareValue{p4-md-cb-share-lfull-beta}{-9.4591}
\ppDeclareValue{p4-md-cb-share-lfull-se}{3.4520}
\ppDeclareValue{p4-md-cb-share-lfull-t}{-2.74}
\ppDeclareValue{p4-md-cb-share-lfull-p}{0.0073}
\ppDeclareValue{p4-md-cb-share-lfull-r2-pct}{5.84}
\ppDeclareValue{p4-md-cb-share-lfull-adjr2-pct}{4.88}
\ppDeclareValue{p4-md-cb-idio-loglfull-beta}{0.2739}
\ppDeclareValue{p4-md-cb-idio-loglfull-se}{0.1062}
\ppDeclareValue{p4-md-cb-idio-loglfull-t}{2.58}
\ppDeclareValue{p4-md-cb-idio-loglfull-p}{0.0114}
\ppDeclareValue{p4-md-cb-idio-loglfull-r2-pct}{6.02}
\ppDeclareValue{p4-md-cb-idio-loglfull-adjr2-pct}{5.06}
\ppDeclareValue{p4-md-bm-capm-share-logl-beta}{-0.1312}
\ppDeclareValue{p4-md-bm-capm-share-logl-se}{0.0272}
\ppDeclareValue{p4-md-bm-capm-share-logl-t}{-4.82}
\ppDeclareValue{p4-md-bm-capm-share-logl-p}{0.0000}
\ppDeclareValue{p4-md-bm-capm-share-logl-r2-pct}{17.07}
\ppDeclareValue{p4-md-bm-capm-share-logl-adjr2-pct}{16.22}
\ppDeclareValue{p4-md-bm-capm-idio-logl-beta}{0.3361}
\ppDeclareValue{p4-md-bm-capm-idio-logl-se}{0.1008}
\ppDeclareValue{p4-md-bm-capm-idio-logl-t}{3.33}
\ppDeclareValue{p4-md-bm-capm-idio-logl-p}{0.0012}
\ppDeclareValue{p4-md-bm-capm-idio-logl-r2-pct}{7.43}
\ppDeclareValue{p4-md-bm-capm-idio-logl-adjr2-pct}{6.48}
\ppDeclareValue{p4-md-bm-looew-share-logl-beta}{-0.1174}
\ppDeclareValue{p4-md-bm-looew-share-logl-se}{0.0285}
\ppDeclareValue{p4-md-bm-looew-share-logl-t}{-4.11}
\ppDeclareValue{p4-md-bm-looew-share-logl-p}{0.0001}
\ppDeclareValue{p4-md-bm-looew-share-logl-r2-pct}{14.01}
\ppDeclareValue{p4-md-bm-looew-share-logl-adjr2-pct}{13.14}
\ppDeclareValue{p4-md-bm-looew-idio-logl-beta}{0.3241}
\ppDeclareValue{p4-md-bm-looew-idio-logl-se}{0.1043}
\ppDeclareValue{p4-md-bm-looew-idio-logl-t}{3.11}
\ppDeclareValue{p4-md-bm-looew-idio-logl-p}{0.0025}
\ppDeclareValue{p4-md-bm-looew-idio-logl-r2-pct}{6.31}
\ppDeclareValue{p4-md-bm-looew-idio-logl-adjr2-pct}{5.35}
\ppDeclareValue{p4-md-bm-loodv-share-logl-beta}{-0.0992}
\ppDeclareValue{p4-md-bm-loodv-share-logl-se}{0.0235}
\ppDeclareValue{p4-md-bm-loodv-share-logl-t}{-4.23}
\ppDeclareValue{p4-md-bm-loodv-share-logl-p}{0.0001}
\ppDeclareValue{p4-md-bm-loodv-share-logl-r2-pct}{12.96}
\ppDeclareValue{p4-md-bm-loodv-share-logl-adjr2-pct}{12.07}
\ppDeclareValue{p4-md-bm-loodv-idio-logl-beta}{0.2809}
\ppDeclareValue{p4-md-bm-loodv-idio-logl-se}{0.1009}
\ppDeclareValue{p4-md-bm-loodv-idio-logl-t}{2.79}
\ppDeclareValue{p4-md-bm-loodv-idio-logl-p}{0.0064}
\ppDeclareValue{p4-md-bm-loodv-idio-logl-r2-pct}{5.43}
\ppDeclareValue{p4-md-bm-loodv-idio-logl-adjr2-pct}{4.46}
\ppDeclareValue{p4-md-bm-loodv-share-logldv-beta}{-0.0983}
\ppDeclareValue{p4-md-bm-loodv-share-logldv-se}{0.0221}
\ppDeclareValue{p4-md-bm-loodv-share-logldv-t}{-4.45}
\ppDeclareValue{p4-md-bm-loodv-share-logldv-p}{0.0000}
\ppDeclareValue{p4-md-bm-loodv-share-logldv-r2-pct}{14.17}
\ppDeclareValue{p4-md-bm-loodv-share-logldv-adjr2-pct}{13.29}
\ppDeclareValue{p4-md-bm-ff5-idio-ldv-beta}{5.6729}
\ppDeclareValue{p4-md-bm-ff5-idio-ldv-se}{2.3847}
\ppDeclareValue{p4-md-bm-ff5-idio-ldv-t}{2.38}
\ppDeclareValue{p4-md-bm-ff5-idio-ldv-p}{0.0193}
\ppDeclareValue{p4-md-bm-ff5-idio-ldv-r2-pct}{4.79}
\ppDeclareValue{p4-md-bm-ff5-idio-ldv-adjr2-pct}{3.82}
\ppDeclareValue{p4-md-bm-looew-idio-ldv-beta}{3.2576}
\ppDeclareValue{p4-md-bm-looew-idio-ldv-se}{2.8433}
\ppDeclareValue{p4-md-bm-looew-idio-ldv-t}{1.15}
\ppDeclareValue{p4-md-bm-looew-idio-ldv-p}{0.2547}
\ppDeclareValue{p4-md-bm-looew-idio-ldv-r2-pct}{1.61}
\ppDeclareValue{p4-md-bm-looew-idio-ldv-adjr2-pct}{0.61}
\ppDeclareValue{p4-md-lda-ndocs}{274339}
\ppDeclareValue{p4-md-lda-angle-mean}{0.582}
\ppDeclareValue{p4-md-lda-grel-ctrl-sh-beta}{1.824}
\ppDeclareValue{p4-md-lda-grel-ctrl-sh-t}{2.81}

\ppDeclareValue{p4-md-fr-share-w-dm-pct}{23.05}
\ppDeclareValue{p4-md-fr-share-w-raw-pct}{-102.18}
\ppDeclareValue{p4-md-fr-share-lfull-dm-pct}{19.42}
\ppDeclareValue{p4-md-fr-share-lfull-raw-pct}{-105.81}
\ppDeclareValue{p4-md-fr-share-loglfull-dm-pct}{25.93}
\ppDeclareValue{p4-md-fr-share-loglfull-raw-pct}{-99.31}
\ppDeclareValue{p4-md-fr-idio-w-dm-pct}{5.16}
\ppDeclareValue{p4-md-fr-idio-w-raw-pct}{1.78}
\ppDeclareValue{p4-md-fr-idio-lfull-dm-pct}{10.33}
\ppDeclareValue{p4-md-fr-idio-lfull-raw-pct}{6.95}
\ppDeclareValue{p4-md-fr-idio-loglfull-dm-pct}{11.54}
\ppDeclareValue{p4-md-fr-idio-loglfull-raw-pct}{8.16}
\ppDeclareValue{p4-md-icc-q-gu}{0.704}
\ppDeclareValue{p4-md-sb-q-gu-lvl}{0.947}
\ppDeclareValue{p4-md-icc-q-lfull}{0.752}
\ppDeclareValue{p4-md-sb-q-lfull-lvl}{0.959}
\ppDeclareValue{p4-md-icc-y-gu}{0.788}
\ppDeclareValue{p4-md-sb-y-gu-lvl}{0.979}
\ppDeclareValue{p4-md-icc-y-lfull}{0.855}
\ppDeclareValue{p4-md-sb-y-lfull-lvl}{0.982}
\ppDeclareValue{p4-md-q-gu-lag-ldv-tmax}{-2.27}
\ppDeclareValue{p4-md-q-gu-d4-tmax}{-3.76}
\ppDeclareValue{p4-md-y-lfull-lag-ldv-tmax}{2.56}
\ppDeclareValue{p4-md-n-firms}{100}
\ppDeclareValue{p4-md-n-adr}{28}
\ppDeclareValue{p4-md-n-full-days}{2435}
\ppDeclareValue{p4-md-n-train-days}{1615}
\ppDeclareValue{p4-md-n-test-days}{820}
\ppDeclareValue{p4-md-rec-raww-tot-r2-pct}{0.023431}
\ppDeclareValue{p4-md-rec-dmw-tot-r2-pct}{1.533}
\ppDeclareValue{p4-md-rec-mad-full-r2-pct}{4.53}
\ppDeclareValue{p4-md-rec-mad-pre-r2-pct}{6.98}
\ppDeclareValue{p4-md-rec-det-idio-full-r2-pct}{6.91}
\ppDeclareValue{p4-md-rec-det-idio-pre-r2-pct}{4.31}
\ppDeclareValue{p4-md-rec-det-sh-full-r2-pct}{19.53}
\ppDeclareValue{p4-md-rec-det-sh-pre-r2-pct}{22.43}
\ppDeclareValue{p4-md-rec-hist-idio-0-pct}{69.14}
\ppDeclareValue{p4-md-rec-hist-idio-1-pct}{69.26}
\ppDeclareValue{p4-md-rec-hist-sh-0-pct}{63.74}
\ppDeclareValue{p4-md-rec-hist-sh-1-pct}{65.74}
\ppDeclareValue{p4-md-rec-fr-w-ct-pct}{10.24}
\ppDeclareValue{p4-md-rec-share-train-mean}{0.4685}
\ppDeclareValue{p4-md-rec-share-test-mean}{0.2884}
\ppDeclareValue{p4-md-rec-4q-n}{3300}
\ppDeclareValue{p4-md-rec-4q-beta}{-2.061}
\ppDeclareValue{p4-md-rec-4q-t}{-4.03}

\ppDeclareValue{p4-md-r1-lin-oos-ew-r1-bg}{2.32}
\ppDeclareValue{p4-md-r1-lin-oos-ew-r1-ba}{-15.62}
\ppDeclareValue{p4-md-r1-lin-oos-ew-r1-f}{1.39}
\ppDeclareValue{p4-md-r1-lin-oos-ew-r1-pf}{0.2410}
\ppDeclareValue{p4-md-r1-lin-oos-ew-r2-bg}{-9.84}
\ppDeclareValue{p4-md-r1-lin-oos-ew-r2-ba}{6.73}
\ppDeclareValue{p4-md-r1-lin-oos-ew-r2-f}{0.09}
\ppDeclareValue{p4-md-r1-lin-oos-ew-r2-pf}{0.7688}
\ppDeclareValue{p4-md-r1-lin-oos-ew-r3-ratio}{1.838}
\ppDeclareValue{p4-md-r1-lin-oos-ew-r3-se}{1.152}
\ppDeclareValue{p4-md-r1-lin-oos-ew-r3-f}{0.02}
\ppDeclareValue{p4-md-r1-lin-oos-ew-r3-pf}{0.8886}
\ppDeclareValue{p4-md-r1-q1-oos-ew-c0}{1.430}
\ppDeclareValue{p4-md-r1-q1-oos-ew-bdg}{3.64}
\ppDeclareValue{p4-md-r1-q1-oos-ew-f}{2.50}
\ppDeclareValue{p4-md-r1-q1-oos-ew-pf}{0.1169}
\ppDeclareValue{p4-md-r1-q1-oos-ew-slope-f}{1.11}
\ppDeclareValue{p4-md-r1-q1-oos-ew-slope-pf}{0.3474}
\ppDeclareValue{p4-md-r1-q1-oos-ew-all-f}{2.14}
\ppDeclareValue{p4-md-r1-q1-oos-ew-all-pf}{0.0820}
\ppDeclareValue{p4-md-r1-q2-oos-ew-f}{0.12}
\ppDeclareValue{p4-md-r1-q2-oos-ew-pf}{0.8834}
\ppDeclareValue{p4-md-r1-quad-oos-ew-c0}{2.486}
\ppDeclareValue{p4-md-r1-quad-oos-ew-c1}{-12.13}
\ppDeclareValue{p4-md-r1-quad-oos-ew-c2}{22.22}
\ppDeclareValue{p4-md-r1-quad-oos-ew-c3}{5.8}
\ppDeclareValue{p4-md-r1-quad-oos-ew-c3-pf}{0.9907}
\ppDeclareValue{p4-md-r1-quad-oos-ew-ratio}{1.831}
\ppDeclareValue{p4-md-r1-quad-oos-ew-ratio-se}{1.383}
\ppDeclareValue{p4-md-r1-quad-oos-ew-ratio-f}{0.01}
\ppDeclareValue{p4-md-r1-quad-oos-ew-ratio-pf}{0.9031}
\ppDeclareValue{p4-md-r1-quad-oos-ew-slope-f}{0.56}
\ppDeclareValue{p4-md-r1-quad-oos-ew-slope-pf}{0.6419}
\ppDeclareValue{p4-md-r1-quad-oos-ew-all-f}{48.56}
\ppDeclareValue{p4-md-r1-quad-oos-ew-all-pf}{2.87e-22}
\ppDeclareValue{p4-md-r1-quad-oos-ew-r2-pct}{4.3}
\ppDeclareValue{p4-md-r1-r4-oos-ew-idio-f}{0.15}
\ppDeclareValue{p4-md-r1-r4-oos-ew-idio-pf}{0.7001}
\ppDeclareValue{p4-md-r1-r4q-oos-ew-idio-f}{0.15}
\ppDeclareValue{p4-md-r1-r4q-oos-ew-idio-pf}{0.6988}
\ppDeclareValue{p4-md-r1-r4q-oos-ew-idio-br}{-3.382}
\ppDeclareValue{p4-md-r1-r4q-oos-ew-idio-se}{8.714}
\ppDeclareValue{p4-md-r1-r4-oos-ew-share-f}{0.91}
\ppDeclareValue{p4-md-r1-r4-oos-ew-share-pf}{0.3431}
\ppDeclareValue{p4-md-r1-r4q-oos-ew-share-f}{1.63}
\ppDeclareValue{p4-md-r1-r4q-oos-ew-share-pf}{0.2044}
\ppDeclareValue{p4-md-r1-r4q-oos-ew-share-br}{-2.433}
\ppDeclareValue{p4-md-r1-r4q-oos-ew-share-se}{1.904}
\ppDeclareValue{p4-md-r1-lin-oos-loo-r1-bg}{2.34}
\ppDeclareValue{p4-md-r1-lin-oos-loo-r1-ba}{-15.49}
\ppDeclareValue{p4-md-r1-lin-oos-loo-r1-f}{1.63}
\ppDeclareValue{p4-md-r1-lin-oos-loo-r1-pf}{0.2044}
\ppDeclareValue{p4-md-r1-lin-oos-loo-r2-bg}{-9.65}
\ppDeclareValue{p4-md-r1-lin-oos-loo-r2-ba}{5.80}
\ppDeclareValue{p4-md-r1-lin-oos-loo-r2-f}{0.07}
\ppDeclareValue{p4-md-r1-lin-oos-loo-r2-pf}{0.7990}
\ppDeclareValue{p4-md-r1-lin-oos-loo-r3-ratio}{1.777}
\ppDeclareValue{p4-md-r1-lin-oos-loo-r3-se}{1.231}
\ppDeclareValue{p4-md-r1-lin-oos-loo-r3-f}{0.03}
\ppDeclareValue{p4-md-r1-lin-oos-loo-r3-pf}{0.8610}
\ppDeclareValue{p4-md-r1-q1-oos-loo-c0}{1.378}
\ppDeclareValue{p4-md-r1-q1-oos-loo-bdg}{0.54}
\ppDeclareValue{p4-md-r1-q1-oos-loo-f}{2.98}
\ppDeclareValue{p4-md-r1-q1-oos-loo-pf}{0.0873}
\ppDeclareValue{p4-md-r1-q1-oos-loo-slope-f}{1.29}
\ppDeclareValue{p4-md-r1-q1-oos-loo-slope-pf}{0.2815}
\ppDeclareValue{p4-md-r1-q1-oos-loo-all-f}{1.72}
\ppDeclareValue{p4-md-r1-q1-oos-loo-all-pf}{0.1511}
\ppDeclareValue{p4-md-r1-q2-oos-loo-f}{0.15}
\ppDeclareValue{p4-md-r1-q2-oos-loo-pf}{0.8579}
\ppDeclareValue{p4-md-r1-quad-oos-loo-c0}{2.580}
\ppDeclareValue{p4-md-r1-quad-oos-loo-c1}{-1.70}
\ppDeclareValue{p4-md-r1-quad-oos-loo-c2}{2.88}
\ppDeclareValue{p4-md-r1-quad-oos-loo-c3}{1.1}
\ppDeclareValue{p4-md-r1-quad-oos-loo-c3-pf}{0.9220}
\ppDeclareValue{p4-md-r1-quad-oos-loo-ratio}{1.694}
\ppDeclareValue{p4-md-r1-quad-oos-loo-ratio-se}{1.512}
\ppDeclareValue{p4-md-r1-quad-oos-loo-ratio-f}{0.04}
\ppDeclareValue{p4-md-r1-quad-oos-loo-ratio-pf}{0.8408}
\ppDeclareValue{p4-md-r1-quad-oos-loo-slope-f}{0.48}
\ppDeclareValue{p4-md-r1-quad-oos-loo-slope-pf}{0.6970}
\ppDeclareValue{p4-md-r1-quad-oos-loo-all-f}{46.12}
\ppDeclareValue{p4-md-r1-quad-oos-loo-all-pf}{1.45e-21}
\ppDeclareValue{p4-md-r1-quad-oos-loo-r2-pct}{3.8}
\ppDeclareValue{p4-md-r1-r4-oos-loo-idio-f}{0.16}
\ppDeclareValue{p4-md-r1-r4-oos-loo-idio-pf}{0.6881}
\ppDeclareValue{p4-md-r1-r4q-oos-loo-idio-f}{0.17}
\ppDeclareValue{p4-md-r1-r4q-oos-loo-idio-pf}{0.6850}
\ppDeclareValue{p4-md-r1-r4q-oos-loo-idio-br}{-3.587}
\ppDeclareValue{p4-md-r1-r4q-oos-loo-idio-se}{8.814}
\ppDeclareValue{p4-md-r1-r4-oos-loo-share-f}{0.80}
\ppDeclareValue{p4-md-r1-r4-oos-loo-share-pf}{0.3730}
\ppDeclareValue{p4-md-r1-r4q-oos-loo-share-f}{1.49}
\ppDeclareValue{p4-md-r1-r4q-oos-loo-share-pf}{0.2259}
\ppDeclareValue{p4-md-r1-r4q-oos-loo-share-br}{-2.275}
\ppDeclareValue{p4-md-r1-r4q-oos-loo-share-se}{1.867}
\ppDeclareValue{p4-md-r1-lin-oos-ff5-r1-bg}{4.89}
\ppDeclareValue{p4-md-r1-lin-oos-ff5-r1-ba}{-24.82}
\ppDeclareValue{p4-md-r1-lin-oos-ff5-r1-f}{2.78}
\ppDeclareValue{p4-md-r1-lin-oos-ff5-r1-pf}{0.0988}
\ppDeclareValue{p4-md-r1-lin-oos-ff5-r2-bg}{-9.84}
\ppDeclareValue{p4-md-r1-lin-oos-ff5-r2-ba}{6.73}
\ppDeclareValue{p4-md-r1-lin-oos-ff5-r2-f}{0.09}
\ppDeclareValue{p4-md-r1-lin-oos-ff5-r2-pf}{0.7688}
\ppDeclareValue{p4-md-r1-lin-oos-ff5-r3-ratio}{2.142}
\ppDeclareValue{p4-md-r1-lin-oos-ff5-r3-se}{0.842}
\ppDeclareValue{p4-md-r1-lin-oos-ff5-r3-f}{0.03}
\ppDeclareValue{p4-md-r1-lin-oos-ff5-r3-pf}{0.8661}
\ppDeclareValue{p4-md-r1-q1-oos-ff5-c0}{1.860}
\ppDeclareValue{p4-md-r1-q1-oos-ff5-bdg}{6.79}
\ppDeclareValue{p4-md-r1-q1-oos-ff5-f}{5.33}
\ppDeclareValue{p4-md-r1-q1-oos-ff5-pf}{0.0231}
\ppDeclareValue{p4-md-r1-q1-oos-ff5-slope-f}{2.81}
\ppDeclareValue{p4-md-r1-q1-oos-ff5-slope-pf}{0.0434}
\ppDeclareValue{p4-md-r1-q1-oos-ff5-all-f}{4.42}
\ppDeclareValue{p4-md-r1-q1-oos-ff5-all-pf}{0.0025}
\ppDeclareValue{p4-md-r1-q2-oos-ff5-f}{0.12}
\ppDeclareValue{p4-md-r1-q2-oos-ff5-pf}{0.8834}
\ppDeclareValue{p4-md-r1-quad-oos-ff5-c0}{2.056}
\ppDeclareValue{p4-md-r1-quad-oos-ff5-c1}{-15.29}
\ppDeclareValue{p4-md-r1-quad-oos-ff5-c2}{34.60}
\ppDeclareValue{p4-md-r1-quad-oos-ff5-c3}{-129.0}
\ppDeclareValue{p4-md-r1-quad-oos-ff5-c3-pf}{0.7673}
\ppDeclareValue{p4-md-r1-quad-oos-ff5-ratio}{2.263}
\ppDeclareValue{p4-md-r1-quad-oos-ff5-ratio-se}{0.972}
\ppDeclareValue{p4-md-r1-quad-oos-ff5-ratio-f}{0.07}
\ppDeclareValue{p4-md-r1-quad-oos-ff5-ratio-pf}{0.7863}
\ppDeclareValue{p4-md-r1-quad-oos-ff5-slope-f}{1.41}
\ppDeclareValue{p4-md-r1-quad-oos-ff5-slope-pf}{0.2443}
\ppDeclareValue{p4-md-r1-quad-oos-ff5-all-f}{50.21}
\ppDeclareValue{p4-md-r1-quad-oos-ff5-all-pf}{9.86e-23}
\ppDeclareValue{p4-md-r1-quad-oos-ff5-r2-pct}{7.9}
\ppDeclareValue{p4-md-r1-r4-oos-ff5-idio-f}{0.09}
\ppDeclareValue{p4-md-r1-r4-oos-ff5-idio-pf}{0.7622}
\ppDeclareValue{p4-md-r1-r4q-oos-ff5-idio-f}{0.07}
\ppDeclareValue{p4-md-r1-r4q-oos-ff5-idio-pf}{0.7919}
\ppDeclareValue{p4-md-r1-r4q-oos-ff5-idio-br}{-2.326}
\ppDeclareValue{p4-md-r1-r4q-oos-ff5-idio-se}{8.788}
\ppDeclareValue{p4-md-r1-r4-oos-ff5-share-f}{1.29}
\ppDeclareValue{p4-md-r1-r4-oos-ff5-share-pf}{0.2595}
\ppDeclareValue{p4-md-r1-r4q-oos-ff5-share-f}{2.28}
\ppDeclareValue{p4-md-r1-r4q-oos-ff5-share-pf}{0.1341}
\ppDeclareValue{p4-md-r1-r4q-oos-ff5-share-br}{-2.914}
\ppDeclareValue{p4-md-r1-r4q-oos-ff5-share-se}{1.929}
\ppDeclareValue{p4-md-r1-r4-oos-n-rej}{0}
\ppDeclareValue{p4-md-r1-r4q-oos-n-rej}{0}
\ppDeclareValue{p4-md-r1-r4q-oos-sm-n-rej}{0}
\ppDeclareValue{p4-md-r1-lin-full-ew-r1-bg}{0.89}
\ppDeclareValue{p4-md-r1-lin-full-ew-r1-ba}{-8.33}
\ppDeclareValue{p4-md-r1-lin-full-ew-r1-f}{0.58}
\ppDeclareValue{p4-md-r1-lin-full-ew-r1-pf}{0.4493}
\ppDeclareValue{p4-md-r1-lin-full-ew-r2-bg}{-6.01}
\ppDeclareValue{p4-md-r1-lin-full-ew-r2-ba}{2.13}
\ppDeclareValue{p4-md-r1-lin-full-ew-r2-f}{0.05}
\ppDeclareValue{p4-md-r1-lin-full-ew-r2-pf}{0.8297}
\ppDeclareValue{p4-md-r1-lin-full-ew-r3-ratio}{1.518}
\ppDeclareValue{p4-md-r1-lin-full-ew-r3-se}{1.158}
\ppDeclareValue{p4-md-r1-lin-full-ew-r3-f}{0.15}
\ppDeclareValue{p4-md-r1-lin-full-ew-r3-pf}{0.7003}
\ppDeclareValue{p4-md-r1-q1-full-ew-c0}{1.192}
\ppDeclareValue{p4-md-r1-q1-full-ew-bdg}{1.87}
\ppDeclareValue{p4-md-r1-q1-full-ew-f}{1.45}
\ppDeclareValue{p4-md-r1-q1-full-ew-pf}{0.2318}
\ppDeclareValue{p4-md-r1-q1-full-ew-slope-f}{0.56}
\ppDeclareValue{p4-md-r1-q1-full-ew-slope-pf}{0.6440}
\ppDeclareValue{p4-md-r1-q1-full-ew-all-f}{1.01}
\ppDeclareValue{p4-md-r1-q1-full-ew-all-pf}{0.4088}
\ppDeclareValue{p4-md-r1-q2-full-ew-f}{0.46}
\ppDeclareValue{p4-md-r1-q2-full-ew-pf}{0.6341}
\ppDeclareValue{p4-md-r1-quad-full-ew-c0}{1.508}
\ppDeclareValue{p4-md-r1-quad-full-ew-c1}{-6.25}
\ppDeclareValue{p4-md-r1-quad-full-ew-c2}{7.60}
\ppDeclareValue{p4-md-r1-quad-full-ew-c3}{115.1}
\ppDeclareValue{p4-md-r1-quad-full-ew-c3-pf}{0.7197}
\ppDeclareValue{p4-md-r1-quad-full-ew-ratio}{1.216}
\ppDeclareValue{p4-md-r1-quad-full-ew-ratio-se}{2.014}
\ppDeclareValue{p4-md-r1-quad-full-ew-ratio-f}{0.15}
\ppDeclareValue{p4-md-r1-quad-full-ew-ratio-pf}{0.6961}
\ppDeclareValue{p4-md-r1-quad-full-ew-slope-f}{0.32}
\ppDeclareValue{p4-md-r1-quad-full-ew-slope-pf}{0.8122}
\ppDeclareValue{p4-md-r1-quad-full-ew-all-f}{44.41}
\ppDeclareValue{p4-md-r1-quad-full-ew-all-pf}{4.70e-21}
\ppDeclareValue{p4-md-r1-quad-full-ew-r2-pct}{4.4}
\ppDeclareValue{p4-md-r1-r4-full-ew-idio-f}{1.43}
\ppDeclareValue{p4-md-r1-r4-full-ew-idio-pf}{0.2352}
\ppDeclareValue{p4-md-r1-r4q-full-ew-idio-f}{1.35}
\ppDeclareValue{p4-md-r1-r4q-full-ew-idio-pf}{0.2482}
\ppDeclareValue{p4-md-r1-r4q-full-ew-idio-br}{6.949}
\ppDeclareValue{p4-md-r1-r4q-full-ew-idio-se}{5.981}
\ppDeclareValue{p4-md-r1-r4-full-ew-share-f}{3.55}
\ppDeclareValue{p4-md-r1-r4-full-ew-share-pf}{0.0624}
\ppDeclareValue{p4-md-r1-r4q-full-ew-share-f}{4.21}
\ppDeclareValue{p4-md-r1-r4q-full-ew-share-pf}{0.0428}
\ppDeclareValue{p4-md-r1-r4q-full-ew-share-br}{-3.845}
\ppDeclareValue{p4-md-r1-r4q-full-ew-share-se}{1.873}
\ppDeclareValue{p4-md-r1-lin-full-loo-r1-bg}{0.95}
\ppDeclareValue{p4-md-r1-lin-full-loo-r1-ba}{-8.40}
\ppDeclareValue{p4-md-r1-lin-full-loo-r1-f}{0.72}
\ppDeclareValue{p4-md-r1-lin-full-loo-r1-pf}{0.3980}
\ppDeclareValue{p4-md-r1-lin-full-loo-r2-bg}{-5.97}
\ppDeclareValue{p4-md-r1-lin-full-loo-r2-ba}{1.87}
\ppDeclareValue{p4-md-r1-lin-full-loo-r2-f}{0.04}
\ppDeclareValue{p4-md-r1-lin-full-loo-r2-pf}{0.8508}
\ppDeclareValue{p4-md-r1-lin-full-loo-r3-ratio}{1.484}
\ppDeclareValue{p4-md-r1-lin-full-loo-r3-se}{1.205}
\ppDeclareValue{p4-md-r1-lin-full-loo-r3-f}{0.15}
\ppDeclareValue{p4-md-r1-lin-full-loo-r3-pf}{0.6978}
\ppDeclareValue{p4-md-r1-q1-full-loo-c0}{1.166}
\ppDeclareValue{p4-md-r1-q1-full-loo-bdg}{0.29}
\ppDeclareValue{p4-md-r1-q1-full-loo-f}{1.72}
\ppDeclareValue{p4-md-r1-q1-full-loo-pf}{0.1933}
\ppDeclareValue{p4-md-r1-q1-full-loo-slope-f}{0.67}
\ppDeclareValue{p4-md-r1-q1-full-loo-slope-pf}{0.5746}
\ppDeclareValue{p4-md-r1-q1-full-loo-all-f}{0.76}
\ppDeclareValue{p4-md-r1-q1-full-loo-all-pf}{0.5542}
\ppDeclareValue{p4-md-r1-q2-full-loo-f}{0.50}
\ppDeclareValue{p4-md-r1-q2-full-loo-pf}{0.6111}
\ppDeclareValue{p4-md-r1-quad-full-loo-c0}{1.550}
\ppDeclareValue{p4-md-r1-quad-full-loo-c1}{-0.92}
\ppDeclareValue{p4-md-r1-quad-full-loo-c2}{1.04}
\ppDeclareValue{p4-md-r1-quad-full-loo-c3}{2.5}
\ppDeclareValue{p4-md-r1-quad-full-loo-c3-pf}{0.7088}
\ppDeclareValue{p4-md-r1-quad-full-loo-ratio}{1.130}
\ppDeclareValue{p4-md-r1-quad-full-loo-ratio-se}{2.136}
\ppDeclareValue{p4-md-r1-quad-full-loo-ratio-f}{0.17}
\ppDeclareValue{p4-md-r1-quad-full-loo-ratio-pf}{0.6834}
\ppDeclareValue{p4-md-r1-quad-full-loo-slope-f}{0.31}
\ppDeclareValue{p4-md-r1-quad-full-loo-slope-pf}{0.8180}
\ppDeclareValue{p4-md-r1-quad-full-loo-all-f}{43.09}
\ppDeclareValue{p4-md-r1-quad-full-loo-all-pf}{1.18e-20}
\ppDeclareValue{p4-md-r1-quad-full-loo-r2-pct}{4.2}
\ppDeclareValue{p4-md-r1-r4-full-loo-idio-f}{1.37}
\ppDeclareValue{p4-md-r1-r4-full-loo-idio-pf}{0.2442}
\ppDeclareValue{p4-md-r1-r4q-full-loo-idio-f}{1.29}
\ppDeclareValue{p4-md-r1-r4q-full-loo-idio-pf}{0.2583}
\ppDeclareValue{p4-md-r1-r4q-full-loo-idio-br}{6.845}
\ppDeclareValue{p4-md-r1-r4q-full-loo-idio-se}{6.019}
\ppDeclareValue{p4-md-r1-r4-full-loo-share-f}{3.57}
\ppDeclareValue{p4-md-r1-r4-full-loo-share-pf}{0.0617}
\ppDeclareValue{p4-md-r1-r4q-full-loo-share-f}{4.23}
\ppDeclareValue{p4-md-r1-r4q-full-loo-share-pf}{0.0424}
\ppDeclareValue{p4-md-r1-r4q-full-loo-share-br}{-3.841}
\ppDeclareValue{p4-md-r1-r4q-full-loo-share-se}{1.866}
\ppDeclareValue{p4-md-r1-lin-full-ff5-r1-bg}{2.15}
\ppDeclareValue{p4-md-r1-lin-full-ff5-r1-ba}{-13.25}
\ppDeclareValue{p4-md-r1-lin-full-ff5-r1-f}{1.72}
\ppDeclareValue{p4-md-r1-lin-full-ff5-r1-pf}{0.1930}
\ppDeclareValue{p4-md-r1-lin-full-ff5-r2-bg}{-6.01}
\ppDeclareValue{p4-md-r1-lin-full-ff5-r2-ba}{2.13}
\ppDeclareValue{p4-md-r1-lin-full-ff5-r2-f}{0.05}
\ppDeclareValue{p4-md-r1-lin-full-ff5-r2-pf}{0.8297}
\ppDeclareValue{p4-md-r1-lin-full-ff5-r3-ratio}{1.887}
\ppDeclareValue{p4-md-r1-lin-full-ff5-r3-se}{0.938}
\ppDeclareValue{p4-md-r1-lin-full-ff5-r3-f}{0.01}
\ppDeclareValue{p4-md-r1-lin-full-ff5-r3-pf}{0.9056}
\ppDeclareValue{p4-md-r1-q1-full-ff5-c0}{1.449}
\ppDeclareValue{p4-md-r1-q1-full-ff5-bdg}{3.43}
\ppDeclareValue{p4-md-r1-q1-full-ff5-f}{3.36}
\ppDeclareValue{p4-md-r1-q1-full-ff5-pf}{0.0697}
\ppDeclareValue{p4-md-r1-q1-full-ff5-slope-f}{1.24}
\ppDeclareValue{p4-md-r1-q1-full-ff5-slope-pf}{0.2989}
\ppDeclareValue{p4-md-r1-q1-full-ff5-all-f}{3.49}
\ppDeclareValue{p4-md-r1-q1-full-ff5-all-pf}{0.0106}
\ppDeclareValue{p4-md-r1-q2-full-ff5-f}{0.46}
\ppDeclareValue{p4-md-r1-q2-full-ff5-pf}{0.6341}
\ppDeclareValue{p4-md-r1-quad-full-ff5-c0}{1.251}
\ppDeclareValue{p4-md-r1-quad-full-ff5-c1}{-7.82}
\ppDeclareValue{p4-md-r1-quad-full-ff5-c2}{13.87}
\ppDeclareValue{p4-md-r1-quad-full-ff5-c3}{60.9}
\ppDeclareValue{p4-md-r1-quad-full-ff5-c3-pf}{0.8332}
\ppDeclareValue{p4-md-r1-quad-full-ff5-ratio}{1.775}
\ppDeclareValue{p4-md-r1-quad-full-ff5-ratio-se}{1.425}
\ppDeclareValue{p4-md-r1-quad-full-ff5-ratio-f}{0.03}
\ppDeclareValue{p4-md-r1-quad-full-ff5-ratio-pf}{0.8745}
\ppDeclareValue{p4-md-r1-quad-full-ff5-slope-f}{0.91}
\ppDeclareValue{p4-md-r1-quad-full-ff5-slope-pf}{0.4399}
\ppDeclareValue{p4-md-r1-quad-full-ff5-all-f}{41.91}
\ppDeclareValue{p4-md-r1-quad-full-ff5-all-pf}{2.74e-20}
\ppDeclareValue{p4-md-r1-quad-full-ff5-r2-pct}{7.0}
\ppDeclareValue{p4-md-r1-r4-full-ff5-idio-f}{3.60}
\ppDeclareValue{p4-md-r1-r4-full-ff5-idio-pf}{0.0608}
\ppDeclareValue{p4-md-r1-r4q-full-ff5-idio-f}{3.76}
\ppDeclareValue{p4-md-r1-r4q-full-ff5-idio-pf}{0.0554}
\ppDeclareValue{p4-md-r1-r4q-full-ff5-idio-br}{12.448}
\ppDeclareValue{p4-md-r1-r4q-full-ff5-idio-se}{6.418}
\ppDeclareValue{p4-md-r1-r4-full-ff5-share-f}{6.70}
\ppDeclareValue{p4-md-r1-r4-full-ff5-share-pf}{0.0112}
\ppDeclareValue{p4-md-r1-r4q-full-ff5-share-f}{8.06}
\ppDeclareValue{p4-md-r1-r4q-full-ff5-share-pf}{0.0055}
\ppDeclareValue{p4-md-r1-r4q-full-ff5-share-br}{-5.535}
\ppDeclareValue{p4-md-r1-r4q-full-ff5-share-se}{1.949}
\ppDeclareValue{p4-md-r1-r4-full-n-rej}{1}
\ppDeclareValue{p4-md-r1-r4q-full-n-rej}{3}
\ppDeclareValue{p4-md-r1-r4q-full-sm-n-rej}{2}
\ppDeclareValue{p4-md-r1-r4-oos-corr-g-r}{0.677}
\ppDeclareValue{p4-md-r1-r4-oos-ff5-share-lr-se}{0.692}
\ppDeclareValue{p4-md-r1-r4-oos-ff5-share-br}{-2.274}
\ppDeclareValue{p4-md-r1-r4-oos-ff5-share-se}{2.004}
\ppDeclareValue{p4-md-r1-r4-oos-ff5-share-se-ratio}{2.90}
\ppDeclareValue{p4-md-r1-r4q-oos-ff5-share-se-ratio}{2.79}
\ppDeclareValue{p4-md-r1-r4-oos-ff5-idio-wcol-f}{4.26}
\ppDeclareValue{p4-md-r1-r4-oos-ff5-idio-wcol-pf}{0.0169}
\ppDeclareValue{p4-md-r1-r4-full-ff5-share-br}{-5.05}
\ppDeclareValue{p4-md-r1-quad-oos-ew-th-c1}{-4.40}
\ppDeclareValue{p4-md-r1-quad-oos-ew-th-c2}{8.80}
\ppDeclareValue{p4-md-r1-quad-oos-ew-th-c3}{-19.3}
\ppDeclareValue{p4-md-r1-fn-oos-ew-int-pct}{3.45}
\ppDeclareValue{p4-md-r1-fn-oos-ew-loo-pct}{3.53}
\ppDeclareValue{p4-md-r1-fn-oos-ew-ff5-pct}{3.23}
\ppDeclareValue{p4-md-r1-fn-oos-ew-cov-mean-pct}{3.99}
\ppDeclareValue{p4-md-r1-fn-oos-ew-cov-max-int-pct}{18.11}
\ppDeclareValue{p4-md-r1-fn-oos-ew-cov-max-loo-pct}{18.14}
\ppDeclareValue{p4-md-r1-fn-oos-ew-n-nonpos}{0}
\ppDeclareValue{p4-md-r1-fn-oos-dv-int-pct}{9.64}
\ppDeclareValue{p4-md-r1-fn-oos-dv-loo-pct}{13.40}
\ppDeclareValue{p4-md-r1-fn-oos-dv-ff5-pct}{11.43}
\ppDeclareValue{p4-md-r1-fn-oos-dv-cov-mean-pct}{3.28}
\ppDeclareValue{p4-md-r1-fn-oos-dv-cov-max-int-pct}{26.99}
\ppDeclareValue{p4-md-r1-fn-oos-dv-cov-max-loo-pct}{30.46}
\ppDeclareValue{p4-md-r1-fn-oos-dv-n-nonpos}{2}
\ppDeclareValue{p4-md-r1-fn-full-ew-int-pct}{2.03}
\ppDeclareValue{p4-md-r1-fn-full-ew-loo-pct}{2.08}
\ppDeclareValue{p4-md-r1-fn-full-ew-ff5-pct}{1.88}
\ppDeclareValue{p4-md-r1-fn-full-ew-cov-mean-pct}{2.03}
\ppDeclareValue{p4-md-r1-fn-full-ew-cov-max-int-pct}{5.13}
\ppDeclareValue{p4-md-r1-fn-full-ew-cov-max-loo-pct}{5.29}
\ppDeclareValue{p4-md-r1-fn-full-ew-n-nonpos}{0}
\ppDeclareValue{p4-md-r1-fn-full-dv-int-pct}{7.59}
\ppDeclareValue{p4-md-r1-fn-full-dv-loo-pct}{10.07}
\ppDeclareValue{p4-md-r1-fn-full-dv-ff5-pct}{9.00}
\ppDeclareValue{p4-md-r1-fn-full-dv-cov-mean-pct}{1.59}
\ppDeclareValue{p4-md-r1-fn-full-dv-cov-max-int-pct}{19.82}
\ppDeclareValue{p4-md-r1-fn-full-dv-cov-max-loo-pct}{29.62}
\ppDeclareValue{p4-md-r1-fn-full-dv-n-nonpos}{0}
\ppDeclareValue{p4-md-r1-vu-q-drawn-lv-mean}{0.0513}
\ppDeclareValue{p4-md-r1-vu-q-drawn-bias-med-pct}{19.0}
\ppDeclareValue{p4-md-r1-vu-q-drawn-bias-mean-pct}{19.5}
\ppDeclareValue{p4-md-r1-vu-q-drawn-bias-max-pct}{117.5}
\ppDeclareValue{p4-md-r1-vu-q-drawn-r-vu}{0.9947}
\ppDeclareValue{p4-md-r1-vu-q-drawn-rv-lv-t}{1.36}
\ppDeclareValue{p4-md-r1-vu-q-drawn-rv-lv-p}{0.1831}
\ppDeclareValue{p4-md-r1-vu-q-drawn-rv-lu-t}{1.64}
\ppDeclareValue{p4-md-r1-vu-q-drawn-rv-lu-p}{0.1087}
\ppDeclareValue{p4-md-r1-vu-q-drawn-r1k-v}{0.137}
\ppDeclareValue{p4-md-r1-vu-q-drawn-r1k-u}{0.035}
\ppDeclareValue{p4-md-r1-vu-q-comp-lv-mean}{0.0475}
\ppDeclareValue{p4-md-r1-vu-q-comp-bias-med-pct}{11.9}
\ppDeclareValue{p4-md-r1-vu-q-comp-bias-mean-pct}{13.0}
\ppDeclareValue{p4-md-r1-vu-q-comp-bias-max-pct}{127.0}
\ppDeclareValue{p4-md-r1-vu-q-comp-r-vu}{0.9905}
\ppDeclareValue{p4-md-r1-vu-q-comp-rv-lv-t}{1.91}
\ppDeclareValue{p4-md-r1-vu-q-comp-rv-lv-p}{0.0640}
\ppDeclareValue{p4-md-r1-vu-q-comp-rv-lu-t}{2.21}
\ppDeclareValue{p4-md-r1-vu-q-comp-rv-lu-p}{0.0336}
\ppDeclareValue{p4-md-r1-vu-q-comp-r1k-v}{0.144}
\ppDeclareValue{p4-md-r1-vu-q-comp-r1k-u}{0.007}
\ppDeclareValue{p4-md-r1-vu-y-drawn-lv-mean}{0.0430}
\ppDeclareValue{p4-md-r1-vu-y-drawn-bias-med-pct}{11.4}
\ppDeclareValue{p4-md-r1-vu-y-drawn-bias-mean-pct}{11.3}
\ppDeclareValue{p4-md-r1-vu-y-drawn-bias-max-pct}{12.5}
\ppDeclareValue{p4-md-r1-vu-y-drawn-r-vu}{1.0000}
\ppDeclareValue{p4-md-r1-vu-y-drawn-rv-lv-t}{2.15}
\ppDeclareValue{p4-md-r1-vu-y-drawn-rv-lv-p}{0.0684}
\ppDeclareValue{p4-md-r1-vu-y-drawn-rv-lu-t}{2.16}
\ppDeclareValue{p4-md-r1-vu-y-drawn-rv-lu-p}{0.0677}
\ppDeclareValue{p4-md-r1-vu-y-comp-lv-mean}{0.0396}
\ppDeclareValue{p4-md-r1-vu-y-comp-bias-med-pct}{3.5}
\ppDeclareValue{p4-md-r1-vu-y-comp-bias-mean-pct}{3.5}
\ppDeclareValue{p4-md-r1-vu-y-comp-bias-max-pct}{6.0}
\ppDeclareValue{p4-md-r1-vu-y-comp-r-vu}{1.0000}
\ppDeclareValue{p4-md-r1-vu-y-comp-rv-lv-t}{2.23}
\ppDeclareValue{p4-md-r1-vu-y-comp-rv-lv-p}{0.0611}
\ppDeclareValue{p4-md-r1-vu-y-comp-rv-lu-t}{2.23}
\ppDeclareValue{p4-md-r1-vu-y-comp-rv-lu-p}{0.0609}
\ppDeclareValue{p4-md-r1-vu-y-comp-r1k-v}{-0.045}
\ppDeclareValue{p4-md-r1-vu-y-comp-r1k-u}{-0.053}
\ppDeclareValue{p4-md-r1-vol-base-bx}{-0.019260}
\ppDeclareValue{p4-md-r1-vol-base-tcgm}{-1.183852}
\ppDeclareValue{p4-md-r1-vol-base-tfirm}{-1.122434}
\ppDeclareValue{p4-md-r1-vol-base-p}{0.269108}
\ppDeclareValue{p4-md-r1-vol-drawn-a-noldv-bx}{-0.1020}
\ppDeclareValue{p4-md-r1-vol-drawn-a-noldv-t}{-3.98}
\ppDeclareValue{p4-md-r1-vol-drawn-a-noldv-p}{0.0003}
\ppDeclareValue{p4-md-r1-vol-drawn-a-ldv-bx}{-0.0411}
\ppDeclareValue{p4-md-r1-vol-drawn-a-ldv-t}{-2.23}
\ppDeclareValue{p4-md-r1-vol-drawn-a-ldv-p}{0.0320}
\ppDeclareValue{p4-md-r1-vol-drawn-a-lag-bx}{-0.0576}
\ppDeclareValue{p4-md-r1-vol-drawn-a-lag-t}{-2.99}
\ppDeclareValue{p4-md-r1-vol-drawn-a-lag-p}{0.0050}
\ppDeclareValue{p4-md-r1-vol-drawn-b-vol-bx}{-0.0195}
\ppDeclareValue{p4-md-r1-vol-drawn-b-vol-t}{-1.13}
\ppDeclareValue{p4-md-r1-vol-drawn-b-vol-p}{0.2642}
\ppDeclareValue{p4-md-r1-vol-drawn-c-noldv-bx}{-0.0890}
\ppDeclareValue{p4-md-r1-vol-drawn-c-noldv-t}{-3.58}
\ppDeclareValue{p4-md-r1-vol-drawn-c-noldv-p}{0.0010}
\ppDeclareValue{p4-md-r1-vol-drawn-c-ldv-bx}{-0.0517}
\ppDeclareValue{p4-md-r1-vol-drawn-c-ldv-t}{-2.70}
\ppDeclareValue{p4-md-r1-vol-drawn-c-ldv-p}{0.0105}
\ppDeclareValue{p4-md-r1-vol-drawn-pl-raw-bx}{-0.1001}
\ppDeclareValue{p4-md-r1-vol-drawn-pl-raw-t}{-3.21}
\ppDeclareValue{p4-md-r1-vol-drawn-pl-raw-p}{0.0028}
\ppDeclareValue{p4-md-r1-vol-drawn-pl-yt-bx}{-0.0423}
\ppDeclareValue{p4-md-r1-vol-drawn-pl-yt-t}{-1.88}
\ppDeclareValue{p4-md-r1-vol-drawn-pl-yt-p}{0.0688}
\ppDeclareValue{p4-md-r1-vol-drawn-pl-ytvol-bx}{-0.0163}
\ppDeclareValue{p4-md-r1-vol-drawn-pl-ytvol-t}{-0.77}
\ppDeclareValue{p4-md-r1-vol-drawn-pl-ytvol-p}{0.4439}
\ppDeclareValue{p4-md-r1-vol-comp-a-noldv-bx}{-0.1167}
\ppDeclareValue{p4-md-r1-vol-comp-a-noldv-t}{-3.84}
\ppDeclareValue{p4-md-r1-vol-comp-a-noldv-p}{0.0005}
\ppDeclareValue{p4-md-r1-vol-comp-a-ldv-bx}{-0.0534}
\ppDeclareValue{p4-md-r1-vol-comp-a-ldv-t}{-2.60}
\ppDeclareValue{p4-md-r1-vol-comp-a-ldv-p}{0.0133}
\ppDeclareValue{p4-md-r1-vol-comp-a-lag-bx}{-0.0717}
\ppDeclareValue{p4-md-r1-vol-comp-a-lag-t}{-3.23}
\ppDeclareValue{p4-md-r1-vol-comp-a-lag-p}{0.0026}
\ppDeclareValue{p4-md-r1-vol-comp-b-vol-bx}{-0.0245}
\ppDeclareValue{p4-md-r1-vol-comp-b-vol-t}{-1.28}
\ppDeclareValue{p4-md-r1-vol-comp-b-vol-p}{0.2073}
\ppDeclareValue{p4-md-r1-vol-comp-c-noldv-bx}{-0.1013}
\ppDeclareValue{p4-md-r1-vol-comp-c-noldv-t}{-3.34}
\ppDeclareValue{p4-md-r1-vol-comp-c-noldv-p}{0.0020}
\ppDeclareValue{p4-md-r1-vol-comp-c-ldv-bx}{-0.0644}
\ppDeclareValue{p4-md-r1-vol-comp-c-ldv-t}{-2.89}
\ppDeclareValue{p4-md-r1-vol-comp-c-ldv-p}{0.0064}
\ppDeclareValue{p4-md-r1-vol-comp-pl-raw-bx}{-0.1115}
\ppDeclareValue{p4-md-r1-vol-comp-pl-raw-t}{-3.18}
\ppDeclareValue{p4-md-r1-vol-comp-pl-raw-p}{0.0030}
\ppDeclareValue{p4-md-r1-vol-comp-pl-yt-bx}{-0.0503}
\ppDeclareValue{p4-md-r1-vol-comp-pl-yt-t}{-2.03}
\ppDeclareValue{p4-md-r1-vol-comp-pl-yt-p}{0.0495}
\ppDeclareValue{p4-md-r1-vol-comp-pl-ytvol-bx}{-0.0195}
\ppDeclareValue{p4-md-r1-vol-comp-pl-ytvol-t}{-0.88}
\ppDeclareValue{p4-md-r1-vol-comp-pl-ytvol-p}{0.3853}
\ppDeclareValue{p4-md-r1-d4-drawn-q-gu-bx}{-0.041}
\ppDeclareValue{p4-md-r1-d4-drawn-q-gu-t}{-1.80}
\ppDeclareValue{p4-md-r1-d4-drawn-q-gu-p}{0.08034}
\ppDeclareValue{p4-md-r1-d4-drawn-q-a-bx}{-0.123}
\ppDeclareValue{p4-md-r1-d4-drawn-q-a-t}{-3.13}
\ppDeclareValue{p4-md-r1-d4-drawn-q-a-p}{0.00365}
\ppDeclareValue{p4-md-r1-d4-drawn-sq-gu-bx}{-0.032}
\ppDeclareValue{p4-md-r1-d4-drawn-sq-gu-t}{-1.51}
\ppDeclareValue{p4-md-r1-d4-drawn-sq-gu-p}{0.14126}
\ppDeclareValue{p4-md-r1-d4-drawn-sq-a-bx}{-0.082}
\ppDeclareValue{p4-md-r1-d4-drawn-sq-a-t}{-2.28}
\ppDeclareValue{p4-md-r1-d4-drawn-sq-a-p}{0.02946}
\ppDeclareValue{p4-md-r1-d4-comp-q-gu-bx}{-0.031}
\ppDeclareValue{p4-md-r1-d4-comp-q-gu-t}{-1.39}
\ppDeclareValue{p4-md-r1-d4-comp-q-gu-p}{0.17505}
\ppDeclareValue{p4-md-r1-d4-comp-q-a-bx}{-0.148}
\ppDeclareValue{p4-md-r1-d4-comp-q-a-t}{-3.76}
\ppDeclareValue{p4-md-r1-d4-comp-q-a-p}{0.00066}
\ppDeclareValue{p4-md-r1-d4-comp-sq-gu-bx}{-0.024}
\ppDeclareValue{p4-md-r1-d4-comp-sq-gu-t}{-1.08}
\ppDeclareValue{p4-md-r1-d4-comp-sq-gu-p}{0.28585}
\ppDeclareValue{p4-md-r1-d4-comp-sq-a-bx}{-0.109}
\ppDeclareValue{p4-md-r1-d4-comp-sq-a-t}{-2.95}
\ppDeclareValue{p4-md-r1-d4-comp-sq-a-p}{0.00573}
\ppDeclareValue{p4-md-r1-holm-n-total}{18}
\ppDeclareValue{p4-md-r1-holm-n-raw}{18}
\ppDeclareValue{p4-md-r1-holm-n-h18}{15}
\ppDeclareValue{p4-md-r1-holm-share-max-p18}{1.48e-03}
\ppDeclareValue{p4-md-r1-holm-idio-l-max-p18}{5.90e-04}
\ppDeclareValue{p4-md-r1-holm-idio-w-min-p18}{0.0834}
\ppDeclareValue{p4-md-r1-ex1-x}{0.683013}
\ppDeclareValue{p4-md-r1-ex1-hhi}{0.5000}
\ppDeclareValue{p4-md-r1-ex1-g}{0.7854}
\ppDeclareValue{p4-md-r1-ex1-l}{0.1963}
\ppDeclareValue{p4-md-r1-ex1-ent-p}{0.6931}
\ppDeclareValue{p4-md-r1-ex1-ent-pp}{0.9728}
\ppDeclareValue{p4-md-r1-ex1-w1-p}{0.7854}
\ppDeclareValue{p4-md-r1-ex1-w1-pp}{0.6802}

\ppDeclareValue{p4-md-lad-w-s3-t}{-0.95}
\ppDeclareValue{p4-md-cal-beta-hem-pool-r}{0.999974}
\ppDeclareValue{p4-md-rc-max-order-pp}{0.31}

\ppDeclareValue{lean-verified-thm:p4-white-f-diversification}{checked}
\ppDeclareValue{lean-disclosure-thm:p4-white-f-diversification}{Machine-checked in the constructed Gaussian hemisphere space in the pinned Lean 4 / mathlib v4.35.0 workspace: squared norm of pooled threshold exposure equals one minus (2/pi) times mean pairwise geodesic dispersion. It establishes the identity under isotropic Gaussian shocks rather than calibrating empirical factor covariance.}
\ppDeclareValue{lean-verified-prop:p4-mad-variance-bounds}{checked}
\ppDeclareValue{lean-disclosure-prop:p4-mad-variance-bounds}{Machine-checked via the spherical triangle inequality and median optimality in the pinned Lean 4 / mathlib v4.35.0 workspace. It establishes deterministic upper and lower variance bounds in terms of within-cloud geodesic MAD under isotropic factor risk.}
\ppDeclareValue{lean-verified-cor:p4-hemisphere-gelbrich-mad}{checked}
\ppDeclareValue{lean-disclosure-cor:p4-hemisphere-gelbrich-mad}{Machine-checked in the constructed Gaussian hemisphere space in the pinned Lean 4 / mathlib v4.35.0 workspace for arbitrary unit-sphere Dirac targets (not required to lie in the firm support). Splits geodesic MAD into half the geodesic energy plus half the mean pairwise geodesic dispersion, equates scaled geodesic W1 to equal-dollar tracking variance plus internal diversification saving, and proves that a unit proxy minimizes equal-dollar tracking variance over any feasible unit-sphere subset if and only if it minimizes mean angular distance.}
\ppDeclareValue{lean-verified-thm:p4-hhi-nesting}{checked}
\ppDeclareValue{lean-disclosure-thm:p4-hhi-nesting}{Machine-checked exact special-case identity in the pinned Lean 4 / mathlib v4.35.0 workspace showing that classical Herfindahl--Hirschman concentration equals white-factor hemisphere exposure variance when activities are mutually orthogonal.}
\ppDeclareValue{lean-verified-thm:p4-anisotropic-variance-identity}{checked}
\ppDeclareValue{lean-disclosure-thm:p4-anisotropic-variance-identity}{Machine-checked algebraic variance--dispersion identity in the pinned Lean 4 / mathlib v4.35.0 workspace decomposing pooled factor variance into average single-activity factor variance minus half the covariance-weighted pairwise dispersion. It does not assume positive definiteness or estimate factor covariance from data.}
\ppDeclareValue{lean-verified-prop:p4-tracking-variance-split}{checked}
\ppDeclareValue{lean-disclosure-prop:p4-tracking-variance-split}{Machine-checked orthogonal tracking-variance decomposition in the constructed Gaussian hemisphere space in the pinned Lean 4 / mathlib v4.35.0 workspace: scaled geodesic W1 equals consolidated tracking variance plus the centered optimal-transport remainder, and geodesic W1 splits into nonnegative level gap and centered remainder on a common finite support (without loss of generality for any two finite supports via zero-padding).}
\ppDeclareValue{lean-verified-cor:p4-merger-saving}{checked}
\ppDeclareValue{lean-disclosure-cor:p4-merger-saving}{Machine-checked merger variance identity in the constructed Gaussian hemisphere space in the pinned Lean 4 / mathlib v4.35.0 workspace: combining two firms with weights w and 1 minus w yields the weighted average standalone variance minus the nonnegative incremental saving w(1 - w) k times the geodesic level gap.}
\ppDeclareValue{lean-verified-prop:p4-orthogonal-active-share}{checked}
\ppDeclareValue{lean-disclosure-prop:p4-orthogonal-active-share}{Machine-checked orthogonal-list reduction in the pinned Lean 4 / mathlib v4.35.0 workspace: on mutually orthogonal unit activities, (2/pi) times geodesic W1 equals half the L1 weight difference (Active Share, via an explicit overlap-preserving coupling and Kantorovich dual potential) and (2/pi) times geodesic energy equals the sum of squared weight differences.}
\ppDeclareValue{lean-verified-prop:p4-market-projection}{checked}
\ppDeclareValue{lean-disclosure-prop:p4-market-projection}{Machine-checked single-market projection identities in the constructed Gaussian hemisphere space in the pinned Lean 4 / mathlib v4.35.0 workspace: derives consolidated tracking variance, market beta, unit market-weighted average beta, orthogonal residual variance, the tracking-variance split, normalized tracking variance, and (when firm retention is positive) the scale-free squared Hilbert cosine systematic share in [0, 1]. Empirical factor betas and realized R-squared values are not certified.}
\ppDeclareValue{lean-verified-cor:p4-loo-scaling}{checked}
\ppDeclareValue{lean-disclosure-cor:p4-loo-scaling}{Machine-checked leave-one-out scaling identity in the pinned Lean 4 / mathlib v4.35.0 workspace: relative to the renormalized market mixture excluding firm i, the full-market geodesic level gap scales by the square of one minus firm i's weight and geodesic 1-Wasserstein distance scales linearly by one minus firm i's weight.}
\ppDeclareValue{lean-verified-prop:p4-risk-reallocation}{checked}
\ppDeclareValue{lean-disclosure-prop:p4-risk-reallocation}{Machine-checked exact calculus identity in the pinned Lean 4 / mathlib v4.35.0 workspace: holding total variance, market variance, and the scaling factor fixed, the derivatives with respect to the level gap are zero for total variance, minus k times beta for systematic variance, and plus k times beta for orthogonal variance. It does not assume a specific empirical shock distribution or hold firm composition fixed along arbitrary off-sphere perturbations.}
\ppDeclareValue{lean-verified-prop:p4-pure-play-averages}{checked}
\ppDeclareValue{lean-disclosure-prop:p4-pure-play-averages}{Machine-checked pure-play transport and two-average identities in the constructed Gaussian hemisphere space in the pinned Lean 4 / mathlib v4.35.0 workspace: geodesic W1 to any unit-sphere Dirac pure play equals the mean angular distance and (pi/2) times one minus pure-play beta; averaging that pure-play distance over the firm yields internal pairwise geodesic dispersion, and averaging it over any finite-support benchmark (on either the same or a separate finite support) yields mean cross-angle. Minimizing the pure-play distance over the unit sphere defines geodesic MAD, whose optimality link to equal-dollar tracking variance is certified separately.}
\ppDeclareValue{lean-verified-cor:p4-breadth-angle-statics}{checked}
\ppDeclareValue{lean-disclosure-cor:p4-breadth-angle-statics}{Machine-checked exact calculus and algebraic identity in real parameters for firm breadth and mean cross-angle at fixed market dispersion and shock scale in the pinned Lean 4 / mathlib v4.35.0 workspace: establishes the six partial derivatives of modeled total, systematic, and orthogonal variance with respect to breadth and mean cross-angle, the derivative of orthogonal variance with respect to breadth holding the level gap fixed, and the exact quadratic formula in the excess cross-angle. Like the level-gap reallocation identity, it treats breadth and mean cross-angle as smooth real parameters rather than restricting to feasible on-sphere perturbations, and does not certify empirical factor regressions.}
\ppDeclareValue{lean-verified-prop:p4-remainder-and-diff}{checked}
\ppDeclareValue{lean-disclosure-prop:p4-remainder-and-diff}{Machine-checked matching remainder and benchmark-difference identities in the constructed Gaussian hemisphere space in the pinned Lean 4 / mathlib v4.35.0 workspace: shows nonnegativity of the coupling-optimization saving (mean cross-angle minus geodesic W1), writes the centered hemisphere remainder as half the sum of firm and benchmark dispersions minus that saving, decomposes the difference between geodesic W1 to a diversified benchmark and to an arbitrary unit pure play, and bounds its absolute value by geodesic W1 between the benchmark and the pure play.}
\ppDeclareValue{lean-verified-prop:p4-clmx-volatility}{checked}
\ppDeclareValue{lean-disclosure-prop:p4-clmx-volatility}{Machine-checked market--industry--firm volatility decomposition in the constructed Gaussian hemisphere space in the pinned Lean 4 / mathlib v4.35.0 workspace for active industries with strictly positive weight: splits weighted average modeled firm variance into market variance plus weighted between-industry and within-industry squared return-tracking norms (each equal to k times the corresponding geodesic level gap by the tracking-variance identity), decomposes average tracking variance into average orthogonal residual variance plus market variance times the cross-sectional dispersion of market betas around one, and proves the parallel-axis identity for weighted pairwise geodesic energy.}
\ppDeclareValue{lean-verified-prop:p4-repositioning-risk-bounds}{checked}
\ppDeclareValue{lean-disclosure-prop:p4-repositioning-risk-bounds}{Machine-checked Lipschitz stability bounds in the constructed Gaussian hemisphere space in the pinned Lean 4 / mathlib v4.35.0 workspace: changing a firm law alters cross-geodesic dispersion by at most geodesic W1, pairwise geodesic dispersion by at most twice geodesic W1, modeled firm variance by at most (4/pi) times squared shock scale times geodesic W1, and modeled covariance with any fixed benchmark law by at most (2/pi) times squared shock scale times geodesic W1, on a common finite support (without loss of generality for any finite supports via zero-padding).}
\ppDeclareValue{lean-verified-lem:p4-vstat-energy-bias}{checked}
\ppDeclareValue{lean-disclosure-lem:p4-vstat-energy-bias}{Machine-checked pointwise finite-sample algebraic identity in the pinned Lean 4 / mathlib v4.35.0 workspace: relates plug-in V-statistic pairwise geodesic dispersion to the leave-diagonal-out U-statistic dispersion by (n minus 1)/n and equates half the difference between plug-in V-statistic energy and U-statistic energy to the sum of the two U-statistic dispersions divided by twice their respective sample sizes. Any subsequent sampling-expectation or Jensen step for random clouds remains analytic in the paper appendix.}
\ppDeclareValue{lean-verified-thm:p6-bc-anisotropic-scale}{checked}
\ppDeclareValue{lean-disclosure-thm:p6-bc-anisotropic-scale}{Machine-checked exact bridge between unnormalized anisotropic quadratic variance and the whitened unit-sphere Gaussian hemisphere carrier: establishes scale-tilted identities, the exact two-residual decomposition (scale-heterogeneity residual plus cosine-versus-geodesic kernel gap), exact vanishing on constant-scale and factor-orthogonal clouds, and scale-MAD standard-deviation error bounds.}

\newcommand{\ppLeanStatusList}{%
  \begin{ppLeanStatusItems}
    \item \Cref{thm:p4-white-f-diversification}: \ppvalue{lean-disclosure-thm:p4-white-f-diversification}
    \item \Cref{prop:p4-mad-variance-bounds}: \ppvalue{lean-disclosure-prop:p4-mad-variance-bounds}
    \item \Cref{cor:p4-hemisphere-gelbrich-mad}: \ppvalue{lean-disclosure-cor:p4-hemisphere-gelbrich-mad}
    \item \Cref{thm:p4-hhi-nesting}: \ppvalue{lean-disclosure-thm:p4-hhi-nesting}
    \item \Cref{thm:p4-anisotropic-variance-identity}: \ppvalue{lean-disclosure-thm:p4-anisotropic-variance-identity}
    \item \Cref{prop:p4-tracking-variance-split}: \ppvalue{lean-disclosure-prop:p4-tracking-variance-split}
    \item \Cref{cor:p4-merger-saving}: \ppvalue{lean-disclosure-cor:p4-merger-saving}
    \item \Cref{prop:p4-orthogonal-active-share}: \ppvalue{lean-disclosure-prop:p4-orthogonal-active-share}
    \item \Cref{prop:p4-market-projection}: \ppvalue{lean-disclosure-prop:p4-market-projection}
    \item \Cref{cor:p4-loo-scaling}: \ppvalue{lean-disclosure-cor:p4-loo-scaling}
    \item \Cref{prop:p4-risk-reallocation}: \ppvalue{lean-disclosure-prop:p4-risk-reallocation}
    \item \Cref{prop:p4-pure-play-averages}: \ppvalue{lean-disclosure-prop:p4-pure-play-averages}
    \item \Cref{cor:p4-breadth-angle-statics}: \ppvalue{lean-disclosure-cor:p4-breadth-angle-statics}
    \item \Cref{prop:p4-remainder-and-diff}: \ppvalue{lean-disclosure-prop:p4-remainder-and-diff}
    \item \Cref{prop:p4-clmx-volatility}: \ppvalue{lean-disclosure-prop:p4-clmx-volatility}
    \item \Cref{prop:p4-repositioning-risk-bounds}: \ppvalue{lean-disclosure-prop:p4-repositioning-risk-bounds}
    \item \Cref{lem:p4-vstat-energy-bias}: \ppvalue{lean-disclosure-lem:p4-vstat-energy-bias}
    \item \Cref{thm:p6-bc-anisotropic-scale}: \ppvalue{lean-disclosure-thm:p6-bc-anisotropic-scale}
  \end{ppLeanStatusItems}%
}

\hypersetup{
  pdftitle={\papertitle},
  pdfauthor={\paperauthors}
}

\title{\papertitle}
\author{\paperauthors\\\paperaffiliations}
\date{\paperdate}

\begin{document}

\maketitle

\begin{abstract}
  We develop a geometric theory of corporate diversification when a firm's latent
activities are proxied by the spherical distribution of language-model
representations of its news articles.
Under isotropic threshold shocks, consolidated firm variance depends solely on
the arcsine kernel mean embedding---declining linearly with pairwise geodesic
breadth, nesting the Herfindahl--Hirschman index on orthogonal activities, and
requiring no optimal transport---and extends directly to anisotropic factor
covariances.
Across \ppvalue{p4-sys-n-firms} U.S.-listed equities over 2016--2026, wider
pre-2023 news breadth predicts lower idiosyncratic variance alongside sector,
volume, and topic controls under Qwen3 and TF--IDF representations, though
significance varies across encoder families.
Within firms, breadth slopes depend on control timing: strictly lagged controls
yield negative quarterly slopes ($t = \ppnum[2]{p4-md-r1-vol-drawn-c-ldv-t}$ to
$\ppnum[2]{p4-md-r1-vol-comp-c-ldv-t}$), whereas contemporaneous volume controls
attenuate lagged breadth and firm-to-market reporting convergence absorbs
contemporaneous four-quarter changes.
Greater distance from the market shifts risk from common factors into
firm-specific variance: in refitted 2023--2026 regressions, doubling the
news-implied market gap lowers systematic variance share by
\num[round-mode=places,round-precision=1]{\fpeval{abs(\ppvalue{p4-md-lad-s0-pp})}}
percentage points uncontrolled, attenuates to
\num[round-mode=places,round-precision=2]{\fpeval{abs(\ppvalue{p4-md-lad-s4-pp})}}
points (95\% interval spanning zero) once sector, foreign-listing, volume, and
prior-share controls enter, and sharpens to
\num[round-mode=places,round-precision=2]{\fpeval{abs(\ppvalue{p4-md-lad-s5-pp})}}
points once prior market beta enters as well.
Frozen 2016--2022 slopes preserve cross-sectional rankings (demeaned
$R^2_{\mathrm{OOS}} = \ppnum[1]{p4-md-fr-share-loglfull-dm-pct}\%$) while
missing the post-2022 shift in average factor shares.
Pairing news factors with prior return covariances recovers
\ppnum[1]{p4-sys-oos-w1-k10-aff-r2-pct}\% of 2023--2026 log systematic
variance, though prior return variances still dominate cross-sectional variance
levels.

\end{abstract}


\medskip

\noindent\textit{JEL classification:} \paperjel

\section{Introduction}\label{sec:introduction}

An aircraft-engine manufacturer is choosing between two acquisitions.
One target makes seats for aircraft, and the other makes equipment for
hospitals.
Either deal would give the engine business and the new division equal shares of
the combined firm.
Any index built from those shares, from a count of divisions to the Herfindahl
index, therefore rates the two deals as equally diversified.
The difference appears when an airline cancels an order for jets.
It cancels the seats as well, and both divisions of the first firm lose
business, while the hospital orders of the second are untouched.
Airlines and hospitals both borrow to buy equipment, however, so tighter credit
still reaches both divisions of either firm.
The hospital deal removes more risk, and in doing so leaves the cost of credit
with a larger share of what remains.

A firm is a portfolio of activities, and the risk that its shareholders bear
depends on how those activities move together
\citep{markowitz_portfolio_1952}.
Investors seldom see the activities separately.
Divisions rarely have share prices of their own, and segment reports and
industry codes record how many businesses a firm has without saying how closely
they are related.
What investors can read is the news, which reports the contracts that each
division wins, the inputs that it buys, and the customers that it serves.
This paper asks how much a firm's activities diversify one another, and where
the risk that remains comes from, using only what has been written about it.

We answer with the model of \citet{gawronsky_continuous_2026}, in which each
article about a firm is a point on a sphere and each activity responds to a
shock only once the shock clears a hurdle.
Under these hurdles, the variance that a firm saves by diversifying is
proportional to the average angle between its activities, which we call its
breadth.
The Herfindahl index is the special case in which every pair of activities is
unrelated.
The same angle, measured between the firm's activities and those of the market,
sets the firm's beta.
Two forces follow.
Breadth lowers a firm's total risk without changing the risk that it shares
with the market.
Distance from the market, at a given breadth, leaves total risk unchanged and
moves it from the market to the firm itself, one for one.

We measure breadth and market distance for \ppvalue{p4-md-n-firms} companies
listed in the United States, using news published before 2023, and compare them
with returns from 2023 to 2026.
Firms whose news was one standard deviation broader, measured by average
angular spread from the firm's center, bore
\num[round-mode=places,round-precision=0]{\ppvalue{p4-scale-oos-mad-1sd-idio-pct}}
percent less firm-specific variance, and the link held after controls for
sector, trading volume, and the spread of topics in their coverage.
Firms with twice the news-implied tracking gap from the market had
\num[round-mode=places,round-precision=0]{\fpeval{abs(\ppvalue{p4-md-lad-s0-pp})}}
percentage points less of their 2023--2026 variance in common factors in a
refitted cross-sectional regression.
The difference was about
\num[round-mode=places,round-precision=0]{\fpeval{abs(\ppvalue{p4-md-lad-s3-pp})}}
points after sector, foreign-listing, and dollar-volume controls,
\num[round-mode=places,round-precision=2]{\fpeval{abs(\ppvalue{p4-md-lad-s4-pp})}}
points (95\% interval including zero) once prior factor share entered, and
\num[round-mode=places,round-precision=2]{\fpeval{abs(\ppvalue{p4-md-lad-s5-pp})}}
points once prior market beta entered as well.
Past residual variance explains
\ppnum[1]{p4-bench-tridio-idio-r2-pct} percent of the variation in later
log residual variance across firms.
What the news adds is where that risk comes from.

For the engine maker, the question is whether the second division will rise and
fall with airline orders.
The articles about the two targets answer it before the deal is signed, and
before the combined firm has any returns from which to estimate its risk.

\section{Related Literature}\label{sec:literature}

Diversification has long been measured by counting.
Strategy research classified firms by the number of their businesses and by
what those businesses shared \citep{rumelt_1974}.
In finance, \citet{lang_stulz_1994} and \citet{berger_ofek_1995} measure
diversification from segment counts and sales-based Herfindahl indexes, finding
that diversified firms trade at a discount relative to single-segment peers.
Counts and shares treat the engine maker's two deals alike.
For risk, what matters is how the divisions move together
\citep{markowitz_portfolio_1952}, and a small division with valuable growth
options can move the parent's shares far more than its sales would suggest.

Lower risk inside a firm is worth something to its shareholders only because of
frictions, since an investor could hold the divisions as separate stocks.
A diversified firm can borrow more \citep{lewellen_1971}, fund investment from
internal cash when outside finance is costly
\citep{froot_scharfstein_stein_1993}, and save on taxes and the costs of
default \citep{leland_2007}.
Segments whose returns are less correlated also go with a lower cost of capital
\citep{hann_ogneva_ozbas_2013}.
We leave aside whether diversification adds value, and study how much risk
shareholders bear and where it comes from.

Measuring how related two businesses are requires a record other than their
prices, since divisions seldom trade.
\citet{jaffe_1986} compares the patent portfolios of firms by the angle between
them, and \citet{fan_lang_relatedness_2000} use input--output tables to find
businesses that buy from or sell to one another.
\citet{hoberg_phillips_2016,hoberg_phillips_2018} measure relatedness from the
products that firms describe in their annual reports.
With embeddings, \citet{hoberg2025scope} find that firms have expanded mostly
into related markets, often without reporting a new segment.
Each record captures a particular kind of tie.
Seats and engines are different products that neither firm buys from the other,
and what joins them is a customer, the airline that orders both.
News reports such ties because it covers contracts and customers as well as
products.

Knowing how related two activities are is not yet a measure of diversification.
\citet{rao_diversity_1982} averages a dissimilarity over pairs of categories.
When all distinct categories are equally dissimilar, the average is one minus
the Herfindahl index, and \citet{carmichael_rao_2023} use it to measure the
diversification of portfolios whose assets are imperfectly correlated.
The average leaves open which dissimilarity to use.
For risk the answer has to come from how activities respond to shocks, and
under the hurdles of \citet{gawronsky_continuous_2026} it is the angle between
them.

A firm's risk also depends on where it stands in the market, and portfolio
managers have tools for this.
\citet{fuller_kerr_1981} estimate the beta of a division from single-business
firms in the same line, known as pure plays.
\citet{roll_tracking_error_1992} measures how far a portfolio departs from its
benchmark by its tracking error, and \citet{cremers_petajisto_2009} by the
share of holdings that differ, called Active Share.
\citet{campbell_lettau_malkiel_xu_2001} divide the volatility of stocks into
parts due to the market, the industry, and the firm.
When the portfolio is a firm and the benchmark is the market, the same
quantities describe how much of the firm's risk it shares with other firms.
Under the hurdles, a firm's tracking error against the market is the part of
the distance of \citet{gawronsky_continuous_2026} that compares averages, and
on a list of unrelated activities the whole distance is Active Share.

News adds a filter of its own, since a division's share of coverage need not
equal its share of equity.
Return variance follows the rate at which information arrives
\citep{ross_information_1989}, and coverage can be stale
\citep{tetlock_reprint_2011}, unusual in its language
\citep{glasserman_mamaysky_2019}, or unusual in its volume
\citep{bali_unusual_2018}.
Breadth is meant to describe the business, which changes slowly, so the tests
have to keep it apart from novelty and attention, which come and go.

\section{Theoretical Framework}\label{sec:theory}

We follow the engine maker of \Cref{sec:introduction}.
Proofs and auxiliary identities are in \Cref{app:p4-core-proofs}.

\subsection{A firm as a portfolio of divisions}\label{sec:theory-white-f}

A firm's equity is the sum of the values of its divisions, so its return is
their value-weighted average.
Let a firm hold activities $a$ in proportions $p_a$ of its equity, and let
$r_a$ be the return of activity $a$, so that the firm earns $r_P=\sum_a
p_a r_a$.
As for any portfolio \citep{markowitz_portfolio_1952}, the firm's variance
falls short of the average variance of its activities by
\begin{equation}\label{eq:p4-polarization-saving}
  \Delta(P)
  =\sum_a p_a\operatorname{Var}(r_a)-\operatorname{Var}(r_P)
  =\tfrac{1}{2}\sum_{a,b}p_a p_b\operatorname{Var}(r_a-r_b)\ge 0.
\end{equation}
The saving is half the average variance of the gap between two activities drawn
from the firm.
Two divisions that always move together save nothing, however different their
products.

\begin{figure}[tbp]
  \centering
  \import{images/}{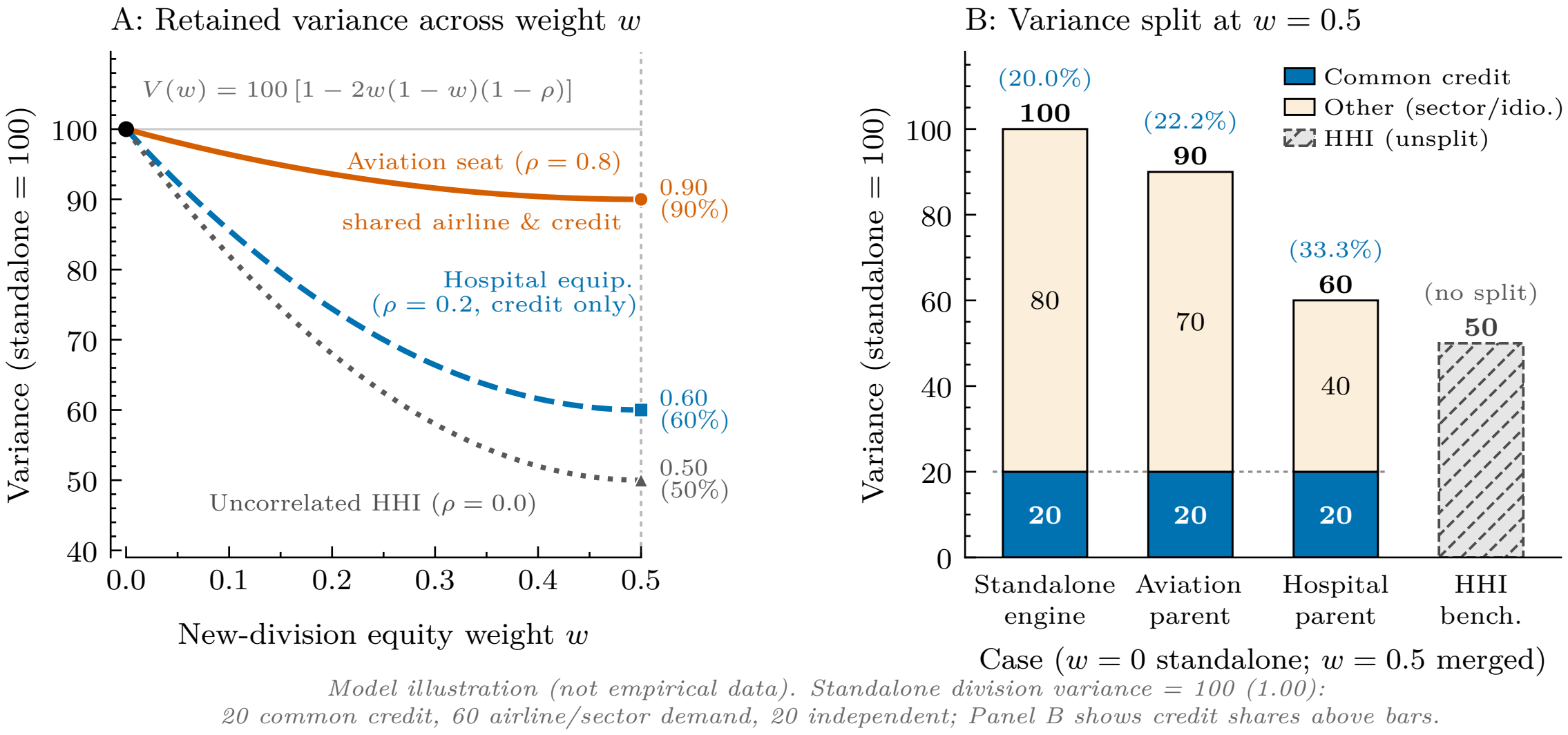}
  \caption[Model illustration of acquisition diversification and credit risk]{%
    Model illustration of two-division acquisition variance for an
    aircraft-engine manufacturer with standalone variance $100$ ($20$ common
    credit, $60$ airline demand, and $20$ independent risk).
    Panel~A plots retained variance $V(w)=100[1-2w(1-w)(1-\rho)]$ against the
    acquired division's equity weight $w\in[0,0.5]$ for the aircraft-seat
    supplier ($\rho=0.8$), the hospital-equipment supplier ($\rho=0.2$), and an
    uncorrelated benchmark ($\rho=0.0$).
    Panel~B compares standalone ($w=0$) and equal-weight ($w=0.5$) total
    variance and its common-credit component (credit shares above bars) for the
    standalone engine maker ($100$: $20$ credit, $20.0\%$, plus $80$ other),
    aviation parent ($90$: $20$ credit, $22.2\%$, plus $70$ other), hospital
    parent ($60$: $20$ credit, $33.3\%$, plus $40$ other), and the uncorrelated
    HHI benchmark (hatched bar at $50$).%
  }
  \label{fig:p4-acquisition-diversification}
\end{figure}

The engine maker has a variance of $100$, which comes from three unrelated
shocks: $20$ from the cost of credit, $60$ from airline demand, and $20$ of its
own.
The seat maker is equally risky and shares the credit and the airline shocks,
so the two are correlated at $0.8$.
The hospital supplier shares only credit, a correlation of $0.2$.
Combining two equally risky divisions with correlation $\rho$ in proportions
$1-w$ and $w$ keeps a share of the variance equal to
\begin{equation}\label{eq:p4-two-division-ratio}
  \frac{\operatorname{Var}\bigl((1-w)\,r_1+w\,r_2\bigr)}{\operatorname{Var}(r_1)}
  =1-2w(1-w)(1-\rho).
\end{equation}
At equal weights the seat deal keeps $90$ of the $100$ and the hospital deal
keeps $60$ (\Cref{fig:p4-acquisition-diversification}).
A division with nothing in common with the engine maker would leave $50$.
Both deals keep all $20$ of the credit risk, so credit's share of the firm's
variance rises from $20$ percent to $22$ percent after the seat deal and to
$33$ percent after the hospital deal.

A concentration index assumes the third case.
When the activities are equally risky and unrelated to one another, the cross
terms in \eqref{eq:p4-polarization-saving} vanish and
\begin{equation}\label{eq:p4-markowitz-hhi}
  \frac{\operatorname{Var}(r_P)}{\operatorname{Var}(r_a)}
  =\sum_a p_a^2=\mathrm{HHI}(P).
\end{equation}
Both deals halve the index, from one to one half, yet only an unrelated
division would remove the half of the risk that the index promises.
An index of sales shares adds a further gap, since sales and equity shares
differ wherever growth options are valuable \citep{lang_stulz_1994}.

\subsection{Breadth}\label{sec:theory-benchmark}

Investors cannot observe the returns of divisions.
What they can read about is the activities.
In the model of \citet{gawronsky_continuous_2026}, each activity is a point $x$
on the unit sphere.
A random shock either clears the hurdle of an activity, which then gains
$\sigma$, or fails to clear it, and the activity loses $\sigma$.
Two activities at an angle $d(x,y)$ respond differently with probability
$d(x,y)/\pi$, so their covariance falls in a straight line with the angle,
\begin{equation}\label{eq:p4-hemisphere-kernel}
  \operatorname{Cov}(r_x,r_y)=\sigma^2\Bigl(1-\frac{2}{\pi}\,d(x,y)\Bigr).
\end{equation}
Correlations of $0.8$, $0.2$, and zero correspond to angles of $18$, $72$, and
$90$ degrees.
We define the breadth of a firm as the average angle between two of its
activities drawn independently,
\begin{equation}\label{eq:p4-pairwise-dispersion}
  G(P)=\sum_{a,b}p_a p_b\,d(x_a,x_b),
\end{equation}
which is the quadratic entropy of \citet{rao_diversity_1982} with the angle as
its dissimilarity.

\begin{theorem}[Breadth]\label{thm:p4-white-f-diversification}
  Under \eqref{eq:p4-hemisphere-kernel}, the variance of every firm is
  \begin{equation}\label{eq:p4-white-f-identity}
    \operatorname{Var}(r_P)=\sigma^2\Bigl(1-\frac{2}{\pi}\,G(P)\Bigr).
  \end{equation}
\end{theorem}

In this isotropic (white-$F$) benchmark, each radian of breadth removes the
same amount of variance, $2\sigma^2/\pi$.
Because $K(x, y) = 1 - \frac{2}{\pi} d(x, y) = \frac{2}{\pi}\arcsin(x^\top y)$
is the arcsine kernel on the unit sphere, the firm's consolidated loading
$b(P) = \sum_a p_a \Phi(x_a)$ is the kernel mean embedding of its activity law
$P$ \citep{gretton2012kernel}, with squared Hilbert norm
$\lVert b(P) \rVert_{\mathcal{H}}^2 = 1 - \frac{2}{\pi} G(P)$.
Normalized breadth $\frac{2}{\pi} G(P) = 1 - \lVert b(P) \rVert_{\mathcal{H}}^2$
is therefore one minus the squared norm of the arcsine kernel mean embedding.
Under this consolidated portfolio model, where every division operates
simultaneously, optimal transport plays no role in firm variance: variance
depends solely on the average pairwise angle $G(P)$, not on any optimal
coupling across activities.
For the engine maker, the seat deal brings a breadth of $0.05\pi$ and the
hospital deal one of $0.2\pi$, which yield the $90$ and the $60$ of
\Cref{sec:theory-white-f}.
If activities responded to shocks in proportion, the saving would grow with the
square of the distance between them, and two similar activities would diversify
each other hardly at all.
Under hurdles the saving begins with the first degree of difference.

\begin{theorem}[The Herfindahl index]\label{thm:p4-hhi-nesting}
  Under \eqref{eq:p4-hemisphere-kernel}, if the activities of a firm are
  mutually orthogonal, then $\operatorname{Var}(r_P)/\sigma^2=\mathrm{HHI}(P)$.
\end{theorem}

The Herfindahl index is thus breadth measured as if every pair of distinct
activities lay at a right angle.
What the news supplies is how far apart they actually lie.

A simpler measure is the average angle $D$ from the firm's activities to the
point on the sphere that lies closest to all of them, its geodesic median.
It brackets breadth, with $D\le G\le 2D$, and has a reading of its own
(\Cref{prop:p4-mad-variance-bounds} and \Cref{cor:p4-hemisphere-gelbrich-mad}).
The median is the single business whose returns would track the firm most
closely.
\citet{fuller_kerr_1981} use single-business firms to learn about a division,
and the median reverses their direction by asking which single business best
stands in for the firm (\Cref{app:p4-core-proofs}).
Our tests use both measures.

\subsection{The firm inside the market}\label{sec:theory-market}

An investor who holds the market cares how much of a firm's risk moves with it.
The market holds firms in proportion to their weights, so its distribution of
activities $P_M$ mixes those of the firms.
Its breadth is $G_M$ and its variance is $\sigma^2 q_M$, where
$q_M=1-2G_M/\pi$.
Let $A$ be the average angle between an activity of the firm and an activity of
the market.
By \eqref{eq:p4-hemisphere-kernel}, the firm's covariance with the market is
$\sigma^2(1-2A/\pi)$, and its beta and the share of its variance that the
market explains are
\begin{equation}\label{eq:p4-scale-free-share}
  \beta=\frac{1-2A/\pi}{q_M},
  \qquad S=\frac{(1-2A/\pi)^2}{q\,q_M},
\end{equation}
where $q=1-2G/\pi$ (\Cref{prop:p4-market-projection}).
Neither depends on $\sigma$, so the news can predict both without knowing how
volatile the shocks are.

The covariance averages over every pair of activities, without matching them.
Every dollar of the firm moves with every dollar of the market, because each
holds all of its activities all of the time.
The firm is in the position of the third shipping company of
\citet{gawronsky_continuous_2026}, whose activities are all live at once, so
timing has nothing to add.
The distance between the firm and the market divides into the same two parts as
before \citep{gelbrich_1990},
\begin{equation}\label{eq:p4-level-gap}
  W_1(P,P_M)=L+R,
  \qquad L=A-\tfrac{1}{2}(G+G_M),
\end{equation}
where $L$ compares the two as wholes and $R\ge 0$ measures how far apart their
activities remain once they are matched one by one
(\Cref{prop:p4-tracking-variance-split}).
The first part is the firm's tracking error, since
$\operatorname{Var}(r_P - r_M) = \sigma^2\lVert b(P) - b(P_M)
\rVert_{\mathcal{H}}^2 = (4\sigma^2/\pi) L$, and beta depends only on $L$ and
the two breadths.
Optimal transport matching, which sets the unknown-timing ceiling on the risk
that two firms can share \citep{gawronsky_continuous_2026}, plays no role in
consolidated firm variance or in the covariance that a firm shares with the
market.

Two forces follow from \eqref{eq:p4-white-f-identity} and
\eqref{eq:p4-scale-free-share}.
Hold the angle to the market fixed and widen the firm's breadth.
Total and firm-specific variance then fall by $2\sigma^2/\pi$ per radian, and
the variance that the firm shares with the market stays as it was.
Hold breadth fixed instead and move the firm away from the market.

\begin{proposition}[Risk moves one for one]\label{prop:p4-risk-reallocation}
  Fix the market and the breadth $G$ of a firm.
  Let $V$ be the firm's total variance, $V_{\mathrm{sys}}=\beta^2\sigma^2 q_M$
  the part that the market explains, and $V_\perp=V-V_{\mathrm{sys}}$ the rest.
  Then
  \begin{equation}\label{eq:p4-risk-reallocation}
    \frac{\partial V}{\partial L}=0,
    \qquad
    \frac{\partial V_{\mathrm{sys}}}{\partial L}=-\frac{4\sigma^2}{\pi}\,\beta,
    \qquad
    \frac{\partial V_\perp}{\partial L}=\frac{4\sigma^2}{\pi}\,\beta.
  \end{equation}
  Where $\beta>0$, moving away from the market lowers market variance and
  raises firm-specific variance by the same amount.
\end{proposition}

The engine maker shows the first force.
The hospital deal cuts its variance from $100$ to $60$ and leaves untouched the
$20$ that comes from credit, a risk that every firm bears.
Diversifying away the airline cycle therefore raises the part of the remaining
risk that comes from the economy as a whole.
The second force is the opposite trade.
A firm that moved into businesses far from the rest of the market, keeping its
breadth, would keep its total risk and exchange market risk for risk of its
own.
These are identities for a single market, and they also explain how the
isotropic total-variance prediction of \Cref{thm:p4-white-f-diversification}
maps empirically to Fama--French residual variance.
Holding a firm's angle to the market fixed, widening breadth leaves common
market variance unchanged and lowers total variance entirely through the
non-market residual $V_\perp$, just as the engine maker's hospital deal cuts
aviation-specific risk while leaving common credit risk untouched.
In equity markets, broad macroeconomic and style shocks captured by the five
factors of \citet{fama_french_five_factor_2015} and momentum are strongly
anisotropic and reach almost every division of a large firm, whereas
division- and industry-specific shocks are closer to isotropic across
activities.
Removing those priced systematic factors therefore isolates the residual
variance component where isotropic breadth operates, while systematic variance
itself requires the unequal-risk framework below.

\subsection{Unequal risks and what the news
reports}\label{sec:theory-anisotropic}

Shocks are not equally large, and diversifying across quiet directions saves
little when every division depends on credit.
Let $\varphi(x)$ be the exposure of activity $x$ to the shocks, $\Sigma$ their
covariance, and $\lVert u\rVert_\Sigma^2=\langle u,\Sigma u\rangle$.

\begin{theorem}[Unequal risks]\label{thm:p4-anisotropic-variance-identity}
  For any covariance $\Sigma$, the systematic variance of a firm with exposure
  $b=\sum_a p_a\varphi(x_a)$ is
  \begin{equation}\label{eq:p4-anisotropic-identity}
    \langle b,\Sigma b\rangle
    =\sum_a p_a\lVert\varphi(x_a)\rVert_\Sigma^2
    -\tfrac{1}{2}\sum_{a,b}p_a p_b
    \lVert\varphi(x_a)-\varphi(x_b)\rVert_\Sigma^2.
  \end{equation}
\end{theorem}

This is \eqref{eq:p4-polarization-saving} again, with each direction weighted
by its variance.
In our primary anisotropic tests the ten directions are principal coordinates
of the pre-2023 pairwise $W_{1,g}$ distance matrix (with the 2022 peer-operator
  factors of \citealp{gawronsky_psf_2026} reported separately as a comparison on
a different window), and their factor covariance is estimated from past
returns.

What the news reports is a separate matter, because articles are observed
coverage draws rather than direct equity-weighted observations of underlying
activities.
Editors report activity $a$ with an intensity $\psi_a$
\citep{gawronsky_continuous_2026}, so the share of news articles that it
receives is
\begin{equation}\label{eq:p4-observation-bridge}
  \omega_a=\frac{\psi_a\,p_a}{\sum_b\psi_b\,p_b}.
\end{equation}
If a dispute in one of two equal divisions draws four times the coverage of the
other, the news shows the firm as $80$ and $20$ percent, and its Herfindahl
index rises from $0.50$ to $0.68$.
A common scale cancels, so only relative intensities matter.
Rankings of firms can survive a modest tilt.
Levels need more, since coverage must then match equity, shocks must be equally
large, and the representations must spread over the sphere as the hurdles
assume.
We therefore expect the news to rank firms more reliably than it measures them.

Coverage can also be broad for a reason unrelated to the business, because
accounts of the same story can disagree.
Disagreement among investors raises volatility
\citep{carlin_longstaff_matoba_2014}, so a negative link between breadth and
risk speaks for diversification.
Breadth should also change slowly, whereas novelty and the volume of coverage
change from one quarter to the next.

\subsection{What returns can show}\label{sec:p4-predictions}

Firms with broader news should bear less firm-specific and total risk, and a
firm whose coverage widens should see its variance fall.
Firms whose news lies farther from the market should have less market variance,
a smaller market share of their risk, and more firm-specific and tracking
variance, while their total variance need not differ (\Cref{hyp:p4-h1}).
Breadth should matter beyond discrete measures, such as the concentration of a
firm's topics, its sector, its trading volume, and concentration across product
markets (\Cref{hyp:p4-h2}).
When shocks differ in size, the ten news factors, weighted by their past
covariance, should explain later systematic variance (\Cref{hyp:p4-h3}).
Breadth, novelty, and attention should each carry a slope of their own
(\Cref{hyp:p4-h4}).

For established firms the natural rival is their own past variance, so the news
is compared with past variance and with the share of risk that past returns
attribute to the market.
Machine-checked disclosures for all formal claims appear in
\Cref{sec:p4-lean-status}.

\section{Data and Empirical Design}\label{sec:empirical-design}

\subsection{Cohort, news clouds, and return benchmarks}\label{sec:design-data}

Testing \Cref{sec:theory} requires separating the latent activity mix $P_i$,
the observed news cloud $C_i$, the return benchmark, and the information date.
We draw dated issuer-linked articles (confidence $\ge 0.5$) from the immutable
CCFinance archive
\citep{gawronsky_ccfinance_2026,ccfinance_release_2026,gawronsky_ccfinance_software_2026}
for a balanced cohort of \ppvalue{p4-md-n-firms} U.S.-listed equities (72
  domestic issuers and \ppvalue{p4-md-n-adr} foreign Form~20-F ADRs across nine
sectors) from \ppvalue{p4-tav-date-start} to \ppvalue{p4-tav-date-end}
(\ppnum[0]{p4-md-n-full-days} trading sessions, \ppvalue{p4-tav-n-quarters}
quarters).
Each firm contributes 4,280 captures over the decade (428,000 captures across
307,329 canonical articles; 74,116 link to multiple cohort firms), with
\ppnum[0]{p4-md-lda-ndocs} pre-2023 captures published through
\ppvalue{p4-sys-train-end} (\ppnum[0]{p4-md-min-pre-articles}--2,800 per firm).
Daily adjusted close prices
\citep{yahoo_finance_historical_2026,aroussi_yfinance_2026} yield annualized
daily raw and excess returns (net of the Fama--French risk-free rate) and
Fama--French five-factor plus momentum (FF5+MOM) residuals.
\Cref{tab:p4-rev-cohort} summarizes the sample, windows, and cross-sectional
distributions.

\begin{table}[tbp]
\centering\scriptsize
\caption[Cohort, design windows, and measure distributions]{Sample design, encoder vintages, and cross-sectional summary statistics ($N=100$). Factor shares and single-market benchmarks use annualized daily excess returns minus the Fama--French risk-free rate, while total variance $\mathrm{Var}_{\mathrm{tot}}$ uses annualized raw returns (raw and excess $\log\mathrm{Var}_{\mathrm{tot}}$ differ by at most $0.0003$). Qwen3-8B pre-2023 cutoffs separate article and return dates, whereas ChronoBERT-2022 additionally enforces a pretraining cutoff of 2022-12-31. Complete EW and DV mixtures compute $G_i$, $G_M$, and $L_i$ from the $100\times 100$ cross-cloud geodesic-distance matrix over all 12,800 selected firm-cloud articles ($k=128$/firm from 274,339 eligible pre-2023 captures); $W_i$, $L_i^{\mathrm{samp}}$, and $R_i$ pair each firm's 128 articles against a 200-article sampled market draw.}
\label{tab:p4-rev-cohort}
\setlength{\tabcolsep}{3.2pt}
\resizebox{\linewidth}{!}{\begin{tabular}{@{}lrrrrrl@{}}
\toprule
\multicolumn{7}{@{}l}{\textbf{Panel A: Cohort, windows, encoders, and market mixtures}} \\
\midrule
Sample \& sectors & \multicolumn{6}{@{}l}{100 U.S.-listed equities (72 domestic, 28 Form 20-F ADRs), 9 sectors} \\
Return windows & \multicolumn{6}{@{}l}{Full 2016-08-03--2026-04-10 (2,435); train $\le$ 2022-12-31 (1,615); OOS 2023-01-03--2026-04-10 (820)} \\
News corpus (CCFinance) & \multicolumn{6}{@{}l}{Full 428,000 (4,280/firm); pre-2023 274,339 (2,685--2,800/firm, $\le$ 2022-12-31)} \\
Encoders \& clouds & \multicolumn{6}{@{}l}{Qwen3-Embedding-8B (4,096d, rel.\ 2025-06); ChronoBERT-2022 (768d, PIT $\le$ 2022-12-31); $k=128$, seed 42} \\
Market mixtures & \multicolumn{6}{@{}l}{Complete EW: 12,800 atoms ($G_M=1.343$, $q_M=0.145$); DV: $N_{\mathrm{eff}}=23.16$; sampled OT: 128/200} \\
\midrule
\multicolumn{7}{@{}l}{\textbf{Panel B: Cross-sectional distributions (pre-2023 Qwen3-8B and OOS 2023--2026, $N=100$)}} \\
Measure & Mean & SD & P10 & Median & P90 & Economic target \\
\midrule
Pairwise breadth $G_i$ (V-stat, rad) & 1.264 & 0.042 & 1.214 & 1.268 & 1.313 & Total variance $V_i$ \\
Pairwise breadth $G_i^{\mathrm{U}}$ (U-stat, rad) & 1.274 & 0.043 & 1.223 & 1.278 & 1.323 & Unbiased $G_i$ \\
Median angular MAD $D_i$ (rad) & 0.993 & 0.044 & 0.940 & 0.996 & 1.046 & Single-proxy spread \\
Market distance $W_i$ (128/200, rad) & 1.174 & 0.027 & 1.147 & 1.173 & 1.200 & Total mismatch $L+R$ \\
Level gap $L_i$ (EW 12,800, rad) & 0.039 & 0.020 & 0.021 & 0.034 & 0.060 & Tracking var.\ $\tau_i^2$ \\
Level gap $L_i^{\mathrm{samp}}$ (128/200, rad) & 0.043 & 0.020 & 0.025 & 0.040 & 0.064 & Sampled $L$ \\
Residual $R_i = W_i - L_i^{\mathrm{samp}}$ (rad) & 1.131 & 0.018 & 1.108 & 1.130 & 1.151 & Centered mismatch \\
Predicted share $S_i^*$ (EW) & 0.752 & 0.094 & 0.648 & 0.759 & 0.847 & EW single-mkt.\ $R^2$ \\
Predicted $4 L_i / (\pi q_M)$ (EW) & 0.347 & 0.176 & 0.183 & 0.301 & 0.527 & Rel.\ tracking var. \\
OOS $\log \mathrm{Var}_{\mathrm{tot}}$ & $-$2.528 & 0.580 & $-$3.274 & $-$2.552 & $-$1.694 & Raw tot. \\
OOS $\log \mathrm{Var}_{\mathrm{idio}}$ & $-$2.898 & 0.581 & $-$3.636 & $-$2.902 & $-$1.997 & FF5+MOM resid. \\
OOS FF5+MOM share $R^2_{\mathrm{FF}}$ & 0.288 & 0.162 & 0.103 & 0.273 & 0.551 & Multi-factor share \\
OOS EW share $R^2_{\mathrm{EW}}$ & 0.247 & 0.142 & 0.054 & 0.234 & 0.437 & Matched EW share \\
OOS realized $\tau_i^2 / V_M$ (EW) & 3.662 & 2.426 & 1.742 & 2.908 & 7.543 & Active variance ratio \\
\bottomrule
\end{tabular}}
\end{table}

Primary article representations are unit-normalized 4,096-dimensional
Qwen3-Embedding-8B vectors \citep{qwen3_embedding_2025}, evaluated on firm news
clouds formed by sampling $k = 128$ pre-2023 articles per firm without
replacement from the \ppnum[0]{p4-md-lda-ndocs} eligible captures
(\ppnum[0]{p4-md-ew-atoms} selected articles in total).
We evaluate two market constructions.
First, the complete equal-weighted market mixture averages across all
\ppnum[0]{p4-md-ew-atoms} sampled firm articles to compute pairwise breadth
$G_i$, median angular spread $D_i$, and market level gap $L_i$ (yielding market
  breadth $G_M = \ppnum[4]{p4-md-ew-gm}$ and market norm $q_M =
\ppnum[4]{p4-md-ew-qm}$), with leave-one-out scaling
(\Cref{cor:p4-loo-scaling}) and pre-2023 dollar-volume weighting checked in
sensitivity tables.
Second, to test whether optimal-transport matching adds explanatory power beyond
the kernel level gap, we pair each firm's 128 sampled articles against a common
200-article pooled market draw (two articles per firm) to compute geodesic
Wasserstein distance $W_i$ and its matching remainder $R_i = W_i - L_i$ on a
shared support where both components are strictly non-negative.
In the main text we keep notation to these core quantities ($G_i$, $D_i$,
$L_i$, $W_i$, $R_i$, and $S_i^*$); sample-size-adjusted ($U$-statistic) and
sampled-support estimator variants are denoted with superscripts in the tables
and defined in \Cref{app:p4-core-proofs,app:p4-extended-proofs}.
Robustness checks vary five random seeds, nested cloud sizes $k \in \{64, 128,
256\}$ with zero firm attrition, and complete within-period panel clouds;
because $G_i$ and $L_i$ aggregate pairwise angles without transport matching and
rankings remain stable across seeds and cloud sizes (\Cref{sec:results}), $k =
128$ avoids the sparse-cloud attenuation documented for pairwise transport in
\citet{gawronsky_continuous_2026}.

Two return benchmarks match two questions.
Theory calibration, adding-up, and \Cref{rem:p4-exclusion-restrictions} tests
(\Cref{prop:p4-market-projection,prop:p4-risk-reallocation,cor:p4-breadth-angle-statics})
use annualized excess returns and the matched equal-weighted internal market
$r_M = \sum_{j=1}^N w_j r_j$ (and leave-one-out $r_{M,-i}$, plus dollar-volume
sensitivity), keeping news and return mixtures aligned so
$\mathrm{Var}_{\mathrm{ex}} = \mathrm{Var}_{\mathrm{sys}} +
\mathrm{Var}_\perp$ holds identically and finite-$N$ own-shock terms $\sum_j
w_j^2 v_j / V_M$ are measured directly.
Asset-pricing tests evaluate FF5+MOM (and CAPM in the supplement), recording
raw-return total variance $\mathrm{Var}_{\mathrm{tot}}$, excess-return
systematic and residual variances $\mathrm{Var}_{\mathrm{sys}}$ and
$\mathrm{Var}_{\mathrm{idio}}$, and excess-return factor share
$R^2_{\mathrm{FF}} = \mathrm{Var}_{\mathrm{sys}} / \mathrm{Var}_{\mathrm{ex}}$
(raw and excess $\log\mathrm{Var}_{\mathrm{tot}}$ differ by at most $0.0003$).

Pre-2023 predictors filter on publication date through
\ppvalue{p4-sys-train-end} (\ppnum[0]{p4-md-n-train-days} training sessions)
and target \ppvalue{p4-sys-test-start}--\ppvalue{p4-tav-date-end} returns
(\ppnum[0]{p4-md-n-test-days} test sessions).
Because Qwen3-Embedding-8B was released in June 2025, pre-2023 truncation
enforces article-date separation while ChronoBERT-2022 (pretraining text $\le$
December~31, 2022; \citealp{he_chronobert_2025}) and a frozen pre-2023
4,096-feature TF--IDF baseline verify pretraining chronology.
Every exhibit labels its protocol: (i)~direct zero-slope calibration,
(ii)~refitted 2023--2026 OLS on pre-2023 predictors, or (iii)~frozen-slope OOS
forecasts carrying 2016--2022 parameters unrefitted into 2023--2026 (raw and
demeaned $R^2_{\mathrm{OOS}}$).
Controls comprise Yahoo Finance sectors, frozen pre-2023 32-topic LDA
concentration and entropy, lagged \citet{glasserman_mamaysky_2019} 4-gram
cross-entropy and unusualness, annual Hoberg--Phillips TNIC concentration
(\ppvalue{p4-h2-hp-n-firms} firms, \ppvalue{p4-h2-hp-tot-madmed-n-obs}
firm--years, 2018--2022; \citealp{hoberg_phillips_2016}), and pre-2023 log
share and dollar volume.
Firm-level accounting controls---specifically market capitalization (size),
financial leverage, and Compustat segment sales Herfindahl indices
\citep{berger_ofek_1995}---as well as quasi-experimental M\&A and spin-off event
designs isolating discrete corporate restructurings lie outside this pinned
dataset and remain priority extensions.

\subsection{Sampling bias, hypotheses, and
inference}\label{sec:design-inference}

Finite samples distort plug-in transport and pairwise angular statistics
asymmetrically (\Cref{lem:p4-vstat-energy-bias}, \Cref{app:p4-core-proofs}).
Because zero self-distances depress plug-in breadth and inflate plug-in market
gaps in small clouds, whereas Jensen's inequality biases empirical optimal
transport $W_i$ upward, pairing $W_i$ with unbiased energy estimates directs
finite-sample transport noise into the remainder $R_i$
(\Cref{app:p4-extended-proofs}).
Panel regressions therefore estimate breadth with the unbiased $U$-statistic
and verify lagged $L_i$ under exact $V$-versus-$U$ correction.
Alongside the structural restrictions of \Cref{rem:p4-exclusion-restrictions},
we test four empirical hypotheses.

\begin{hypothesis}[Internal diversification, comovement, and market detachment]
  \label{hyp:p4-h1}
  Motivated by
  \Cref{thm:p4-white-f-diversification,prop:p4-mad-variance-bounds,prop:p4-risk-reallocation}:
  (a)~across firms and in lagged panels, wider internal breadth ($G_i$ or
  $D_i$) associates with lower FF5+MOM residual and total variance; (b)~within
  firms, four-quarter breadth changes $\Delta_4 G_{i,t}$ co-move negatively
  with $\Delta_4 \log\mathrm{RV}_{i,t}$; and (c)~greater market distance ($L_i$
  or $W_i$) associates with lower systematic variance, higher residual and
  tracking variance, and lower systematic variance share without pinning raw
  total variance.
\end{hypothesis}

\begin{hypothesis}[Continuous geometry beyond discrete concentration]
  \label{hyp:p4-h2}
  Motivated by \Cref{thm:p4-hhi-nesting}, geodesic breadth $D_i$ retains a
  negative partial slope on residual variance alongside sector fixed effects,
  32-topic LDA concentration and entropy, and trading volume in the pre-2023
  cross-section, and alongside lagged LDA or TNIC concentration in two-way
  fixed-effects panels.
\end{hypothesis}

\begin{hypothesis}[Anisotropic factor covariance beyond isotropic breadth]
  \label{hyp:p4-h3}
  Motivated by \Cref{thm:p4-anisotropic-variance-identity}, the logged affine
  predictor $\log([1, z_i^\top]\widehat\Sigma[1, z_i^\top]^\top)$ from frozen
  rank-$K$ pre-2023 coordinates explains out-of-sample
  $\log\mathrm{Var}_{\mathrm{sys}}$ above a 999-draw within-sector
  permutation null, compared descriptively against isotropic breadth and
  32-topic PCA benchmarks.
\end{hypothesis}

\begin{hypothesis}[Separation of breadth, novelty, and attention]
  \label{hyp:p4-h4}
  Under \Cref{sec:theory-anisotropic}, lagged breadth ($D_{i,t-1}$ and market
  distance), contemporaneous novelty (unbiased linear $\mathrm{MMD}^2_{it}$,
  topic shifts, and TF--IDF cosine novelty), and abnormal reporting attention
  ($\log(1 + N_{\mathrm{art}})$) carry distinct partial slopes in joint
  quarterly two-way fixed-effects panels.
\end{hypothesis}

Cross-sectional regressions estimate
\begin{equation}
  y_i = \alpha + \beta^\top x_i + \gamma^\top c_i + \delta_{s(i)} + u_i
  \label{eq:p4-cs-spec}
\end{equation}
on $N = \ppvalue{p4-md-n-firms}$ firms with HC3 standard errors (never
entering $W_i$, $L_i$, and $R_i$ simultaneously on the matched market draw).
Every Wald restriction pairs its HC3 $F$ statistic with its HC3 $F$-reference
$p_F$ (a degrees-of-freedom reference adjustment rather than asymptotic
$\chi^2$), paired $R^2$ differences use a 1,000-draw 21-day time-block
bootstrap, and explored functional forms ($\mathrm{raw}$, $\sqrt{\cdot}$,
$\log$) are checked under Holm--Bonferroni multiplicity correction, Cook's
distance, and leave-one-firm-out ranges.
Within-firm quarterly and annual panels estimate
\begin{equation}
  \log\mathrm{RV}_{it}^{(m)}
  = \alpha_i + \tau_t + \rho\,\log\mathrm{RV}_{i,t-1}^{(m)}
  + \beta^\top X_{i,t-1} + \theta^\top Z_{it}
  + \gamma^\top C_{it} + \varepsilon_{it},
  \label{eq:p4-panel-spec}
\end{equation}
summarizing \citet[CGM]{cameron_gelbach_miller_2011}, firm-clustered, and
\citet{driscoll_kraay_1998} (lag~4 quarterly) standard errors conservatively
via $t_{\max} = \hat{b} / \max(\mathrm{SE}_{\mathrm{CGM}},
\mathrm{SE}_{\mathrm{firm}}, \mathrm{SE}_{\mathrm{DK}})$ and small-$T$
$p$-values.
To separate timing from look-ahead, we distinguish contemporaneous from
strictly lagged $\log(1 + N_{i,t-1})$ and trading-volume controls, pair them
with placebo leads, check \citet{dhaene_jochmans_2015} half-panel jackknife
bias, and report $\mathrm{ICC}_1$ and split-half Spearman--Brown reliabilities.
To test \Cref{thm:p4-hhi-nesting} directly, we decompose frozen 32-topic LDA
shares across all \ppnum[0]{p4-md-lda-ndocs} pre-2023 captures into
$G_{\mathrm{orth}} = \frac{\pi}{2}(1 - \mathrm{HHI})$ and $G_{\mathrm{rel}} =
\sum_{a \neq b} p_{ia} p_{ib}(\theta_{ab} - \pi / 2)$, and in
\Cref{hyp:p4-h3} keep $W_{1,g}$ principal coordinates, frozen 2022
peer-operator factors \citep{gawronsky_psf_2026}, and hemisphere Gram features
distinct.

\section{Empirical Results}\label{sec:results}

\subsection{Internal breadth and residual
risk}\label{sec:results-diversification}

Across firms, wider pre-2023 news breadth predicts lower 2023--2026 FF5+MOM
residual variance (\Cref{tab:p4-rev-breadth}, Panel~A; supplementary regressions
sit in \Cref{sec:p4-core-diagnostics}).
Pairwise geodesic breadth $G_i$, median angular spread $D_i$, and chordal
dispersion $1 - \lVert \bar{x}_i \rVert^2$ built from the Euclidean mean
resultant length correlate almost perfectly ($r = 0.9998$ between $G_i$ and
chordal dispersion in \Cref{tab:p4-rev-breadth}, Panel~A) and deliver virtually
identical slopes, confirming empirically that breadth operates through the
arcsine kernel mean embedding rather than optimal transport.
A one-standard-deviation wider pre-2023 news cloud ($D_i$) is associated with
\ppnum[1]{p4-scale-oos-mad-1sd-idio-pct}\% lower out-of-sample residual variance
(HC3 $t = \ppnum[2]{p4-div-oos-q-madmed-idio-t}$; \Cref{prop:p4-mad-variance-bounds}),
matching full-sample gradients reported in \Cref{tab:p4-rev-breadth}.

Linear variance decompositions localize this cross-sectional gradient almost
entirely to firm-specific residual variance rather than common factor variance
(\Cref{tab:p4-variance-level-decomp}), matching \Cref{sec:theory}'s prediction
that activity breadth diversifies division-specific shocks while leaving
aggregate macro risk intact.
The negative breadth slope persists after controlling jointly for sector fixed
effects, pre-2023 log dollar trading volume, and frozen 32-topic LDA entropy
($t = \ppnum[2]{p4-bench-j-mad-dvol-lda-sec-t}$, $p =
\ppnum[4]{p4-bench-j-mad-dvol-lda-sec-p}$; \Cref{hyp:p4-h2}), as well as
against \citet{glasserman_mamaysky_2019} 4-gram text-complexity benchmarks ($t =
\ppnum[2]{p4-gm19-idio-full-g-t}$; \Cref{tab:p4-core-diagnostics-summary}),
whereas the smaller annual Hoberg--Phillips TNIC overlap
(\ppvalue{p4-h2-hp-n-firms} firms) leaves both measures imprecise
(\Cref{tab:p4-generalization}).
Because article spread mixes coverage of distinct corporate activities with
disagreement across accounts of the same story---and investor disagreement
raises rather than lowers return volatility
\citep{carlin_longstaff_matoba_2014}---the negative cross-sectional slope favors
corporate diversification over reporting disagreement.
Decomposing total spread directly into within-story disagreement and
between-story activity breadth is left for future work.

\begin{table}[tbp]
\centering\scriptsize
\caption[Internal breadth, topic relatedness, and within-firm timing]{Internal breadth comparisons and compact within-firm timing. Panel~A reports unstandardized refitted OOS slopes $\hat b$ (HC3 $t$, $R^2$) from pre-2023 Qwen3-8B clouds ($k=128$, $N=100$) onto 2023--2026 returns; 32-LDA relatedness decomposes frozen topic shares into $G_{\mathrm{orth}}$ and $G_{\mathrm{rel}}$ (controlled row adds sector FE, ADR, and $\log$ dollar volume; full table in \Cref{tab:p4-rev-app-topics}). Panel~B reports raw slopes per radian with $t_{\max} = \hat b / \max(\mathrm{SE}_{\mathrm{CGM}}, \mathrm{SE}_{\mathrm{firm}}, \mathrm{SE}_{\mathrm{DK}})$ in parentheses for quarterly ($\Delta_4$, $N=3{,}700 / 3{,}400 / 3{,}000$) and annual ($\Delta_1$, $N=800 / 800 / 700$) panels, controlling for contemporaneous $\log(1+N_{i,t})$ (or its difference) and omitting contemporaneous trading volume (full FE/SE/reverse grid in \Cref{tab:p4-rev-app-timing-icc}).}
\label{tab:p4-rev-breadth}
\setlength{\tabcolsep}{2.8pt}
\resizebox{\linewidth}{!}{\begin{tabular}{@{}lcccc@{}}
\toprule
\multicolumn{5}{@{}l}{\textbf{Panel A: Cross-sectional breadth, topic relatedness, and cosine exposure (OOS 2023--2026, refitted OLS)}} \\
Predictor & $r(\cdot, G_i)$ & $\log\mathrm{Var}_{\mathrm{tot}}$ & $\log\mathrm{Var}_{\mathrm{idio}}$ & FF5+MOM share \\
\midrule
Pairwise $G_i$ (V-stat) & 1.0000 & $-$1.83 ($-$1.57, 1.8\%) & $-$2.75 ($-$2.38, 4.1\%) & $+$0.65 ($+$1.86, 2.9\%) \\
Pairwise $G_i^{\mathrm{U}}$ (U-stat) & 1.0000 & $-$1.81 ($-$1.57, 1.8\%) & $-$2.73 ($-$2.38, 4.1\%) & $+$0.64 ($+$1.86, 2.9\%) \\
Median angular MAD $D_i$ & 0.9990 & $-$1.80 ($-$1.63, 1.9\%) & $-$2.65 ($-$2.43, 4.0\%) & $+$0.59 ($+$1.72, 2.6\%) \\
Fr\'echet RMS spread & 0.9987 & $-$1.86 ($-$1.64, 1.9\%) & $-$2.69 ($-$2.41, 4.0\%) & $+$0.58 ($+$1.67, 2.4\%) \\
Chordal $1 - \|\bar x_i\|^2$ & 0.9998 & $-$1.98 ($-$1.59, 1.8\%) & $-$2.93 ($-$2.39, 4.0\%) & $+$0.67 ($+$1.79, 2.7\%) \\
32-LDA $G_{\mathrm{orth}} = \frac{\pi}{2}(1-\mathrm{HHI})$ & $+$0.546 & $-$0.52 ($-$0.40, 0.5\%) & $-$1.31 ($-$1.31, 3.1\%) & $+$0.53 ($+$2.44, 6.5\%) \\
32-LDA $G_{\mathrm{rel}}$ ($+$ $G_{\mathrm{orth}}$) & $-$0.538 & $+$3.42 ($+$1.14, 1.9\%) & $+$3.55 ($+$1.35, 4.6\%) & $+$0.03 ($+$0.04, 6.5\%) \\
32-LDA $G_{\mathrm{rel}}$ ($+$ $G_{\mathrm{orth}}$, ctrls.) & $-$0.538 & $+$4.32 ($+$1.21, 30.7\%) & $+$1.51 ($+$0.39, 35.7\%) & $+$1.82 ($+$2.81, 56.7\%) \\
Pooled cosine $\cos(\bar x_i, \bar x_M)$ & --- & --- & $-$3.42 ($-$4.43, 11.2\%) & $+$1.38 ($+$3.86, 23.6\%) \\
Hemisphere $\cos_{\mathcal{H}}(b_i, b_M)$ & --- & --- & $-$3.37 ($-$4.40, 11.2\%) & $+$1.37 ($+$3.92, 23.9\%) \\
\midrule
\multicolumn{5}{@{}l}{\textbf{Panel B: Within-firm timing on $\log\mathrm{RV}^{\mathrm{FF}}$ (Firm $+$ Sector$\times$Period FE; conservative $t_{\max}$)}} \\
Measure \& freq. & Lagged level (w/ LDV) & Contemp.\ $\Delta$ & Forward $\Delta$ & $\mathrm{ICC}_1$ \\
\midrule
Quarterly $G_i^{\mathrm{U}}$ & $-$0.75 ($-$2.27) & $-$1.85 ($-$3.76) & $+$0.06 ($+$0.12) & 0.704 \\
Quarterly $L_i$ (EW) & $+$1.05 ($+$1.30) & $+$1.27 ($+$1.16) & $+$1.41 ($+$1.16) & 0.752 \\
Annual $G_i^{\mathrm{U}}$ & $-$2.04 ($-$2.58) & $+$0.44 ($+$0.56) & $-$1.81 ($-$1.76) & 0.788 \\
Annual $L_i$ (EW) & $+$6.32 ($+$2.56) & $-$4.46 ($-$1.94) & $+$7.64 ($+$2.28) & 0.855 \\
\bottomrule
\end{tabular}}
\end{table}

Decomposing frozen 32-topic LDA shares across pre-2023 articles tests
\Cref{thm:p4-hhi-nesting} directly by splitting breadth into an orthogonal
Herfindahl term and a pairwise topic-relatedness adjustment
(\Cref{tab:p4-rev-breadth}, Panel~A; \Cref{tab:p4-rev-app-topics}).
Because topic centroids sit inside an acute cone (mean off-diagonal angle
\ppnum[3]{p4-md-lda-angle-mean} radians versus $\pi / 2$), pairwise relatedness
heavily offsets raw concentration.
Once sector fixed effects, the foreign-listing indicator, and dollar volume
enter, topic relatedness loads positively on FF5+MOM systematic variance share
($\hat{b} = \ppnum[3]{p4-md-lda-grel-ctrl-sh-beta}$, $t =
\ppnum[2]{p4-md-lda-grel-ctrl-sh-t}$), confirming that pairwise angles capture
risk structure missed by orthogonal counts.

Within firms, news breadth is highly persistent ($\mathrm{ICC}_1 =
  \ppnum[3]{p4-md-icc-q-gu}$ quarterly and $\ppnum[3]{p4-md-icc-y-gu}$ annually;
\Cref{tab:p4-rev-breadth}, Panel~B), leaving limited within-firm variation
relative to permanent cross-firm differences.
In quarterly two-way fixed-effects tests of \Cref{hyp:p4-h4}
(\Cref{tab:p4-breadth-innovation}, \Cref{fig:p4-anisotropy-channels}, Panel~B),
contemporaneous abnormal news volume (\citealp{bali_unusual_2018}; $t =
\ppnum[2]{p4-h4-ff-bbst-t}$) and coverage-centroid shifts track residual
volatility positively while lagged breadth stays near zero.
Four-gram complexity controls likewise sit near zero alongside centroid shifts
(\Cref{tab:p4-core-diagnostics-summary}).

Reconciling lagged quarterly specifications shows that within-firm breadth
slopes depend materially on control timing rather than providing causal proof
(\Cref{tab:p4-app-timing-bias-summary}; \Cref{tab:p4-rev-app-vstat-panel},
Panel~A).
Conditioning on contemporaneous trading volume and contemporaneous article
counts attenuates lagged quarterly breadth to insignificance ($t =
\ppnum[2]{p4-md-r1-vol-base-tcgm}$).
Replacing those contemporaneous controls with strictly lagged trading volume,
lagged article counts, and lagged volatility yields negative slopes on both
sampled ($t_{\max} = \ppnum[2]{p4-md-r1-vol-drawn-c-ldv-t}$) and complete
($t_{\max} = \ppnum[2]{p4-md-r1-vol-comp-c-ldv-t}$) clouds, with placebo leads
turning null once current volatility and lagged volume enter.
Because the sign and significance hinge on whether contemporaneous market
activity is held fixed, the lagged panel documents control-timing sensitivity
rather than causal identification of corporate diversification.

Contemporaneous four-quarter changes reinforce this caution
(\Cref{tab:p4-contemp-dispersion-vol}; \Cref{tab:p4-rev-app-vstat-panel},
Panel~B).
Univariately, four-quarter breadth changes move inversely with four-quarter
changes in FF5+MOM residual variance ($t = \ppnum[2]{p4-md-rec-4q-t}$ with
article-count controls and null Granger leads).
Once contemporaneous four-quarter changes in the firm's average angle to the
market enter jointly alongside article-count controls, however, that
market-angle shift loads strongly negative ($t_{\max} =
\ppnum[2]{p4-md-r1-d4-comp-sq-a-t}$) and absorbs the breadth slope ($t_{\max} =
  \ppnum[2]{p4-md-r1-d4-comp-sq-gu-t}$, turning slightly positive once trading
volume is added in \Cref{tab:p4-rev-app-vstat-panel}, Panel~B).
Short-horizon within-firm breadth co-movement therefore reflects reporting
convergence toward shared macro shocks during turbulent markets rather than
structural scope expansion.
Within-firm market distance $L_i$ likewise exhibits finite-sample self-distance
bias (\Cref{lem:p4-vstat-energy-bias}) and two-way annual feedback once
corrected (\Cref{tab:p4-rev-breadth}, Panel~B;
\Cref{tab:p4-rev-app-vstat-panel}, Panel~C).

\subsection{Market exposure and the composition of
risk}\label{sec:results-anisotropy}

\begin{figure}[tbp]
  \centering
  \import{images/}{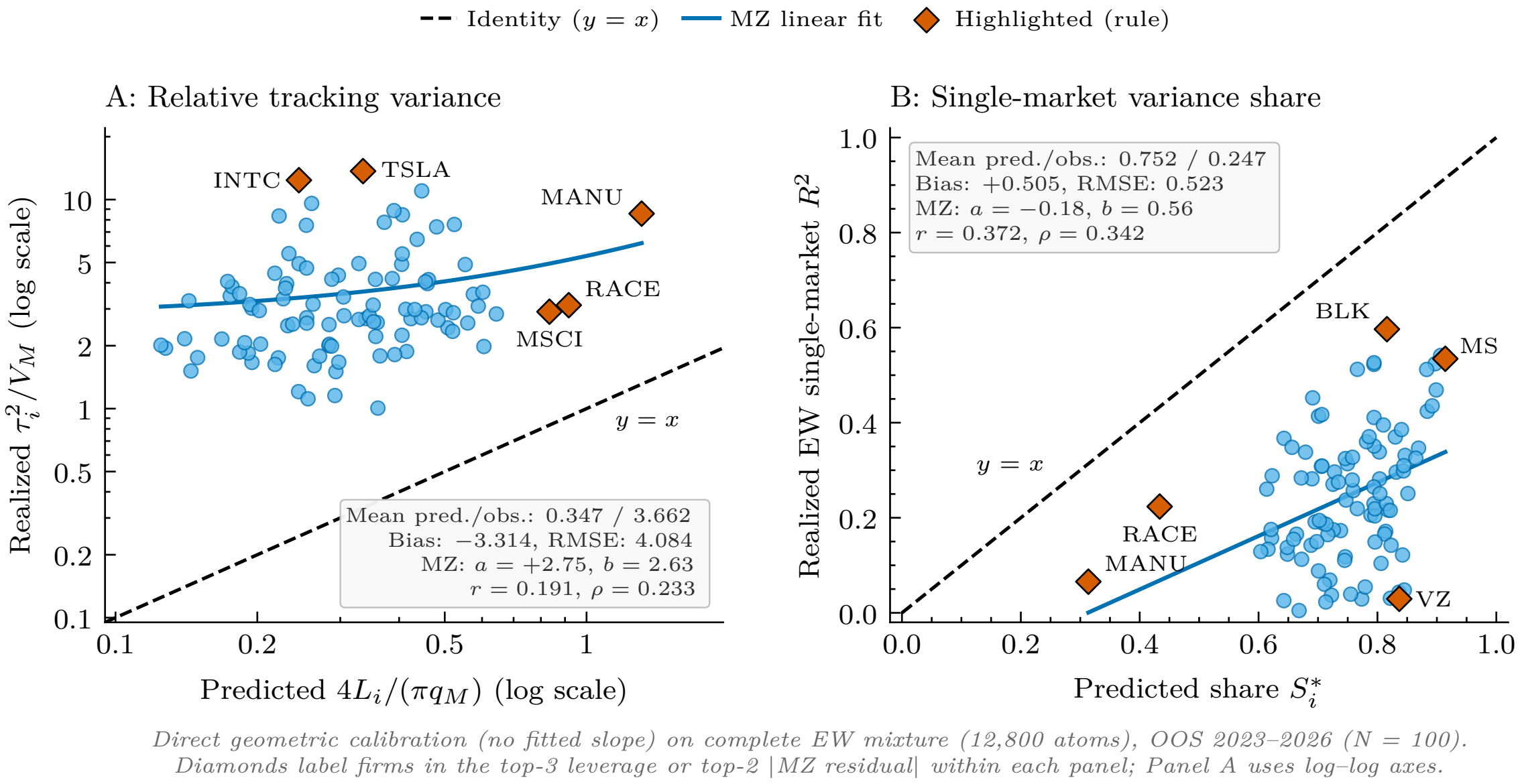}
  \caption[Direct geometric calibration against realized
  single-market outcomes]{%
    Direct geometric calibration (no fitted slope) on the complete
    equal-weighted mixture (\ppnum[0]{p4-md-ew-atoms} atoms) against realized
    2023--2026 equal-weighted single-market outcomes ($N =
    \ppvalue{p4-md-n-firms}$).
    Panel~A plots predicted relative tracking variance $4 L_i / (\pi q_M)$
    against realized $\tau_i^2 / V_M$ on log--log axes; Panel~B plots
    predicted systematic variance share $S_i^*$ against realized
    single-market $R^2$ on linear axes.
    Dashed lines show $y = x$, solid lines show Mincer--Zarnowitz linear fits,
    and diamonds label firms in the union of the top three hat-matrix leverages
  and top two absolute Mincer--Zarnowitz residuals within each panel.}
  \label{fig:p4-market-calibration}
\end{figure}

While internal breadth lowers residual variance, distance from the market shifts
risk from common factors into firm-specific variance.
Direct zero-free-parameter predictions from \Cref{prop:p4-market-projection} on
the complete equal-weighted mixture rank firms positively against realized
2023--2026 single-market outcomes but miss raw risk levels sharply
(\Cref{fig:p4-market-calibration}, \Cref{tab:p4-rev-market-decomp}, Panel~A, and
\Cref{tab:p4-rev-app-calibration}).
Predicted systematic share $S_i^*$ averages
\ppnum[3]{p4-md-cal-hem-share-pred-mean} against realized
\ppnum[3]{p4-md-cal-hem-share-obs-mean}, and relative tracking variance is
similarly understated, yet $S_i^*$ ranks firms positively ($r =
  \ppnum[3]{p4-md-cal-hem-share-r}$, alongside unbiased average beta predictions
in \Cref{tab:p4-rev-market-decomp}).
Acute clustering of Qwen3-8B article embeddings inside a narrow cone inflates
geometric cosine similarity relative to return correlation, creating the level
gap even while preserving cross-sectional ordering.

On Qwen3-8B, simple pooled-vector cosines nearly replicate these hemisphere
predictions (\Cref{tab:p4-rev-app-calibration,tab:p4-app-sensitivity-summary}).
Hemisphere exposure cosine correlates with pooled centroid cosine at $r =
\ppnum[4]{p4-md-cos-corr-h}$, and predicted betas agree even more closely
(\Cref{tab:p4-app-sensitivity-summary}), yielding virtually identical
correlations with realized return outcomes.
The arcsine kernel derivation therefore buys exact closed-form variance
accounting and a clean separation between internal breadth and market position
rather than an empirically distinct proxy on this embedding space.

\begin{figure}[tbp]
  \centering
  \import{images/}{breadth_and_risk_composition\ppfiguresuffix.pgf}
  \caption[Common-variance reallocation and systematic-share control ladder]{%
    Joint risk reallocation and systematic-share control ladder from pre-2023
    Qwen3-8B complete equal-weighted mixtures (\ppnum[0]{p4-md-ew-atoms}
    atoms) to out-of-sample 2023--2026 returns ($N =
      \ppvalue{p4-md-n-firms}$, \ppnum[0]{p4-md-n-test-days} sessions; 95\% HC3
    confidence intervals).
    Panel~A reports joint $(G_i, L_i)$ OLS slopes in scale-free $V / V_M$
    units per radian on equal-weighted single-market total, market, and
    residual variance (satisfying exact adding-up, market plus residual
    equals total), alongside open diamonds marking the theoretical prior at
    $\bar\beta^* = 1$.
    Panel~B reports the percentage-point change in FF5+MOM systematic variance
    share from doubling $L_i$ ($100\,\hat{b}\,\ln 2$, explored proportional
    specification) and model $R^2$ across sequential controls, with the shaded
  bottom rows adding pre-2023 returns.}
  \label{fig:p4-breadth-risk-comp}
\end{figure}

Joint regressions of single-market total, market, and residual variance on
breadth $G_i$ and market gap $L_i$ confirm the one-for-one reallocation of
\Cref{prop:p4-risk-reallocation} (\Cref{fig:p4-breadth-risk-comp}, Panel~A;
\Cref{tab:p4-rev-app-calibration}, Panel~B).
Holding $G_i$ fixed in scale-free variance units, wider $L_i$ lowers market
variance ($\hat{b} = \ppnum[2]{p4-md-addup-sf-sys-l-beta}$, $t =
\ppnum[2]{p4-md-addup-sf-sys-l-t}$), raises residual variance by a matching
positive slope, and leaves total variance indistinguishable from zero ($t =
\ppnum[2]{p4-md-addup-sf-total-l-t}$), while breadth slopes track
\Cref{cor:p4-breadth-angle-statics}.
Formal exclusion and quadratic restriction tests of
\Cref{rem:p4-exclusion-restrictions} (\Cref{tab:p4-rev-app-remark1} for matched
  single-market benchmarks; \Cref{tab:p4-rev-app-restrictions}, Panel~C for
six-factor FF5+MOM) draw a sharp empirical boundary: single-market exclusion
restrictions on total and market variance pass while six-factor systematic
variance rejects single-market restrictions as multi-factor structure enters,
and residual-variance tests strongly reject the zero-intercept level prediction
even though collinearity leaves individual quadratic slopes too imprecise to
pin theoretical magnitudes.

\begin{table}[tbp]
\centering\scriptsize
\caption[Market distance decomposition, controls, and OOS protocols]{Market distance, level-gap decomposition, and prior-return benchmarks distinguishing three evaluation protocols ($N=100$). Panel~A tests direct geometric predictions with no fitted slope against realized EW single-market outcomes. Panel~B refits OLS on 2023--2026 FF5+MOM outcomes; two-regressor rows list slopes in the order named. Panel~C reports the percentage-point change in FF5+MOM share from doubling complete-EW $L_i$ ($100\,\hat b\,\ln 2$, note $\log L_i$ doubling reaches $-7.64$~pp after sector FE, ADR, and $\log$ dollar volume). Panel~D carries the frozen pre-2023 intercept and slope into 2023--2026; raw $R^2_{\mathrm{OOS}}$ is strongly negative because mean FF5+MOM share fell from 46.8\% to 28.8\%.}
\label{tab:p4-rev-market-decomp}
\setlength{\tabcolsep}{2.5pt}
\resizebox{\linewidth}{!}{\begin{tabular}{@{}llcccc@{}}
\toprule
\multicolumn{6}{@{}l}{\textbf{Panel A: Direct geometric calibration (no fitted slope; EW single-market outcomes)}} \\
Target & Protocol & Mean pred./obs. & Bias (RMSE) & MZ slope & $r$ / $\rho$ \\
\midrule
Market beta $\beta_i^*$ & Direct & 1.000 / 1.000 & $+$0.000 (RMSE 0.456) & 1.33 & 0.195 / 0.226 \\
Single-market share $S_i^*$ & Direct & 0.752 / 0.247 & $+$0.505 (RMSE 0.523) & 0.56 & 0.372 / 0.342 \\
Rel.\ tracking var.\ $4L_i/(\pi q_M)$ & Direct & 0.347 / 3.662 & $-$3.314 (RMSE 4.084) & 2.63 & 0.191 / 0.233 \\
\midrule
\multicolumn{6}{@{}l}{\textbf{Panel B: Refitted 2023--2026 cross-section (FF5+MOM outcomes; HC3 $t$ in parentheses)}} \\
Specification & Protocol & $\log\mathrm{Var}_{\mathrm{idio}}$ $\hat b$ ($t$) & $R^2$ & Share $\hat b$ ($t$) & $R^2$ (note) \\
\midrule
$W_i$ (128/200) & Refitted & $+$5.00 ($+$2.23) & 5.27\% & $-$2.94 ($-$4.58) & 23.48\% (128/200) \\
$L_i^{\mathrm{samp}}$ & Refitted & $+$9.25 ($+$4.34) & 9.85\% & $-$3.76 ($-$3.69) & 21.00\% (128/200) \\
$R_i^{\mathrm{samp}}$ & Refitted & $-$0.12 ($-$0.04) & 0.00\% & $-$1.89 ($-$2.32) & 4.55\% (128/200) \\
$L_i^{\mathrm{samp}}, R_i^{\mathrm{samp}}$ & Refitted & $+$9.25 ($+$4.26); $+$0.02 ($+$0.01) & 9.85\% & $-$3.78 ($-$3.15); $-$1.95 ($-$2.82) & 25.82\% (joint) \\
$D_i, W_i$ & Refitted & $-$2.58 ($-$2.73); $+$4.90 ($+$2.53) & 9.10\% & $+$0.55 ($+$1.70); $-$2.92 ($-$3.78) & 25.72\% (joint) \\
$L_i$ (EW 12,800) & Refitted & $+$9.38 ($+$4.45) & 10.48\% & $-$3.57 ($-$3.90) & 19.62\% (EW) \\
$\log L_i$ (EW 12,800) & Refitted & $+$0.45 ($+$4.30) & 12.09\% & $-$0.19 ($-$5.86) & 26.15\% (EW) \\
ChronoBERT $L_i$ (EW) & Refitted & $+$30.49 ($+$2.00) & 4.70\% & $-$9.46 ($-$2.74) & 5.84\% (PIT) \\
ChronoBERT $\log L_i$ (EW) & Refitted & $+$0.27 ($+$2.58) & 6.02\% & $-$0.07 ($-$2.71) & 5.55\% (PIT) \\
\midrule
\multicolumn{6}{@{}l}{\textbf{Panel C: $\log L_i$ (EW) doubling effect on FF5+MOM share across nested controls}} \\
Controls & Protocol & $100\,\hat b\,\ln 2$ & 95\% HC3 CI (pp) & $t_{\mathrm{HC3}}$ & $R^2$ (adj.) \\
\midrule
Uncontrolled & Refitted & $-$12.87 pp & [$-$17.22, $-$8.51] & $-$5.86 & 26.2\% (adj.\ 25.4\%) \\
$+$ Sector FE & Refitted & $-$12.18 pp & [$-$16.48, $-$7.87] & $-$5.62 & 51.9\% (adj.\ 47.0\%) \\
$+$ ADR & Refitted & $-$9.37 pp & [$-$14.10, $-$4.63] & $-$3.93 & 57.0\% (adj.\ 52.2\%) \\
$+$ $\log$ dollar volume & Refitted & $-$7.64 pp & [$-$12.71, $-$2.57] & $-$2.99 & 59.7\% (adj.\ 54.6\%) \\
$+$ Prior FF5+MOM share & Refitted & $-$3.46 pp & [$-$7.48, $+$0.55] & $-$1.72 & 72.3\% (adj.\ 68.5\%) \\
$+$ Prior share $+$ prior $\beta_{\mathrm{mkt}}$ & Refitted & $-$6.08 pp & [$-$9.64, $-$2.51] & $-$3.39 & 83.9\% (adj.\ 81.5\%) \\
\midrule
\multicolumn{6}{@{}l}{\textbf{Panel D: Frozen-slope OOS on FF5+MOM share (fit $\le$ 2022, applied to 2023--2026)}} \\
Predictor & Protocol & Train $R^2$ & Raw $R^2_{\mathrm{OOS}}$ & vs.\ train mean & Demeaned $R^2_{\mathrm{OOS}}$ \\
\midrule
$W_i$ (128/200) & Frozen & 20.1\% & $-$102.2\% & $+$10.2\% & $+$23.1\% \\
$L_i^{\mathrm{samp}}$ (128/200) & Frozen & 18.9\% & $-$104.5\% & $+$9.2\% & $+$20.7\% \\
$L_i$ (EW 12,800) & Frozen & 18.2\% & $-$105.8\% & $+$8.6\% & $+$19.4\% \\
$\log L_i$ (EW 12,800) & Frozen & 24.6\% & $-$99.3\% & $+$11.5\% & $+$25.9\% \\
Prior $\beta_{\mathrm{mkt}}$ (pre-2023) & Frozen & 23.0\% & $-$80.4\% & $+$19.9\% & $+$44.8\% \\
\bottomrule
\end{tabular}}
\end{table}

Splitting market distance $W_i$ into the kernel level gap $L_i$ and the
optimal-transport matching remainder $R_i$ confirms empirically that the
mean-embedding gap---not optimal transport---drives firm-specific risk
(\Cref{tab:p4-rev-market-decomp}, Panel~B;
\Cref{tab:p4-rev-app-restrictions,tab:p4-rev-app-restrictions-boot}).
On out-of-sample FF5+MOM residual variance, the matching remainder $R_i$ sits
at zero ($t = \ppnum[2]{p4-md-mp-idio-rsamp-t}$), equality of the $L_i$ and
$R_i$ slopes is rejected ($p = \ppnum[4]{p4-md-mp-idio-wald-eq-p}$), and
complete-mixture $L_i$ raises $R^2$ over raw $W_i$ by
\ppnum[2]{p4-md-boot-idio-lfull-vs-w-pp} percentage points
(\Cref{tab:p4-rev-app-restrictions-boot}).
Across single-market benchmarks, the matching remainder is null out of sample
once breadth and market distance enter jointly, while on FF5+MOM share strong
collinearity between breadth and remainder inflates standard errors without
establishing independent transport power (\Cref{tab:p4-rev-app-remark1},
Panel~C).
We likewise set aside the exploratory difference $W_i - D_i$ despite its
competitive fit because internal breadth cancels algebraically inside it
(\Cref{prop:p4-remainder-and-diff}; \Cref{app:p4-extended-proofs}).

On FF5+MOM systematic variance share, raw $W_i$ loses statistical significance
once sector, foreign-listing, and dollar-volume controls enter, whereas the
logarithmic level gap $\log L_i$ retains a large cross-sectional gradient
(\Cref{fig:p4-breadth-risk-comp}, Panel~B; \Cref{tab:p4-rev-market-decomp},
Panel~C).
In refitted 2023--2026 regressions, doubling $L_i$ lowers systematic variance
share by
\num[round-mode=places,round-precision=2]{\fpeval{abs(\ppvalue{p4-md-lad-s0-pp})}}
percentage points uncontrolled and
\num[round-mode=places,round-precision=2]{\fpeval{abs(\ppvalue{p4-md-lad-s3-pp})}}
percentage points after sector, foreign-listing, and dollar-volume controls
($t = \ppnum[2]{p4-md-lad-s3-t}$).

Functional-form, reference-center, and benchmark checks confirm that outliers
and transport-order choices do not drive these slopes.
Taking logarithms eliminates right-tail leverage from niche issuers such as
MANU, RACE, and MSCI, lowering maximum Cook's distance from
\ppnum[3]{p4-md-infl-raw-max-cook} to \ppnum[3]{p4-md-infl-log-max-cook} without
dropping any firm (\Cref{tab:p4-rev-app-funcform}), and
\ppvalue{p4-md-r1-holm-n-h18} of \ppvalue{p4-md-r1-holm-n-total} functional-form
tests survive Holm--Bonferroni multiplicity correction
(\Cref{tab:p4-rev-app-vstat-panel}, Panel~E).
Crossing reference centers with transport orders shows that measuring distance
against the pooled market cloud rather than a point centroid governs fit while
switching between $W_1$ and $W_2$ changes $R^2$ minimally
(\Cref{tab:p4-rev-app-transport-center}), and comparable $\log L_i$ share
gradients hold under CAPM, leave-one-out equal-weighted, leave-one-out
dollar-volume, and domestic-only benchmarks (\Cref{tab:p4-rev-app-factors}).

\subsection{Prior returns, unequal variances, and encoder
sensitivity}\label{sec:results-history}

For seasoned equities with return histories, historical return variance remains
the primary benchmark for cross-sectional variance levels
(\Cref{tab:p4-rev-market-decomp}, Panels~C--D;
\Cref{tab:p4-rev-app-calibration}).
Pre-2023 residual variance alone explains
\ppnum[1]{p4-bench-tridio-idio-r2-pct}\% of 2023--2026
$\log\mathrm{Var}_{\mathrm{idio}}$ and subsumes both pre-2023 breadth ($p =
\ppnum[4]{p4-bench-j-mad-tridio-p}$) and $\log L_i$ ($t =
\ppnum[2]{p4-md-lad-idio-s4-t}$).
On the matched single-market benchmark, pre-2023 realized moments likewise
outperform direct text predictions for 2023--2026 beta, systematic share, and
tracking variance (\Cref{tab:p4-rev-app-calibration}).

On FF5+MOM systematic variance share, pre-2023 market gap adds incremental
information in refitted 2023--2026 regressions, though the partial slope moves
non-monotonically as prior-return controls enter
(\Cref{tab:p4-rev-market-decomp}, Panel~C).
Adding prior systematic share alongside sector, foreign-listing, and
dollar-volume controls attenuates the doubling effect of $L_i$ to
\ppnum[2]{p4-md-lad-s4-pp} percentage points (95\% CI
  $[\ppnum[2]{p4-md-lad-s4-cilo}, +\ppnum[2]{p4-md-lad-s4-cihi}]$, spanning
zero).
Once pre-2023 market beta enters as well, the slope jumps back to
\ppnum[2]{p4-md-lad-s5-pp} percentage points (95\% CI
$[\ppnum[2]{p4-md-lad-s5-cilo}, \ppnum[2]{p4-md-lad-s5-cihi}]$), showing that
the full-control estimate reflects a conditional contrast at fixed prior beta
rather than a monotonic attenuation check.

Distinguishing these refitted regressions from true frozen-slope forecasts
separates cross-sectional ranking from level prediction
(\Cref{tab:p4-rev-market-decomp}, Panel~D).
Carrying 2016--2022 parameters unrefitted into 2023--2026 preserves
cross-sectional ranking once period means are removed, with demeaned
$R^2_{\mathrm{OOS}}$ reaching \ppnum[1]{p4-md-fr-share-loglfull-dm-pct}\% for
$\log L_i$.
Without demeaning, however, raw $R^2_{\mathrm{OOS}}$ turns strongly negative
(\ppnum[1]{p4-md-fr-share-loglfull-raw-pct}\%) because average FF5+MOM
systematic share dropped from \ppnum[3]{p4-md-rec-share-train-mean} in
2016--2022 to \ppnum[3]{p4-md-rec-share-test-mean} in 2023--2026, confirming
that frozen news slopes capture relative rankings but miss aggregate shifts in
average risk shares.

Allowing unequal shock variances (\Cref{thm:p4-anisotropic-variance-identity},
  \Cref{hyp:p4-h3}; \Cref{tab:p4-anisotropy} and
\Cref{fig:p4-anisotropy-channels}, Panel~A) recovers systematic variance levels
far better than isotropic breadth.
The logged rank-10 affine predictor built from pre-2023 pairwise $W_{1,g}$
principal coordinates explains \ppnum[1]{p4-sys-oos-w1-k10-aff-r2-pct}\% of
2023--2026 $\log\mathrm{Var}_{\mathrm{sys}}$ (within-sector permutation $p =
\ppnum[3]{p4-sys-oos-w1-k10-aff-null-p}$), far above isotropic breadth at
\ppnum[1]{p4-div-oos-q-hemvar-sys-r2-pct}\% and 32-topic LDA coordinates
(\Cref{tab:p4-anisotropy}).

Unpacking the affine expansion clarifies both the source of this fit and its
limits relative to past returns (\Cref{tab:p4-anisotropy}).
In separate univariate regressions, the linear market-covariance cross-term
accounts for \ppnum[1]{p4-sys-oos-w1-k10-cross-r2-pct}\% in levels whereas the
logged pure quadratic factor-dispersion term explains only
\ppnum[1]{p4-sys-oos-w1-k10-psf-r2-pct}\% (a separate 12-month 2022 check using
the peer-operator basis of \citealp{gawronsky_psf_2026} yields a similar fit).
Pre-2023 systematic variance and prior market beta subsume the news predictor on
variance levels, though pairing it with prior share raises systematic-share fit
to \ppnum[1]{p4-bench-j-w1aff-trshare-r2-pct}\%.

Cross-sectional breadth results exhibit clear heterogeneity across text
encoders (\Cref{tab:p4-core-diagnostics-summary}; full nine-rung ladder in
\Cref{tab:p4-nine-rung-ablation}).
Negative residual-variance slopes are statistically significant across the Qwen3
family---Qwen3-8B ($t = \ppnum[2]{p4-ab-qwen8b-h1-idio-t}$), Qwen3-4B,
Qwen3-0.6B, and Matryoshka truncations down to 32 dimensions---as well as on a
frozen pre-2023 lexical TF--IDF baseline ($t =
\ppnum[2]{p4-cone-tfidf-pre2023-idio-t}$).
By contrast, the same breadth slope is statistically insignificant for BGE-M3
($t = \ppnum[2]{p4-ab-bgem3-h1-idio-t}$), BGE-large-en-v1.5, and
EmbeddingGemma-300M, showing that empirical breadth detection depends on
representations that preserve angular separation across business activities
rather than compressing articles into a tight cone.

Point-in-time ChronoBERT-2022 (pretrained strictly through
\ppvalue{p4-sys-train-end}) separates pretraining chronology from cone geometry
(\Cref{tab:p4-core-diagnostics-summary,tab:p4-app-sensitivity-summary}).
Because unaligned ChronoBERT-2022 embeddings collapse into a narrow cone, its
raw breadth slope is null ($t = \ppnum[2]{p4-ab-cb-h1-idio-t}$), yet removing
cone anisotropy via all-but-the-top centering or ZCA whitening restores a strong
out-of-sample residual-variance slope ($t =
\ppnum[2]{p4-cone-cb-oos-abtt3-idio-t}$).
Even without whitening, ChronoBERT-2022 preserves market-gap share gradients
and rank-10 anisotropic systematic-variance recovery
(\ppnum[1]{p4-sys-oos-cb-k10-aff-r2-pct}\%; \Cref{tab:p4-rev-market-decomp}),
confirming that pretraining look-ahead does not manufacture the results.

Market-weighting, sampling-stability, and expected-return checks define the
remaining scope (\Cref{tab:p4-app-sensitivity-summary,tab:p4-core-diagnostics-summary};
\Cref{tab:p4-rev-app-seed-size,tab:p4-rev-app-dv-weighted}).
Weighting the market mixture by pre-2023 dollar volume preserves the
leave-one-out market-gap share gradient ($t =
\ppnum[2]{p4-md-bm-loodv-share-logldv-t}$) while attenuating residual-variance
slopes as concentrated weights raise own-shock market shares; across five seeds
and cloud sizes $k \in \{64, 128, 256\}$, minimum cross-firm correlations exceed
\ppnum[3]{p4-md-seed-lfull-r-min} for $L_i$.
Expected-return tests yield mixed, design-dependent estimates---breadth-sorted
quintile spreads switch sign between pre-2023 out-of-sample portfolios
($+\ppnum[2]{p4-alpha-oos-ls-ann}\%$, $p = \ppnum[4]{p4-alpha-oos-ls-p}$) and
annual rebalancing (\Cref{tab:p4-core-diagnostics-summary})---establishing
second-moment variance composition rather than expected-return alpha as the
consistent empirical signal.

\section{Conclusion}\label{sec:conclusion}

An aircraft-engine manufacturer choosing between an aircraft-seat supplier and
a hospital-equipment supplier faces two equal-weight acquisitions that look
identical to any index based only on division shares.
Representing a firm as a distribution of activities on the unit sphere explains
why shareholders experience the two deals differently.
Internal breadth, the average angular separation among a firm's own activities,
governs total variance reduction when divisions face distinct shocks; market
distance, the separation between the firm and the market mixture, shifts
modeled risk one-for-one between systematic and firm-specific variance at fixed
breadth.
Buying seats leaves both divisions exposed to canceled jet orders, whereas
buying hospital equipment separates the order book, lowers total variance, and
leaves common credit risk with a larger share of what remains.

Across \ppvalue{p4-md-n-firms} U.S.-listed equities over 2016--2026, news
geometry recovers both channels in cross-sectional ordering.
Wider internal breadth predicts lower idiosyncratic variance in and out of
sample alongside sector, volume, and topic controls under Qwen3 and TF--IDF
representations, with a one-standard-deviation wider geodesic mean absolute
deviation corresponding to
\num[round-mode=places,round-precision=0]{\fpeval{abs(\ppvalue{p4-scale-oos-mad-1sd-idio-pct})}}\%
lower 2023--2026 idiosyncratic variance in refitted cross-sectional regressions.
Within firms, breadth slopes are sensitive to control timing---negative under
strictly lagged controls yet attenuated under contemporaneous volume
controls---and contemporaneous four-quarter breadth changes are absorbed by
firm-to-market reporting convergence during turbulent markets.
Past residual variance explains \ppnum[1]{p4-bench-tridio-idio-r2-pct}\% of the
variation in later log residual variance across firms, so news adds most by
locating the source of risk.
Moving further from the market center shifts risk from common factors into
idiosyncratic variance: in 2023--2026 refits, doubling the news-implied
tracking gap $L_i$ lowers FF5+MOM factor share by
\num[round-mode=places,round-precision=2]{\fpeval{abs(\ppvalue{p4-md-lad-s0-pp})}}
percentage points uncontrolled,
\num[round-mode=places,round-precision=2]{\fpeval{abs(\ppvalue{p4-md-lad-s3-pp})}}
points with sector, foreign-listing, and dollar-volume controls,
\num[round-mode=places,round-precision=2]{\fpeval{abs(\ppvalue{p4-md-lad-s4-pp})}}
points (95\% interval spanning zero) once prior factor share enters, and
\num[round-mode=places,round-precision=2]{\fpeval{abs(\ppvalue{p4-md-lad-s5-pp})}}
points (95\% interval
$[\ppnum[2]{p4-md-lad-s5-cilo}, \ppnum[2]{p4-md-lad-s5-cihi}]$) once prior
market beta enters as well.
Allowing unequal factor variances raises refitted 2023--2026 recovery of log
systematic variance to \ppnum[1]{p4-sys-oos-w1-k10-aff-r2-pct}\% using $W_{1,g}$
distance principal coordinates, driven by the linear market-covariance
cross-term (\ppnum[1]{p4-sys-oos-w1-k10-cross-r2-pct}\% alone in levels versus
\ppnum[1]{p4-sys-oos-w1-k10-psf-r2-pct}\% for the pure quadratic term).

Four boundaries qualify these estimates.
First, because language-model embeddings cluster inside an acute cone, direct
scale-free predictions miss raw variance levels (rejecting the zero
  residual-variance intercept in \Cref{tab:p4-rev-app-remark1} even where
collinear slope tests remain imprecise), and frozen 2016--2022 slopes preserve
cross-sectional rankings while missing the post-2022 shift in average factor
shares.
Second, within-firm panel slopes are sensitive to control timing and short-run
reporting convergence rather than establishing causal diversification, and
cross-sectional breadth slopes are encoder-dependent (significant under Qwen3,
  TF--IDF, and whitened ChronoBERT, but insignificant under BGE and
EmbeddingGemma).
Third, for seasoned equities with long return histories, past return variances
still dominate cross-sectional variance levels and subsume news breadth,
leaving news most valuable for systematic share and for firms or divisions
without market prices.
Fourth, firm-level accounting controls---size, leverage, and Compustat segment
Herfindahl indices \citep{berger_ofek_1995}---as well as quasi-experimental
M\&A and spin-off event studies lie outside this pinned dataset and remain
priority extensions.

Both acquisitions add a second division, yet only selling to hospitals
separates the order book, and in either merger shareholders continue to bear
the cost of credit.

\ifdefined\ppEssayPrefix\else
\section*{Data availability and declarations}

\ifdefined\ppanonymous
Firm news records come from a pinned public financial-news corpus release, daily
adjusted prices from Yahoo Finance \citep{yahoo_finance_historical_2026} via
\texttt{yfinance} \citep{aroussi_yfinance_2026}, primary embeddings from
Qwen3-Embedding-8B \citep{qwen3_embedding_2025}, and pretraining-cutoff checks
from ChronoBERT \citep{he_chronobert_2025}.
Persistent DOIs and repository links for the corpus, replication
code, and Lean~4
proofs identify the authors and are withheld from this anonymized manuscript.
\else
Firm news records come from the pinned CCFinance release on Hugging
Face\footnote{\url{https://huggingface.co/datasets/marcusinthesky/CCFinance}}
\citep{gawronsky_ccfinance_2026,ccfinance_release_2026}, built with CCFinance
software \citep{gawronsky_ccfinance_software_2026}.
Daily adjusted prices come from Yahoo Finance
\citep{yahoo_finance_historical_2026} via \texttt{yfinance}
\citep{aroussi_yfinance_2026}, primary embeddings from Qwen3-Embedding-8B
\citep{qwen3_embedding_2025}, and pretraining-cutoff checks from ChronoBERT
\citep{he_chronobert_2025}.
Replication code, Lean~4 proofs, and versioned supplementary material are
archived at \url{https://doi.org/10.5281/zenodo.22689255}
\citep{gawronsky_pricing_perspective_2026} alongside \texttt{statadic}
\citep{gawronsky_statadic_2026}. All core proofs and diagnostic appendices
accompany this manuscript.
\fi
The authors received no funding and declare no conflict of interest.
\fi

\bibliographystyle{plainnat}
\bibliography{refs}

\clearpage
\appendix
\section{Core proofs}
\label{app:p4-core-proofs}

This section records the Hilbert-space exposure construction and proofs of the
core results in \Cref{sec:theory} together with the pointwise $V$-versus-$U$
energy-bias lemma; worked examples, repositioning Lipschitz bounds, analytic
sampling remarks, the spherical ANOVA identity, and the anisotropic scale
bridge sit in \Cref{app:p4-extended-proofs}.

\subsection{Hilbert exposure setup and internal diversification proofs}
\label{app:p4-hilbert-bias}

For a finite-support activity law $P = \sum_{a \in A} p_a \delta_{x_a}$ on
$S^{d-1} \subset \mathbb{R}^d$ and $Z \sim \mathcal{N}(0, I_d)$, define the
hemisphere threshold map $\Phi(x)(Z) := \operatorname{sign}(x^\top Z) \in
L^2(P_Z)$ ($P_Z$-a.e.) and pooled loading
\begin{equation}
  b(P) = \sum_{a \in A} p_a \Phi(x_a) = \int_{S^{d-1}} \Phi(x)\, dP(x)
  \label{eq:p4-aggregate-exposure}
\end{equation}
in $\mathcal{H}_{\mathrm{hem}} := \overline{\operatorname{span}}\{\Phi(x) : x
\in S^{d-1}\} \subset L^2(P_Z)$.
Two-dimensional Gaussian rotational symmetry gives
$\mathbb{P}(\Phi(x)(Z) \neq \Phi(y)(Z)) = d_g(x, y) / \pi$
\citep{gawronsky_continuous_2026}, hence $\langle \Phi(x), \Phi(y)
\rangle_{\mathcal{H}} = K(x, y) = 1 - \frac{2}{\pi} d_g(x, y) =
\frac{2}{\pi}\arcsin(x^\top y)$ (the arcsine kernel), so $b(P)$ is the
associated kernel mean embedding \citep{gretton2012kernel} and
\begin{equation}
  \lVert \Phi(x) - \Phi(y) \rVert_{\mathcal{H}}^2 = \frac{4}{\pi} d_g(x, y).
  \label{eq:p4-carrier-normalization}
\end{equation}
A scaled isonormal Gaussian process $F$ on $\mathcal{H}_{\mathrm{hem}}$ with
$\operatorname{Cov}(\langle u, F \rangle, \langle v, F \rangle) = \sigma_F^2
\langle u, v \rangle_{\mathcal{H}}$ assigns $r_x = \langle \Phi(x), F \rangle$
with $\operatorname{Var}(r_x) = \sigma_F^2$, $\operatorname{Cov}(r_x, r_y) =
\sigma_F^2 K(x, y)$, $\operatorname{Var}(r_x - r_y) = k\, d_g(x, y)$ ($k =
4\sigma_F^2 / \pi$), and $V_P = \operatorname{Var}(r_P) = \sigma_F^2 \lVert
b(P) \rVert_{\mathcal{H}}^2$.

\begin{proof}[Proof of \Cref{thm:p4-white-f-diversification}]
  Inserting $\operatorname{Var}(r_{x_a}) = \sigma_F^2$ and
  $\operatorname{Var}(r_{x_a} - r_{x_b}) = k\, d_g(x_a, x_b)$ into
  \eqref{eq:p4-polarization-saving} gives $\Delta(P) = \frac{k}{2} G(P)$ and
  $V_P = \sigma_F^2 - \frac{k}{2} G(P) = \sigma_F^2\bigl(1 - \frac{2}{\pi}
  G(P)\bigr) = \sigma_F^2 \lVert b(P) \rVert_{\mathcal{H}}^2$.
\end{proof}

\begin{proof}[Proof of \Cref{thm:p4-hhi-nesting}]
  For any pairwise angles $\theta_{ab} = d_g(x_a, x_b)$ ($\theta_{aa} = 0$),
  writing $\theta_{ab} = \frac{\pi}{2} + (\theta_{ab} - \frac{\pi}{2})$ for $a
  \neq b$ gives $G(P) = \frac{\pi}{2}\bigl(1 - \sum_{a \in A} p_a^2\bigr) +
  \sum_{a \neq b} p_a p_b (\theta_{ab} - \frac{\pi}{2}) = G_{\mathrm{orth}} +
  G_{\mathrm{rel}}$.
  When $\{e_a\}$ are mutually orthogonal, $\theta_{ab} = \frac{\pi}{2}$ for $a
  \neq b$, so $G_{\mathrm{rel}} = 0$ and \Cref{thm:p4-white-f-diversification}
  yields $V_P / \sigma_F^2 = \sum_{a \in A} p_a^2 = \mathrm{HHI}(P)$.
\end{proof}

\begin{proposition}[Pure-play distance and two averages]
  \label{prop:p4-pure-play-averages}
  Under \eqref{eq:p4-hemisphere-kernel} with $\sigma_F^2 > 0$, for any
  finite-support law $P_i$ and any $y \in S^{d-1}$ (not required to lie in
  $\operatorname{supp}(P_i)$), $f_i(y) := W_{1,g}(P_i, \delta_y) =
  A_{P_i, \delta_y} =
  \frac{\pi}{2}\bigl(1 - \beta_y(P_i)\bigr)$.
  Minimizing $f_i(y)$ over $S^{d-1}$ defines geodesic mean absolute deviation
  $D_i := \min_{y \in S^{d-1}} f_i(y)$; averaging over $P_i$ yields pairwise
  breadth $G_i = \sum_a p_{ia} f_i(x_a)$; and averaging over any benchmark $M
  = \sum_b m_b \delta_{y_b}$ yields mean cross-angle $A_i := A_{P_i M} =
  \sum_b m_b f_i(y_b)$.
\end{proposition}

\begin{proof}[Proof of \Cref{prop:p4-pure-play-averages}]
  The sole coupling in $\Pi(P_i, \delta_y)$ is $P_i \otimes \delta_y$ (adding
  $y$ with weight zero if $y \notin \operatorname{supp}(P_i)$), so $f_i(y) =
  W_{1,g}(P_i, \delta_y) = A_{P_i,\delta_y} = \sum_a p_{ia}\, d_g(x_a, y)$.
  Dividing $\operatorname{Cov}(r_i, r_y) = \sigma_F^2\bigl(1 - \frac{2}{\pi}
  f_i(y)\bigr)$ by $\operatorname{Var}(r_y) = \sigma_F^2 > 0$ gives
  $\beta_y(P_i) = 1 - \frac{2}{\pi} f_i(y)$, and continuity on compact
  $S^{d-1}$ guarantees attainment of $D_i = \min_{y \in S^{d-1}} f_i(y)$.
  Symmetry of $d_g$ yields $\sum_b p_{ib} f_i(x_b) = G_i$ and $\sum_b m_b
  f_i(y_b) = A_{P_i M}$.
\end{proof}

\begin{proposition}[Financial tracking-variance decomposition]
  \label{prop:p4-tracking-variance-split}
  Under \eqref{eq:p4-hemisphere-kernel} with $\sigma_F^2 > 0$ ($k =
  4\sigma_F^2 / \pi$), for any finite-support laws $P$ and $Q$ on $S^{d-1}$,
  \begin{equation}
    k W_{PQ}
    = \inf_{\gamma \in \Pi(P, Q)}
    \mathbb{E}_\gamma\bigl[\operatorname{Var}(r_X - r_Y)\bigr]
    = \operatorname{Var}(r_P - r_Q)
    + \inf_{\gamma \in \Pi(P, Q)}
    \mathbb{E}_\gamma\bigl[\operatorname{Var}\bigl((r_X - r_P) - (r_Y -
    r_Q)\bigr)\bigr].
    \label{eq:p4-tracking-split}
  \end{equation}
  Equivalently, $W_{PQ} = L_{PQ} + R_{PQ}$ with $L_{PQ} = \frac{\pi}{4}\lVert
  b(P) - b(Q) \rVert_{\mathcal{H}}^2 \ge 0$, $k L_{PQ} =
  \operatorname{Var}(r_P - r_Q)$, and $R_{PQ} = \frac{\pi}{4}
  W_{2,\mathcal{H}}^2\bigl((\Phi_\# P)_c, (\Phi_\# Q)_c\bigr) \ge 0$.
\end{proposition}

\begin{proof}[Proof of \Cref{prop:p4-tracking-variance-split}]
  By \eqref{eq:p4-carrier-normalization}, $\operatorname{Var}(r_{x_a} -
  r_{y_b}) = k\, d_g(x_a, y_b)$, yielding the first equality of
  \eqref{eq:p4-tracking-split}, while expanding $\lVert b(P) - b(Q)
  \rVert_{\mathcal{H}}^2 = \frac{4}{\pi} L_{PQ}$ gives $L_{PQ} =
  \frac{\pi}{4}\lVert b(P) - b(Q) \rVert_{\mathcal{H}}^2 \ge 0$ and $k L_{PQ}
  = \operatorname{Var}(r_P - r_Q)$.
  For any $\gamma \in \Pi(P, Q)$, expanding $r_{x_a} - r_{y_b} = (r_P - r_Q) +
  [(r_{x_a} - r_P) - (r_{y_b} - r_Q)]$ over the shock gives
  \[
    \sum_{a,b} \gamma_{ab} \operatorname{Var}(r_{x_a} - r_{y_b})
    = \operatorname{Var}(r_P - r_Q)
    + \sum_{a,b} \gamma_{ab} \operatorname{Var}\bigl[(r_{x_a} - r_P) -
    (r_{y_b} - r_Q)\bigr],
  \]
  because the cross-covariance $2\operatorname{Cov}\bigl(r_P - r_Q,\, \sum_{a,b}
  \gamma_{ab}[(r_{x_a} - r_P) - (r_{y_b} - r_Q)]\bigr)$ vanishes by the
  marginal constraints $\sum_b \gamma_{ab} = p_a$ and $\sum_a
  \gamma_{ab} = q_b$.
  Taking the infimum over $\gamma \in \Pi(P, Q)$ establishes
  \eqref{eq:p4-tracking-split}, and dividing by $k > 0$ yields $W_{PQ} =
  L_{PQ} + R_{PQ}$ with $R_{PQ} = \frac{\pi}{4} W_{2,\mathcal{H}}^2\bigl(
  (\Phi_\# P)_c, (\Phi_\# Q)_c\bigr) \ge 0$.
\end{proof}

\begin{corollary}[Hemisphere--Gelbrich MAD specialization]
  \label{cor:p4-hemisphere-gelbrich-mad}
  Under \eqref{eq:p4-hemisphere-kernel} with $\sigma_F^2 > 0$, for any
  finite-support law $P$ and any $c \in S^{d-1}$ with $D_c(P) :=
  \mathbb{E}_{X \sim P}[d_g(X, c)]$, setting $Q = \delta_c$ gives
  $W_{1,g}(P, \delta_c) = D_c(P)$, $L_{P,\delta_c} = D_c(P) - \frac{1}{2}
  G(P)$, $R_{P,\delta_c} = \frac{1}{2} G(P)$, and
  \begin{equation}
    k W_{1,g}(P, \delta_c) = \operatorname{Var}(r_P - r_c) + \Delta(P),
    \qquad
    W_{1,g}(P, \delta_c) = \frac{1}{2}\mathcal{E}_g(P, \delta_c) +
    \frac{1}{2} G(P).
    \label{eq:p4-mad-gelbrich-split}
  \end{equation}
  Over any feasible proxy set $\mathcal{C} \subseteq S^{d-1}$, $c^* \in
  \mathcal{C}$ minimizes equal-dollar tracking variance
  $\operatorname{Var}(r_P - r_c)$ if and only if it minimizes $D_c(P)$.
\end{corollary}

\begin{proof}[Proof of \Cref{cor:p4-hemisphere-gelbrich-mad}]
  For $Q = \delta_c$, the unique coupling $P \otimes \delta_c$ gives
  $W_{1,g}(P, \delta_c) = D_c(P)$, $G(\delta_c) = 0$, $L_{P,\delta_c} = D_c(P)
  - \frac{1}{2} G(P)$, and centered variance $\sum_a p_a \operatorname{Var}(
  r_{x_a} - r_P) = \Delta(P) = \frac{k}{2} G(P)$, yielding
  \eqref{eq:p4-mad-gelbrich-split}.
  Because $k > 0$ and $\Delta(P)$ is independent of $c$, minimizing
  $\operatorname{Var}(r_P - r_c) = k D_c(P) - \Delta(P)$ over $\mathcal{C}
  \subseteq S^{d-1}$ is equivalent to minimizing $D_c(P)$.
\end{proof}

\begin{proposition}[Geodesic MAD variance bounds]
  \label{prop:p4-mad-variance-bounds}
  For any finite-support law $P$ on $S^{d-1}$ and any $\mu \in S^{d-1}$ with
  $D_\mu(P) \le D_{x_a}(P)$ for all $x_a \in \operatorname{supp}(P)$,
  $D_\mu(P) \le G(P) \le 2 D_\mu(P)$.
  Under \eqref{eq:p4-hemisphere-kernel} with $\sigma_F^2 > 0$,
  \begin{equation}
    \sigma_F^2 \max\left\{0,\, 1 - \frac{4 D_\mu(P)}{\pi}\right\}
    \le V_P
    \le \sigma_F^2 \left(1 - \frac{2 D_\mu(P)}{\pi}\right).
    \label{eq:p4-mad-bounds}
  \end{equation}
\end{proposition}

\begin{proof}[Proof of \Cref{prop:p4-mad-variance-bounds}]
  Averaging $d_g(x_a, x_b) \le d_g(x_a, \mu) + d_g(\mu, x_b)$ over $P \otimes
  P$ gives $G(P) \le 2 D_\mu(P)$, while averaging $D_\mu(P) \le D_{x_b}(P)$
  over $x_b \sim P$ gives $D_\mu(P) \le G(P)$; inserting into
  \eqref{eq:p4-white-f-identity} with $V_P \ge 0$ gives
  \eqref{eq:p4-mad-bounds}.
\end{proof}

\begin{corollary}[Acquisition merger saving]
  \label{cor:p4-merger-saving}
  Combining finite-support firms $P$ and $Q$ with weights $w \in [0, 1]$ and
  $1 - w$ forms $P_w := w P + (1 - w) Q$ with modeled variance
  \begin{equation}
    V_{P_w} = w V_P + (1 - w) V_Q - w(1 - w) k L_{PQ}.
    \label{eq:p4-merger-saving}
  \end{equation}
\end{corollary}

\begin{proof}[Proof of \Cref{cor:p4-merger-saving}]
  Applying \eqref{eq:p4-polarization-saving} to $r_{P_w} = w r_P + (1 - w)
  r_Q$ yields $V_{P_w} = w V_P + (1 - w) V_Q - w(1 - w)\operatorname{Var}(r_P
  - r_Q)$ with $\operatorname{Var}(r_P - r_Q) = k L_{PQ}$ by
  \Cref{prop:p4-tracking-variance-split}.
\end{proof}

\begin{proposition}[Orthogonal-list Active Share and energy]
  \label{prop:p4-orthogonal-active-share}
  If $P = \sum_{a \in A} p_a \delta_{e_a}$ and $Q = \sum_{a \in A} q_a
  \delta_{e_a}$ share mutually orthogonal unit vectors $\{e_a\}_{a \in A}
  \subset S^{d-1}$, then
  \begin{equation}
    \frac{2}{\pi} W_{PQ} = \frac{1}{2} \sum_{a \in A} \lvert p_a - q_a \rvert,
    \qquad
    \frac{2}{\pi} \mathcal{E}_g(P, Q) = \sum_{a \in A} (p_a - q_a)^2.
    \label{eq:p4-active-share}
  \end{equation}
\end{proposition}

\begin{proof}[Proof of \Cref{prop:p4-orthogonal-active-share}]
  With $d_g(e_a, e_b) = \frac{\pi}{2}\mathbf{1}\{a \neq b\}$, any $\gamma \in
  \Pi(P, Q)$ has cost $\frac{\pi}{2}(1 - \sum_a \gamma_{aa}) \ge
  \frac{\pi}{2} t$, where $t := \frac{1}{2}\sum_a \lvert p_a - q_a \rvert = 1
  - \sum_a \min(p_a, q_a)$ and $\gamma_{aa} \le \min(p_a, q_a)$.
  Equality holds at $\gamma_{aa} = p_a$ if $t = 0$ and at $\gamma_{aa} =
  \min(p_a, q_a)$, $\gamma_{ab} = t^{-1}(p_a - q_a)_+(q_b - p_b)_+$ ($a \neq
  b$) if $t > 0$, giving $\frac{2}{\pi} W_{PQ} = t$.
  Directly expanding $A_{PQ} = \frac{\pi}{2}(1 - \sum_a p_a q_a)$, $G_P$, and
  $G_Q$ gives $\frac{2}{\pi}\mathcal{E}_g(P, Q) = \sum_a (p_a - q_a)^2$.
\end{proof}

\subsection{Market projection, comparative statics, and sampling-bias proofs}
\label{app:p4-market-and-bias}

\begin{proposition}[Single-market projection and scale-free predictions]
  \label{prop:p4-market-projection}
  Under \eqref{eq:p4-hemisphere-kernel} with $\sigma_F^2 > 0$ and $q_M > 0$,
  tracking-error variance $\tau_i^2 := \operatorname{Var}(r_i - r_M)$ and
  market beta $\beta_i^* := \operatorname{Cov}(r_i, r_M) / V_M$ satisfy
  \begin{equation}
    \tau_i^2 = k L_i,
    \qquad
    \beta_i^* = \frac{V_i + V_M - k L_i}{2 V_M} = \frac{1 - 2 A_{iM}
    / \pi}{q_M},
    \label{eq:p4-market-beta}
  \end{equation}
  with $\sum_{i=1}^N w_i \beta_i^* = 1$.
  Setting $V_i^{\mathrm{sys}} := (\beta_i^*)^2 V_M$ and $V_i^\perp :=
  \operatorname{Var}(r_i - \beta_i^* r_M)$ gives $V_i^\perp = V_i -
  (\beta_i^*)^2 V_M$, $\tau_i^2 = (\beta_i^* - 1)^2 V_M + V_i^\perp$, and
  $\tau_i^2 / V_M = 4 L_i / (\pi q_M)$.
  When $q_i > 0$, writing $\cos_{\mathcal{H}}^2(u, v) := \langle u, v
  \rangle_{\mathcal{H}}^2 / (\lVert u \rVert_{\mathcal{H}}^2 \lVert v
  \rVert_{\mathcal{H}}^2)$, the systematic share $S_i^* := V_i^{\mathrm{sys}}
  / V_i$ satisfies \eqref{eq:p4-scale-free-share},
  $S_i^* = \cos_{\mathcal{H}}^2(b(P_i), b(P_M)) \in [0, 1]$,
  and both $S_i^*$ and $\tau_i^2 / V_M$ are independent of $\sigma_F$.
\end{proposition}

\begin{proof}[Proof of \Cref{prop:p4-market-projection}]
  With $b(P_M) = \sum_j w_j b(P_j)$, \Cref{prop:p4-tracking-variance-split}
  gives $\tau_i^2 = k L_i$.
  Solving $\tau_i^2 = V_i + V_M - 2\operatorname{Cov}(r_i, r_M)$ yields
  $\beta_i^* = (V_i + V_M - k L_i) / (2 V_M) = (1 - 2 A_{iM} / \pi) / q_M$,
  with $\sum_i w_i \beta_i^* = 1$.
  Orthogonality of $\beta_i^* r_M$ and $r_i - \beta_i^* r_M$ gives $V_i^\perp
  = V_i - (\beta_i^*)^2 V_M$, $\tau_i^2 = (\beta_i^* - 1)^2 V_M + V_i^\perp$,
  and $\tau_i^2 / V_M = 4 L_i / (\pi q_M)$.
  When $q_i > 0$, $\lVert b(P_i) \rVert_{\mathcal{H}}^2 = q_i$, $\lVert b(P_M)
  \rVert_{\mathcal{H}}^2 = q_M$, and $\langle b(P_i), b(P_M)
  \rangle_{\mathcal{H}} = 1 - \frac{2}{\pi} A_{iM}$ yield
  \eqref{eq:p4-scale-free-share} in $[0, 1]$ by Cauchy--Schwarz.
\end{proof}

\begin{corollary}[Exact leave-one-out scaling]
  \label{cor:p4-loo-scaling}
  For any firm $i$ with $w_i < 1$ and leave-one-out market $P_{M,-i} := (1 -
  w_i)^{-1} \sum_{j \neq i} w_j P_j$,
  \begin{equation}
    L_{P_i P_M} = (1 - w_i)^2 L_{P_i P_{M,-i}},
    \qquad
    W_{1,g}(P_i, P_M) = (1 - w_i) W_{1,g}(P_i, P_{M,-i}).
    \label{eq:p4-loo-scaling}
  \end{equation}
\end{corollary}

\begin{proof}[Proof of \Cref{cor:p4-loo-scaling}]
  Since $P_M = w_i P_i + (1 - w_i) P_{M,-i}$, $b(P_i) - b(P_M) = (1 -
  w_i)(b(P_i) - b(P_{M,-i}))$ gives $L_{P_i P_M} = (1 - w_i)^2 L_{P_i
  P_{M,-i}}$.
  By Kantorovich--Rubinstein duality on $\operatorname{supp}(P_i) \cup
  \operatorname{supp}(P_{M,-i})$, linearity of $\int f\, d(P_i - P_M) = (1 -
  w_i)\int f\, d(P_i - P_{M,-i})$ for every $1$-Lipschitz $f$ with $1 - w_i >
  0$ gives $W_{1,g}(P_i, P_M) = (1 - w_i) W_{1,g}(P_i, P_{M,-i})$.
\end{proof}

\begin{proof}[Proof of \Cref{prop:p4-risk-reallocation}]
  With $V_i$, $V_M > 0$, and $k$ fixed, $\partial V_i / \partial L_i = 0$ and
  $\partial \beta_i^* / \partial L_i = -k / (2 V_M)$, so $\partial
  V_i^{\mathrm{sys}} / \partial L_i = 2\beta_i^* V_M (-k / (2 V_M)) =
  -k\beta_i^*$ and $\partial V_i^\perp / \partial L_i = +k\beta_i^*$, giving
  strict one-for-one reallocation whenever $\beta_i^* > 0$.
  For feasibility at any fixed $V_i$ satisfying $0 < V_i \le \sigma_F^2$ when
  $d \ge 2$, set $q_i := V_i / \sigma_F^2$ ($0 < q_i \le 1$), $p := \frac{1 +
  \sqrt{q_i}}{2}$ ($\frac{1}{2} < p \le 1$), and $P_i(v) := p\delta_v + (1 -
  p)\delta_{-v}$ for $v \in S^{d-1}$.
  Then $G(P_i(v)) = 2p(1 - p)\pi = \frac{\pi}{2}(1 - q_i) = G_i$ and
  $V_{P_i(v)} = V_i$ are invariant in $v$, while $\Phi(-v) = -\Phi(v)$
  $P_Z$-a.e.\ gives $b(P_i(v)) = (2p - 1)\Phi(v) = \sqrt{q_i}\,\Phi(v)$.
  Since $V_M > 0$ implies $b(P_M) \neq 0$ in $\mathcal{H}_{\mathrm{hem}} =
  \overline{\operatorname{span}}\{\Phi(v) : v \in S^{d-1}\}$, some $v_0 \in
  S^{d-1}$ has $c := \langle \Phi(v_0), b(P_M) \rangle_{\mathcal{H}} > 0$;
  antisymmetry and continuity of $v \mapsto \langle \Phi(v), b(P_M)
  \rangle_{\mathcal{H}}$ on connected $S^{d-1}$ ($d \ge 2$) imply that
  $\langle b(P_i(v)), b(P_M) \rangle_{\mathcal{H}}$ sweeps $[-\sqrt{q_i}\,c,\,
  +\sqrt{q_i}\,c]$ and $L_i(v) = \frac{\pi}{4}(q_i + q_M - 2\langle b(P_i(v)),
  b(P_M) \rangle_{\mathcal{H}})$ sweeps a nontrivial interval of half-width
  $\frac{\pi}{2}\sqrt{q_i}\,c > 0$ (for point market $P_M = \delta_m$ with
    $\theta := d_g(v, m) \in [0, \pi]$, $L_i(v)$ sweeps $[\frac{\pi}{4}(1 -
    \sqrt{q_i})^2,\, \frac{\pi}{4}(1 + \sqrt{q_i})^2]$ of length
  $\pi\sqrt{q_i} > 0$).
\end{proof}

\begin{corollary}[Breadth--angle comparative statics and exact quadratic]
  \label{cor:p4-breadth-angle-statics}
  Fix $\sigma_F^2 > 0$ ($k = 4\sigma_F^2 / \pi$) and fixed $(G_M,
  q_M)$ with $q_M > 0$.
  Viewing $(V_i, V_i^{\mathrm{sys}}, V_i^\perp)$ as real functions of $(G_i,
  A_{iM})$, their partial derivatives are $(-k/2, 0)$, $(0, -k\beta_i^*)$,
  and $(-k/2, +k\beta_i^*)$, giving a $2\beta_i^* : -1$ slope pair
  for $V_i^\perp$.
  Holding $L_i$ fixed yields $\partial V_i^\perp / \partial G_i|_{L_i} =
  \frac{2\sigma_F^2}{\pi}(\beta_i^* - 1)$.
  With $a_i := A_{iM} - G_M$, exact residual variance satisfies
  \begin{equation}
    \frac{V_i^\perp}{\sigma_F^2}
    = \frac{2}{\pi}\bigl[2 a_i - (G_i - G_M)\bigr] - \frac{4 a_i^2}{\pi^2 q_M}.
    \label{eq:p4-perp-quadratic}
  \end{equation}
\end{corollary}

\begin{proof}[Proof of \Cref{cor:p4-breadth-angle-statics}]
  Differentiating $V_i = \sigma_F^2 - \frac{k}{2} G_i$ and $\beta_i^* = (1 -
  \frac{2}{\pi} A_{iM}) / q_M$ gives partials $(-k/2, 0)$ for $V_i$, $(0,
  -k\beta_i^*)$ for $V_i^{\mathrm{sys}} = (\beta_i^*)^2 V_M$, and $(-k/2,
  +k\beta_i^*)$ for $V_i^\perp = V_i - V_i^{\mathrm{sys}}$.
  At fixed $L_i$, $A_{iM} = L_i + \frac{1}{2}(G_i + G_M)$ yields $\partial
  V_i^\perp / \partial G_i|_{L_i} = \frac{2\sigma_F^2}{\pi}(\beta_i^* - 1)$.
  With $a_i = A_{iM} - G_M$, subtracting $V_i^{\mathrm{sys}} / \sigma_F^2 =
  q_M - \frac{4}{\pi} a_i + \frac{4 a_i^2}{\pi^2 q_M}$ from $V_i / \sigma_F^2
  = q_M - \frac{2}{\pi}(G_i - G_M)$ yields \eqref{eq:p4-perp-quadratic}.
\end{proof}

\begin{proposition}[Matching remainder and benchmark-difference identity]
  \label{prop:p4-remainder-and-diff}
  For finite-support unit-sphere laws $P$ and $M$, define the transport
  matching saving $T(P, M) := A_{PM} - W_{1,g}(P, M)$.
  Then $T(P, M) \ge 0$ and $R_\Phi(P, M) = \frac{1}{2} G(P) + \frac{1}{2}
  G(M) - T(P, M)$.
  For any unit vector $y \in S^{d-1}$,
  \begin{equation}
    W_{1,g}(P, M) - W_{1,g}(P, \delta_y)
    = L_{PM} - L_{P,\delta_y} + \frac{1}{2} G(M) - T(P, M),
    \label{eq:p4-diff-benchmark}
  \end{equation}
  and $\lvert W_{1,g}(P, M) - W_{1,g}(P, \delta_y) \rvert \le
  W_{1,g}(M, \delta_y)$.
\end{proposition}

\begin{proof}[Proof of \Cref{prop:p4-remainder-and-diff}]
  Product coupling $P \otimes M \in \Pi(P, M)$ gives $W_{1,g}(P, M) \le
  A_{PM}$, so $T(P, M) \ge 0$, and $R_\Phi(P, M) = W_{1,g}(P, M) - L_{PM} =
  \frac{1}{2} G(P) + \frac{1}{2} G(M) - T(P, M)$.
  Subtracting $W_{1,g}(P, \delta_y) = L_{P,\delta_y} + \frac{1}{2} G(P)$
  (\Cref{cor:p4-hemisphere-gelbrich-mad}) yields \eqref{eq:p4-diff-benchmark},
  and the reverse triangle inequality for the metric $W_{1,g}$ bounds the
  absolute difference by $W_{1,g}(M, \delta_y)$.
\end{proof}

\begin{remark}[Testable exclusion and quadratic restrictions]
  \label{rem:p4-exclusion-restrictions}
  Dividing \Cref{prop:p4-market-projection,cor:p4-breadth-angle-statics} by
  $V_M = \sigma_F^2 q_M$ for a matched single-market benchmark ($q_M > 0$,
  $\Delta G_i := G_i - G_M$, $a_i := A_{iM} - G_M$) yields exact scale-free
  identities, $V_i / V_M = 1 - \frac{2}{\pi q_M}\Delta G_i$,
  $V_i^{\mathrm{sys}} / V_M = 1 - \frac{4}{\pi q_M} a_i + \frac{4}{\pi^2
  q_M^2} a_i^2$, and $V_i^\perp / V_M = -\frac{2}{\pi q_M}\Delta G_i +
  \frac{4}{\pi q_M} a_i - \frac{4}{\pi^2 q_M^2} a_i^2$, and four
  restrictions (rescaling $(\Delta G_{i,-i}, a_{i,-i})$ by $1/q_{M,-i}$ makes
  leave-one-out slopes exact constants $(-2/\pi,\, +4/\pi,\, -4/\pi^2)$):
  (R1)~$b_{\Delta G} = 0$ and $(c_0, c_1, c_2, c_3) = \bigl(1,\, 0,\,
  -\frac{4}{\pi q_M},\, \frac{4}{\pi^2 q_M^2}\bigr)$ in
  $V_i^{\mathrm{sys}}/V_M$;
  (R2)~$b_a = b_{a^2} = 0$ (linearly $b_A = 0$) in $V_i/V_M$;
  (R3)~$V_i^\perp/V_M$ with $(c_0, c_1, c_2, c_3) = \bigl(0,\, -\frac{2}{\pi
  q_M},\, \frac{4}{\pi q_M},\, -\frac{4}{\pi^2 q_M^2}\bigr)$ and $c_2 /
  (-c_1) = 2$; and
  (R4)~$b_R = 0$ conditional on $(G_i, a_i^{\mathrm{samp}},
  (a_i^{\mathrm{samp}})^2)$ on identical support.
  Six-factor (FF5+MOM) regressions are evaluated separately.
\end{remark}

\begin{proposition}[Market--industry--firm volatility decomposition]
  \label{prop:p4-clmx-volatility}
  Under \eqref{eq:p4-hemisphere-kernel} with $\sigma_F^2 > 0$, $q_M > 0$,
  $W_s > 0$, and $\tau_{P,Q}^2 := k L_{PQ}$,
  \begin{equation}
    \sum_{i=1}^N w_i V_i
    = V_M + \sum_s W_s \tau_{M_s, P_M}^2 + \sum_{i=1}^N w_i
    \tau_{P_i, M_{s(i)}}^2,
    \qquad
    \sum_{i=1}^N w_i \tau_i^2
    = \sum_{i=1}^N w_i V_i^\perp + V_M \sum_{i=1}^N w_i (\beta_i^* - 1)^2,
    \label{eq:p4-clmx}
  \end{equation}
  and $\sum_{j=1}^N w_j \mathcal{E}_g(P_i, P_j) = \mathcal{E}_g(P_i, P_M) +
  \sum_{j=1}^N w_j \mathcal{E}_g(P_j, P_M)$ for every firm $i$.
\end{proposition}

\begin{proof}[Proof of \Cref{prop:p4-clmx-volatility}]
  Applying polarization twice, within each industry $s$ ($W_s > 0$) and then
  across industries for $r_M = \sum_s W_s r_{M_s}$, yields the first identity
  of \eqref{eq:p4-clmx}.
  Weighting $\tau_i^2 = (\beta_i^* - 1)^2 V_M + V_i^\perp$
  (\Cref{prop:p4-market-projection}) by $w_i$ gives the second identity.
  For the parallel-axis identity, expanding $\lVert (b(P_i) - b(P_M)) + (b(P_M)
  - b(P_j)) \rVert_{\mathcal{H}}^2$, averaging over $w_j$ (killing the
  cross-term via $\sum_j w_j b(P_j) = b(P_M)$), and multiplying by $\pi / 2$
  finishes the proof.
\end{proof}

\begin{proof}[Proof of \Cref{thm:p4-anisotropic-variance-identity}]
  By symmetry of $\Sigma_F$, $\lVert \varphi(x_a) - \varphi(x_b)
  \rVert_{\Sigma_F}^2 = \lVert \varphi(x_a) \rVert_{\Sigma_F}^2 + \lVert
  \varphi(x_b) \rVert_{\Sigma_F}^2 - 2\langle \varphi(x_a), \Sigma_F
  \varphi(x_b) \rangle$; summing against $\frac{1}{2} p_{ia} p_{ib}$ with
  $\sum_b p_{ib} = 1$ gives \eqref{eq:p4-anisotropic-identity}.
\end{proof}

\begin{lemma}[Pointwise $V$-versus-$U$ self-distance energy bias]
  \label{lem:p4-vstat-energy-bias}
  Let $\hat{P} = n^{-1}\sum_{r=1}^n \delta_{X_r}$ and $\hat{M} =
  m^{-1}\sum_{s=1}^m \delta_{Y_s}$ be empirical clouds on $S^{d-1}$ with $n, m
  \ge 2$, $G_V(\hat{P}) := n^{-2}\sum_{r,r'} d_g(X_r, X_{r'})$, $G_U(\hat{P})
  := \frac{1}{n(n-1)}\sum_{r \neq r'} d_g(X_r, X_{r'})$ (and analogously for
  $\hat{M}$), $\hat{\mathcal{E}}_V := 2 A(\hat{P}, \hat{M}) - G_V(\hat{P}) -
  G_V(\hat{M})$, and $\hat{\mathcal{E}}_U := 2 A(\hat{P}, \hat{M}) -
  G_U(\hat{P}) - G_U(\hat{M})$.
  Then pointwise,
  \begin{gather}
    G_V(\hat{P}) = \frac{n-1}{n} G_U(\hat{P}),
    \qquad
    G_V(\hat{M}) = \frac{m-1}{m} G_U(\hat{M}), \nonumber \\
    \frac{1}{2}\hat{\mathcal{E}}_V - \frac{1}{2}\hat{\mathcal{E}}_U
    = \frac{1}{2n} G_U(\hat{P}) + \frac{1}{2m} G_U(\hat{M}).
    \label{eq:p4-vstat-bias}
  \end{gather}
\end{lemma}

\begin{proof}
  Since $d_g(X_r, X_r) = 0$, $G_V(\hat{P}) = \frac{n-1}{n} G_U(\hat{P})$, so
  $G_U(\hat{P}) - G_V(\hat{P}) = \frac{1}{n} G_U(\hat{P})$ and analogously for
  $\hat{M}$; subtracting $\frac{1}{2}\hat{\mathcal{E}}_U$ from
  $\frac{1}{2}\hat{\mathcal{E}}_V$ cancels $A(\hat{P}, \hat{M})$ and leaves
  \eqref{eq:p4-vstat-bias}.
\end{proof}

\section{Formal verification}\label{sec:p4-lean-status}

\ppThesisOrStandalone{%
  \Cref{prop:p4-within-between-anova} and the probabilistic expectation,
  Jensen transport-bias, and internal-mixture remarks following
  \Cref{lem:p4-vstat-energy-bias} are proved analytically in
  \Cref{app:p4-extended-proofs} rather than registered in the formal manifest;
  itemized per-claim scope disclosures appear in
  \ppThesisCref{sec:companion-lean-p4}.%
}{%
  All 18 core mathematical claims in this paper are machine-checked in Lean~4
  with mathlib and registered in the verification manifest below under the
  exact hypotheses recorded in each entry; \Cref{prop:p4-within-between-anova}
  and the probabilistic expectation, Jensen transport-bias, and
  internal-mixture remarks following \Cref{lem:p4-vstat-energy-bias} are proved
  analytically in \Cref{app:p4-extended-proofs}, while empirical regressions,
  Riemannian--Weiszfeld optimization, and permutation calibrations lie outside
  the formalized claims.%
}

\ppLeanStatusBlock

\section{Core empirical tables and figures}
\label{sec:p4-core-diagnostics}

This section retains the direct calibration, exact single-market
\Cref{rem:p4-exclusion-restrictions},
six-factor FF5+MOM decomposition, sensitivity, timing/reliability, anisotropic
factor-variance, and encoder-diagnostic exhibits supporting
\Cref{sec:results}.
Across the empirical tables, estimator superscripts distinguish unbiased
$U$-statistic breadth and market-gap variants ($G_i^{\mathrm{U}}$,
$L_i^{\mathrm{U}}$) from plug-in $V$-statistic variants ($G_i$,
$L_i^{\mathrm{V}}$, $A_i^{\mathrm{V}}$), sampled 128-by-200 optimal-transport
components ($L_i^{\mathrm{samp}}$, $R_i^{\mathrm{samp}}$, $W_i^{\mathrm{samp}}$),
and equal-weighted versus dollar-volume-weighted market mixtures
($L_i^{\mathrm{EW}}$, $L_i^{\mathrm{DV}}$).
Full benchmark, functional-form, sampling, timing, and baseline grids sit in
\ppThesisOrStandalone{the accompanying online companion
(\ppThesisCref{app:companion-essay-distributional-variance})}{\Cref{app:p4-supp-tables}}.

\begin{table}[tbp]
\centering\scriptsize
\caption[Direct calibration and common-variance adding-up]{Direct calibration and exact common-variance adding-up on the complete EW mixture ($N=100$). Panel~A compares hemisphere predictions, pooled-vector predictions, and historical pre-2023 realized moments against 2023--2026 EW outcomes (MZ $p$ reports the HC3 $F_{2,98}$ test of $H_0: (a, b) = (0, 1)$). Panel~B enters $G_i$ and $L_i$ jointly in raw annualized variance and scale-free $/V_M$ units (OOS $V_M = 0.02034$); max slope adding-up error is $7.38\times 10^{-12}$.}
\label{tab:p4-rev-app-calibration}
\setlength{\tabcolsep}{2.1pt}
\resizebox{\linewidth}{!}{\begin{tabular}{@{}llcccccc@{}}
\toprule
\multicolumn{8}{@{}l}{\textbf{Panel A: Direct calibration on OOS 2023--2026 EW single-market outcomes ($N=100$)}} \\
Source & Target & Pred./obs. & Bias & RMSE & MZ $\hat a / \hat b$ & MZ $p$ & $r / \rho$ \\
\midrule
Hemisphere & $\beta$ & 1.000 / 1.000 & $+$0.000 & 0.456 & $-$0.33 / 1.33 & 0.811 & 0.195 / 0.226 \\
Hemisphere & Share $S$ & 0.752 / 0.247 & $+$0.505 & 0.523 & $-$0.18 / 0.56 & $2.2\times 10^{-59}$ & 0.372 / 0.342 \\
Hemisphere & $\tau^2 / V_M$ & 0.347 / 3.662 & $-$3.314 & 4.084 & $+$2.75 / 2.63 & $1.6\times 10^{-23}$ & 0.191 / 0.233 \\
Pooled vec. & $\beta$ & 1.000 / 1.000 & $+$0.000 & 0.456 & $-$0.35 / 1.35 & 0.792 & 0.195 / 0.224 \\
Pooled vec. & Share $S$ & 0.770 / 0.247 & $+$0.522 & 0.540 & $-$0.18 / 0.56 & $9.9\times 10^{-61}$ & 0.370 / 0.346 \\
Pooled vec. & $\tau^2 / V_M$ & 0.316 / 3.662 & $-$3.346 & 4.110 & $+$2.78 / 2.78 & $8.6\times 10^{-24}$ & 0.193 / 0.233 \\
Pre-2023 ret. & $\beta$ & 1.000 / 1.000 & $+$0.000 & 0.267 & $-$0.39 / 1.39 & $1.6\times 10^{-4}$ & 0.852 / 0.859 \\
Pre-2023 ret. & Share $S$ & 0.404 / 0.247 & $+$0.157 & 0.183 & $-$0.09 / 0.82 & $7.3\times 10^{-30}$ & 0.763 / 0.748 \\
Pre-2023 ret. & $\tau^2 / V_M$ & 1.739 / 3.662 & $-$1.923 & 2.538 & $+$0.84 / 1.62 & $9.7\times 10^{-22}$ & 0.788 / 0.772 \\
\midrule
\multicolumn{8}{@{}l}{\textbf{Panel B: Common-variance adding-up (joint $G_i + L_i$ OLS; $\hat b_{\mathrm{tot}} = \hat b_{\mathrm{sys}} + \hat b_{\perp}$)}} \\
Win. & Scale / spec. & $G_i$: Total & $G_i$: Market & $G_i$: Resid. & $L_i$: Total & $L_i$: Market & $L_i$: Resid. \\
\midrule
OOS & Raw level (unctrl.) & $-$0.13 ($-$0.71) & $-$0.11 ($-$1.88) & $-$0.02 ($-$0.14) & $+$0.14 ($+$0.29) & $-$0.32 ($-$2.54) & $+$0.45 ($+$1.18) \\
OOS & $/V_M$ (unctrl.) & $-$6.47 ($-$0.71) & $-$5.49 ($-$1.88) & $-$0.98 ($-$0.14) & $+$6.73 ($+$0.29) & $-$15.62 ($-$2.54) & $+$22.35 ($+$1.18) \\
OOS & $/V_M$ ($+$ prior tot.) & $+$4.70 ($+$0.77) & $-$1.81 ($-$0.82) & $+$6.51 ($+$1.24) & $+$9.13 ($+$0.39) & $-$14.83 ($-$2.36) & $+$23.96 ($+$1.24) \\
Full & Raw level (unctrl.) & $-$0.17 ($-$0.86) & $-$0.11 ($-$1.78) & $-$0.06 ($-$0.39) & $+$0.07 ($+$0.22) & $-$0.28 ($-$2.23) & $+$0.35 ($+$1.43) \\
Full & $/V_M$ (unctrl.) & $-$4.94 ($-$0.86) & $-$3.28 ($-$1.78) & $-$1.66 ($-$0.39) & $+$2.13 ($+$0.22) & $-$8.33 ($-$2.23) & $+$10.47 ($+$1.43) \\
Full & $/V_M$ ($+$ prior tot.) & $+$0.68 ($+$0.56) & $-$1.55 ($-$1.43) & $+$2.23 ($+$1.61) & $+$1.63 ($+$0.33) & $-$8.49 ($-$2.97) & $+$10.12 ($+$2.48) \\
\bottomrule
\end{tabular}}
\end{table}

\begin{table}[tbp]
\centering\scriptsize
\caption[Single-market exact quadratic and remainder-null tests]{Cross-sectional tests of single-market \Cref{rem:p4-exclusion-restrictions} restrictions (R1)--(R4) in OOS (2023--2026) and full (2016--2026) samples across equal-weight (EW) and exact-scaled leave-one-out EW (LOO-EW*) benchmarks ($N=100$; six-factor FF5+MOM tests sit separately in \Cref{tab:p4-rev-app-restrictions}). Every Wald statistic reports HC3 $F$ paired with its HC3 $F$-reference $p_F$ in parentheses (never asymptotic $\chi^2$). Asterisked LOO-EW* rows rescale regressors by $1/q_{M,-i}$ so theoretical quadratic slopes are exact constants $(-2/\pi, +4/\pi, -4/\pi^2) \approx (-0.64, +1.27, -0.41)$ rather than mean-$q_M$ approximations. Panel~A fits exact quadratic (R1) on $V_i^{\mathrm{sys}}/V_M$ (testing $b_{\Delta G}=0$ and all four coefficients including $c_0=1$; every single-market cell passes), (R2) on $V_i/V_M$ (both quadratic $a_i=a_i^2=0$ and exact linear $b_A=0$), and (R3) residual quadratic ratio $\hat c_2/(-\hat c_1)=2$ (delta-method SE). Panel~B reports the exact quadratic (R3) slopes on $V_i^\perp/V_M$: slope-only $F_{3,96}$ never rejects under wide collinear slope SEs, whereas full joint $F_{4,96}$ including $c_0=0$ strongly rejects, documenting a clear level discrepancy on $V_i^\perp/V_M$. Panel~C tests $b_R=0$ conditional on $(G_i, a_i^{\mathrm{samp}}, (a_i^{\mathrm{samp}})^2)$ on identical 128/200 support (0/10 single-market cells reject at 5\% OOS; 2/10 full, solely on systematic share); the last column tests the linear collapse to $W_i^{\mathrm{samp}}$ on $\log V_{\mathrm{idio}}$.}
\label{tab:p4-rev-app-remark1}
\setlength{\tabcolsep}{2.0pt}
\resizebox{\linewidth}{!}{\begin{tabular}{@{}llcccccc@{}}
\toprule
\multicolumn{8}{@{}l}{\textbf{Panel A: Single-market exact quadratic (R1), total-variance (R2), and residual ratio (R3) ($/V_M$; $N=100$)}} \\
Win. & Bench. & (R1) $\hat b_{\Delta G}$ ($F_{1,96}, p_F$) & (R1) All $F_{4,96}$ & (R2) $a{=}a^2{=}0$ $F_{2,96}$ & (R2) lin.\ $b_A{=}0$ & (R3) $\hat c_2/(-\hat c_1) \pm$ SE & (R3) $=2$ $F_{1,96}$ \\
\midrule
OOS & EW & $+$3.64 (2.50, 0.117) & 2.14 (0.082) & 0.12 (0.883) & 0.09 (0.769) & 1.831 $\pm$ 1.383 & 0.01 (0.903) \\
OOS & LOO-EW* & $+$0.54 (2.98, 0.087) & 1.72 (0.151) & 0.15 (0.858) & 0.07 (0.799) & 1.694 $\pm$ 1.512 & 0.04 (0.841) \\
Full & EW & $+$1.87 (1.45, 0.232) & 1.01 (0.409) & 0.46 (0.634) & 0.05 (0.830) & 1.216 $\pm$ 2.014 & 0.15 (0.696) \\
Full & LOO-EW* & $+$0.29 (1.72, 0.193) & 0.76 (0.554) & 0.50 (0.611) & 0.04 (0.851) & 1.130 $\pm$ 2.136 & 0.17 (0.683) \\
\midrule
\multicolumn{8}{@{}l}{\textbf{Panel B: Exact quadratic (R3) on $V_i^\perp / V_M \sim c_0 + c_1 \Delta G_i + c_2 a_i + c_3 a_i^2$}} \\
Win. & Bench. & $\hat c_1$ (th.) & $\hat c_2$ (th.) & $\hat c_3$ (th.) & Slopes $=$ th.\ $F_{3,96}$ & All incl.\ $c_0{=}0$ $F_{4,96}$ & $R^2$ \\
\midrule
OOS & EW & $-$12.13 ($-$4.40) & $+$22.22 ($+$8.80) & $+$5.8 ($-$19.3) & 0.56 (0.642) & 48.56 ($2.9\times 10^{-22}$) & 4.3\% \\
OOS & LOO-EW* & $-$1.70 ($-$0.64) & $+$2.88 ($+$1.27) & $+$1.06 ($-$0.41) & 0.48 (0.697) & 46.12 ($1.5\times 10^{-21}$) & 3.8\% \\
Full & EW & $-$6.25 ($-$4.33) & $+$7.60 ($+$8.65) & $+$115.1 ($-$18.7) & 0.32 (0.812) & 44.41 ($4.7\times 10^{-21}$) & 4.4\% \\
Full & LOO-EW* & $-$0.92 ($-$0.64) & $+$1.04 ($+$1.27) & $+$2.54 ($-$0.41) & 0.31 (0.818) & 43.09 ($1.2\times 10^{-20}$) & 4.2\% \\
\midrule
\multicolumn{8}{@{}l}{\textbf{Panel C: (R4) quadratic remainder-null $G_i + a_i^{\mathrm{samp}} + (a_i^{\mathrm{samp}})^2 + R_i^{\mathrm{samp}}$ ($H_0$: $b_R{=}0$, $F_{1,95}$; 128/200 support)}} \\
Win. & Bench. & $V_{\mathrm{tot}}/V_M$ & $V_{\mathrm{sys}}/V_M$ & $V_\perp/V_M$ & $\log V_{\mathrm{idio}}$ & Sys.\ share & $W$ coll.\ $F_{2,96}$ \\
\midrule
OOS & EW & 0.99 (0.323) & 0.92 (0.339) & 0.82 (0.366) & 0.15 (0.699) & 1.63 (0.204) & 2.43 (0.094) \\
OOS & LOO-EW* & 1.00 (0.320) & 0.81 (0.371) & 0.88 (0.350) & 0.17 (0.685) & 1.49 (0.226) & 2.40 (0.097) \\
Full & EW & 0.04 (0.845) & 1.25 (0.267) & 0.16 (0.686) & 1.35 (0.248) & 4.21 (0.043) & 2.10 (0.127) \\
Full & LOO-EW* & 0.04 (0.833) & 1.30 (0.257) & 0.13 (0.719) & 1.29 (0.258) & 4.23 (0.042) & 2.10 (0.128) \\
\bottomrule
\end{tabular}}
\end{table}

\begin{table}[tbp]
\centering\scriptsize
\caption[Six-factor FF5+MOM multivariate models and quadratic restrictions]{Six-factor FF5+MOM market-position decomposition restrictions and comparison against the single-market quadratic identities of \Cref{rem:p4-exclusion-restrictions} ($N=100$; single-market EW and LOO-EW tests sit in \Cref{tab:p4-rev-app-remark1}; paired bootstrap $\Delta R^2$ tests sit in \Cref{tab:p4-rev-app-restrictions-boot}). All $W_i$, $L_i^{\mathrm{samp}}$, and $R_i^{\mathrm{samp}}$ share the identical 128/200 sampled support; $W_i$ is never entered simultaneously with both $L_i$ and $R_i$. Every Wald test reports HC3 $F$ paired with its HC3 $F$-reference $p_F$ in parentheses. Panel~A HC3 Wald tests ($F$-ref.\ $p_F$): $\log\mathrm{Var}_{\mathrm{idio}}$ ($L+R$): $b_L=b_R$ $F=8.38$ ($p=0.0047$), $b_R=0$ $F=0.00$ ($p=0.994$); FF5+MOM share ($L+R$): $b_L=b_R$ $F=2.65$ ($p=0.107$), $b_R=0$ $F=7.93$ ($p=0.0059$). Panel~C evaluates six-factor FF5+MOM outcomes under the exact quadratic specification: unlike matched single-market EW and LOO-EW, six-factor FF5+MOM rejects (R1) on OOS systematic variance ($F_{1,96}=5.33$, $p_F=0.023$; joint $F_{4,96}=4.42$, $p_F=0.0025$).}
\label{tab:p4-rev-app-restrictions}
\setlength{\tabcolsep}{3.0pt}
\begin{tabularx}{\linewidth}{@{}ll>{\raggedright\arraybackslash}Xrr@{}}
\toprule
\multicolumn{5}{@{}l}{\textbf{Panel A: Multivariate models in original radian units (OOS 2023--2026)}} \\
Outcome & Model & Slopes $\hat b$ ($t_{\mathrm{HC3}}$) & $R^2$ & Adj.\ $R^2$ \\
\midrule
$\log\mathrm{Var}_{\mathrm{idio}}$ & $L_i^{\mathrm{samp}} + R_i^{\mathrm{samp}}$ & $L$: $+$9.25 ($+$4.26); $R$: $+$0.02 ($+$0.01) & 9.85\% & 8.00\% \\
$\log\mathrm{Var}_{\mathrm{idio}}$ & $G_i + L_i^{\mathrm{samp}} + R_i^{\mathrm{samp}}$ & $G$: $+$1.69 ($+$0.36); $L$: $+$11.70 ($+$1.75); $R$: $-$2.61 ($-$0.30) & 10.00\% & 7.18\% \\
$\log\mathrm{Var}_{\mathrm{idio}}$ & $D_i + W_i$ & $D$: $-$2.58 ($-$2.73); $W$: $+$4.90 ($+$2.53) & 9.10\% & 7.22\% \\
$\log\mathrm{Var}_{\mathrm{idio}}$ & $G_i + L_i$ (EW) & $G$: $+$0.84 ($+$0.58); $L$: $+$10.65 ($+$3.46) & 10.66\% & 8.82\% \\
$\log\mathrm{Var}_{\mathrm{idio}}$ & $G_i + \log L_i$ (EW) & $G$: $+$0.78 ($+$0.62); $\log L$: $+$0.50 ($+$3.75) & 12.27\% & 10.46\% \\
$\log\mathrm{Var}_{\mathrm{idio}}$ & $W_i - D_i$ (exploratory) & $W - D$: $+$3.22 ($+$3.43) & 8.29\% & 7.35\% \\
FF5+MOM share & $L_i^{\mathrm{samp}} + R_i^{\mathrm{samp}}$ & $L$: $-$3.78 ($-$3.15); $R$: $-$1.95 ($-$2.82) & 25.82\% & 24.29\% \\
FF5+MOM share & $G_i + L_i^{\mathrm{samp}} + R_i^{\mathrm{samp}}$ & $G$: $+$0.21 ($+$0.16); $L$: $-$3.48 ($-$1.43); $R$: $-$2.27 ($-$1.13) & 25.85\% & 23.53\% \\
FF5+MOM share & $D_i + W_i$ & $D$: $+$0.55 ($+$1.70); $W$: $-$2.92 ($-$3.78) & 25.72\% & 24.19\% \\
FF5+MOM share & $G_i + L_i$ (EW) & $G$: $-$1.15 ($-$2.39); $L$: $-$5.31 ($-$3.25) & 24.05\% & 22.48\% \\
FF5+MOM share & $G_i + \log L_i$ (EW) & $G$: $-$1.19 ($-$3.49); $\log L$: $-$0.26 ($-$6.97) & 31.56\% & 30.15\% \\
FF5+MOM share & $W_i - D_i$ (exploratory) & $W - D$: $-$1.20 ($-$4.46) & 14.81\% & 13.94\% \\
\bottomrule
\end{tabularx}
\medskip
\begin{tabularx}{\linewidth}{@{}llrrr>{\raggedright\arraybackslash}X@{}}
\toprule
\multicolumn{6}{@{}l}{\textbf{Panel C: Six-factor FF5+MOM comparison under exact quadratic (R1)--(R4) ($/V_{M,\mathrm{EW}}$)}} \\
Win. & Model & (R1) $\hat b_{\Delta G}$ ($F_{1,96}, p_F$) & (R1) All $F_{4,96}$ & (R2) $a{=}a^2{=}0$ $F_{2,96}$ & (R3) slopes $F_{3,96}$; (R4) $b_R{=}0$ $F_{1,95}$ \\
\midrule
OOS & FF5+MOM & $+$6.79 (5.33, 0.023) & 4.42 (0.0025) & 0.12 (0.883) & (R3) 1.41 (0.244); (R4) idio 0.07 (0.792), share 2.28 (0.134) \\
Full & FF5+MOM & $+$3.43 (3.36, 0.070) & 3.49 (0.011) & 0.46 (0.634) & (R3) 0.91 (0.440); (R4) idio 3.76 (0.055), share 8.06 (0.0055) \\
\bottomrule
\end{tabularx}
\end{table}

\begin{table}[tbp]
\centering\scriptsize
\caption[Paired time-block bootstrap R-squared differences (FF5+MOM)]{Panel~B: Paired time-block bootstrap $\Delta R^2$ for six-factor FF5+MOM market-position models ($B=1{,}000$, block length 21 days, OOS 2023--2026, $N=100$; companion to \Cref{tab:p4-rev-app-restrictions}).}
\label{tab:p4-rev-app-restrictions-boot}
\setlength{\tabcolsep}{3.5pt}
\begin{tabularx}{\linewidth}{@{}l>{\raggedright\arraybackslash}Xrrrr@{}}
\toprule
Outcome & Comparison & $R^2_A$ vs.\ $R^2_B$ & $\Delta R^2$ & 95\% CI (pp) & $p$-value \\
\midrule
$\log\mathrm{Var}_{\mathrm{idio}}$ & $L_i^{\mathrm{samp}} - W_i$ & 9.85\% vs.\ 5.27\% & $+$4.59 pp & [$+$2.46, $+$6.46] & 0.0010 \\
$\log\mathrm{Var}_{\mathrm{idio}}$ & $L_i^{\mathrm{EW}} - W_i$ & 10.48\% vs.\ 5.27\% & $+$5.21 pp & [$+$2.82, $+$7.35] & 0.0010 \\
$\log\mathrm{Var}_{\mathrm{idio}}$ & $(L_i^{\mathrm{samp}} + R_i^{\mathrm{samp}}) - W_i$ & 9.85\% vs.\ 5.27\% & $+$4.59 pp & [$+$2.65, $+$6.77] & 0.0010 \\
$\log\mathrm{Var}_{\mathrm{idio}}$ & $(L_i^{\mathrm{samp}} + R_i^{\mathrm{samp}}) - L_i^{\mathrm{samp}}$ & 9.85\% vs.\ 9.85\% & $+$0.00 pp & [$+$0.00, $+$0.43] & 1.000 \\
$\log\mathrm{Var}_{\mathrm{idio}}$ & $\log L_i^{\mathrm{EW}} - L_i^{\mathrm{EW}}$ & 12.09\% vs.\ 10.48\% & $+$1.61 pp & [$+$0.33, $+$2.83] & 0.017 \\
$\log\mathrm{Var}_{\mathrm{idio}}$ & $\log L_i^{\mathrm{EW}} - W_i$ & 12.09\% vs.\ 5.27\% & $+$6.82 pp & [$+$4.32, $+$8.81] & 0.0010 \\
FF5+MOM share & $L_i^{\mathrm{samp}} - W_i$ & 21.00\% vs.\ 23.48\% & $-$2.48 pp & [$-$4.97, $+$0.75] & 0.084 \\
FF5+MOM share & $L_i^{\mathrm{EW}} - W_i$ & 19.62\% vs.\ 23.48\% & $-$3.86 pp & [$-$6.54, $-$0.33] & 0.017 \\
FF5+MOM share & $(L_i^{\mathrm{samp}} + R_i^{\mathrm{samp}}) - W_i$ & 25.82\% vs.\ 23.48\% & $+$2.34 pp & [$+$1.21, $+$3.80] & 0.0010 \\
FF5+MOM share & $(L_i^{\mathrm{samp}} + R_i^{\mathrm{samp}}) - L_i^{\mathrm{samp}}$ & 25.82\% vs.\ 21.00\% & $+$4.83 pp & [$+$2.98, $+$6.35] & 0.0010 \\
FF5+MOM share & $\log L_i^{\mathrm{EW}} - L_i^{\mathrm{EW}}$ & 26.15\% vs.\ 19.62\% & $+$6.54 pp & [$+$4.41, $+$8.11] & 0.0010 \\
FF5+MOM share & $\log L_i^{\mathrm{EW}} - W_i$ & 26.15\% vs.\ 23.48\% & $+$2.67 pp & [$-$0.78, $+$6.62] & 0.160 \\
\bottomrule
\end{tabularx}
\end{table}

\begin{table}[tbp]
  \centering\scriptsize
  \caption[Sensitivity highlights: sampling, ChronoBERT-2022, reference
  center, and relatedness]{%
    Decisive sensitivity highlights across sampling seeds and cloud sizes
    ($N = \ppvalue{p4-md-n-firms}$, min pre-2023 articles
    \ppnum[0]{p4-md-min-pre-articles}), point-in-time ChronoBERT-2022
    ($q_M = \ppnum[4]{p4-md-cb-qm}$), reference-center versus transport-order
    contrasts (128/200 support, $B = 1{,}000$ 21-day blocks), and 32-topic LDA
    relatedness (\ppnum[0]{p4-md-lda-ndocs} pre-2023 documents) plus pooled
    cosine versus hemisphere exposure. Full grids sit in
  \Cref{tab:p4-rev-app-seed-size,tab:p4-rev-app-transport-center,tab:p4-rev-app-topics}.}
  \label{tab:p4-app-sensitivity-summary}
  \begin{tabular}{@{}llll@{}}
    \toprule
    Check & Specification & Primary estimate & Companion metric \\
    \midrule
    \multicolumn{4}{@{}l}{\emph{Panel A: Seed ($\{42..46\}$), nested $k \in
    \{64,128,256\}$, and ChronoBERT-2022 PIT}} \\
    Seed / nested-$k$ & $L_i^{\mathrm{EW}}$ vs.\ $W_i$ &
    min $r = \ppnum[3]{p4-md-seed-lfull-r-min}$ ($L_i$) &
    $W_i$ $\ppnum[3]{p4-md-seed-wsamp-r-min}$, $G_i^{\mathrm{U}}$
    $\ppnum[3]{p4-md-seed-gu-r-min}$ \\
    ChronoBERT-2022 & $L_i^{\mathrm{EW}} \to$ share &
    $R^2 = \ppnum[2]{p4-md-cb-share-lfull-r2-pct}\%$ ($t =
    \ppnum[2]{p4-md-cb-share-lfull-t}$) &
    $r(L_{\mathrm{CB}}, L_{\mathrm{Qwen}}) = \ppnum[4]{p4-md-cb-l-corr-qwen}$ \\
    ChronoBERT-2022 & $\log L_i^{\mathrm{EW}} \to \log V_{\mathrm{idio}}$ &
    $R^2 = \ppnum[2]{p4-md-cb-idio-loglfull-r2-pct}\%$ ($t =
    \ppnum[2]{p4-md-cb-idio-loglfull-t}$) &
    $W_i$ share $\ppnum[2]{p4-md-cb-share-w-r2-pct}\%$ ($t =
    \ppnum[2]{p4-md-cb-share-w-t}$) \\
    \midrule
    \multicolumn{4}{@{}l}{\emph{Panel B: Reference center versus transport
    order and 32-LDA relatedness}} \\
    Center gain ($W_1$) & $C_{\mathrm{mkt}} - \delta_{\bar\mu}$ (share) &
    $\Delta R^2 = +\ppnum[2]{p4-md-rc-cmkt-vs-mubar-pp}$ pp &
    95\% CI $[\ppnum[2]{p4-md-rc-cmkt-vs-mubar-cilo},
    \ppnum[2]{p4-md-rc-cmkt-vs-mubar-cihi}]$ \\
    Order gap & $\max |R^2(W_2) - R^2(W_1)|$ &
    $\le \ppnum[2]{p4-md-rc-max-order-pp}$ pp across centers &
    Center dominates order \\
    32-LDA relatedness & $G_{\mathrm{rel}}$ ctrl.\ (share) &
    $\hat b = \ppnum[3]{p4-md-lda-grel-ctrl-sh-beta}$ ($t =
    \ppnum[2]{p4-md-lda-grel-ctrl-sh-t}$) &
    Mean angle $\ppnum[3]{p4-md-lda-angle-mean}$ rad \\
    Cosine vs.\ hem. & $\cos(\bar x_i, \bar x_M)$ vs.\ $\cos_{\mathcal{H}}$ &
    $r = \ppnum[6]{p4-md-cos-corr-h}$ &
    $\beta^*$ $r = \ppnum[6]{p4-md-cal-beta-hem-pool-r}$ \\
    \bottomrule
  \end{tabular}
\end{table}

\begin{table}[tbp]
  \centering\scriptsize
  \caption[Timing, reliability, V-vs-U bias, finite-N, and
  multiplicity highlights]{%
    Decisive within-firm reliability, trading-volume timing reconciliation,
    $\Delta_4 A_i^{\mathrm{V}}$ reversal, $V$-versus-$U$ energy-bias,
    finite-$N$ own-shock, and Holm--Bonferroni multiplicity highlights. Full
  grids sit in \Cref{tab:p4-rev-app-timing-icc,tab:p4-rev-app-vstat-panel}.}
  \label{tab:p4-app-timing-bias-summary}
  \begin{tabular}{@{}llll@{}}
    \toprule
    Diagnostic & Specification & Primary estimate & Companion metric \\
    \midrule
    Reliability & Q / Y $G^{\mathrm{U}}, L$ &
    $\mathrm{ICC}_1$: $\ppnum[3]{p4-md-icc-q-gu}$/$\ppnum[3]{p4-md-icc-y-gu}$
    ($G^{\mathrm{U}}$) &
    $L$ $\ppnum[3]{p4-md-icc-q-lfull}$/$\ppnum[3]{p4-md-icc-y-lfull}$; SB
    $\ppnum[3]{p4-md-sb-q-gu-lvl}$--$\ppnum[3]{p4-md-sb-y-lfull-lvl}$ \\
    Volume timing & Lag $G^{\mathrm{U}} \to \mathrm{RV}$ &
    Strict $t_{\max}$: $\ppnum[2]{p4-md-r1-vol-drawn-c-ldv-t}$ /
    $\ppnum[2]{p4-md-r1-vol-comp-c-ldv-t}$ &
    Contemp.\ $\ppnum[2]{p4-md-r1-vol-base-tcgm}$; placebo
    $\ppnum[2]{p4-md-r1-vol-comp-pl-ytvol-t}$ \\
    $\Delta_4$ reversal & $\Delta_4 G^{\mathrm{U}} + \Delta_4 A^{\mathrm{V}}$ &
    $A^{\mathrm{V}}$ $t_{\max} = \ppnum[2]{p4-md-r1-d4-comp-sq-a-t}$ ($p =
    \ppnum[4]{p4-md-r1-d4-comp-sq-a-p}$) &
    $G^{\mathrm{U}}$ $\ppnum[2]{p4-md-r1-d4-comp-sq-gu-t}$
    (dr.\ $A^{\mathrm{V}}$
    $\ppnum[2]{p4-md-r1-d4-drawn-sq-a-t}$) \\
    $V$-vs-$U$ bias & Q $L^{\mathrm{V}} \to L^{\mathrm{U}}$ &
    Med.\ \ppnum[1]{p4-md-r1-vu-q-comp-bias-med-pct}\% (dr.\
    \ppnum[1]{p4-md-r1-vu-q-drawn-bias-med-pct}\%) &
    $r(\cdot,1/k)$
    $\ppnum[3]{p4-md-r1-vu-q-comp-r1k-v}\!\to\!\ppnum[3]{p4-md-r1-vu-q-comp-r1k-u}$;
    $t$
    $\ppnum[2]{p4-md-r1-vu-q-comp-rv-lv-t}\!\to\!\ppnum[2]{p4-md-r1-vu-q-comp-rv-lu-t}$
    \\
    Finite-$N$ shock & $\sum w_j^2 v_j / V_M$ &
    EW \ppnum[2]{p4-md-r1-fn-oos-ew-int-pct}\% (OOS) &
    DV \ppnum[2]{p4-md-r1-fn-oos-dv-int-pct}\% ($N_{\mathrm{eff}} =
    \ppnum[2]{p4-md-dv-neff}$) \\
    Multiplicity & Holm (18 tests) &
    \ppvalue{p4-md-r1-holm-n-h18}/\ppvalue{p4-md-r1-holm-n-total} at 5\% &
    9/9 share ($p \le \ppnume[2]{p4-md-r1-holm-share-max-p18}$); 6/6 $L$ idio \\
    \bottomrule
  \end{tabular}
\end{table}

\begin{figure}[tbp]
  \centering
  \import{images/}{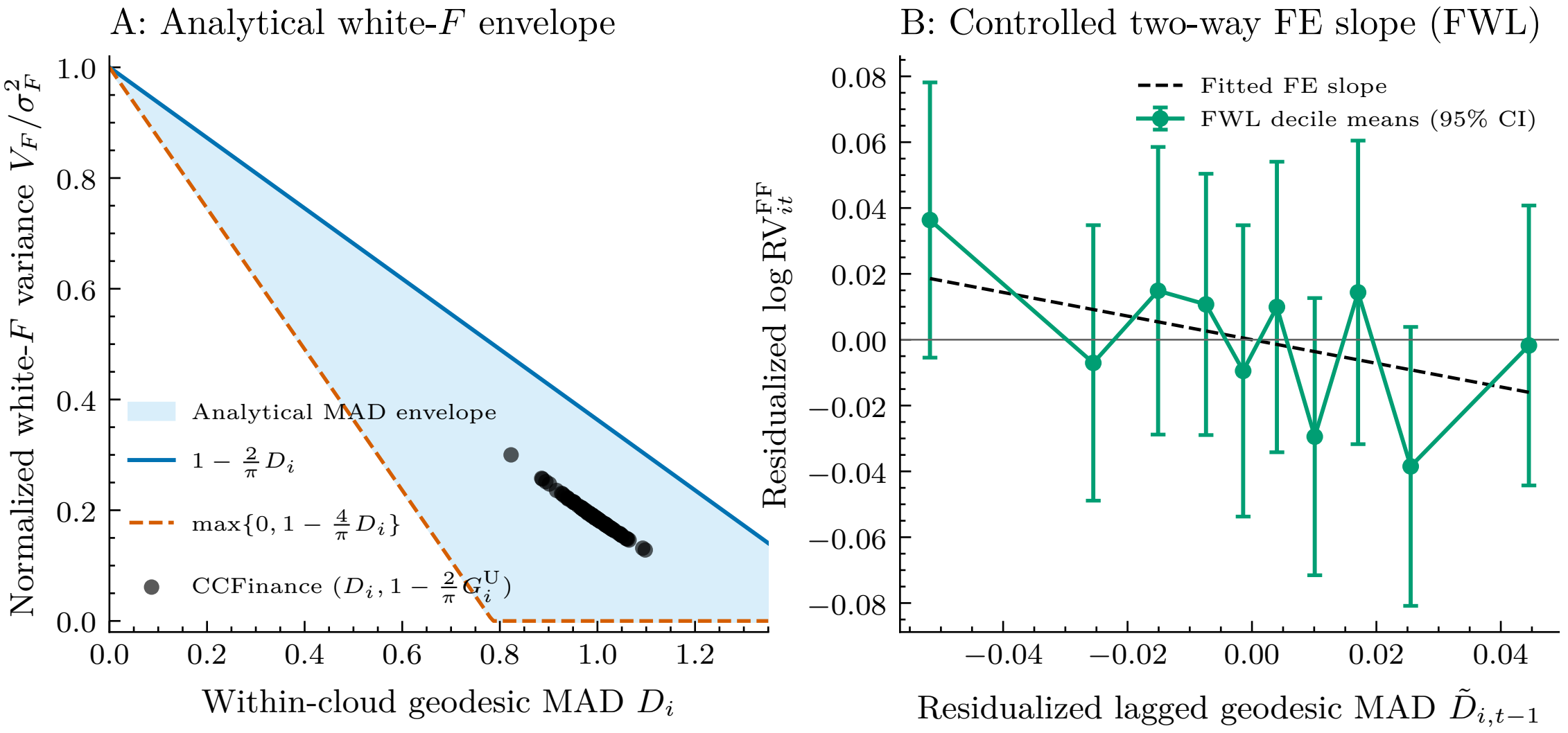}
  \caption[White-$F$ diversification bounds and fixed-effects slopes]{%
    Cross-sectional white-$F$ diversification bounds (Panel~A) and quarterly
    two-way fixed-effects binned scatter with fitted slope (Panel~B) for
  Qwen3-Embedding-8B article clouds ($N = 100$ firms, 2016--2026).}
  \label{fig:p4-diversification-envelope}
\end{figure}

\begin{figure}[tbp]
  \centering
  \import{images/}{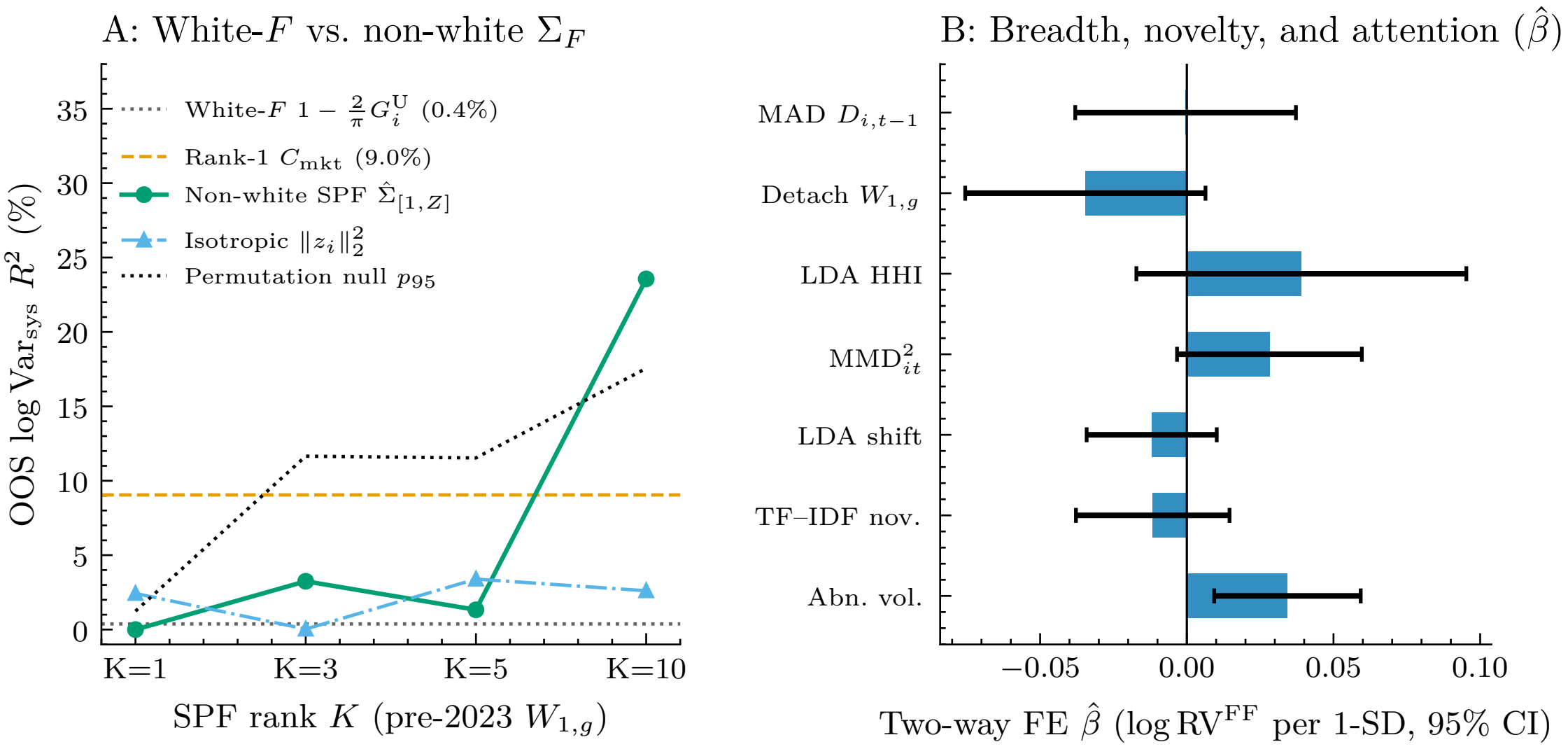}
  \caption[Anisotropic systematic variance recovery and quarterly channel
  coefficients]{%
    Out-of-sample $\log\mathrm{Var}_{\mathrm{sys}}$ $R^2$ against 999
    within-sector permutations (Panel~A) and joint quarterly two-way
    fixed-effects slopes with 95\% CGM confidence intervals across breadth,
    novelty, and attention channels (Panel~B; Qwen3-8B, $N = 100$ firms,
  2016--2026).}
  \label{fig:p4-anisotropy-channels}
\end{figure}

\Cref{fig:p4-diversification-envelope} illustrates the cross-sectional
isotropic-factor diversification bounds and quarterly fixed-effects slope, while
\Cref{fig:p4-anisotropy-channels} displays the anisotropic permutation $R^2$
benchmark alongside the joint breadth, novelty, and attention channel slopes.

\begin{table}[tbp]
\centering\scriptsize
\caption[Isotropic dispersion, anisotropic SPF covariance, and pre-2023 return benchmarks]{Isotropic dispersion, anisotropic SPF covariance, and pre-2023 return benchmarks ($\widehat\Sigma_{[1,Z]}$ fitted on 2016-08-03--2022-12-31; prospective cross-sectional OLS refitted on 2023-01-01--2026-04-10, $N=100$, Qwen3-Embedding-8B). Positive SPF variance/norm predictors enter in logs (including peer-operator and BKS [Bybee, Kelly, and Su, 2023] 32-LDA rows, 12-mo.\ 2022 basis). Panel~A Col.~4 reports the single-model within-sector permutation null $p_{95}$ ($M=999$) for $\log\mathrm{Var}_{\mathrm{sys}}$ (no paired $R^2$-difference test). Panel~B reports $R^2/\bar R^2$ alongside demeaned frozen-slope $R^2_{\mathrm{OOS}}$ (sys / share; 2016--2022 OLS slopes evaluated unrefitted on 2023--2026 cross-sectional dispersion; standalone text frozen $R^2_{\mathrm{OOS}}$ on joint rows).}
\label{tab:p4-anisotropy}
\setlength{\tabcolsep}{3.0pt}
\begin{tabularx}{\linewidth}{@{}>{\raggedright\arraybackslash}Xccc@{}}
\toprule
\multicolumn{4}{@{}l}{\textbf{Panel A: Textual isotropic and anisotropic SPF predictors (pre-2023 $\to$ 2023--2026)}} \\
Predictor & $\log\mathrm{Var}_{\mathrm{sys}}$ & Sys.\ Share ($R^2_{\mathrm{FF}}$) & Null $p_{95}$ ($\log\mathrm{Var}_{\mathrm{sys}}$) \\
\midrule
White-$F$ pairwise law $1-\frac{2}{\pi}G_i^{\mathrm{U}}$ (2016--2022) & $-0.06$ ($-0.68$, $0.4\%$) & $-0.17$ ($-1.86$, $2.9\%$) & --- \\
Rank-1 market detachment $W_{1,g}(C_i,C_m)$ (2016--2022) & $-0.30$ ($-3.28$, $9.0\%$) & $-0.48$ ($-4.58$, $23.5\%$) & --- \\
White-$F$ SPF norm $\log\|z_i\|_2^2$ ($W_{1,g}$ PCoA, $K=10$) & $-0.16$ ($-1.77$, $2.6\%$) & $-0.43$ ($-5.05$, $18.1\%$) & --- \\
Pure quadratic $\log(z_i^\top \widehat\Sigma_F z_i)$ ($W_{1,g}$ PCoA, $K=10$) & $+0.06$ ($+0.66$, $0.4\%$) & $-0.20$ ($-2.20$, $3.8\%$) & --- \\
Cross-term $2\operatorname{Cov}(a_t,f_t)^\top z_i$ (levels, $K=10$) & $+0.53$ ($+5.70$, $28.3\%$) & $+0.52$ ($+6.18$, $27.4\%$) & --- \\
Full non-white $\log([1,z_i^\top]\widehat\Sigma_{[1,Z]}[1,z_i^\top]^\top)$ ($W_{1,g}$ 2016--2022, $K=5$) & $+0.12$ ($+1.19$, $1.3\%$) & $+0.00$ ($+0.02$, $0.0\%$) & $11.5\%$ ($p=0.956$) \\
Full non-white $\log([1,z_i^\top]\widehat\Sigma_{[1,Z]}[1,z_i^\top]^\top)$ ($W_{1,g}$ 2016--2022, $K=10$) & $+0.49$ ($+5.47$, $23.6\%$) & $+0.34$ ($+4.17$, $11.6\%$) & $17.6\%$ ($p=0.004$) \\
SPF $W_{1,g}$ peer operator ($K=5$, 12-mo.\ 2022) & $+0.32$ ($+3.25$, $10.3\%$) & $+0.15$ ($+1.73$, $2.1\%$) & $12.8\%$ ($p=0.136$) \\
SPF $W_{1,g}$ peer operator ($K=10$, 12-mo.\ 2022) & $+0.49$ ($+6.20$, $23.8\%$) & $+0.35$ ($+4.55$, $12.5\%$) & $15.1\%$ ($p=0.002$) \\
BKS 32-LDA topic PCA ($K=5$, 12-mo.\ 2022) & $-0.04$ ($-0.43$, $0.2\%$) & $-0.02$ ($-0.15$, $0.0\%$) & $5.8\%$ ($p=0.899$) \\
BKS 32-LDA topic PCA ($K=10$, 12-mo.\ 2022) & $+0.40$ ($+5.11$, $16.1\%$) & $+0.29$ ($+3.31$, $8.6\%$) & $13.3\%$ ($p=0.012$) \\
\midrule
\multicolumn{3}{@{}l}{\textbf{Panel B: Pre-2023 return benchmarks ($\hat\beta$, $t_{\mathrm{HC3}}$; $R^2/\bar R^2$)}} & \textbf{Frozen $R^2_{\mathrm{OOS}}$} \\
Pre-2023 $\log\mathrm{Var}_{\mathrm{sys}}$ alone & $+0.83$ ($+14.41$, $68.7\%$) & $+0.72$ ($+11.13$, $52.5\%$) & --- \\
Pre-2023 market beta $\hat\beta^{\mathrm{MKT}}_{\mathrm{pre}}$ alone & $+0.85$ ($+15.32$, $72.6\%$) & $+0.72$ ($+10.79$, $52.5\%$) & $65.1\%$ / $44.8\%$ \\
Pre-2023 Sys.\ Share $R^2_{\mathrm{FF,pre}}$ alone & $+0.39$ ($+5.34$, $15.6\%$) & $+0.80$ ($+15.80$, $63.7\%$) & --- \\
Joint: Non-white $W_{1,g}$ ($K=10$) + pre-2023 outcome & $-0.11$ ($-1.09$; $69.3/68.7\%$) & $+0.18$ ($+2.67$; $66.7/66.0\%$) & $22.8\%$ / $9.7\%$ \\
Joint: Non-white $W_{1,g}$ ($K=10$) + pre-2023 $\hat\beta^{\mathrm{MKT}}_{\mathrm{pre}}$ & $-0.02$ ($-0.21$; $72.6/72.1\%$) & --- & $64.4\%$ / --- \\
Joint: Detachment $W_{1,g}(C_i,C_m)$ + pre-2023 outcome & $-0.05$ ($-0.99$; $68.9/68.2\%$) & $-0.16$ ($-2.29$; $65.7/65.0\%$) & $7.8\%$ / $23.1\%$ \\
\bottomrule
\end{tabularx}
\end{table}

\begin{table}[tbp]
\centering\scriptsize
\setlength{\tabcolsep}{3.0pt}
\caption[Summary of core robustness and inferential diagnostics]{Core robustness and inferential diagnostics. All cross-sectional $G_i^{\mathrm{U}}$ and $D_i$ slopes (including rival-controls and linear-level rows) are standardized ($z$-scored predictor and outcome, SD per SD). The top block reports full-period (2016--2026) 128-article standardized cross-sectional $G_i^{\mathrm{U}}$ slopes on trailing FF5+MOM $\log\mathrm{Var}_{\mathrm{idio}}$ (plus strictly pre-2023 out-of-sample cone-centered ChronoBERT-2022 and frozen TF--IDF checks, distinct from pre-2023 out-of-sample standardized $D_i$ slopes). ChronoBERT-2022 uses a fixed 2022-12-31 pretraining-text cutoff (released 2025). \ppThesisOrStandalone{Full multi-panel tables appear in the accompanying online companion (\ppThesisCref{app:companion-essay-distributional-variance}).}{Full multi-panel tables appear in \Cref{app:p4-supp-tables}.}}
\label{tab:p4-core-diagnostics-summary}
\begin{tabularx}{\linewidth}{@{}>{\raggedright\arraybackslash}p{0.27\linewidth}>{\raggedright\arraybackslash}p{0.22\linewidth}>{\raggedright\arraybackslash}X>{\raggedright\arraybackslash}p{0.24\linewidth}@{}}
\toprule
Diagnostic dimension & Check / benchmark & Headline estimate ($t$ / $p$) & Auxiliary statistic \\
\midrule
Qwen3-Embedding-8B (4096-d, primary) & Cross-sec.\ $G_i^{\mathrm{U}} \to \log\mathrm{Var}_{\mathrm{idio}}$ & $-0.240$ ($-2.56$) & Qtrly $\mathrm{MMD}^2$: $+0.015$ ($+1.50$) \\
Qwen3-Embedding-8B MRL 32-d & Cross-sec.\ $G_i^{\mathrm{U}} \to \log\mathrm{Var}_{\mathrm{idio}}$ & $-0.199$ ($-2.42$) & Qtrly $\mathrm{MMD}^2$: $+0.010$ ($+0.93$) \\
Qwen3-Embedding-4B (2560-d) & Cross-sec.\ $G_i^{\mathrm{U}} \to \log\mathrm{Var}_{\mathrm{idio}}$ & $-0.265$ ($-2.95$) & Qtrly $\mathrm{MMD}^2$: $+0.014$ ($+1.36$) \\
Qwen3-Embedding-0.6B (1024-d) & Cross-sec.\ $G_i^{\mathrm{U}} \to \log\mathrm{Var}_{\mathrm{idio}}$ & $-0.245$ ($-2.23$) & Qtrly $\mathrm{MMD}^2$: $+0.014$ ($+1.34$) \\
BGE-M3 (1024-d) & Cross-sec.\ $G_i^{\mathrm{U}} \to \log\mathrm{Var}_{\mathrm{idio}}$ & $-0.092$ ($-0.97$) & Qtrly $\mathrm{MMD}^2$: $+0.008$ ($+0.88$) \\
BGE-large-en-v1.5 (1024-d) & Cross-sec.\ $G_i^{\mathrm{U}} \to \log\mathrm{Var}_{\mathrm{idio}}$ & $-0.096$ ($-1.04$) & Qtrly $\mathrm{MMD}^2$: $+0.008$ ($+0.79$) \\
EmbeddingGemma-300M (768-d) & Cross-sec.\ $G_i^{\mathrm{U}} \to \log\mathrm{Var}_{\mathrm{idio}}$ & $-0.098$ ($-1.07$) & Qtrly $\mathrm{MMD}^2$: $+0.009$ ($+0.96$) \\
ChronoBERT-2022 (fixed 2022-12-31, MLM) & Cross-sec.\ $G_i^{\mathrm{U}} \to \log\mathrm{Var}_{\mathrm{idio}}$ & $+0.031$ ($+0.34$) & Qtrly $\mathrm{MMD}^2$: $-0.004$ ($-0.47$) \\
TF--IDF document-cloud baseline & Cross-sec.\ $G_i^{\mathrm{U}} \to \log\mathrm{Var}_{\mathrm{idio}}$ & $-0.314$ ($-3.96$) & Qtrly $\mathrm{MMD}^2$: -- \\
ChronoBERT-2022 ABTT-3 (pre-2023 $\to$ OOS) & OOS $G_i^{\mathrm{U}} \to \log\mathrm{Var}_{\mathrm{idio}}$ & $-0.333$ ($-4.54$) & Cent.\ $-0.221$ ($-1.45$); ZCA $-0.333$ ($-4.15$) \\
Frozen pre-2023 TF--IDF (4096-feat, OOS) & OOS $G_i^{\mathrm{U}} \to \log\mathrm{Var}_{\mathrm{idio}}$ & $-0.304$ ($-3.92$) & $\bar G=1.470$; tot.\ $t=-2.61$ \\
OOS $D_i$ + $\log\mathrm{Vol}$ + $\hat\beta^{\mathrm{MKT}}$ + Sector FE & Cross-sec.\ rival controls & $-0.300$ ($-3.53$) & $R^2=48.7\%$ \\
Quarterly FE ($T=37$) $\log\mathrm{RV}^{\mathrm{FF}}$ & Dyn.\ FE / HPJ & FE $-0.042$ ($t_{\mathrm{DK}}=-3.89$; $t_{\mathrm{CGM}}=-2.40$) & HPJ $-0.055$ (no vol./$\beta$ ctrl.) \\
OOS Q5$-$Q1 \& 5Q GRS (2023--2026) & FF5+MOM $\alpha$ (frozen $D_i$) & $\hat\alpha=+6.49\%$ ($p=0.193$) & GRS $p=0.374$ \\
Annual Q5$-$Q1 \& 5Q GRS (2018--2025) & FF5+MOM $\alpha$ (lagged $D_{i,y-1}$) & $\hat\alpha=-4.84\%$ ($p=0.164$) & 5Q GRS $p=0.028$ \\
Linear-level OOS $\mathrm{Var}_{\mathrm{idio}} \sim G_i^{\mathrm{U}}$ & Thm.~\ref{thm:p4-white-f-diversification} functional form & $-0.190$ ($-1.99$) & Huber $p=0.072$ \\
Anisotropic $W_{1,g}$ SPF ($K=10$, OOS) & Within-sector null \& EIV & $R^2=23.6\%$ ($p=0.004$) & EIV boot SE 2.6 pp \\
ChronoBERT-2022 SPF ($K=10$, centroid PCoA) & OOS $\log\mathrm{Var}_{\mathrm{sys}}$ null & $R^2=23.5\%$ ($p=0.005$) & $W_{1,g}$ PCoA: $R^2=30.5\%$ ($p=0.002$) \\
Self-transport bias (raw vs.\ deb.\ $W_{2,g}^2$) & Qtrly cross-sec.\ $\log\mathrm{Var}_{\mathrm{idio}}$ & Raw $\ppnum[3]{p4-tav-cs-q-raw-beta}$ ($t=\ppnum[2]{p4-tav-cs-q-raw-t}$) & Deb.\ $\ppnum[3]{p4-tav-cs-q-deb-beta}$ ($t=\ppnum[2]{p4-tav-cs-q-deb-t}$); $\mathrm{MMD}^2$ $t=\ppnum[2]{p4-tav-cs-q-mmd2-t}$ \\
\bottomrule
\end{tabularx}
\end{table}

\ifdefined\ppEssayPrefix\else
\section{Extended proofs, worked examples, and scale bounds}
\label{app:p4-extended-proofs}

This section records the four-activity counterexample to
\Cref{prop:p4-remainder-and-diff}, the Lipschitz repositioning risk-change
bounds, the analytic sampling-expectation and proxy-bridge remarks following
\Cref{lem:p4-vstat-energy-bias}, the spherical within--between dispersion
identity, and the anisotropic $\Sigma_F$ scale-bridge theorem supporting
\Cref{sec:theory,sec:empirical-design,sec:results}.

To illustrate \Cref{prop:p4-remainder-and-diff} (Example~1), place four
mutually orthogonal unit activities $\{e_1, e_2, e_3, e_4\} \subset S^{d-1}$
($d \ge 4$) under the uniform market $M = (\tfrac{1}{4}, \tfrac{1}{4},
\tfrac{1}{4}, \tfrac{1}{4})$, where $G(M) = \frac{3\pi}{8}$ and $q_M = \frac{1}{4}$.
Compare firm $P = (\tfrac{1}{2}, \tfrac{1}{2}, 0, 0)$ against firm $P' =
\bigl(x, \tfrac{1-x}{3}, \tfrac{1-x}{3}, \tfrac{1-x}{3}\bigr)$ with $x =
\frac{1 + \sqrt{3}}{4} \approx \ppvalue{p4-md-r1-ex1-x}$.
Because $4x^2 - 2x = \frac{1}{2}$, $\mathrm{HHI}(P') = x^2 +
\frac{(1-x)^2}{3} = \frac{4x^2 - 2x + 1}{3} = \frac{1}{2} = \mathrm{HHI}(P)$
(\ppvalue{p4-md-r1-ex1-hhi}).
Hence both firms share $G = \frac{\pi}{4}$ ($\approx
\ppvalue{p4-md-r1-ex1-g}$), $q = \frac{1}{2}$, $A(\cdot, M) =
\frac{3\pi}{8}$, $L(\cdot, M) = \frac{\pi}{16}$ ($\approx
\ppvalue{p4-md-r1-ex1-l}$), $\beta^* = 1$, $S^* = \frac{1}{2}$, and identical
modeled variances $V = \sigma_F^2 / 2$, $V^{\mathrm{sys}} = V^\perp = \tau^2
= \sigma_F^2 / 4$.
Yet by \Cref{prop:p4-orthogonal-active-share}, $W_{1,g}(P, M) =
\frac{\pi}{4}$ ($\approx \ppvalue{p4-md-r1-ex1-w1-p}$) whereas $W_{1,g}(P',
M) = \frac{\pi\sqrt{3}}{8}$ ($\approx \ppvalue{p4-md-r1-ex1-w1-pp}$), with
distinct remainders $R_\Phi(P, M) = \frac{3\pi}{16}$ versus $R_\Phi(P', M) =
\frac{(2\sqrt{3} - 1)\pi}{16}$, distinct Shannon entropies $\ln 2 \approx
\ppvalue{p4-md-r1-ex1-ent-p}$ versus $\approx \ppvalue{p4-md-r1-ex1-ent-pp}$,
and distinct benchmark differences $W_{1,g}(P, M) - D(P) = 0$ (since $D(P) =
\frac{\pi}{4}$ at $e_1$) versus $W_{1,g}(P', M) - D(P') = \frac{(2\sqrt{3} -
3)\pi}{8} > 0$ (since $D(P') = \frac{(3 - \sqrt{3})\pi}{8}$ at $e_1$).
Thus $W_{1,g}$, $R_\Phi$, $W_{1,g} - D$, and entropy all rank two firms
differently despite identical risk profiles.

\begin{proposition}[Lipschitz risk-change bounds under repositioning]
  \label{prop:p4-repositioning-risk-bounds}
  For any finite-support unit-sphere laws $P, P', M$ on $S^{d-1}$ and any
  $\sigma_F \in \mathbb{R}$, under the Gaussian hemisphere carrier
  \eqref{eq:p4-hemisphere-kernel},
  \begin{align}
    \lvert A(P', M) - A(P, M) \rvert &\le W_{1,g}(P, P'), \nonumber \\
    \lvert G(P') - G(P) \rvert &\le 2 W_{1,g}(P, P'), \nonumber \\
    \lvert V_{P'} - V_P \rvert &\le \frac{4\sigma_F^2}{\pi} W_{1,g}(P, P'),
    \nonumber \\
    \bigl\lvert \operatorname{Cov}(r_{P'}, r_M) - \operatorname{Cov}(r_P,
    r_M) \bigr\rvert &\le \frac{2\sigma_F^2}{\pi} W_{1,g}(P, P').
    \label{eq:p4-repositioning-bounds}
  \end{align}
\end{proposition}

\begin{proof}
  For any fixed $y \in S^{d-1}$ and any coupling $\gamma \in \Pi(P, P')$, the
  triangle inequality gives $\lvert A(P', \delta_y) - A(P, \delta_y) \rvert =
  \lvert \mathbb{E}_\gamma[d_g(X', y) - d_g(X, y)] \rvert \le
  \mathbb{E}_\gamma[d_g(X, X')]$.
  Averaging over $y \sim M$ and taking the infimum over $\gamma \in \Pi(P,
  P')$ yields $\lvert A(P', M) - A(P, M) \rvert \le W_{1,g}(P, P')$.
  By symmetry of $d_g$, for any second pair $(Q, Q')$, $\lvert A(P', Q') -
  A(P, Q) \rvert \le \lvert A(P', Q') - A(P, Q') \rvert + \lvert A(P, Q') -
  A(P, Q) \rvert \le W_{1,g}(P, P') + W_{1,g}(Q, Q')$; setting $Q = P$ and
  $Q' = P'$ gives $\lvert G(P') - G(P) \rvert \le 2 W_{1,g}(P, P')$.
  Applying $V_P = \sigma_F^2(1 - \frac{2}{\pi} G(P))$ and
  $\operatorname{Cov}(r_P, r_M) = \sigma_F^2(1 - \frac{2}{\pi} A(P, M))$
  gives the final two inequalities of \eqref{eq:p4-repositioning-bounds}.
\end{proof}

Taking expectations in \Cref{lem:p4-vstat-energy-bias} over independent
i.i.d.\ samples $X_1, \dots, X_n \sim \Omega_i$ and $Y_1, \dots, Y_m \sim
\Omega_M$ yields (analytically, outside the formal manifest)
$\mathbb{E}[G_U(\hat{P})] = G(\Omega_i)$, $\mathbb{E}[G_V(\hat{P})] =
\frac{n-1}{n} G(\Omega_i)$, $\mathbb{E}[\frac{1}{2}\hat{\mathcal{E}}_U] =
L_{\Omega_i \Omega_M}$, and upward $V$-statistic bias
$\mathbb{E}[\frac{1}{2}\hat{\mathcal{E}}_V] - L_{\Omega_i \Omega_M} =
\frac{1}{2n} G(\Omega_i) + \frac{1}{2m} G(\Omega_M) \ge 0$.
Moreover, writing $W_{1,g}(\mu, \nu) = \sup_{f \in \mathcal{F}_1} (\int f\,
d\mu - \int f\, d\nu)$ over $1$-Lipschitz functions on compact $(S^{d-1},
d_g)$ and applying Jensen's inequality ($\mathbb{E}[\sup_f \cdot] \ge \sup_f
\mathbb{E}[\cdot]$) gives $\mathbb{E}[W_{1,g}(\hat{P}, \hat{M})] \ge \sup_{f
\in \mathcal{F}_1}(\int f\, d\Omega_i - \int f\, d\Omega_M) =
W_{1,g}(\Omega_i, \Omega_M)$.
Consequently, pairing empirical $W_{1,g}(\hat{P}, \hat{M})$ with unbiased
$\frac{1}{2}\hat{\mathcal{E}}_U$ directs all upward finite-sample transport
bias into the remainder $\hat{R}_\Phi^{\mathrm{U}} := W_{1,g}(\hat{P}, \hat{M})
- \frac{1}{2}\hat{\mathcal{E}}_U$, giving
$\mathbb{E}[\hat{R}_\Phi^{\mathrm{U}}] - R_{\Omega_i \Omega_M} =
\mathbb{E}[W_{1,g}(\hat{P}, \hat{M})] - W_{1,g}(\Omega_i, \Omega_M) \ge 0$.
When $\hat{M} = N^{-1}\sum_{j=1}^N \hat{P}_j$ is the equal-weighted internal
mixture of $N$ firm clouds of sizes $k_j \ge 2$ (including firm $i$ itself)
and $\delta_j := G_U(\hat{P}_j) / k_j$, $A_V(i, \hat{M}) - A_U(i, \hat{M}) =
-\delta_i / N$ and $G_V(\hat{M}) - G_U(\hat{M}) = -N^{-2}\sum_{j=1}^N
\delta_j$, so the exact internal-mixture bias is $L_i^{\mathrm{V}} -
L_i^{\mathrm{U}} = (\frac{1}{2} - \frac{1}{N})\delta_i +
\frac{1}{2N^2}\sum_{j=1}^N \delta_j$.
Note also that uniform relative reporting intensity across
$\operatorname{supp}(P_i)$ in \eqref{eq:p4-observation-bridge} is sufficient
but not necessary for $G(\Omega_i) = G(P_i)$: for $P_i = (0.2, 0.8)$
separated by angle $\theta > 0$, $\psi = (16, 1)$ swaps weights to $\Omega_i
= (0.8, 0.2) \neq P_i$ while keeping $G(\Omega_i) = G(P_i) = 0.32\,\theta$.
Finally, for the factor-of-two ranking wedge in
\Cref{prop:p4-mad-variance-bounds}, a two-site cloud with weights $(p, 1 -
p)$, $\frac{1}{2} \le p < 1$, and angle $\theta$ has median at the heavier
site, $D = (1 - p)\theta$, $G = 2p(1 - p)\theta$, $G / D = 2p$ with $1 \le G
/ D < 2$: $(p = 0.50, \theta = 1.0)$ gives $D = G = 0.50$, whereas $(p = 0.75,
\theta = 1.6)$ gives smaller $D = 0.40$ yet larger $G = 0.60$.

\subsection{Within--between ANOVA and anisotropic scale bridge}
\label{app:p4-gelbrich-perturbation}

Aggregating finite-support firm clouds $C_1, \dots, C_N$ with weights $w_i
\ge 0$ summing to one defines $\bar{C}_w := \sum_{i=1}^N w_i C_i$.

\begin{proposition}[Spherical within--between dispersion identity]
  \label{prop:p4-within-between-anova}
  For any finite-support unit-sphere firm clouds $C_1, \dots, C_N$ and
  weights $w_i \ge 0$ summing to one,
  \begin{equation}
    G(\bar{C}_w)
    = \sum_{i=1}^N w_i G(C_i)
    + \frac{1}{2} \sum_{i=1}^N \sum_{j=1}^N w_i w_j \mathcal{E}_g(C_i, C_j)
    = \sum_{i=1}^N w_i G(C_i) + 2 \sum_{i=1}^N w_i L_{C_i \bar{C}_w},
    \label{eq:p4-spherical-anova}
  \end{equation}
  and $\lVert b(\bar{C}_w) \rVert_{\mathcal{H}}^2 = \sum_{i=1}^N w_i \bigl(1 -
  \frac{2}{\pi} G(C_i)\bigr) - \frac{1}{\pi}\sum_{i,j=1}^N w_i w_j
  \mathcal{E}_g(C_i, C_j)$.
\end{proposition}

\begin{proof}[Proof of \Cref{prop:p4-within-between-anova}]
  Substituting $A_{C_i C_j} = \frac{1}{2}\mathcal{E}_g(C_i, C_j) +
  \frac{1}{2} G(C_i) + \frac{1}{2} G(C_j)$ into $G(\bar{C}_w) = \sum_{i,j=1}^N
  w_i w_j A_{C_i C_j}$ yields the first equality of \eqref{eq:p4-spherical-anova}.
  Since $\sum_i w_i A_{C_i \bar{C}_w} = G(\bar{C}_w)$, $\sum_i w_i L_{C_i
  \bar{C}_w} = \frac{1}{2}\bigl(G(\bar{C}_w) - \sum_i w_i G(C_i)\bigr)$, giving the
  second equality; inserting into $\lVert b(\bar{C}_w) \rVert_{\mathcal{H}}^2
  = 1 - \frac{2}{\pi} G(\bar{C}_w)$ gives the norm formula.
\end{proof}

Evaluating \eqref{eq:p4-spherical-anova} with equal weights $w_i = 1 / N$
across complete firm--quarter $V$-statistic clouds confirms the identity to
machine precision (maximum residual \ppnume[2]{p4-xpr-anova-max-err},
diagonal error \ppnume[2]{p4-xpr-anova-diag-err}): within-firm dispersion
accounts for \ppnum[1]{p4-xpr-anova-within-pct}\%
(\ppnum[3]{p4-xpr-anova-within-g} radians) and half the weighted between-firm
energy accounts for \ppnum[1]{p4-xpr-anova-between-pct}\%
(\ppnum[3]{p4-xpr-anova-between-eg} radians) of total market dispersion
(\ppnum[3]{p4-xpr-anova-total-g} radians).

Next, factoring a nonsingular anisotropic factor covariance as $\Sigma_F =
T^\top T$ links unnormalized linear exposure variance
$b_{\mathrm{lin}}(p)^\top \Sigma_F b_{\mathrm{lin}}(p)$ ($b_{\mathrm{lin}}(p)
:= \sum_{a \in A} p_a x_a$) to the whitened unit-sphere hemisphere carrier
$\Phi_\Sigma(x_a) := \Phi(\widehat{x}_a)$ with $\widehat{x}_a := T x_a /
\lVert T x_a \rVert_2$.
Write $s_{\mathrm{avg}}(p) := \sum_{a \in A} p_a \lVert T x_a \rVert_2$,
$p^{\mathrm{tilt}}_a := p_a \lVert T x_a \rVert_2 / s_{\mathrm{avg}}(p)$,
$\Psi_\Sigma(x_a) := \lVert T x_a \rVert_2 \Phi_\Sigma(x_a)$,
$d_{g,\Sigma}(x_a, x_b) := d_g(\widehat{x}_a, \widehat{x}_b)$, $G_\Sigma(p)
:= \sum_{a,b} p_a p_b d_{g,\Sigma}(x_a, x_b)$,
\[
  \Delta_{\mathrm{scale}}^{\mathrm{hem}}(T, x, p)
  := \frac{2}{\pi} \sum_{a,b} p_a p_b
  \bigl(s_{\mathrm{avg}}(p)^2 - \lVert T x_a \rVert_2 \lVert T x_b \rVert_2\bigr)
  d_{g,\Sigma}(x_a, x_b),
\]
and
\[
  \Delta_{\mathrm{ker}}(T, x, p)
  := \sum_{a,b} p_a p_b \lVert T x_a \rVert_2 \lVert T x_b \rVert_2
  \Bigl(\cos d_{g,\Sigma}(x_a, x_b)
  - \Bigl(1 - \frac{2}{\pi} d_{g,\Sigma}(x_a, x_b)\Bigr)\Bigr).
\]

\begin{theorem}[Anisotropic $\Sigma_F$ scale bridge and scale-MAD error
  bound]\label{thm:p6-bc-anisotropic-scale}
  Let $T : \mathbb{R}^d \to \mathbb{R}^d$ be nonsingular with $\Sigma_F =
  T^\top T$, let $\{x_a\}_{a \in A} \subset \mathbb{R}^d \setminus \{0\}$,
  and let $p$ be a probability distribution on $A$.
  \begin{enumerate}
    \item \emph{Scale-tilted identities.}
      We have $\lVert \Psi_\Sigma(x_a) \rVert_{\mathcal{H}}^2 = \langle x_a,
      \Sigma_F x_a \rangle$ and
      \begin{align*}
        \langle b_{\mathrm{lin}}(p), \Sigma_F b_{\mathrm{lin}}(p) \rangle
        &= s_{\mathrm{avg}}(p)^2
        \lVert b_{\mathrm{lin}}(p^{\mathrm{tilt}}; \widehat{x}) \rVert_2^2, \\
        \Bigl\lVert \sum_{a \in A} p_a \Psi_\Sigma(x_a)
        \Bigr\rVert_{\mathcal{H}}^2
        &= s_{\mathrm{avg}}(p)^2
        \left(1 - \frac{2}{\pi} G_\Sigma(p^{\mathrm{tilt}})\right).
      \end{align*}
    \item \emph{Exact two-residual bridge.}
      With $b_\Sigma(p) := \sum_{a \in A} p_a \Phi_\Sigma(x_a)$,
      \[
        \langle b_{\mathrm{lin}}(p), \Sigma_F b_{\mathrm{lin}}(p) \rangle
        = s_{\mathrm{avg}}(p)^2 \lVert b_\Sigma(p) \rVert_{\mathcal{H}}^2
        + \Delta_{\mathrm{scale}}^{\mathrm{hem}}(T, x, p)
        + \Delta_{\mathrm{ker}}(T, x, p),
      \]
      where $\Delta_{\mathrm{scale}}^{\mathrm{hem}} = 0$ on constant-scale
      clouds and $\Delta_{\mathrm{ker}} = 0$ on $\Sigma_F$-orthogonal clouds.
    \item \emph{Scale-MAD bound.}
      Both $\lvert \lVert T b_{\mathrm{lin}}(p) \rVert_2 -
      s_{\mathrm{avg}}(p) \lVert b_{\mathrm{lin}}(p; \widehat{x}) \rVert_2
      \rvert$ and $\lvert \lVert \sum_{a \in A} p_a \Psi_\Sigma(x_a)
      \rVert_{\mathcal{H}} - s_{\mathrm{avg}}(p) \lVert b_\Sigma(p)
      \rVert_{\mathcal{H}} \rvert$ are at most $\sum_{a \in A} p_a \lvert
      \lVert T x_a \rVert_2 - s_{\mathrm{avg}}(p) \rvert$.
  \end{enumerate}
\end{theorem}

\begin{proof}[Proof of \Cref{thm:p6-bc-anisotropic-scale}]
  Set $s_a := \lVert T x_a \rVert_2 > 0$ so $T x_a = s_a \widehat{x}_a$.
  \emph{Part~1} follows from $\lVert \Phi_\Sigma(x_a) \rVert_{\mathcal{H}}^2
  = 1$, $T b_{\mathrm{lin}}(p) = s_{\mathrm{avg}}(p)\,
  b_{\mathrm{lin}}(p^{\mathrm{tilt}}; \widehat{x})$, $\sum_a p_a
  \Psi_\Sigma(x_a) = s_{\mathrm{avg}}(p) \sum_a p_a^{\mathrm{tilt}}
  \Phi_\Sigma(x_a)$, and \Cref{thm:p4-white-f-diversification} on $\{\widehat{x}_a\}$.
  \emph{Part~2:} expanding $\lVert T b_{\mathrm{lin}}(p) \rVert_2^2 =
  \sum_{a,b} p_a p_b s_a s_b \cos d_{g,\Sigma}(x_a, x_b)$, adding and
  subtracting $\sum_{a,b} p_a p_b s_a s_b (1 - \frac{2}{\pi}
  d_{g,\Sigma}(x_a, x_b))$, and subtracting $s_{\mathrm{avg}}(p)^2 \lVert
  b_\Sigma(p) \rVert_{\mathcal{H}}^2 = s_{\mathrm{avg}}(p)^2 -
  \frac{2}{\pi}\sum_{a,b} p_a p_b s_{\mathrm{avg}}(p)^2 d_{g,\Sigma}(x_a,
  x_b)$ leaves $\Delta_{\mathrm{scale}}^{\mathrm{hem}} +
  \Delta_{\mathrm{ker}}$; the first vanishes when $s_a \equiv
  s_{\mathrm{avg}}(p)$ and the second when $d_{g,\Sigma}(x_a, x_b) \in \{0,
  \pi / 2\}$ (since $\cos\theta = 1 - \frac{2}{\pi}\theta$ there).
  \emph{Part~3} follows from the reverse triangle inequality: $\lvert \lVert
  T b_{\mathrm{lin}}(p) \rVert_2 - s_{\mathrm{avg}}(p) \lVert
  b_{\mathrm{lin}}(p; \widehat{x}) \rVert_2 \rvert \le \lVert \sum_a p_a (s_a
  - s_{\mathrm{avg}}(p)) \widehat{x}_a \rVert_2 \le \sum_a p_a \lvert s_a -
  s_{\mathrm{avg}}(p) \rvert$, and identically with $\Phi_\Sigma(x_a)$ in
  place of $\widehat{x}_a$.
\end{proof}

\section{Supplementary empirical tables}
\label{app:p4-supp-tables}

This section collects the full benchmark, functional-form, sampling,
reference-center, topic-relatedness, timing, dollar-volume, and baseline
empirical tables summarized in \Cref{sec:results,sec:p4-core-diagnostics}.

\begin{table}[tbp]
\centering\scriptsize
\caption[Factor-model benchmark alternatives (OOS and full)]{Cross-sectional univariate regressions across four return-model benchmarks (FF5+MOM, CAPM, leave-one-out internal equal-weight, and leave-one-out internal dollar-volume) in OOS (2023--2026) and full (2016--2026) samples ($N=100$). Cells report unstandardized slope $\hat b$ (HC3 $t$, $R^2$); OOS uses pre-2023 Qwen3-8B clouds and full uses full-period clouds.}
\label{tab:p4-rev-app-factors}
\setlength{\tabcolsep}{2.4pt}
\resizebox{\linewidth}{!}{\begin{tabular}{@{}lllcccc@{}}
\toprule
Window & Model & Predictor & Sys.\ share & $\log\mathrm{Var}_{\mathrm{sys}}$ & $\log\mathrm{Var}_{\mathrm{idio}}$ & $\log\mathrm{Var}_{\mathrm{active}}$ \\
\midrule
OOS & FF5+MOM & $G_i$ & $+$0.65 ($+$1.86, 2.9\%) & $+$1.46 ($+$0.68, 0.4\%) & $-$2.75 ($-$2.38, 4.1\%) & $-$2.14 ($-$2.00, 3.3\%) \\
OOS & FF5+MOM & $W_i$ & $-$2.94 ($-$4.58, 23.5\%) & $-$11.31 ($-$3.28, 9.0\%) & $+$5.00 ($+$2.23, 5.3\%) & $+$3.48 ($+$1.64, 3.4\%) \\
OOS & FF5+MOM & $L_i^{\mathrm{EW}}$ & $-$3.57 ($-$3.90, 19.6\%) & $-$10.93 ($-$2.52, 4.8\%) & $+$9.38 ($+$4.45, 10.5\%) & $+$6.86 ($+$3.35, 7.4\%) \\
OOS & FF5+MOM & $\log L_i^{\mathrm{EW}}$ & $-$0.19 ($-$5.86, 26.2\%) & $-$0.55 ($-$2.93, 6.0\%) & $+$0.45 ($+$4.30, 12.1\%) & $+$0.33 ($+$3.58, 8.5\%) \\
OOS & CAPM & $G_i$ & $+$0.41 ($+$1.36, 1.5\%) & $+$1.08 ($+$0.26, 0.1\%) & $-$2.38 ($-$2.09, 3.4\%) & $-$2.14 ($-$2.00, 3.3\%) \\
OOS & CAPM & $W_i$ & $-$2.15 ($-$4.33, 16.4\%) & $-$13.72 ($-$2.15, 3.6\%) & $+$3.26 ($+$1.42, 2.5\%) & $+$3.48 ($+$1.64, 3.4\%) \\
OOS & CAPM & $L_i^{\mathrm{EW}}$ & $-$2.50 ($-$3.54, 12.6\%) & $-$10.57 ($-$1.19, 1.2\%) & $+$7.24 ($+$3.35, 7.0\%) & $+$6.86 ($+$3.35, 7.4\%) \\
OOS & CAPM & $\log L_i^{\mathrm{EW}}$ & $-$0.13 ($-$4.82, 17.1\%) & $-$0.59 ($-$1.40, 1.9\%) & $+$0.34 ($+$3.33, 7.4\%) & $+$0.33 ($+$3.58, 8.5\%) \\
OOS & LOO EW & $G_i$ & $+$0.25 ($+$0.95, 0.6\%) & $-$0.22 ($-$0.09, 0.0\%) & $-$2.18 ($-$1.86, 2.6\%) & $-$1.96 ($-$1.75, 2.3\%) \\
OOS & LOO EW & $W_i$ & $-$2.11 ($-$4.19, 16.2\%) & $-$10.66 ($-$2.56, 5.4\%) & $+$3.31 ($+$1.39, 2.4\%) & $+$3.27 ($+$1.44, 2.6\%) \\
OOS & LOO EW & $L_i^{\mathrm{EW}}$ & $-$2.23 ($-$3.57, 10.2\%) & $-$7.05 ($-$1.44, 1.3\%) & $+$6.97 ($+$3.04, 5.9\%) & $+$6.41 ($+$2.86, 5.6\%) \\
OOS & LOO EW & $\log L_i^{\mathrm{EW}}$ & $-$0.12 ($-$4.11, 14.0\%) & $-$0.39 ($-$1.58, 2.0\%) & $+$0.32 ($+$3.11, 6.3\%) & $+$0.30 ($+$3.07, 6.2\%) \\
OOS & LOO DV & $G_i$ & $+$0.34 ($+$1.26, 1.4\%) & $-$2.22 ($-$0.58, 0.2\%) & $-$2.27 ($-$2.04, 3.2\%) & $-$1.92 ($-$2.03, 3.7\%) \\
OOS & LOO DV & $W_i$ & $-$1.64 ($-$4.16, 12.7\%) & $-$12.61 ($-$2.00, 2.9\%) & $+$2.40 ($+$1.01, 1.4\%) & $+$3.20 ($+$1.68, 4.0\%) \\
OOS & LOO DV & $L_i^{\mathrm{EW}}$ & $-$1.91 ($-$3.42, 9.8\%) & $-$4.17 ($-$0.57, 0.2\%) & $+$6.24 ($+$2.77, 5.4\%) & $+$6.13 ($+$3.26, 8.4\%) \\
OOS & LOO DV & $\log L_i^{\mathrm{EW}}$ & $-$0.10 ($-$4.23, 13.0\%) & $-$0.28 ($-$0.72, 0.4\%) & $+$0.28 ($+$2.79, 5.4\%) & $+$0.30 ($+$3.70, 9.9\%) \\
OOS & LOO DV & $\log L_i^{\mathrm{DV}}$ & $-$0.10 ($-$4.45, 14.2\%) & $-$0.49 ($-$1.33, 1.3\%) & $+$0.13 ($+$1.20, 1.3\%) & $+$0.18 ($+$1.96, 3.8\%) \\
\midrule
Full & FF5+MOM & $G_i$ & $+$0.48 ($+$1.36, 2.1\%) & $-$0.41 ($-$0.30, 0.1\%) & $-$2.70 ($-$2.35, 4.8\%) & $-$2.17 ($-$2.02, 3.9\%) \\
Full & FF5+MOM & $W_i$ & $-$2.61 ($-$5.02, 19.5\%) & $-$6.09 ($-$3.18, 5.5\%) & $+$5.81 ($+$3.22, 6.9\%) & $+$3.09 ($+$1.76, 2.5\%) \\
Full & FF5+MOM & $L_i^{\mathrm{EW}}$ & $-$2.99 ($-$3.92, 15.5\%) & $-$4.80 ($-$1.95, 2.1\%) & $+$9.00 ($+$4.00, 10.1\%) & $+$6.16 ($+$3.33, 5.9\%) \\
Full & FF5+MOM & $\log L_i^{\mathrm{EW}}$ & $-$0.16 ($-$4.97, 22.5\%) & $-$0.26 ($-$2.10, 3.2\%) & $+$0.45 ($+$4.52, 12.9\%) & $+$0.29 ($+$3.30, 6.9\%) \\
Full & CAPM & $G_i$ & $+$0.36 ($+$1.16, 1.7\%) & $-$0.60 ($-$0.46, 0.2\%) & $-$2.38 ($-$2.15, 4.2\%) & $-$2.17 ($-$2.02, 3.9\%) \\
Full & CAPM & $W_i$ & $-$1.70 ($-$4.72, 12.0\%) & $-$4.73 ($-$2.58, 3.2\%) & $+$3.31 ($+$1.85, 2.6\%) & $+$3.09 ($+$1.76, 2.5\%) \\
Full & CAPM & $L_i^{\mathrm{EW}}$ & $-$2.16 ($-$3.51, 11.8\%) & $-$3.64 ($-$1.44, 1.1\%) & $+$6.65 ($+$3.51, 6.3\%) & $+$6.16 ($+$3.33, 5.9\%) \\
Full & CAPM & $\log L_i^{\mathrm{EW}}$ & $-$0.11 ($-$4.36, 16.1\%) & $-$0.20 ($-$1.62, 1.8\%) & $+$0.31 ($+$3.36, 6.9\%) & $+$0.29 ($+$3.30, 6.9\%) \\
Full & LOO EW & $G_i$ & $+$0.23 ($+$0.86, 0.7\%) & $-$1.08 ($-$0.90, 0.5\%) & $-$2.20 ($-$2.02, 3.5\%) & $-$1.92 ($-$1.84, 3.0\%) \\
Full & LOO EW & $W_i$ & $-$1.70 ($-$4.24, 11.3\%) & $-$4.41 ($-$2.27, 2.8\%) & $+$3.46 ($+$1.95, 2.7\%) & $+$3.14 ($+$1.80, 2.5\%) \\
Full & LOO EW & $L_i^{\mathrm{EW}}$ & $-$1.87 ($-$3.30, 8.3\%) & $-$2.29 ($-$0.90, 0.5\%) & $+$6.35 ($+$3.47, 5.6\%) & $+$5.67 ($+$3.18, 4.9\%) \\
Full & LOO EW & $\log L_i^{\mathrm{EW}}$ & $-$0.10 ($-$3.61, 11.9\%) & $-$0.14 ($-$1.12, 0.9\%) & $+$0.29 ($+$3.28, 6.3\%) & $+$0.27 ($+$3.06, 5.7\%) \\
Full & LOO DV & $G_i$ & $+$0.29 ($+$0.95, 1.3\%) & $-$0.72 ($-$0.45, 0.2\%) & $-$2.26 ($-$2.19, 4.5\%) & $-$1.88 ($-$1.95, 4.5\%) \\
Full & LOO DV & $W_i$ & $-$1.24 ($-$3.75, 7.3\%) & $-$4.16 ($-$1.95, 1.7\%) & $+$2.40 ($+$1.35, 1.6\%) & $+$2.57 ($+$1.69, 2.6\%) \\
Full & LOO DV & $L_i^{\mathrm{EW}}$ & $-$1.67 ($-$2.82, 8.0\%) & $-$3.04 ($-$0.99, 0.6\%) & $+$5.65 ($+$3.14, 5.3\%) & $+$5.37 ($+$3.08, 6.9\%) \\
Full & LOO DV & $\log L_i^{\mathrm{EW}}$ & $-$0.09 ($-$3.38, 10.9\%) & $-$0.17 ($-$1.16, 0.9\%) & $+$0.25 ($+$2.88, 5.5\%) & $+$0.26 ($+$3.34, 8.5\%) \\
Full & LOO DV & $\log L_i^{\mathrm{DV}}$ & $-$0.10 ($-$3.98, 16.8\%) & $-$0.31 ($-$2.25, 3.4\%) & $+$0.18 ($+$2.19, 3.2\%) & $+$0.21 ($+$2.67, 6.2\%) \\
\bottomrule
\end{tabular}}
\end{table}

\begin{table}[tbp]
\centering\scriptsize
\caption[Functional form and influence diagnostics]{Functional-form sensitivity and single-firm influence diagnostics on OOS 2023--2026 FF5+MOM outcomes ($N=100$). All firms are retained; Panel~B reports maximum hat-matrix leverage $h_{ii}$, maximum Cook's distance $D_i$ (and count exceeding $4/N=0.04$), LOFO slope and HC3 $t$-statistic ranges, and the five highest-Cook's-$D$ tickers. Taking $\log L_i^{\mathrm{EW}}$ compresses right-tail leverage (e.g., MANU) without removing observations.}
\label{tab:p4-rev-app-funcform}
\setlength{\tabcolsep}{2.4pt}
\resizebox{\linewidth}{!}{\begin{tabular}{@{}lcrlll@{}}
\toprule
\multicolumn{6}{@{}l}{\textbf{Panel A: Functional-form comparison (OOS 2023--2026 FF5+MOM; $\hat b$, HC3 $t$, $R^2$)}} \\
Measure & Transform & Sys.\ share & $\mathrm{logit}$(share) & $\log V_{\mathrm{idio}}$ & $\log V_{\mathrm{sys}}$ \\
\midrule
$L_i^{\mathrm{EW}}$ & raw & $-$3.57 ($-$3.90, 19.6\%) & $-$20.31 ($-$4.71, 19.9\%) & $+$9.38 ($+$4.45, 10.5\%) & $-$10.93 ($-$2.52, 4.8\%) \\
$L_i^{\mathrm{EW}}$ & sqrt & $-$1.73 ($-$5.21, 23.4\%) & $-$9.59 ($-$5.39, 22.6\%) & $+$4.35 ($+$4.27, 11.5\%) & $-$5.23 ($-$2.83, 5.6\%) \\
$L_i^{\mathrm{EW}}$ & log & $-$0.19 ($-$5.86, 26.2\%) & $-$1.01 ($-$5.66, 24.2\%) & $+$0.45 ($+$4.30, 12.1\%) & $-$0.55 ($-$2.93, 6.0\%) \\
$L_i^{\mathrm{samp}}$ & raw & $-$3.76 ($-$3.69, 21.0\%) & $-$21.24 ($-$4.63, 21.1\%) & $+$9.25 ($+$4.34, 9.9\%) & $-$11.99 ($-$2.58, 5.6\%) \\
$L_i^{\mathrm{samp}}$ & sqrt & $-$1.89 ($-$5.26, 25.2\%) & $-$10.43 ($-$5.68, 24.1\%) & $+$4.41 ($+$4.10, 10.6\%) & $-$6.03 ($-$3.17, 6.7\%) \\
$L_i^{\mathrm{samp}}$ & log & $-$0.21 ($-$6.30, 28.5\%) & $-$1.15 ($-$6.22, 26.1\%) & $+$0.47 ($+$4.08, 11.0\%) & $-$0.67 ($-$3.48, 7.4\%) \\
$W_i$ (128/200) & raw & $-$2.94 ($-$4.58, 23.5\%) & $-$16.31 ($-$5.53, 22.8\%) & $+$5.00 ($+$2.23, 5.3\%) & $-$11.31 ($-$3.28, 9.0\%) \\
$W_i$ (128/200) & sqrt & $-$6.47 ($-$4.69, 23.8\%) & $-$35.83 ($-$5.61, 23.0\%) & $+$10.90 ($+$2.22, 5.2\%) & $-$24.93 ($-$3.35, 9.2\%) \\
$W_i$ (128/200) & log & $-$3.56 ($-$4.80, 24.1\%) & $-$19.68 ($-$5.68, 23.2\%) & $+$5.94 ($+$2.20, 5.2\%) & $-$13.73 ($-$3.42, 9.3\%) \\
$G_i$ (V-stat) & raw & $+$0.65 ($+$1.86, 2.9\%) & $+$4.21 ($+$1.93, 3.9\%) & $-$2.75 ($-$2.38, 4.1\%) & $+$1.46 ($+$0.68, 0.4\%) \\
$G_i$ (V-stat) & sqrt & $+$1.46 ($+$1.90, 3.0\%) & $+$9.48 ($+$1.94, 3.9\%) & $-$6.13 ($-$2.36, 4.0\%) & $+$3.36 ($+$0.71, 0.4\%) \\
$G_i$ (V-stat) & log & $+$0.82 ($+$1.93, 3.0\%) & $+$5.33 ($+$1.96, 4.0\%) & $-$3.40 ($-$2.33, 4.0\%) & $+$1.93 ($+$0.74, 0.4\%) \\
\midrule
\multicolumn{6}{@{}l}{\textbf{Panel B: Leverage, Cook's $D$, and leave-one-firm-out (LOFO) ranges (all 100 firms retained)}} \\
Regression & $\max h_{ii}$ & $\max D_i$ ($n>4/N$) & LOFO $\hat b$ range & LOFO $t_{\mathrm{HC3}}$ range & Top-5 by Cook's $D$ \\
\midrule
$L_i^{\mathrm{EW}} \to$ share & 0.310 & 0.376 (5) & [$-$4.20, $-$3.39] & [$-$4.02, $-$3.42] & MANU (0.376), RACE (0.083), MSCI (0.062), BAC (0.054), GS (0.042) \\
$\log L_i^{\mathrm{EW}} \to$ share & 0.114 & 0.067 (7) & [$-$0.19, $-$0.18] & [$-$6.21, $-$5.38] & BAC (0.067), PG (0.050), GS (0.047), KO (0.042), C (0.042) \\
$L_i^{\mathrm{samp}} \to$ share & 0.324 & 0.543 (5) & [$-$4.51, $-$3.57] & [$-$4.07, $-$3.15] & MANU (0.543), RACE (0.109), BAC (0.056), MSCI (0.046), GS (0.043) \\
$\log L_i^{\mathrm{samp}} \to$ share & 0.123 & 0.068 (4) & [$-$0.22, $-$0.20] & [$-$6.62, $-$5.83] & BAC (0.068), GS (0.045), RACE (0.043), WMT (0.043), C (0.040) \\
$W_i \to$ share & 0.258 & 0.274 (5) & [$-$3.33, $-$2.78] & [$-$4.63, $-$4.08] & MANU (0.274), RACE (0.128), BAC (0.063), GS (0.045), C (0.044) \\
$L_i^{\mathrm{EW}} \to \log V_{\mathrm{idio}}$ & 0.310 & 0.052 (2) & [$+$8.86, $+$10.21] & [$+$3.06, $+$4.81] & INTC (0.052), RACE (0.049), MSCI (0.032), TSLA (0.032), ORCL (0.030) \\
$\log L_i^{\mathrm{EW}} \to \log V_{\mathrm{idio}}$ & 0.114 & 0.063 (2) & [$+$0.41, $+$0.48] & [$+$3.83, $+$4.58] & MANU (0.063), INTC (0.052), BRK-A (0.035), ORCL (0.033), TSLA (0.031) \\
$G_i \to \log V_{\mathrm{idio}}$ & 0.178 & 0.099 (3) & [$-$3.22, $-$2.20] & [$-$2.61, $-$2.17] & MANU (0.099), MSCI (0.062), IBN (0.044), AMD (0.039), BRK-A (0.035) \\
\bottomrule
\end{tabular}}
\end{table}

\begin{table}[tbp]
\centering\scriptsize
\caption[Seed, cloud-size, and ChronoBERT-2022 PIT sensitivity]{Sampling stability across five fixed seeds ($\{42..46\}$ at $k=128$), nested cloud sizes ($k\in\{64,128,256\}$; minimum available pre-2023 articles per firm is 2,685, so zero firms suffer attrition), and point-in-time ChronoBERT-2022 validation (768d, 12,800-atom complete EW mixture; note $G_i^{\mathrm{U}}$ stays flat across $k$ while V-stat $G_i$ and $L_i$ shift slightly via the $1/k$ diagonal term).}
\label{tab:p4-rev-app-seed-size}
\setlength{\tabcolsep}{2.8pt}
\resizebox{\linewidth}{!}{\begin{tabular}{@{}lcccc@{}}
\toprule
\multicolumn{5}{@{}l}{\textbf{Panel A: Qwen3-8B seed ($\{42..46\}$, $k=128$) and nested cloud-size ($k\in\{64,128,256\}$, 0 attrition) stability}} \\
Measure & Seed $r$ (min/mean) & Seed $\rho$ (min/mean) & Nested $k$ (min $r$/$\rho$) & Mean ($k=64/128/256$) \\
\midrule
$G_i$ (V-stat) & 0.953 / 0.962 & 0.924 / 0.943 & 0.967 / 0.943 & 1.2542 / 1.2630 / 1.2694 \\
$G_i^{\mathrm{U}}$ (U-stat) & 0.953 / 0.962 & 0.924 / 0.943 & 0.967 / 0.943 & 1.2741 / 1.2730 / 1.2744 \\
$D_i$ (median MAD) & 0.952 / 0.961 & 0.927 / 0.943 & 0.965 / 0.941 & 0.9869 / 0.9918 / 0.9963 \\
$L_i^{\mathrm{EW}}$ (complete) & 0.958 / 0.966 & 0.926 / 0.946 & 0.980 / 0.966 & 0.0445 / 0.0400 / 0.0370 \\
$L_i^{\mathrm{samp}}$ (128/200) & 0.944 / 0.954 & 0.898 / 0.930 & 0.980 / 0.963 & 0.0477 / 0.0432 / 0.0401 \\
$W_i$ (128/200) & 0.896 / 0.916 & 0.790 / 0.841 & 0.966 / 0.939 & 1.1988 / 1.1819 / 1.1695 \\
\midrule
\multicolumn{5}{@{}l}{\textbf{Panel B: ChronoBERT-2022 point-in-time ($\le$ 2022-12-31) pre-2023 clouds $\to$ OOS FF5+MOM}} \\
Predictor & $r/\rho$ vs.\ Qwen3 & $\log V_{\mathrm{idio}}$ $\hat b$ ($t$, $R^2$) & Share $\hat b$ ($t$, $R^2$) & Note \\
\midrule
$W_i$ (128/200) & 0.816 / 0.704 & $+$22.14 ($+$2.84, 6.3\%) & $-$7.56 ($-$4.52, 9.5\%) & $q_M=0.887$ \\
$L_i^{\mathrm{samp}}$ (128/200) & --- & $+$31.55 ($+$2.27, 5.0\%) & $-$10.02 ($-$3.03, 6.5\%) & $q_M=0.887$ \\
$L_i^{\mathrm{EW}}$ (complete) & 0.806 / 0.711 & $+$30.49 ($+$2.00, 4.7\%) & $-$9.46 ($-$2.74, 5.8\%) & $q_M=0.887$ \\
$\log L_i^{\mathrm{EW}}$ (complete) & --- & $+$0.27 ($+$2.58, 6.0\%) & $-$0.07 ($-$2.71, 5.6\%) & $q_M=0.887$ \\
\bottomrule
\end{tabular}}
\end{table}

\begin{table}[tbp]
\centering\scriptsize
\caption[Reference-center by transport-order comparison]{Disentangling reference-center choice from transport order on common 128/200 Qwen3-8B support ($N=100$; 8-iteration Wasserstein barycenter $\bar C$). Changing the reference center from $\delta_{\bar\mu}$ to $C_{\mathrm{mkt}}$ shifts OOS FF5+MOM share $R^2$ by over 11~pp, whereas switching $W_1$ vs.\ $W_2$ at a fixed center changes $R^2$ by at most 0.31~pp. Bootstrap uses $B=1{,}000$ 21-day blocks.}
\label{tab:p4-rev-app-transport-center}
\setlength{\tabcolsep}{2.5pt}
\resizebox{\linewidth}{!}{\begin{tabular}{@{}lcccc@{}}
\toprule
\multicolumn{5}{@{}l}{\textbf{Panel A: Reference-center $\times$ transport-order cells (common 128/200 support; $\hat b$, HC3 $t$, $R^2$)}} \\
Reference center & Order & OOS share & OOS $\log V_{\mathrm{idio}}$ & Full share \\
\midrule
Own Fr\'echet mean $\delta_{\bar x_i}$ & $W_1$ & $+$0.59 ($+$1.72, 2.6\%) & $-$2.66 ($-$2.42, 4.0\%) & $+$0.43 ($+$1.30, 1.8\%) \\
Own Fr\'echet mean $\delta_{\bar x_i}$ & $W_2$ & $+$0.58 ($+$1.67, 2.4\%) & $-$2.69 ($-$2.41, 4.0\%) & $+$0.44 ($+$1.28, 1.8\%) \\
Point market $\delta_{\bar\mu}$ & $W_1$ & $-$1.57 ($-$4.01, 11.9\%) & $+$2.31 ($+$1.42, 2.0\%) & $-$1.08 ($-$3.16, 7.4\%) \\
Point market $\delta_{\bar\mu}$ & $W_2$ & $-$1.55 ($-$3.93, 11.7\%) & $+$2.29 ($+$1.44, 2.0\%) & $-$1.07 ($-$3.13, 7.4\%) \\
Wasserstein barycenter $\bar C$ & $W_1$ & $-$1.56 ($-$4.89, 15.6\%) & $+$2.91 ($+$1.99, 4.2\%) & $-$1.23 ($-$4.26, 11.5\%) \\
Wasserstein barycenter $\bar C$ & $W_2$ & $-$1.54 ($-$4.82, 15.3\%) & $+$2.88 ($+$1.98, 4.2\%) & $-$1.22 ($-$4.18, 11.5\%) \\
Pooled market $C_{\mathrm{mkt}}$ & $W_1$ & $-$2.94 ($-$4.58, 23.5\%) & $+$5.00 ($+$2.23, 5.3\%) & $-$2.61 ($-$5.02, 19.5\%) \\
Pooled market $C_{\mathrm{mkt}}$ & $W_2$ & $-$3.01 ($-$4.58, 23.3\%) & $+$5.07 ($+$2.19, 5.1\%) & $-$2.63 ($-$5.04, 19.2\%) \\
Complete EW $L_i$ (energy) & --- & $-$3.57 ($-$3.90, 19.6\%) & $+$9.38 ($+$4.45, 10.5\%) & $-$2.99 ($-$3.92, 15.5\%) \\
\midrule
\multicolumn{5}{@{}l}{\textbf{Panel B: Paired time-block bootstrap $\Delta R^2$ (OOS; 95\% CI in pp)}} \\
Comparison & Axis & Share $\Delta R^2$ (95\% CI) & $\log V_{\mathrm{idio}}$ $\Delta R^2$ (95\% CI) & Share $p$ \\
\midrule
$\bar C - \delta_{\bar\mu}$ ($W_1$) & Center & $+$3.72 pp [$+$2.32, $+$4.62] & $+$2.23 pp [$+$1.17, $+$3.26] & 0.0010 \\
$C_{\mathrm{mkt}} - \bar C$ ($W_1$) & Center & $+$7.90 pp [$+$6.68, $+$8.70] & $+$1.05 pp [$+$0.45, $+$1.67] & 0.0010 \\
$C_{\mathrm{mkt}} - \delta_{\bar\mu}$ ($W_1$) & Center & $+$11.62 pp [$+$9.46, $+$12.81] & $+$3.28 pp [$+$1.90, $+$4.51] & 0.0010 \\
$L_i^{\mathrm{EW}} - C_{\mathrm{mkt}}$ ($W_1$) & Center & $-$3.86 pp [$-$6.54, $-$0.33] & $+$5.21 pp [$+$2.82, $+$7.35] & 0.017 \\
$W_2 - W_1$ at $\delta_{\bar\mu}$ & Order & $-$0.14 pp [$-$0.20, $-$0.05] & $+$0.01 pp [$-$0.03, $+$0.04] & 0.0020 \\
$W_2 - W_1$ at $\bar C$ & Order & $-$0.31 pp [$-$0.46, $-$0.08] & $-$0.05 pp [$-$0.11, $+$0.02] & 0.0020 \\
$W_2 - W_1$ at $C_{\mathrm{mkt}}$ & Order & $-$0.18 pp [$-$0.38, $+$0.01] & $-$0.15 pp [$-$0.22, $-$0.06] & 0.079 \\
\bottomrule
\end{tabular}}
\end{table}

\begin{table}[tbp]
\centering\scriptsize
\caption[Topic relatedness and pooled cosine vs. hemisphere exposure]{Direct 32-topic LDA relatedness test and pooled-vector comparison (274,339 pre-2023 documents, 0 ID mismatches, identity max error $5.55\times 10^{-16}$). Mean off-diagonal topic angle is 0.582~rad (vs.\ $\pi/2 = 1.571$), so mean $G_{\mathrm{rel}} = $-$0.932$ offsets $G_{\mathrm{orth}} = 1.435$. Controlled rows include sector FE, ADR, and $\log$ dollar volume. Joint Panel~B slopes are nearly collinear ($r = 0.99994$, $\rho = 0.99960$).}
\label{tab:p4-rev-app-topics}
\setlength{\tabcolsep}{2.3pt}
\resizebox{\linewidth}{!}{\begin{tabular}{@{}lllcccr@{}}
\toprule
\multicolumn{7}{@{}l}{\textbf{Panel A: 32-topic LDA relatedness decomposition (OOS 2023--2026 FF5+MOM; $\hat b$, HC3 $t$)}} \\
Variant & Outcome & Spec. & $G_{\mathrm{orth}}$ & $G_{\mathrm{rel}}$ & $G_{\mathrm{within}}$ & $R^2$ \\
\midrule
All pre, global $\hat\mu_a$ & $\log V_{\mathrm{idio}}$ & Uncontrolled & $+$1.34 ($+$0.55) & $+$3.55 ($+$1.35) & --- & 4.6\% \\
All pre, global $\hat\mu_a$ & $\log V_{\mathrm{idio}}$ & Controlled & $-$0.32 ($-$0.12) & $+$1.51 ($+$0.39) & --- & 35.7\% \\
All pre, global $\hat\mu_a$ & $\log V_{\mathrm{idio}}$ & Ctrl. + within & $-$2.82 ($-$1.00) & $-$2.16 ($-$0.53) & $-$3.40 ($-$2.02) & 39.0\% \\
All pre, global $\hat\mu_a$ & Share & Uncontrolled & $+$0.55 ($+$1.03) & $+$0.03 ($+$0.04) & --- & 6.5\% \\
All pre, global $\hat\mu_a$ & Share & Controlled & $+$1.39 ($+$2.54) & $+$1.82 ($+$2.81) & --- & 56.7\% \\
All pre, global $\hat\mu_a$ & Share & Ctrl. + within & $+$2.10 ($+$4.17) & $+$2.87 ($+$4.00) & $+$0.97 ($+$2.62) & 60.2\% \\
All pre, LOO $\hat\mu_a$ & $\log V_{\mathrm{idio}}$ & Uncontrolled & $+$0.48 ($+$0.17) & $+$2.58 ($+$0.88) & --- & 3.8\% \\
All pre, LOO $\hat\mu_a$ & $\log V_{\mathrm{idio}}$ & Controlled & $-$0.78 ($-$0.29) & $+$0.95 ($+$0.23) & --- & 35.6\% \\
All pre, LOO $\hat\mu_a$ & $\log V_{\mathrm{idio}}$ & Ctrl. + within & $-$3.68 ($-$1.23) & $-$3.35 ($-$0.74) & $-$3.42 ($-$2.02) & 38.9\% \\
All pre, LOO $\hat\mu_a$ & Share & Uncontrolled & $+$0.50 ($+$0.94) & $-$0.05 ($-$0.08) & --- & 6.5\% \\
All pre, LOO $\hat\mu_a$ & Share & Controlled & $+$1.17 ($+$1.69) & $+$1.63 ($+$2.12) & --- & 55.9\% \\
All pre, LOO $\hat\mu_a$ & Share & Ctrl. + within & $+$2.04 ($+$3.55) & $+$2.93 ($+$3.55) & $+$1.03 ($+$2.68) & 59.8\% \\
$k=128$, global $\hat\mu_a$ & $\log V_{\mathrm{idio}}$ & Uncontrolled & $+$1.71 ($+$0.72) & $+$4.01 ($+$1.62) & --- & 5.0\% \\
$k=128$, global $\hat\mu_a$ & $\log V_{\mathrm{idio}}$ & Controlled & $+$0.41 ($+$0.16) & $+$2.39 ($+$0.67) & --- & 35.7\% \\
$k=128$, global $\hat\mu_a$ & $\log V_{\mathrm{idio}}$ & Ctrl. + within & $-$2.37 ($-$0.86) & $-$1.64 ($-$0.41) & $-$3.43 ($-$2.01) & 39.1\% \\
$k=128$, global $\hat\mu_a$ & Share & Uncontrolled & $+$0.51 ($+$1.01) & $-$0.02 ($-$0.03) & --- & 6.5\% \\
$k=128$, global $\hat\mu_a$ & Share & Controlled & $+$1.17 ($+$2.17) & $+$1.50 ($+$2.48) & --- & 56.1\% \\
$k=128$, global $\hat\mu_a$ & Share & Ctrl. + within & $+$1.98 ($+$4.06) & $+$2.69 ($+$3.93) & $+$1.01 ($+$2.74) & 59.8\% \\
\midrule
\multicolumn{7}{@{}l}{\textbf{Panel B: Pooled cosine $\cos(\bar x_i, \bar x_M)$ vs.\ hemisphere $\cos_{\mathcal{H}}(b_i, b_M)$ (EW mixture)}} \\
Outcome & $\cos(\bar x_i,\bar x_M)$ only & $\cos_{\mathcal{H}}$ only & Joint $\cos$ & Joint $\cos_{\mathcal{H}}$ & Joint $R^2$ & Pair corr. \\
\midrule
FF5+MOM share & $+$1.38 ($+$3.86, 23.6\%) & $+$1.37 ($+$3.92, 23.9\%) & $-$64.9 ($-$2.86) & $+$65.4 ($+$2.91) & 29.9\% & $r=0.99994$ \\
FF5+MOM $\log V_{\mathrm{idio}}$ & $-$3.42 ($-$4.43, 11.2\%) & $-$3.37 ($-$4.40, 11.2\%) & $-$20.4 ($-$0.25) & $+$16.7 ($+$0.21) & 11.3\% & $r=0.99994$ \\
EW single-mkt.\ share & $+$0.89 ($+$3.55, 12.6\%) & $+$0.88 ($+$3.58, 12.8\%) & $-$37.0 ($-$1.70) & $+$37.4 ($+$1.74) & 15.3\% & $r=0.99994$ \\
Realized EW $\hat\beta$ & $+$1.36 ($+$2.14, 2.8\%) & $+$1.35 ($+$2.16, 2.8\%) & $-$93.4 ($-$1.38) & $+$93.5 ($+$1.40) & 4.3\% & $r=0.99994$ \\
\bottomrule
\end{tabular}}
\end{table}

\begin{table}[tbp]
\centering\scriptsize
\caption[Within-firm timing, ICC, and split-half reliability]{Full quarterly ($k=128$, 38 quarters) and annual ($k=128$, 9 years) within-firm timing grid for $G_i^{\mathrm{U}}$ and complete-EW $L_i$ on $\log\mathrm{RV}^{\mathrm{FF}}$. All specifications control for contemporaneous $\log(1+N_{i,t})$ (or $\Delta\log(1+N_{i,t})$) and omit contemporaneous trading volume (unlike the baseline Paper~4 panel specification). Reverse rows regress $\Delta X_{t+h}$ on $\Delta\log\mathrm{RV}^{\mathrm{FF}}_t$. Column ``Cache $t_{\max}$'' re-estimates the Firm$+$Sector$\times$Period FE specification on complete-cloud Paper~6 caches. Panel~B reports one-way $\mathrm{ICC}_1$, two-way within variance share, disjoint split-half Spearman--Brown reliability (levels and two-way demeaned differences), and independent redraw correlation.}
\label{tab:p4-rev-app-timing-icc}
\setlength{\tabcolsep}{2.1pt}
\resizebox{\linewidth}{!}{\begin{tabular}{@{}lllrcccr@{}}
\toprule
\multicolumn{8}{@{}l}{\textbf{Panel A: Within-firm TWFE regressions on $\log\mathrm{RV}^{\mathrm{FF}}$ (raw slopes per radian)}} \\
Freq. & Var. & Timing & $N_{\mathrm{obs}}$ & F$+$T $\hat b$ ($t_{\max}$) & F$+$S$\times$T $\hat b$ & CGM / Firm / DK / max $t$ & Cache $t_{\max}$ \\
\midrule
Q & $G_i^{\mathrm{U}}$ & Lagged lvl (no LDV) & 3,700 & $-$1.829 ($-$3.98) & $-$1.639 & $-$3.64 / $-$3.66 / $-$5.12 / $-$3.64 & $-$3.65 \\
Q & $G_i^{\mathrm{U}}$ & Lagged lvl (w/ LDV) & 3,700 & $-$0.736 ($-$2.23) & $-$0.745 & $-$2.35 / $-$2.27 / $-$2.69 / $-$2.27 & $-$2.52 \\
Q & $G_i^{\mathrm{U}}$ & Contemp.\ $\Delta_4$ & 3,400 & $-$2.593 ($-$5.12) & $-$1.853 & $-$3.76 / $-$3.83 / $-$4.98 / $-$3.76 & $-$3.88 \\
Q & $G_i^{\mathrm{U}}$ & Forward $\Delta_4$ & 3,000 & $-$0.009 ($-$0.02) & $+$0.058 & $+$0.12 / $+$0.13 / $+$0.16 / $+$0.12 & $+$0.21 \\
Q & $G_i^{\mathrm{U}}$ & Reverse $\Delta_4$ & 3,000 & $+$0.000 ($+$0.19) & $-$0.001 & $-$0.64 / $-$0.65 / $-$0.66 / $-$0.64 & $+$0.06 \\
Q & $L_i$ & Lagged lvl (no LDV) & 3,700 & $+$2.134 ($+$2.15) & $+$2.418 & $+$2.37 / $+$2.31 / $+$3.19 / $+$2.31 & $+$2.62 \\
Q & $L_i$ & Lagged lvl (w/ LDV) & 3,700 & $+$0.780 ($+$0.99) & $+$1.048 & $+$1.38 / $+$1.30 / $+$1.49 / $+$1.30 & $+$1.96 \\
Q & $L_i$ & Contemp.\ $\Delta_4$ & 3,400 & $+$1.336 ($+$1.17) & $+$1.274 & $+$1.17 / $+$1.16 / $+$1.56 / $+$1.16 & $+$0.61 \\
Q & $L_i$ & Forward $\Delta_4$ & 3,000 & $+$1.732 ($+$1.12) & $+$1.409 & $+$1.22 / $+$1.36 / $+$1.16 / $+$1.16 & $+$1.39 \\
Q & $L_i$ & Reverse $\Delta_4$ & 3,000 & $+$0.000 ($+$0.64) & $+$0.000 & $+$0.63 / $+$0.61 / $+$0.55 / $+$0.55 & $+$0.37 \\
\midrule
Y & $G_i^{\mathrm{U}}$ & Lagged lvl (no LDV) & 800 & $-$2.380 ($-$2.65) & $-$2.399 & $-$2.97 / $-$2.76 / $-$3.28 / $-$2.76 & $-$2.85 \\
Y & $G_i^{\mathrm{U}}$ & Lagged lvl (w/ LDV) & 800 & $-$1.939 ($-$2.29) & $-$2.043 & $-$2.81 / $-$2.58 / $-$2.91 / $-$2.58 & $-$2.61 \\
Y & $G_i^{\mathrm{U}}$ & Contemp.\ $\Delta_1$ & 800 & $-$1.102 ($-$1.05) & $+$0.438 & $+$0.62 / $+$0.56 / $+$0.63 / $+$0.56 & $-$0.72 \\
Y & $G_i^{\mathrm{U}}$ & Forward $\Delta_1$ & 700 & $-$1.504 ($-$1.11) & $-$1.812 & $-$1.76 / $-$1.89 / $-$2.18 / $-$1.76 & $-$1.59 \\
Y & $G_i^{\mathrm{U}}$ & Reverse $\Delta_1$ & 700 & $+$0.000 ($+$0.12) & $+$0.000 & $-$0.06 / $-$0.09 / $-$0.05 / $-$0.05 & $+$0.06 \\
Y & $L_i$ & Lagged lvl (no LDV) & 800 & $+$5.615 ($+$2.23) & $+$6.724 & $+$2.97 / $+$2.62 / $+$3.30 / $+$2.62 & $+$2.43 \\
Y & $L_i$ & Lagged lvl (w/ LDV) & 800 & $+$5.152 ($+$2.08) & $+$6.325 & $+$2.68 / $+$2.56 / $+$3.20 / $+$2.56 & $+$2.16 \\
Y & $L_i$ & Contemp.\ $\Delta_1$ & 800 & $-$2.942 ($-$1.14) & $-$4.460 & $-$2.38 / $-$1.94 / $-$2.38 / $-$1.94 & $-$1.39 \\
Y & $L_i$ & Forward $\Delta_1$ & 700 & $+$5.984 ($+$1.57) & $+$7.642 & $+$2.78 / $+$2.28 / $+$2.93 / $+$2.28 & $+$1.89 \\
Y & $L_i$ & Reverse $\Delta_1$ & 700 & $+$0.001 ($+$0.50) & $+$0.001 & $+$0.55 / $+$0.69 / $+$0.44 / $+$0.44 & $+$0.49 \\
\midrule
\multicolumn{8}{@{}l}{\textbf{Panel B: Intraclass correlation (ICC) and split-half / redraw reliability}} \\
Freq. & Var. & Source & $r$(drawn, comp.) & $\mathrm{ICC}_1$ (d/c) & Within share & SB (lvl / $\Delta$ TWFE) & Redraw $r$ \\
\midrule
Quarterly & $G_i^{\mathrm{U}}$ & Drawn/Comp & 0.984 & 0.704 / 0.727 & 0.245 & 0.947 / 0.708 & 0.969 \\
Quarterly & $L_i$ & Drawn/Comp & 0.985 & 0.752 / 0.771 & 0.211 & 0.959 / 0.730 & 0.975 \\
Annual & $G_i^{\mathrm{U}}$ & Drawn/Comp & 0.986 & 0.788 / 0.805 & 0.150 & 0.979 / 0.770 & 0.972 \\
Annual & $L_i$ & Drawn/Comp & 0.988 & 0.855 / 0.874 & 0.120 & 0.982 / 0.745 & 0.977 \\
\bottomrule
\end{tabular}}
\end{table}

\begin{table}[tbp]
\centering\scriptsize
\caption[Panel volume reconciliation, V-vs-U bias, and finite-N]{Panel reconciliation, finite-sample V-vs-U bias, finite-$N$ firm-shock weights, and multiplicity checks. Panel~A reconciles lagged quarterly $G_i^{\mathrm{U}}$ across volume controls using conservative $t_{\max}$ and small-sample $p$: on the exact baseline parquet, controlling for contemporaneous $\log\mathrm{vol}_t$ and $\beta_{t-1}$ yields $\hat b = -0.019$ ($t_{\mathrm{CGM}} = -1.18$, $t_{\mathrm{firm}} = -1.12$, $p = 0.2691$), matching the frozen-abstract baseline, whereas strictly lagged $\log\mathrm{vol}_{t-1} + \log N_{t-1}$ remains strongly negative and the placebo lead turns null once $y_t$ and $\log\mathrm{vol}_{t-1}$ are controlled. Panel~B documents a within-firm reversal relative to the cross-section: $\Delta_4 A_i^{\mathrm{V}}$ is strongly negative on $\Delta_4\log\mathrm{RV}^{\mathrm{FF}}$ and absorbs $\Delta_4 G_i^{\mathrm{U}}$, whereas within-quarter $\Delta_4$ FF5+MOM share is null (U-stat $\Delta_4 A_i^{\mathrm{U}}$ is virtually identical). Panel~C reports exact EW-mixture bias $L^{\mathrm{V}} - L^{\mathrm{U}}$ as a share of mean $L^{\mathrm{V}}$ (zero negative $L^{\mathrm{U}}$; annual drawn $r(\cdot, 1/k)$ is undefined because $k=128$ is constant across all 900 firm-years). Panel~D evaluates $\sum w_j^2 v_j / V_M$ and firm-level $w_i v_i / \mathrm{Cov}_{iM}$ across three residual sources; Panel~E summarizes Holm--Bonferroni corrections across the 18 OOS functional-form tests (only the three $W_i^{\mathrm{samp}}$ $\log V_{\mathrm{idio}}$ specs miss).}
\label{tab:p4-rev-app-vstat-panel}
\setlength{\tabcolsep}{2.0pt}
\resizebox{\linewidth}{!}{\begin{tabular}{@{}lcccccc@{}}
\toprule
\multicolumn{7}{@{}l}{\textbf{Panel A: Lagged quarterly $G_i^{\mathrm{U}} \to \log\mathrm{RV}^{\mathrm{FF}}$ volume reconciliation and placebo lead (Firm$+$Q, $N=3{,}700$, $x$-std.)}} \\
Specification & Drawn $\hat b$ & $t_{\max}$ & $p$ & Comp.\ $\hat b$ & $t_{\max}$ & $p$ \\
\midrule
(a) No vol., no LDV, $\log N_t$ & $-$0.1020 & $-$3.98 & $3.2\times 10^{-4}$ & $-$0.1167 & $-$3.84 & $4.7\times 10^{-4}$ \\
(a) No vol., w/ LDV, $\log N_t$ & $-$0.0411 & $-$2.23 & 0.032 & $-$0.0534 & $-$2.60 & 0.013 \\
(a) No vol., w/ LDV, $\log N_{t-1}$ & $-$0.0576 & $-$2.99 & 0.0050 & $-$0.0717 & $-$3.23 & 0.0026 \\
(b) Contemp.\ $\log\mathrm{vol}_t$, w/ LDV & $-$0.0195 & $-$1.13 & 0.264 & $-$0.0245 & $-$1.28 & 0.207 \\
(b) Contemp.\ $\log\mathrm{vol}_t + \beta_{t-1}$ & $-$0.0193 & $-$1.13 & 0.267 & $-$0.0242 & $-$1.28 & 0.209 \\
(c) Strict lag $\log\mathrm{vol}_{t-1}, \log N_{t-1}$ & $-$0.0890 & $-$3.58 & 0.0010 & $-$0.1013 & $-$3.34 & 0.0020 \\
(c) Strict lag, w/ LDV & $-$0.0517 & $-$2.70 & 0.010 & $-$0.0644 & $-$2.89 & 0.0064 \\
Placebo lead $y_{t-1}$ on $G_{u,t}$ (raw) & $-$0.1001 & $-$3.21 & 0.0028 & $-$0.1115 & $-$3.18 & 0.0030 \\
Placebo lead (ctrl.\ $y_t$) & $-$0.0423 & $-$1.88 & 0.069 & $-$0.0503 & $-$2.03 & 0.049 \\
Placebo lead (ctrl.\ $y_t, \log\mathrm{vol}_{t-1}$) & $-$0.0163 & $-$0.77 & 0.444 & $-$0.0195 & $-$0.88 & 0.385 \\
\midrule
\multicolumn{7}{@{}l}{\textbf{Panel B: Joint quarterly $\Delta_4 G_i^{\mathrm{U}} + \Delta_4 A_i^{\mathrm{V}}$ (ctrl.\ $\Delta_4\log N_t$, $N=3{,}400$, $x$-std.; cross-section reversal)}} \\
Arm, FE, outcome & 2nd var. & $G_u$ $\hat b$ & $G_u$ $t_{\max}$ ($p$) & Controls & 2nd $\hat b$ & 2nd $t_{\max}$ ($p$) \\
\midrule
Drawn, F$+$Q ($\log\mathrm{RV}$) & $\Delta_4 A^{\mathrm{V}}$ & $-$0.041 & $-$1.80 (0.080) & $\Delta_4\log N_t$ & $-$0.123 & $-$3.13 (0.0037) \\
Drawn, F$+$S$\times$Q ($\log\mathrm{RV}$) & $\Delta_4 A^{\mathrm{V}}$ & $-$0.032 & $-$1.51 (0.141) & $\Delta_4\log N_t$ & $-$0.082 & $-$2.28 (0.029) \\
Comp., F$+$Q ($\log\mathrm{RV}$) & $\Delta_4 A^{\mathrm{V}}$ & $-$0.031 & $-$1.39 (0.175) & $\Delta_4\log N_t$ & $-$0.148 & $-$3.76 ($6.6\times 10^{-4}$) \\
Comp., F$+$S$\times$Q ($\log\mathrm{RV}$) & $\Delta_4 A^{\mathrm{V}}$ & $-$0.024 & $-$1.08 (0.286) & $\Delta_4\log N_t$ & $-$0.109 & $-$2.95 (0.0057) \\
Comp., F$+$S$\times$Q ($+\Delta_4\log\mathrm{vol}$) & $\Delta_4 A^{\mathrm{V}}$ & $+$0.006 & $+$0.34 (0.735) & $\Delta_4\log N_t, \mathrm{vol}$ & $-$0.080 & $-$3.06 (0.0044) \\
Comp., F$+$S$\times$Q (reparam.) & $\Delta_4 L^{\mathrm{V}}$ & $-$0.136 & $-$4.18 ($2.0\times 10^{-4}$) & $\Delta_4\log N_t$ & $-$0.087 & $-$2.64 (0.013) \\
Comp., F$+$S$\times$Q (Share$_{\mathrm{FF}}$) & $\Delta_4 A^{\mathrm{V}}$ & $+$0.001 & $+$0.24 (0.810) & $\Delta_4\log N_t$ & $-$0.003 & $-$0.35 (0.730) \\
\midrule
\multicolumn{7}{@{}l}{\textbf{Panel C: Exact V-vs-U EW-mixture bias and lagged $L^{\mathrm{V}} \to L^{\mathrm{U}}$ TWFE (Firm$+$Period, $\log N_{t-1}$, w/ LDV)}} \\
Freq., arm ($N$) & Mean $L^{\mathrm{V}}$ & Bias med/mean/max & $r(L^{\mathrm{V}}, L^{\mathrm{U}})$ & $r(\cdot, 1/k)$: V $\to$ U & $\log\mathrm{RV}$ $t_{\max}$ ($p$): V $\to$ U & Share$_{\mathrm{FF}}$ $t_{\max}$ \\
\midrule
Q drawn ($k \le 64$, 3{,}800) & 0.0513 & 19.0 / 19.5 / 117.5\% & 0.9947 & $+$0.137 $\to$ $+$0.035 & $+$1.36 (0.183) $\to$ $+$1.64 (0.109) & $-$1.78 $\to$ $-$1.72 \\
Q comp.\ ($k = n_i$, 3{,}800) & 0.0475 & 11.9 / 13.0 / 127.0\% & 0.9905 & $+$0.144 $\to$ $+$0.007 & $+$1.91 (0.064) $\to$ $+$2.21 (0.034) & $-$1.42 $\to$ $-$1.38 \\
Y drawn ($k = 128$, 900) & 0.0430 & 11.4 / 11.3 / 12.5\% & 1.0000 & --- & $+$2.15 (0.068) $\to$ $+$2.16 (0.068) & $-$1.14 $\to$ $-$1.14 \\
Y comp.\ ($k = n_i$, 900) & 0.0396 & 3.5 / 3.5 / 6.0\% & 1.0000 & $-$0.045 $\to$ $-$0.053 & $+$2.23 (0.061) $\to$ $+$2.23 (0.061) & $-$1.16 $\to$ $-$1.15 \\
\midrule
\multicolumn{7}{@{}l}{\textbf{Panel D: Finite-$N$ firm-shock share $\sum w_j^2 v_j / V_M$ and $w_i v_i / \mathrm{Cov}_{iM}$ (positive-covariance firms)}} \\
Win., weights ($N_{\mathrm{eff}}$) & Internal & LOO & FF5+MOM & $w_i v_i/\mathrm{Cov}$ mean & max (int./LOO) & $\mathrm{Cov}\le 0$ \\
\midrule
OOS EW ($N_{\mathrm{eff}}=100.00$) & 3.45\% & 3.53\% & 3.23\% & 3.99\% & 18.11 / 18.14\% & 0 \\
OOS DV ($N_{\mathrm{eff}}=23.16$) & 9.64\% & 13.40\% & 11.43\% & 3.28\% & 26.99 / 30.46\% & 2 \\
Full EW ($N_{\mathrm{eff}}=100.00$) & 2.03\% & 2.08\% & 1.88\% & 2.03\% & 5.13 / 5.29\% & 0 \\
Full DV ($N_{\mathrm{eff}}=23.16$) & 7.59\% & 10.07\% & 9.00\% & 1.59\% & 19.82 / 29.62\% & 0 \\
\midrule
\multicolumn{7}{@{}l}{\textbf{Panel E: Holm--Bonferroni multiplicity over 18 OOS FF5+MOM tests (raw/sqrt/log $\times$ $L^{\mathrm{EW}}, L^{\mathrm{samp}}, W^{\mathrm{samp}}$)}} \\
Family & Tests & Raw $p<0.05$ & Holm-9 & Holm-18 & Max pass $p_{18}$ & Min fail $p_{18}$ \\
\midrule
FF5+MOM share (9 tests) & 9 & 9/9 & 9/9 & 9/9 & 0.0015 & --- \\
$\log V_{\mathrm{idio}}$ (9 tests) & 9 & 9/9 & 6/9 & 6/9 & $5.9\times 10^{-4}$ & 0.083 \\
Pooled family (18 tests) & 18 & 18/18 & 15/18 & 15/18 & 0.0015 & 0.083 \\
\bottomrule
\end{tabular}}
\end{table}

\begin{table}[tbp]
\centering\scriptsize
\caption[Dollar-volume-weighted market mixture sensitivity]{Pre-2023 dollar-volume-weighted market mixture (2016-08-02--2022-12-30) compared against equal weights ($N=100$, $r(L_i^{\mathrm{DV}}, L_i^{\mathrm{EW}}) = 0.9754$). Top-5 DV weights: TSLA (11.40\%), AAPL (9.16\%), AMZN (8.83\%), NVDA (4.81\%), MSFT (4.78\%). LOO error reports $\max_i |L(i,M) - (1-w_i)^2 L(i, M_{-i})|$.}
\label{tab:p4-rev-app-dv-weighted}
\setlength{\tabcolsep}{2.3pt}
\resizebox{\linewidth}{!}{\begin{tabular}{@{}lcccccr@{}}
\toprule
\multicolumn{7}{@{}l}{\textbf{Panel A: Complete 12,800-atom mixture weights and LOO identity error (pre-2023)}} \\
Mixture & $N_{\mathrm{eff}}$ & Top-5 / Top-10 & $G_M$ & $q_M$ & Mean $L_i$ & Max LOO err. \\
\midrule
Equal-weight (EW) & 100.00 & 5.00\% / 10.00\% & 1.3434 & 0.1448 & 0.0395 & $3.89\times 10^{-16}$ \\
Dollar-volume (DV) & 23.16 & 38.98\% / 55.15\% & 1.3350 & 0.1501 & 0.0420 & $4.51\times 10^{-16}$ \\
\midrule
\multicolumn{7}{@{}l}{\textbf{Panel B: OOS cross-sectional comparison of EW vs.\ DV level gaps ($\hat b$, HC3 $t$, $R^2$)}} \\
Benchmark & Predictor & Sys.\ share & $\log V_{\mathrm{sys}}$ & $\log V_{\mathrm{idio}}$ & $\log V_{\mathrm{active}}$ & Sample \\
\midrule
FF5+MOM & $L_i^{\mathrm{EW}}$ & $-$3.57 ($-$3.90, 19.6\%) & $-$10.93 ($-$2.52, 4.8\%) & $+$9.38 ($+$4.45, 10.5\%) & $+$6.86 ($+$3.35, 7.4\%) & OOS \\
FF5+MOM & $L_i^{\mathrm{DV}}$ & $-$3.08 ($-$4.44, 18.2\%) & $-$12.04 ($-$2.85, 7.2\%) & $+$5.67 ($+$2.38, 4.8\%) & $+$3.85 ($+$1.63, 2.9\%) & OOS \\
FF5+MOM & $\log L_i^{\mathrm{EW}}$ & $-$0.19 ($-$5.86, 26.2\%) & $-$0.55 ($-$2.93, 6.0\%) & $+$0.45 ($+$4.30, 12.1\%) & $+$0.33 ($+$3.58, 8.5\%) & OOS \\
FF5+MOM & $\log L_i^{\mathrm{DV}}$ & $-$0.16 ($-$5.79, 22.3\%) & $-$0.64 ($-$3.63, 9.0\%) & $+$0.26 ($+$2.31, 4.4\%) & $+$0.18 ($+$1.73, 2.7\%) & OOS \\
LOO EW & $L_i^{\mathrm{EW}}$ & $-$2.23 ($-$3.57, 10.2\%) & $-$7.05 ($-$1.44, 1.3\%) & $+$6.97 ($+$3.04, 5.9\%) & $+$6.41 ($+$2.86, 5.6\%) & OOS \\
LOO EW & $L_i^{\mathrm{DV}}$ & $-$1.67 ($-$3.63, 7.2\%) & $-$8.05 ($-$1.76, 2.2\%) & $+$3.26 ($+$1.15, 1.6\%) & $+$2.98 ($+$1.09, 1.5\%) & OOS \\
LOO EW & $\log L_i^{\mathrm{EW}}$ & $-$0.12 ($-$4.11, 14.0\%) & $-$0.39 ($-$1.58, 2.0\%) & $+$0.32 ($+$3.11, 6.3\%) & $+$0.30 ($+$3.07, 6.2\%) & OOS \\
LOO EW & $\log L_i^{\mathrm{DV}}$ & $-$0.08 ($-$3.14, 7.2\%) & $-$0.43 ($-$1.87, 2.7\%) & $+$0.12 ($+$1.00, 0.9\%) & $+$0.11 ($+$1.04, 1.0\%) & OOS \\
LOO DV & $L_i^{\mathrm{EW}}$ & $-$1.91 ($-$3.42, 9.8\%) & $-$4.17 ($-$0.57, 0.2\%) & $+$6.24 ($+$2.77, 5.4\%) & $+$6.13 ($+$3.26, 8.4\%) & OOS \\
LOO DV & $L_i^{\mathrm{DV}}$ & $-$1.83 ($-$3.74, 11.1\%) & $-$7.76 ($-$1.11, 0.8\%) & $+$3.26 ($+$1.23, 1.8\%) & $+$3.68 ($+$1.76, 3.8\%) & OOS \\
LOO DV & $\log L_i^{\mathrm{EW}}$ & $-$0.10 ($-$4.23, 13.0\%) & $-$0.28 ($-$0.72, 0.4\%) & $+$0.28 ($+$2.79, 5.4\%) & $+$0.30 ($+$3.70, 9.9\%) & OOS \\
LOO DV & $\log L_i^{\mathrm{DV}}$ & $-$0.10 ($-$4.45, 14.2\%) & $-$0.49 ($-$1.33, 1.3\%) & $+$0.13 ($+$1.20, 1.3\%) & $+$0.18 ($+$1.96, 3.8\%) & OOS \\
\midrule
\multicolumn{7}{@{}l}{\textbf{Panel C: Direct hemisphere calibration across EW, LOO EW, DV, and LOO DV (OOS)}} \\
Portfolio & $\beta^*$ ($r/\rho$) & $S_i^*$ ($r/\rho$) & $S_i^*$ pred./obs. & $\tau^2/V_M$ ($r/\rho$) & $\tau^2/V_M$ pred./obs. & Protocol \\
\midrule
EW & 0.195 / 0.226 & 0.372 / 0.342 & 0.752 / 0.247 & 0.191 / 0.233 & 0.347 / 3.662 & Direct \\
LOO EW & 0.206 / 0.237 & 0.378 / 0.337 & 0.747 / 0.233 & 0.185 / 0.238 & 0.354 / 3.747 & Direct \\
DV & 0.301 / 0.326 & 0.413 / 0.423 & 0.738 / 0.195 & 0.181 / 0.221 & 0.356 / 2.106 & Direct \\
LOO DV & 0.267 / 0.305 & 0.374 / 0.394 & 0.734 / 0.183 & 0.148 / 0.229 & 0.362 / 2.176 & Direct \\
\bottomrule
\end{tabular}}
\end{table}

\begin{table}[tbp]
\centering\scriptsize
\caption[Internal diversification and firm-level return variance]{Internal diversification, market detachment, and return variance (2016-08-03--2026-04-10, $N=100$, Qwen3-Embedding-8B). Panel~A shows standardized HC3 slopes $\hat\beta$ ($t$, $R^2$); OOS rows freeze clouds through 2022-12-31 and refit OLS on 2023-01-01--2026-04-10 returns. Panel~B shows lagged two-way FE slopes (raw $\log\mathrm{RV}$ per 1-SD predictor; CGM $t$, plus $t_{\mathrm{firm}}$ after semicolon); dual $N_{\mathrm{obs}}$ counts apply to $\mathrm{tot}/\mathrm{FF}$ vs.\ OOS $\mathrm{sem}$.}
\label{tab:p4-diversification}
\setlength{\tabcolsep}{2.5pt}
\resizebox{\linewidth}{!}{\begin{tabular}{@{}lcccc@{}}
\toprule
\multicolumn{5}{@{}l}{\textbf{Panel A: Cross-sectional dispersion ($N=100$)}} \\
Predictor & $\log\mathrm{Var}_{\mathrm{tot}}$ & $\log\mathrm{Var}_{\mathrm{sys}}$ & $\log\mathrm{Var}_{\mathrm{idio}}$ & Sys.\ Share \\
\midrule
Geodesic MAD $D_i$ (full) & $-0.17$ ($-1.94$, $2.8\%$) & $-0.03$ ($-0.35$, $0.1\%$) & $-0.21$ ($-2.33$, $4.5\%$) & $+0.14$ ($+1.30$, $1.8\%$) \\
Pairwise $G_i^{\mathrm{U}}$ (full) & $-0.17$ ($-1.94$, $2.8\%$) & $-0.03$ ($-0.30$, $0.1\%$) & $-0.22$ ($-2.35$, $4.8\%$) & $+0.14$ ($+1.36$, $2.1\%$) \\
Geodesic MAD $D_i$ (pre-2023 $\to$ OOS) & $-0.14$ ($-1.63$, $1.9\%$) & $+0.05$ ($+0.59$, $0.3\%$) & $-0.20$ ($-2.43$, $4.0\%$) & $+0.16$ ($+1.72$, $2.6\%$) \\
Pairwise $G_i^{\mathrm{U}}$ (pre-2023 $\to$ OOS) & $-0.13$ ($-1.57$, $1.8\%$) & $+0.06$ ($+0.68$, $0.4\%$) & $-0.20$ ($-2.38$, $4.1\%$) & $+0.17$ ($+1.86$, $2.9\%$) \\
Detachment $W_{1,g}(C_i,C_m)$ (OOS) & $+0.02$ ($+0.13$, $0.0\%$) & $-0.30$ ($-3.28$, $9.0\%$) & $+0.23$ ($+2.23$, $5.3\%$) & $-0.48$ ($-4.58$, $23.5\%$) \\
\midrule
\multicolumn{5}{@{}l}{\textbf{Panel B: Lagged two-way fixed-effects panels (firm + period FE)}} \\
Specification & $\log\mathrm{RV}^{\mathrm{tot}}_{it}$ & $\log\mathrm{RV}^{\mathrm{FF}}_{it}$ & $\log\mathrm{RV}^{\mathrm{sem}}_{it}$ (OOS) & $N_{\mathrm{obs}}$ \\
\midrule
Qtrly FE: MAD $D_{i,t-1}$ & $-0.007$ ($-0.48$) & $-0.020$ ($-1.23$) & $-0.020$ ($-0.48$) & 3,700 / 1,200 \\
Qtrly FE: Pairwise $G_{i,t-1}^{\mathrm{U}}$ & $-0.008$ ($-0.56$) & $-0.019$ ($-1.18$) & $-0.024$ ($-0.55$) & 3,700 / 1,200 \\
Qtrly FE: Detach.\ $W_{1,g}$ & $-0.022$ ($-1.13$) & $-0.024$ ($-1.15$) & $-0.040$ ($-1.81$) & 3,700 / 1,200 \\
Annual FE ($T=8$): MAD $D_{i,t-1}$ & $-0.059$ ($-1.75$; $-1.57$) & $-0.077$ ($-1.97$; $-1.99$) & --- & 800 \\
Matched OOS ($T=12$): MAD $D_{i,t-1}$ & $-0.001$ ($-0.03$; $-0.04$) & $-0.017$ ($-0.39$; $-0.43$) & $-0.020$ ($-0.48$; $-0.57$) & 1,200 \\
\bottomrule
\end{tabular}}
\end{table}


\begin{table}[tbp]
\centering\scriptsize
\caption[Contemporaneous four-quarter dispersion--variance co-movement and Granger nulls]{Within-firm contemporaneous four-quarter changes $\Delta_4 G_{i,t}^{\mathrm{U}}$ and $\Delta_4\log\mathrm{RV}_{i,t}$ (firm and sector-by-quarter FE, article-count controls, $N_{\mathrm{obs}}=3,300$ baseline) with predetermined 1Q and 4Q Granger tests. A $+0.05$-radian rise at $\hat\beta=-2.061$ implies $9.8\%$ lower variance and $5.0\%$ lower volatility.}
\label{tab:p4-contemp-dispersion-vol}
\setlength{\tabcolsep}{4pt}
\resizebox{\linewidth}{!}{\begin{tabular}{@{}lrrrrll@{}}
\toprule
Specification & $\hat\beta$ & SE & $t$ & $p$ & SE type & Robustness / Contrast \\
\midrule
Contemp.\ 4Q $\Delta_4 G \to \Delta_4\log\mathrm{RV}^{\mathrm{resid}}$ & $-$2.061 & 0.511 & $-$4.03 & $3.2\times 10^{-4}$ & CGM & All 4 phases $<0$ \\
Contemp.\ 4Q $\Delta_4 G \to \Delta_4\log\mathrm{RV}^{\mathrm{resid}}$ & $-$2.061 & 0.510 & $-$4.04 & $3.1\times 10^{-4}$ & DK(4) & Baseline DK \\
Contemp.\ 4Q $\Delta_4 G \to \Delta_4\log\mathrm{RV}^{\mathrm{total}}$ & $-$2.237 & 0.459 & $-$4.87 & $2.7\times 10^{-5}$ & CGM & Total log-var \\
Contemp.\ 4Q excl.\ 2020 (resid) & $-$1.590 & 0.570 & $-$2.79 & 0.010 & CGM & DK $t=-2.79$ \\
Contemp.\ 4Q + nonlinear vol/crash controls & $-$1.926 & 0.503 & $-$3.83 & $5.6\times 10^{-4}$ & CGM & Atten.\ 6.5\% \\
Contemp.\ 4Q negative-return quarters & $-$1.742 & 0.844 & $-$2.06 & 0.047 & CGM & Downside \\
Contemp.\ 4Q positive-return quarters & $-$2.147 & 0.672 & $-$3.20 & 0.0031 & CGM & Diff $t=+0.43$ \\
\midrule
Strict 1Q Granger $\Delta G_t \to \Delta\log\mathrm{RV}^{\mathrm{resid}}_{t+1}$ & +0.156 & 0.303 & +0.52 & 0.608 & CGM & Lag-2 $t=+0.07$ \\
Strict 1Q reverse $\Delta\log\mathrm{RV}^{\mathrm{resid}}_t \to \Delta G_{t+1}$ & $-$0.0014 & 0.0009 & $-$1.47 & 0.150 & CGM & Total $t=-1.00$ \\
Strict 4Q Granger $\Delta_4 G_t \to \Delta_4\log\mathrm{RV}^{\mathrm{resid}}_{t+4}$ & $-$0.520 & 0.410 & $-$1.27 & 0.215 & DK(4) & Rev.\ $t=+0.13$ \\
\bottomrule
\end{tabular}}
\end{table}

\begin{table}[tbp]
\centering\scriptsize
\caption[Joint separation of breadth, novelty, and attention]{Joint quarterly two-way FE separation of lagged breadth ($t-1$), contemporaneous novelty ($t$), and attention ($t$); $N_{\mathrm{obs}}=3,500$ for $\mathrm{tot}/\mathrm{FF}$ and 1,200 OOS for $\mathrm{sem}$. Cells report $X$-standardized slopes on raw $\log\mathrm{RV}$ (standard panel controls; CGM clustered $t$). BBST denotes Bali, Bodnaruk, Scherbina, and Tang (2018).}
\label{tab:p4-breadth-innovation}
\setlength{\tabcolsep}{3.5pt}
\resizebox{\linewidth}{!}{\begin{tabular}{llccc}
\toprule
Pillar & Predictor & $\log\mathrm{RV}^{\mathrm{tot}}_{it}$ & $\log\mathrm{RV}^{\mathrm{FF}}_{it}$ & $\log\mathrm{RV}^{\mathrm{sem}}_{it}$ (OOS) \\
\midrule
Breadth & Lagged geodesic MAD $D_{i,t-1}$ & $+0.007$ ($+0.41$) & $-0.000$ ($-0.02$) & $+0.002$ ($+0.05$) \\
Breadth & Lagged market detachment $W_{1,g}(C_{i,t-1},C_{m,t-1})$ & $-0.025$ ($-1.42$) & $-0.035$ ($-1.66$) & $-0.051$ ($-1.85$) \\
Breadth & Lagged 32-topic LDA concentration ($\mathrm{HHI}_{i,t-1}$) & $+0.027$ ($+1.21$) & $+0.039$ ($+1.36$) & $+0.038$ ($+0.97$) \\
Novelty & Linear $\mathrm{MMD}^2_{it}$ (coverage-centroid motion) & $+0.010$ ($+0.75$) & $+0.028$ ($+1.75$) & $+0.010$ ($+0.54$) \\
Novelty & LDA topic shift $\|\Delta\bar\theta_{it}\|_2^2$ & $+0.005$ ($+0.62$) & $-0.012$ ($-1.06$) & $+0.018$ ($+1.36$) \\
Novelty & TF--IDF cosine novelty ($1 - \cos$) & $-0.003$ ($-0.30$) & $-0.012$ ($-0.87$) & $-0.028$ ($-1.16$) \\
Attention & BBST (2018) abnormal news volume & $+0.026$ ($+3.17$) & $+0.034$ ($+2.69$) & $+0.099$ ($+1.64$) \\
\midrule
 & $N_{\mathrm{obs}}$ & 3,500 & 3,500 & 1,200 \\
\bottomrule
\end{tabular}}
\end{table}


\begin{table}[tbp]
\centering\scriptsize
\caption[Linear-level variance decomposition on full-corpus dispersion]{Full-period linear-level variance decomposition on 2017--2025 mean annual $G_i^{\mathrm{U}}$ ($N=100$, unstandardized HC3 OLS without and with Yahoo Finance sector FE). Both $\mathrm{Var}_{\mathrm{tot}}$ (excess returns) and $\mathrm{Var}_{\mathrm{resid}}$ (backward-looking trailing 252-day FF5+MOM residuals) are aligned to the identical 2,375-session window, so row~3 is their exact matched difference. No-FE total-variance denominator is imprecise ($t=-1.88$, $p=0.063$); eight-year predictive FM $r=-0.24$ ($t=-8.14$).}
\label{tab:p4-variance-level-decomp}
\setlength{\tabcolsep}{3.2pt}
\resizebox{\linewidth}{!}{\begin{tabular}{@{}lrrrrrrr@{}}
\toprule
Variance component & $\hat\beta_{\text{no FE}}$ & $t_{\text{no FE}}$ & $p_{\text{no FE}}$ & $\hat\beta_{\text{Sec FE}}$ & $t_{\text{Sec FE}}$ & $p_{\text{Sec FE}}$ & Ratio (no FE / Sec FE) \\
\midrule
Total excess-return variance $\mathrm{Var}_{\mathrm{tot}}$ (2,375d) & $-$0.244 & $-$1.88 & 0.063 & $-$0.343 & $-$2.14 & 0.035 & 100.0\% / 100.0\% \\
Trailing FF5+MOM residual $\mathrm{Var}_{\mathrm{resid}}$ (2,375d) & $-$0.221 & $-$2.26 & 0.026 & $-$0.355 & $-$3.00 & 0.0034 & 90.6\% / 103.6\% \\
Matched difference $\mathrm{Var}_{\mathrm{tot}}-\mathrm{Var}_{\mathrm{resid}}$ (2,375d) & $-$0.023 & $-$0.40 & 0.691 & +0.012 & +0.19 & 0.853 & 9.4\% / $-$3.6\% \\
\bottomrule
\end{tabular}}
\end{table}


\begin{table}[tbp]
\centering\scriptsize
\caption[Full-period dispersion and cross-market detachment across reference centers]{Full-period unconditional cross-sectional regressions (2016-08-03--2026-04-10, $N=100$, 2,435 sessions) on geodesic $W_{1,g}$ and $W_{2,g}$ distance to four reference centers (standardized HC3 $\hat\beta$, $t$, $R^2$). Here $\delta_{\mu_i}$ and $\delta_{\bar\mu}$ denote extrinsic unit-normalized Euclidean means; share regressions are unconditional.}
\label{tab:p4-barycenter-detachment}
\setlength{\tabcolsep}{3.5pt}
\resizebox{\linewidth}{!}{\begin{tabular}{@{}llcccc@{}}
\toprule
Reference center & Metric & $\log\mathrm{Var}(r_i)$ & $\log\mathrm{Var}_{\mathrm{idio}}(r_i)$ & Idio.\ Share ($1-R^2_{\mathrm{FF}}$) & Tracking Error \\
\midrule
Per-firm norm.\ mean ($\delta_{\mu_i}$) & $W_{1,g}$ & $-$0.17 ($-$1.95, 0.028) & $-$0.21 ($-$2.33, 0.045) & $-$0.14 ($-$1.30, 0.018) & $-$0.09 ($-$0.84, 0.007) \\
 & $W_{2,g}$ & $-$0.17 ($-$2.02, 0.030) & $-$0.22 ($-$2.38, 0.047) & $-$0.13 ($-$1.28, 0.018) & $-$0.09 ($-$0.85, 0.007) \\
\midrule
All-firm norm.\ mean ($\delta_{\bar\mu}$) & $W_{1,g}$ & $-$0.08 ($-$0.80, 0.007) & +0.08 (+0.73, 0.006) & +0.27 (+3.16, 0.074) & +0.22 (+2.34, 0.047) \\
 & $W_{2,g}$ & $-$0.08 ($-$0.79, 0.006) & +0.08 (+0.75, 0.006) & +0.27 (+3.13, 0.074) & +0.22 (+2.35, 0.048) \\
\midrule
All-firm $W$-Barycenter ($\bar C$) & $W_{1,g}$ & +0.00 (+0.04, 0.000) & +0.19 (+2.01, 0.035) & +0.34 (+4.26, 0.115) & +0.26 (+2.94, 0.067) \\
 & $W_{2,g}$ & +0.01 (+0.06, 0.000) & +0.19 (+2.01, 0.036) & +0.34 (+4.18, 0.115) & +0.26 (+2.94, 0.069) \\
\midrule
All-firm Pooled ($C_{\mathrm{mkt}}$) & $W_{1,g}$ & +0.03 (+0.34, 0.001) & +0.26 (+3.22, 0.069) & +0.44 (+5.02, 0.195) & +0.34 (+4.31, 0.114) \\
 & $W_{2,g}$ & +0.03 (+0.37, 0.001) & +0.26 (+3.18, 0.069) & +0.44 (+5.04, 0.192) & +0.34 (+4.22, 0.113) \\
\bottomrule
\end{tabular}}
\end{table}

\begin{table}[tbp]
\centering\scriptsize
\caption[Geodesic MAD versus discrete LDA and TNIC concentration]{Geodesic MAD $D_i$ versus discrete concentration across three separate control specifications. Rows~1--2 report pre-2023 OOS standardized cross-sectional slopes with HC3 $t$ ($N=100$, Yahoo Finance sector FE + frozen 32-LDA). Rows~3--6 report two-way FE $X$-standardized slopes with standard panel controls and CGM $t$ (plus $t_{\mathrm{firm}}$ on the separate 16-firm, 77 firm--year TNIC overlap).}
\label{tab:p4-generalization}
\setlength{\tabcolsep}{3.5pt}
\resizebox{\linewidth}{!}{\begin{tabular}{lccccc}
\toprule
Specification & Geodesic MAD $D_i$ & LDA $\mathrm{HHI}$ & LDA Entropy & TNIC $\mathrm{HHI}$ & $R^2$ \\
\midrule
OOS Cross-section $\log\mathrm{Var}_{\mathrm{tot}}$ (+ Sector FE) & $-0.20$ ($-1.53$) & $+0.25$ ($+0.37$) & $+0.26$ ($+0.52$) & --- & 28.8\% \\
OOS Cross-section $\log\mathrm{Var}_{\mathrm{idio}}$ (+ Sector FE) & $-0.29$ ($-2.44$) & $+0.03$ ($+0.05$) & $-0.01$ ($-0.01$) & --- & 37.1\% \\
Quarterly FE $\log\mathrm{RV}^{\mathrm{tot}}_{it}$ ($N_{\mathrm{obs}}=3,700$) & $+0.003$ ($+0.20$) & $-0.069$ ($-1.31$) & $-0.083$ ($-1.42$) & --- & --- \\
Quarterly FE $\log\mathrm{RV}^{\mathrm{FF}}_{it}$ ($N_{\mathrm{obs}}=3,700$) & $-0.012$ ($-0.62$) & $-0.036$ ($-0.60$) & $-0.050$ ($-0.80$) & --- & --- \\
Annual FE + HP TNIC $\log\mathrm{RV}^{\mathrm{tot}}_{it}$ ($N_{\mathrm{obs}}=77$) & $-0.105$ ($-0.76$; $-0.83$) & --- & --- & $-0.005$ ($-0.30$; $-0.11$) & --- \\
Annual FE + HP TNIC $\log\mathrm{RV}^{\mathrm{FF}}_{it}$ ($N_{\mathrm{obs}}=77$) & $-0.167$ ($-1.31$; $-1.31$) & --- & --- & $-0.020$ ($-1.01$; $-0.42$) & --- \\
\bottomrule
\end{tabular}}
\end{table}

\section{Robustness diagnostics and encoder sensitivity}
\label{app:p4-diagnostics}

This appendix documents the finite-sample self-transport checks, ChronoBERT
pretraining-cutoff diagnostics, quarterly intertemporal innovation
regressions, the \citet{glasserman_mamaysky_2019} 4-gram cross-entropy
horse-race, the nine-rung encoder ablation, and inferential-validity checks
supporting \Cref{sec:empirical-design,sec:results} and
\Cref{sec:p4-core-diagnostics}.

\Cref{tab:p4-tav-diagnostics} evaluates $k$-scaling of raw versus split-half
debiased $W_{2,g}^2$ alongside entropic Sinkhorn $\varepsilon$-sweeps,
showing why plug-in balanced optimal transport attenuates or reverses
volatility slopes relative to unbiased kernel and $U$-statistic estimators.
\Cref{tab:p4-tav-controls-pit,tab:p4-pit-diagnostic} report ChronoBERT
pretraining-cutoff diagnostics \citep{he_chronobert_2025}, distinguishing
fixed ChronoBERT-2022 (December~31, 2022 cutoff,
\Cref{tab:p4-pit-diagnostic}, Panel~A) from rolling ChronoBERT-2017--2024
(vintage $\min(\max(\mathrm{year} - 1, 2017), 2024)$,
\Cref{tab:p4-tav-controls-pit} and \Cref{tab:p4-pit-diagnostic}, Panel~B).
Because ChronoBERT is an unaligned masked language model trained without
contrastive embedding fine-tuning (all checkpoints released in 2025), it
separates pretraining-text chronology from contrastive cone geometry: rank-1
market detachment ($R^2 = \ppnum[1]{p4-div-oos-cb-det-share-r2-pct}\%$ on
systematic share) and rank-10 anisotropic systematic-variance recovery ($R^2
  = \ppnum[1]{p4-sys-oos-cb-k10-aff-r2-pct}\%$, $p =
  \ppnum[3]{p4-sys-oos-cb-k10-aff-null-p}$ under centroid-angle PCoA;
  $\ppnum[1]{p4-sys-oos-cbw1-k10-aff-r2-pct}\%$, $p =
\ppnum[3]{p4-sys-oos-cbw1-k10-aff-null-p}$ under $W_{1,g}$ PCoA) persist,
whereas raw within-firm \Cref{hyp:p4-h1} geodesic-MAD slopes attenuate
($\hat\beta = \ppnum[3]{p4-div-oos-cb-madmed-idio-beta}$, $p =
  \ppnum[4]{p4-div-oos-cb-madmed-idio-p}$; annual $t_{\mathrm{firm}} =
  \ppnum[2]{p4-h1-a-cb-ff-madmed-tfirm}$, $p_{\mathrm{firm}} =
\ppnum[4]{p4-h1-a-cb-ff-madmed-pfirm}$).
\Cref{tab:p4-tav-main} reports complementary intertemporal action
regressions, and \Cref{tab:p4-gm19-horserace} reports the matched
\citet{glasserman_mamaysky_2019} 4-gram cross-entropy (relative to a lagged
training corpus) and rolling unusualness horse-race discussed in
\Cref{sec:results-diversification}.

\begin{table}[tbp]
\centering
\scriptsize
\caption[Finite-sample self-transport bias and Sinkhorn diagnostics]{Finite-sample self-transport bias diagnostics for five-year ($k$-scaling, Panel~A) and quarterly Sinkhorn $\varepsilon$-regularized (Panel~B) temporal action against $\log$ FF5+MOM idiosyncratic variance and panel realized volatility.}
\label{tab:p4-tav-diagnostics}
\setlength{\tabcolsep}{4pt}
\resizebox{\linewidth}{!}{\begin{tabular}{lrrrrrr}
\toprule
\multicolumn{7}{l}{\textbf{Panel A: Split-half $k$-scaling on five-year clouds}} \\
$k$ & Mean raw $W_2^2$ & Mean self-OT & Mean debiased & Raw $t_{\mathrm{HC3}}$ & Deb.\ $\hat\beta$ & Deb.\ $t_{\mathrm{HC3}}$ \\
\midrule
40 & 1.251 & 1.171 & 0.080 & -3.06 & +0.147 & +1.45 \\
100 & 1.168 & 1.056 & 0.112 & -2.94 & +0.295 & +3.22 \\
250 & 1.094 & 0.948 & 0.146 & -3.01 & +0.235 & +2.54 \\
500 & 1.043 & 0.866 & 0.177 & -3.02 & +0.221 & +2.39 \\
1000 & 0.999 & 0.785 & 0.214 & -2.74 & +0.252 & +2.79 \\
\midrule
\multicolumn{7}{l}{\textbf{Panel B: Entropic Sinkhorn divergence $\varepsilon$-sweep (quarterly, FF5+MOM residual RV)}} \\
$\varepsilon$ & $\hat\beta$ & $t_{\mathrm{HC3}}$ & Spearman $\rho$ & FE $t_{\text{2-way}}$ & HR $\mathrm{MMD}^2$ $t$ & HR Sinkhorn $t$ \\
\midrule
0.05 & -0.307 & -3.39 & -0.373 & -5.29 & +2.90 & -1.22 \\
0.10 & -0.284 & -3.16 & -0.343 & -5.55 & +3.07 & -1.23 \\
0.25 & +0.010 & +0.09 & -0.037 & -2.05 & +4.06 & -0.99 \\
0.50 & +0.293 & +2.62 & +0.259 & +0.49 & +2.70 & -0.84 \\
1.00 & +0.365 & +3.46 & +0.356 & +1.24 & +1.87 & -0.77 \\
2.00 & +0.384 & +3.69 & +0.389 & +1.52 & +1.61 & -0.75 \\
5.00 & +0.392 & +3.77 & +0.407 & +1.66 & +1.52 & -0.74 \\
\midrule
\multicolumn{7}{l}{\textbf{Panel C: Matched Hemisphere-Gelbrich decomposition and Wald tests}} \\
Outcome & $\hat\beta_A$ ($t_A$) & $\hat\beta_R$ ($t_R$) & $p(\beta_R=0)$ & $p(\beta_A=\beta_R)$ & $p(\text{joint})$ & Partial $R^2$ (\%) \\
\midrule
FF5+MOM $\log\mathrm{RV}^{\mathrm{resid}}_{it}$ & +2.981 (+2.46) & -2.403 (-5.42) & $<0.001$ & $<0.001$ & $<0.001$ & 2.27 \\
Lead $\log\mathrm{RV}^{\mathrm{resid}}_{i,t+1}$ & +2.227 (+1.56) & -2.004 (-4.68) & $<0.001$ & 0.007 & $<0.001$ & 1.57 \\
Rolling $\log\|\Delta\hat\beta_{it}\|_2^2$ & +3.690 (+1.81) & -2.749 (-3.66) & $<0.001$ & 0.006 & $<0.001$ & 0.84 \\
Systematic placebo $\log\mathrm{RV}^{\mathrm{sys}}_{it}$ & +0.663 (+0.56) & -1.135 (-2.21) & 0.027 & 0.219 & 0.083 & 0.54 \\
\bottomrule
\end{tabular}}
\end{table}

\begin{table}[tbp]
\centering
\scriptsize
\caption[Temporal action controls and rolling ChronoBERT robustness]{Article-count, lagged-volatility, sector, and rolling ChronoBERT-2017--2024 pretraining-cutoff robustness for temporal information action. Each transition $(q_0, q_1)$ with $q_1 \ge 2018\mathrm{Q}1$ uses the pre-outcome vintage $\min(\max(\mathrm{year}(q_1)-1, 2017), 2024)$ (checkpoints released 2025).}
\label{tab:p4-tav-controls-pit}
\setlength{\tabcolsep}{4pt}
\resizebox{\linewidth}{!}{\begin{tabular}{lrrrrr}
\toprule
\multicolumn{6}{l}{\textbf{Panel A: Quarterly cross-section controlling for article count and sector FEs}} \\
Metric & $\hat\beta$ & $t_{\mathrm{HC3}}$ & $p_{\mathrm{HC3}}$ & Total $R^2$ (\%) & Spearman $\rho$ \\
\midrule
Linear $\mathrm{MMD}^2$ & +0.425 & +4.38 & $<0.001$ & 39.5 & --- \\
Geodesic energy & +0.407 & +4.08 & $<0.001$ & 38.8 & --- \\
Debiased $W_2^2$ & +0.174 & +1.56 & 0.121 & 29.7 & --- \\
Raw $W_2^2$ & -0.412 & -4.64 & $<0.001$ & 40.9 & --- \\
\midrule
\multicolumn{6}{l}{\textbf{Panel B: Two-way FE controlling for $\log(1+N_{\mathrm{art}})$ and $\log\mathrm{RV}^{\mathrm{resid}}_{i,t-1}$}} \\
Outcome / Metric & $N_{\mathrm{obs}}$ & Partial $r$ & $t_{\mathrm{homo}}$ & $t_{\text{2-way}}$ & $p_{\text{2-way}}$ \\
\midrule
$\log\mathrm{RV}^{\mathrm{resid}}_{it}$: Linear $\mathrm{MMD}^2$ & 3,700 & +0.038 & +2.29 & +1.75 & 0.080 \\
$\log\mathrm{RV}^{\mathrm{resid}}_{it}$: Geodesic energy & 3,700 & +0.038 & +2.27 & +1.71 & 0.088 \\
$\log\mathrm{RV}^{\mathrm{resid}}_{it}$: Debiased $W_2^2$ & 3,082 & -0.003 & -0.16 & -0.14 & 0.885 \\
$\log\mathrm{RV}^{\mathrm{resid}}_{it}$: Raw $W_2^2$ & 3,082 & -0.087 & -4.75 & -4.23 & $<0.001$ \\
$|\Delta\log\mathrm{RV}^{\mathrm{resid}}_{it}|$: Linear $\mathrm{MMD}^2$ & 3,700 & +0.050 & +3.02 & +1.88 & 0.060 \\
$|\Delta\log\mathrm{RV}^{\mathrm{resid}}_{it}|$: Geodesic energy & 3,700 & +0.049 & +2.93 & +1.84 & 0.066 \\
$|\Delta\log\mathrm{RV}^{\mathrm{resid}}_{it}|$: Debiased $W_2^2$ & 3,082 & +0.011 & +0.61 & +0.55 & 0.582 \\
$|\Delta\log\mathrm{RV}^{\mathrm{resid}}_{it}|$: Raw $W_2^2$ & 3,082 & +0.017 & +0.93 & +0.95 & 0.343 \\
\midrule
\multicolumn{6}{l}{\textbf{Panel C: Strictly pre-quarter ChronoBERT PIT audit (2018--2026)}} \\
PIT Cross-section (Linear $\mathrm{MMD}^2$) & 100 & +0.393 & --- & +3.18 & 0.002 \\
PIT Cross-section (Geodesic energy) & 100 & +0.394 & --- & +3.55 & $<0.001$ \\
PIT Cross-section (Debiased $W_2^2$) & 100 & +0.337 & --- & +3.34 & 0.001 \\
PIT Cross-section (Raw $W_2^2$) & 100 & +0.045 & --- & +0.50 & 0.617 \\
PIT FE ($\log\mathrm{RV}^{\mathrm{resid}}_{it}$: Linear $\mathrm{MMD}^2$) & 3,300 & +0.014 & +0.78 & +0.81 & 0.421 \\
PIT FE ($\log\mathrm{RV}^{\mathrm{resid}}_{it}$: Geodesic energy) & 3,300 & +0.012 & +0.67 & +0.63 & 0.530 \\
PIT FE ($\log\mathrm{RV}^{\mathrm{resid}}_{it}$: Debiased $W_2^2$) & 2,794 & -0.009 & -0.47 & -0.44 & 0.662 \\
PIT FE ($\log\mathrm{RV}^{\mathrm{resid}}_{it}$: Raw $W_2^2$) & 2,794 & -0.048 & -2.46 & -2.11 & 0.043 \\
PIT FE ($|\Delta\log\mathrm{RV}^{\mathrm{resid}}_{it}|$: Linear $\mathrm{MMD}^2$) & 3,300 & +0.052 & +2.91 & +2.87 & 0.007 \\
PIT FE ($|\Delta\log\mathrm{RV}^{\mathrm{resid}}_{it}|$: Geodesic energy) & 3,300 & +0.052 & +2.92 & +2.93 & 0.006 \\
PIT FE ($|\Delta\log\mathrm{RV}^{\mathrm{resid}}_{it}|$: Debiased $W_2^2$) & 2,794 & +0.029 & +1.49 & +1.64 & 0.111 \\
PIT FE ($|\Delta\log\mathrm{RV}^{\mathrm{resid}}_{it}|$: Raw $W_2^2$) & 2,794 & +0.024 & +1.26 & +1.32 & 0.198 \\
PIT FE + ctrl ($\log\mathrm{RV}^{\mathrm{resid}}_{it}$: Linear $\mathrm{MMD}^2$) & 3,300 & -0.009 & -0.53 & -0.54 & 0.591 \\
PIT FE + ctrl ($\log\mathrm{RV}^{\mathrm{resid}}_{it}$: Geodesic energy) & 3,300 & -0.011 & -0.60 & -0.60 & 0.550 \\
PIT FE + ctrl ($\log\mathrm{RV}^{\mathrm{resid}}_{it}$: Debiased $W_2^2$) & 2,794 & -0.024 & -1.24 & -1.23 & 0.218 \\
PIT FE + ctrl ($\log\mathrm{RV}^{\mathrm{resid}}_{it}$: Raw $W_2^2$) & 2,794 & -0.046 & -2.35 & -2.53 & 0.011 \\
PIT FE + ctrl ($|\Delta\log\mathrm{RV}^{\mathrm{resid}}_{it}|$: Linear $\mathrm{MMD}^2$) & 3,300 & +0.043 & +2.44 & +2.57 & 0.010 \\
PIT FE + ctrl ($|\Delta\log\mathrm{RV}^{\mathrm{resid}}_{it}|$: Geodesic energy) & 3,300 & +0.044 & +2.46 & +2.62 & 0.009 \\
PIT FE + ctrl ($|\Delta\log\mathrm{RV}^{\mathrm{resid}}_{it}|$: Debiased $W_2^2$) & 2,794 & +0.023 & +1.21 & +1.33 & 0.183 \\
PIT FE + ctrl ($|\Delta\log\mathrm{RV}^{\mathrm{resid}}_{it}|$: Raw $W_2^2$) & 2,794 & +0.025 & +1.31 & +1.40 & 0.161 \\
\bottomrule
\end{tabular}}
\end{table}

\begin{table}[tbp]
\centering\scriptsize
\caption[ChronoBERT pretraining-cutoff diagnostic for diversification and anisotropy]{ChronoBERT diagnostic (2016-08-03--2026-04-10, $N=100$; unaligned MLMs, \texttt{manelalab/chrono-bert-v1-YYYY1231}, released 2025). Panel~A uses fixed ChronoBERT-2022 (2022-12-31 cutoff; logged affine SPF predictors). Panel~B uses rolling ChronoBERT-2017--2024 ($\min(\max(\mathrm{year}-1,2017),2024)$); dual $N_{\mathrm{obs}}$ counts apply to $\mathrm{tot}/\mathrm{FF}$ vs.\ OOS $\mathrm{sem}$.}
\label{tab:p4-pit-diagnostic}
\setlength{\tabcolsep}{3.5pt}
\resizebox{\linewidth}{!}{\begin{tabular}{lcccc}
\toprule
\multicolumn{5}{l}{\textbf{Panel A: Cross-sectional OOS, fixed ChronoBERT-2022 ($N=100$)}} \\
Predictor & $\log\mathrm{Var}_{\mathrm{tot}}$ & $\log\mathrm{Var}_{\mathrm{sys}}$ & $\log\mathrm{Var}_{\mathrm{idio}}$ & Sys.\ Share \\
\midrule
Geodesic-median MAD $D_i$ (pre-2023 $\to$ OOS) & $-0.09$ ($-1.00$, $0.8\%$) & $-0.07$ ($-0.79$, $0.5\%$) & $-0.04$ ($-0.44$, $0.2\%$) & $-0.10$ ($-0.84$, $0.9\%$) \\
Pairwise dispersion $G_i^{\mathrm{U}}$ (pre-2023 $\to$ OOS) & $-0.09$ ($-1.01$, $0.8\%$) & $-0.07$ ($-0.82$, $0.6\%$) & $-0.03$ ($-0.39$, $0.1\%$) & $-0.10$ ($-0.90$, $1.1\%$) \\
Market detachment $W_{1,g}(C_i,C_m)$ (pre-2023 $\to$ OOS) & $+0.12$ ($+1.27$, $1.4\%$) & $-0.14$ ($-2.19$, $1.8\%$) & $+0.25$ ($+2.84$, $6.3\%$) & $-0.31$ ($-4.52$, $9.5\%$) \\
Non-white SPF $K=10$, centroid-angle PCoA ($p=0.005$) & --- & $+0.48$ ($+5.84$, $23.5\%$) & --- & $+0.40$ ($+4.88$, $16.1\%$) \\
Non-white SPF $K=10$, $W_{1,g}$ PCoA ($p=0.002$) & --- & $+0.55$ ($+7.19$, $30.5\%$) & --- & $+0.47$ ($+5.61$, $22.3\%$) \\
\midrule
\multicolumn{5}{l}{\textbf{Panel B: Lagged two-way FE, rolling ChronoBERT-2017--2024 panels (firm + period FE)}} \\
Specification & $\log\mathrm{RV}^{\mathrm{tot}}_{it}$ & $\log\mathrm{RV}^{\mathrm{FF}}_{it}$ & $\log\mathrm{RV}^{\mathrm{sem}}_{it}$ (OOS) & $N_{\mathrm{obs}}$ \\
\midrule
Quarterly FE, ChronoBERT PIT: Geodesic MAD $D_{i,t-1}$ & $-0.003$ ($-0.21$) & $-0.008$ ($-0.44$) & $-0.015$ ($-0.48$) & 3,200 / 1,200 \\
Annual FE, ChronoBERT PIT ($T=7$): Geodesic MAD $D_{i,t-1}$ & $-0.013$ ($-0.31$; $-0.45$) & $-0.046$ ($-1.43$; $-1.54$) & --- & 700 \\
Matched OOS Qtrs ($T=12$), ChronoBERT PIT: MAD $D_{i,t-1}$ & $-0.007$ ($-0.29$; $-0.34$) & $-0.022$ ($-0.75$; $-1.07$) & $-0.015$ ($-0.48$; $-0.69$) & 1,200 \\
\bottomrule
\end{tabular}}
\end{table}

\begin{table}[tbp]
\centering
\linespread{1.05}\selectfont
\scriptsize
\caption[Temporal information action and return volatility]{Temporal information action and return volatility (2016-08-03--2026-04-10, $N=100$, $Q=38$). Panel~A regresses standardized $\log$ FF5+MOM idiosyncratic variance (systematic variance in placebo) on standardized mean temporal action (HC3 $t$, Spearman $\rho$). Panel~B reports two-way FE partial correlations on FF5+MOM residual RV and $|\Delta\log\mathrm{RV}|$ (two-way clustered $t$).}
\label{tab:p4-tav-main}
\setlength{\tabcolsep}{4pt}
\renewcommand{\arraystretch}{0.92}
\resizebox{\linewidth}{!}{\begin{tabular}{lrrrrr}
\toprule
\multicolumn{6}{l}{\textbf{Panel A: Cross-sectional idiosyncratic volatility ($\log \mathrm{Var}_{\mathrm{idio}}$)}} \\
Metric & $\hat\beta$ & $t_{\mathrm{HC3}}$ & $p_{\mathrm{HC3}}$ & $R^2$ (\%) & Spearman $\rho$ \\
\midrule
\multicolumn{6}{l}{\textit{Quarterly cross-section}} \\
Linear $\mathrm{MMD}^2$ & +0.421 & +4.10 & $<0.001$ & 17.7 & +0.468 \\
Geodesic energy & +0.414 & +4.00 & $<0.001$ & 17.2 & +0.468 \\
Debiased $W_2^2$ & +0.241 & +2.29 & 0.024 & 5.8 & +0.264 \\
Raw $W_2^2$ & -0.327 & -3.65 & $<0.001$ & 10.7 & -0.393 \\
\midrule
\multicolumn{6}{l}{\textit{Annual cross-section}} \\
Linear $\mathrm{MMD}^2$ & +0.274 & +1.85 & 0.068 & 7.5 & +0.409 \\
Geodesic energy & +0.267 & +1.86 & 0.066 & 7.1 & +0.410 \\
Debiased $W_2^2$ & +0.293 & +2.54 & 0.013 & 8.6 & +0.316 \\
Raw $W_2^2$ & -0.302 & -3.39 & 0.001 & 9.1 & -0.361 \\
\midrule
\multicolumn{6}{l}{\textit{Five-year cross-section}} \\
Linear $\mathrm{MMD}^2$ & +0.212 & +2.21 & 0.030 & 4.5 & +0.193 \\
Geodesic energy & +0.203 & +2.11 & 0.038 & 4.1 & +0.206 \\
Debiased $W_2^2$ & +0.203 & +2.22 & 0.029 & 4.1 & +0.221 \\
Raw $W_2^2$ & -0.267 & -2.96 & 0.004 & 7.1 & -0.317 \\
\midrule
Quarterly systematic-variance placebo ($\mathrm{MMD}^2$) & +0.115 & +1.11 & 0.271 & 1.3 & +0.093 \\
\midrule
\multicolumn{6}{l}{\textbf{Panel B: Two-way fixed-effects panel (firm + quarter FE)}} \\
Metric & $N_{\mathrm{obs}}$ & Partial $r$ & $t_{\mathrm{homo}}$ & $t_{\text{2-way}}$ & $p_{\text{2-way}}$ \\
\midrule
\multicolumn{6}{l}{\textit{Two-way FE: $\log\mathrm{RV}^{\mathrm{resid}}_{it}$}} \\
Linear $\mathrm{MMD}^2$ & 3,700 & +0.058 & +3.46 & +2.30 & 0.027 \\
Geodesic energy & 3,700 & +0.058 & +3.45 & +2.24 & 0.032 \\
Debiased $W_2^2$ & 3,082 & -0.005 & -0.29 & -0.25 & 0.805 \\
Raw $W_2^2$ & 3,082 & -0.134 & -7.35 & -4.79 & $<0.001$ \\
\midrule
\multicolumn{6}{l}{\textit{Two-way FE: $|\Delta\log\mathrm{RV}^{\mathrm{resid}}_{it}|$}} \\
Linear $\mathrm{MMD}^2$ & 3,700 & +0.061 & +3.67 & +2.30 & 0.027 \\
Geodesic energy & 3,700 & +0.060 & +3.58 & +2.26 & 0.030 \\
Debiased $W_2^2$ & 3,082 & +0.012 & +0.67 & +0.61 & 0.547 \\
Raw $W_2^2$ & 3,082 & +0.001 & +0.06 & +0.07 & 0.946 \\
\bottomrule
\end{tabular}}
\end{table}

\begin{table}[tbp]
\centering\footnotesize
\setlength{\tabcolsep}{4pt}
\caption[Glasserman--Mamaysky (2019) entropy and unusualness horse-race]{Matched horse-race against Glasserman and Mamaysky (2019) 4-gram plug-in entropy and rolling unusualness ($\mathrm{ENTALL}$). Panel~A reports cross-sectional standardized $\hat\beta$ and HC3 $t$ ($N=100$). Panel~B reports quarterly two-way FE $X$-standardized slopes ($N_{\mathrm{obs}}=3,300$, CGM $t$, controlling for lagged $\log\mathrm{RV}^{\mathrm{resid}}$ and $\log(1+N_{\mathrm{art}})$).}
\label{tab:p4-gm19-horserace}
\resizebox{\linewidth}{!}{%
\begin{tabular}{@{}lrrrr@{}}
\toprule
\multicolumn{5}{@{}l}{\textit{Panel A: Cross-sectional diversification horse-race (both-$X$-and-$Y$ standardized $\hat\beta$ and HC3 $t$)}} \\
Specification & Geodesic $G_i^{\mathrm{U}}$ & GM19 4-gram entropy & LDA HHI / Entropy & $R^2$ \\
\midrule
$\log\mathrm{Var}_{\mathrm{idio}}$: GM19 plug-in entropy alone & --- & $-0.231$ ($-2.36$) & --- & 5.3\% \\
$\log\mathrm{Var}_{\mathrm{idio}}$: Geodesic $G_i^{\mathrm{U}}$ + GM19 entropy & $-0.167$ ($-1.27$) & $-0.150$ ($-1.16$) & --- & 7.5\% \\
$\log\mathrm{Var}_{\mathrm{idio}}$: + LDA + Sector FE & $-0.313$ ($-1.98$) & $-0.252$ ($-1.63$) & $+0.127$ ($+0.24$) / $+0.212$ ($+0.43$) & 35.6\% \\
$\log\mathrm{Var}_{\mathrm{tot}}$: GM19 plug-in entropy alone & --- & $-0.117$ ($-1.28$) & --- & 1.4\% \\
$\log\mathrm{Var}_{\mathrm{tot}}$: Geodesic $G_i^{\mathrm{U}}$ + GM19 entropy & $-0.192$ ($-1.57$) & $-0.022$ ($-0.19$) & --- & 4.2\% \\
$\log\mathrm{Var}_{\mathrm{tot}}$: + LDA + Sector FE & $-0.301$ ($-1.86$) & $-0.011$ ($-0.07$) & $+0.265$ ($+0.44$) / $+0.391$ ($+0.74$) & 29.7\% \\
\midrule
\multicolumn{5}{@{}l}{\textit{Panel B: Quarterly two-way FE temporal volatility horse-race (CGM clustered $t$)}} \\
Predictor & \multicolumn{2}{c}{$\log\mathrm{RV}^{\mathrm{resid}}_{it}$} & \multicolumn{2}{c}{$|\Delta\log\mathrm{RV}^{\mathrm{resid}}_{it}|$} \\
 & Standalone & Joint horse-race & Standalone & Joint horse-race \\
\midrule
Linear $\mathrm{MMD}^2$ (centroid motion) & $+0.019$ ($+1.82$) & $+0.034$ ($+2.65$) & $+0.018$ ($+1.75$) & $+0.020$ ($+1.44$) \\
Geodesic energy $\mathcal{E}_g$ & $+0.019$ ($+1.78$) & --- & $+0.017$ ($+1.71$) & --- \\
GM (2019) 4-gram unusualness ($\mathrm{ENTALL}$) & $+0.002$ ($+0.20$) & $+0.004$ ($+0.37$) & $+0.004$ ($+0.52$) & $+0.004$ ($+0.65$) \\
GM (2019) plug-in 4-gram entropy & $-0.006$ ($-0.51$) & $-0.004$ ($-0.30$) & $-0.003$ ($-0.25$) & $-0.004$ ($-0.36$) \\
BFKR (2019) LDA topic shift & $+0.001$ ($+0.12$) & $-0.009$ ($-1.09$) & $+0.010$ ($+1.16$) & $+0.004$ ($+0.38$) \\
BFKR (2019) LDA topic entropy & $+0.001$ ($+0.05$) & $+0.008$ ($+0.29$) & $+0.036$ ($+2.37$) & $+0.041$ ($+2.40$) \\
Tetlock (2011) TF--IDF cosine novelty & $-0.013$ ($-0.96$) & $-0.028$ ($-1.91$) & $+0.005$ ($+0.40$) & $-0.010$ ($-0.73$) \\
BBST (2018) abnormal news volume & $+0.096$ ($+2.87$) & $+0.101$ ($+3.43$) & $+0.007$ ($+0.26$) & $+0.004$ ($+0.16$) \\
\bottomrule
\end{tabular}%
}
\end{table}

\subsection{Encoder, Matryoshka, and pretraining sensitivity}
\label{app:p4-nine-rung}

\Cref{tab:p4-nine-rung-ablation} maps cross-sectional \Cref{hyp:p4-h1} slopes
and quarterly \Cref{hyp:p4-h4} two-way fixed-effects innovation slopes across
nine representation specifications: Qwen3-8B (4,096d), Matryoshka truncations
down to 32d, smaller contrastive encoders (Qwen3-4B, Qwen3-0.6B,
EmbeddingGemma-300M, BGE-M3, and BGE-large-en-v1.5), fixed-vintage
ChronoBERT-2022, matched-compute static MLM and CLM pretraining controls, and
a lexical TF--IDF document-cloud baseline.
Contrastive Qwen3 embeddings preserve wide angular dispersion across scale
and dimension, sustaining negative residual-variance slopes for Qwen3-0.6B
($t = \ppnum[2]{p4-ab-qwen06b-h1-idio-t}$) and 32d Matryoshka truncation ($t
= \ppnum[2]{p4-ab-mrl32-h1-idio-t}$), alongside lexical TF--IDF clouds
($\hat\beta = \ppnum[3]{p4-ab-tfidf-h1-idio-beta}$, $t =
\ppnum[2]{p4-ab-tfidf-h1-idio-t}$).
By contrast, EmbeddingGemma-300M ($t = \ppnum[2]{p4-ab-gemma-h1-idio-t}$),
BGE-M3 ($t = \ppnum[2]{p4-ab-bgem3-h1-idio-t}$), BGE-large-en-v1.5, fixed-vintage
ChronoBERT-2022 ($\hat\beta = \ppnum[3]{p4-ab-cb-h1-idio-beta}$, $t =
\ppnum[2]{p4-ab-cb-h1-idio-t}$), and static non-contrastive MLM and CLM
checkpoints display tighter cones and attenuated within-firm slopes.
Removing the global mean and top three principal components (ABTT-3) or
applying ZCA whitening opens the ChronoBERT-2022 cone and restores a strong
pre-2023 out-of-sample residual-variance slope ($\hat\beta =
  \ppnum[3]{p4-cone-cb-oos-abtt3-idio-beta}$, $t =
  \ppnum[2]{p4-cone-cb-oos-abtt3-idio-t}$; ZCA $t =
\ppnum[2]{p4-cone-cb-oos-zca-idio-t}$), while freezing the TF--IDF vocabulary
before 2023 yields $\hat\beta = \ppnum[3]{p4-cone-tfidf-pre2023-idio-beta}$
($t = \ppnum[2]{p4-cone-tfidf-pre2023-idio-t}$).

\begin{table}[tbp]
\centering\footnotesize
\setlength{\tabcolsep}{4pt}
\caption[Nine-rung encoder and Matryoshka dispersion ablation]{Nine-rung encoder, Matryoshka (32--4096-d), fixed-vintage ChronoBERT-2022, matched-compute MLM/CLM, and TF--IDF ablation. Cols.~2--5 report full-period (2016--2026) 128-article empirical $G_i^{\mathrm{U}}$ slopes on trailing FF5+MOM $\log\mathrm{Var}_{\mathrm{idio}}$ and $\log\mathrm{Var}_{\mathrm{tot}}$ (HC3 $t$). Cols.~6--7 report quarterly two-way FE innovation slopes (CGM $t$).}
\label{tab:p4-nine-rung-ablation}
\resizebox{\linewidth}{!}{%
\begin{tabular}{@{}lrrrrrr@{}}
\toprule
Representation / Rung & $\bar G$ & Cross-sec.\ $\log\mathrm{Var}_{\mathrm{idio}}$ ($t$) & Spearman $\rho$ & Cross-sec.\ $\log\mathrm{Var}_{\mathrm{tot}}$ ($t$) & Qtrly $\mathrm{MMD}^2$ ($t$) & Qtrly $\mathcal{E}_g$ ($t$) \\
\midrule
\multicolumn{7}{@{}l}{\textit{Panel A: Primary contrastive encoder}} \\
Qwen3-8B (4096-d) & 1.260 & $-0.240$ ($-2.56$) & $-0.264$ & $-0.203$ ($-2.29$) & $+0.015$ ($+1.50$) & $+0.015$ ($+1.45$) \\
\midrule
\multicolumn{7}{@{}l}{\textit{Panel B: Matryoshka truncation ladder (Qwen3-8B, 32--1024-d)}} \\
Qwen3-8B MRL (1024-d) & 1.242 & $-0.236$ ($-2.52$) & $-0.274$ & $-0.202$ ($-2.24$) & $+0.015$ ($+1.49$) & $+0.015$ ($+1.44$) \\
Qwen3-8B MRL (256-d) & 1.212 & $-0.191$ ($-2.15$) & $-0.198$ & $-0.182$ ($-2.14$) & $+0.014$ ($+1.46$) & $+0.014$ ($+1.46$) \\
Qwen3-8B MRL (64-d) & 1.130 & $-0.231$ ($-2.67$) & $-0.253$ & $-0.217$ ($-2.42$) & $+0.010$ ($+1.05$) & $+0.011$ ($+1.17$) \\
Qwen3-8B MRL (32-d) & 1.093 & $-0.199$ ($-2.42$) & $-0.196$ & $-0.176$ ($-2.07$) & $+0.010$ ($+0.93$) & $+0.011$ ($+1.05$) \\
\midrule
\multicolumn{7}{@{}l}{\textit{Panel C: Cross-encoder architecture and scale ladder}} \\
Qwen3-4B (2560-d) & 1.305 & $-0.265$ ($-2.95$) & $-0.294$ & $-0.217$ ($-2.49$) & $+0.014$ ($+1.36$) & $+0.014$ ($+1.27$) \\
Qwen3-0.6B (1024-d) & 1.288 & $-0.245$ ($-2.23$) & $-0.280$ & $-0.207$ ($-2.11$) & $+0.014$ ($+1.34$) & $+0.014$ ($+1.27$) \\
EmbeddingGemma-300M (768-d) & 1.186 & $-0.098$ ($-1.07$) & $-0.119$ & $-0.120$ ($-1.29$) & $+0.009$ ($+0.96$) & $+0.009$ ($+0.96$) \\
BGE-M3 (1024-d) & 1.051 & $-0.092$ ($-0.97$) & $-0.082$ & $-0.133$ ($-1.35$) & $+0.008$ ($+0.88$) & $+0.007$ ($+0.80$) \\
BGE-large-en-v1.5 (1024-d) & 1.003 & $-0.096$ ($-1.04$) & $-0.101$ & $-0.124$ ($-1.31$) & $+0.008$ ($+0.79$) & $+0.008$ ($+0.71$) \\
\midrule
\multicolumn{7}{@{}l}{\textit{Panel D: Fixed-vintage masked language model control (unaligned MLM, 2022-12-31 cutoff)}} \\
ChronoBERT-2022 (MLM, 768-d) & 0.169 & $+0.031$ ($+0.34$) & $+0.034$ & $-0.038$ ($-0.45$) & $-0.004$ ($-0.47$) & $-0.005$ ($-0.62$) \\
\midrule
\multicolumn{7}{@{}l}{\textit{Panel E: Matched-compute MLM vs.\ CLM pretraining controls (128/firm, static)}} \\
Matched-compute 610M-CLM (1152-d, static) & 0.873 & $+0.102$ ($+0.99$) & $+0.105$ & $-0.007$ ($-0.07$) & --- & --- \\
Matched-compute 610M-MLM30 (1152-d, static) & 0.744 & $-0.006$ ($-0.07$) & $-0.016$ & $-0.088$ ($-0.97$) & --- & --- \\
Matched-compute 610M-MLM40 (1152-d, static) & 0.830 & $-0.048$ ($-0.52$) & $-0.051$ & $-0.099$ ($-1.15$) & --- & --- \\
Matched-compute 610M-MLM50 (1152-d, static) & 0.806 & $-0.089$ ($-0.96$) & $-0.081$ & $-0.119$ ($-1.35$) & --- & --- \\
\midrule
\multicolumn{7}{@{}l}{\textit{Panel F: Lexical TF--IDF document-cloud baseline (128/firm, static)}} \\
TF-IDF doc cloud (4096-feat, static) & 1.457 & $-0.314$ ($-3.96$) & $-0.342$ & $-0.235$ ($-2.87$) & --- & --- \\
\midrule
\multicolumn{7}{@{}l}{\textit{Panel G: Cone-centered/whitened ChronoBERT-2022 and frozen pre-2023 TF--IDF (128/firm)}} \\
ChronoBERT-2022 mean-centered (full) & 1.483 & $-0.200$ ($-1.61$) & $-0.292$ & $-0.103$ ($-1.43$) & --- & --- \\
ChronoBERT-2022 ABTT-3 (full) & 1.497 & $-0.338$ ($-3.86$) & $-0.388$ & $-0.176$ ($-2.26$) & --- & --- \\
ChronoBERT-2022 ZCA-whitened (full) & 1.511 & $-0.329$ ($-3.86$) & $-0.414$ & $-0.153$ ($-2.27$) & --- & --- \\
ChronoBERT-2022 ABTT-3 (pre-2023 $\to$ OOS) & 1.493 & $-0.333$ ($-4.54$) & $-0.393$ & $-0.224$ ($-2.80$) & --- & --- \\
ChronoBERT-2022 ZCA-whitened (pre-2023 $\to$ OOS) & 1.510 & $-0.333$ ($-4.15$) & $-0.392$ & $-0.172$ ($-2.07$) & --- & --- \\
Frozen pre-2023 TF--IDF (4096-feat, $\to$ OOS) & 1.470 & $-0.304$ ($-3.92$) & $-0.308$ & $-0.203$ ($-2.61$) & --- & --- \\
\bottomrule
\end{tabular}%
}
\end{table}

\subsection{Inferential validity, Nickell bias, and breadth pricing}
\label{app:p4-inferential-validity}

\Cref{tab:p4-diagnostics-validity} reports dynamic two-way fixed-effects
specifications---CGM and \citet{driscoll_kraay_1998} lag-4 standard errors,
the \citet{dhaene_jochmans_2015} half-panel jackknife, static fixed effects,
Wooldridge AR(1), and Pesaran CD---alongside cross-sectional residual
diagnostics across logarithmic and linear
\Cref{thm:p4-white-f-diversification} specifications and non-matched
breadth-sorted FF5+MOM Jensen's $\alpha$ spreads.

\begin{table}[tbp]
\centering\scriptsize
\setlength{\tabcolsep}{3.5pt}
\caption[Inferential validity, Nickell jackknife, and breadth-pricing diagnostics]{Inferential-validity audit. Panel~A compares dynamic two-way FE slopes $\hat\beta_{\mathrm{FE}}$ (CGM $t$; Driscoll--Kraay lag-4 $t$), Dhaene--Jochmans (2015) half-panel jackknife $\hat\beta_{\mathrm{HPJ}}$, static FE, Wooldridge AR(1) $p$, and Pesaran CD. Panel~B reports cross-sectional OLS, Huber RLM, and residual tests ($N=100$). Panel~C tests non-matched breadth-sorted Q5$-$Q1 spreads for FF5+MOM $\alpha$ (Newey--West lag~5).}
\label{tab:p4-diagnostics-validity}
\resizebox{\linewidth}{!}{\begin{tabular}{@{}lccccc@{}}
\toprule
\multicolumn{6}{@{}l}{\textbf{Panel A: Panel Nickell-bias, serial-correlation, and cross-sectional-dependence audit}} \\
Panel specification & Dyn.\ FE ($t_{\mathrm{CGM}}$; $t_{\mathrm{DK}}$) & HPJ $\hat\beta_{\mathrm{HPJ}}$ & Static FE ($t_{\mathrm{CGM}}$) & Wooldr.\ $p$ & Pesaran CD \\
\midrule
Quarterly ($T=37$): $\log\mathrm{RV}^{\mathrm{tot}}$ & $-0.027$ ($-1.61$; $-2.87$) & $-0.032$ & $-0.086$ ($-3.49$) & {<}0.001 & $-3.56$ \\
Quarterly ($T=37$): $\log\mathrm{RV}^{\mathrm{FF}}$ & $-0.042$ ($-2.40$; $-3.89$) & $-0.055$ & $-0.103$ ($-4.03$) & {<}0.001 & $-4.07$ \\
OOS Qtrs ($T=12$): $\log\mathrm{RV}^{\mathrm{tot}}$ & $-0.004$ ($-0.11$; $-0.19$) & $-0.015$ & $-0.043$ ($-1.01$) & 0.012 & $-1.94$ \\
OOS Qtrs ($T=12$): $\log\mathrm{RV}^{\mathrm{FF}}$ & $-0.020$ ($-0.50$; $-0.72$) & $-0.032$ & $-0.062$ ($-1.39$) & 0.151 & $-2.30$ \\
Annual ($T=8$): $\log\mathrm{RV}^{\mathrm{tot}}$ & $-0.079$ ($-2.15$; $-3.89$) & $-0.037$ & $-0.094$ ($-2.42$) & 0.394 & $-1.60$ \\
Annual ($T=8$): $\log\mathrm{RV}^{\mathrm{FF}}$ & $-0.099$ ($-2.41$; $-3.08$) & $-0.071$ & $-0.122$ ($-2.72$) & 0.411 & $-1.70$ \\
\midrule
\multicolumn{6}{@{}l}{\textbf{Panel B: Cross-sectional residual, functional-form (log vs.\ linear), and influence audit ($N=100$)}} \\
Cross-sectional model & OLS $\hat\beta$ ($t_{\mathrm{HC3}}$) & Huber RLM ($p$) & BP / JB $p$ & RESET $p$ & Max Cook $D$ \\
\midrule
Full-sample $\log\mathrm{Var}_{\mathrm{idio}} \sim D_i$ & $-0.213$ ($-2.33$) & $-0.224$ (0.025) & 0.955 / 0.408 & 0.265 & $0.093$ \\
Pre-2023 $\to$ OOS $\log\mathrm{Var}_{\mathrm{idio}} \sim D_i$ & $-0.201$ ($-2.43$) & $-0.200$ (0.054) & 0.638 / 0.316 & 0.492 & $0.094$ \\
Full-sample linear $\mathrm{Var}_{\mathrm{idio}} \sim G_i^{\mathrm{U}}$ (Thm.~\ref{thm:p4-white-f-diversification}) & $-0.193$ ($-1.94$) & $-0.155$ (0.032) & 0.471 / {<}0.001 & 0.490 & $0.208$ \\
Pre-2023 $\to$ OOS linear $\mathrm{Var}_{\mathrm{idio}} \sim G_i^{\mathrm{U}}$ & $-0.190$ ($-1.99$) & $-0.129$ (0.072) & 0.219 / {<}0.001 & 0.584 & $0.185$ \\
\midrule
\multicolumn{6}{@{}l}{\textbf{Panel C: Breadth-sorted quintile FF5+MOM Jensen's $\alpha$ and no-arbitrage check}} \\
Portfolio spread & Ann.\ $\hat\alpha$ & $t_{\mathrm{NW}}$ ($p$) & Excess SR & Ann.\ Vol & Resid.\ BG $p$ \\
\midrule
OOS pre-2023 $D_i$ Q5 (Broad) $-$ Q1 (Narrow) (2023--2026, $T=820$) & $+6.49$\% & $+1.30$ (0.193) & $+0.67$ & $10.07\%$ & 0.083 \\
OOS pre-2023 $D_i$ Q5 $-$ Q1 (IVOL-orth.) (2023--2026, $T=820$) & $+9.45$\% & $+1.88$ (0.061) & $+1.21$ & $9.59\%$ & 0.448 \\
Annual lagged $D_{i,y-1}$ Q5 $-$ Q1 (rebal.) (2018--2025, $T=2,011$) & $-4.84$\% & $-1.39$ (0.164) & $-0.38$ & $11.00\%$ & 0.241 \\
\bottomrule
\end{tabular}}
\end{table}

\fi

\end{document}